\documentclass{aaEC}

\usepackage{graphicx}
\usepackage{natbib}
\usepackage{scalerel}
\usepackage{csquotes}
\usepackage{lastpage}

\usepackage[table]{xcolor}
\usepackage{lscape}

\usepackage[flushleft]{threeparttable}

\usepackage{txfonts}

\usepackage[pdfencoding=auto,psdextra]{hyperref}
\hypersetup{
    colorlinks=true,
    linkcolor=blue,
    filecolor=magenta,      
    urlcolor=blue,
    citecolor=blue
}
\makeatletter
\renewcommand*\aa@pageof{, page \thepage{} of \pageref*{LastPage}}
\makeatother

\usepackage[utf8]{inputenc}

\usepackage[switch, modulo]{lineno}

\usepackage{xspace}
\newcommand{\Euclid}{\textit{Euclid}\xspace}

\defcitealias{2026A&A...711A..37Z}{Paper~I}
\defcitealias{proceedings}{Paper~II}
\begin{document}


\title{Euclid DR1 Legacy Science on Ultracool Dwarfs: A Photometric Study of the Wide Survey}

\newcommand{\orcid}[1]{} 
\author{M.~{\v Z}erjal\orcid{0000-0001-6023-4974}\inst{\ref{aff1},\ref{aff2}}
\and N.~Vitas\orcid{0000-0003-2150-0787}\inst{\ref{aff1},\ref{aff2}}
\and J.~Olivares\orcid{0000-0003-0316-2956}\inst{\ref{aff3}}
\and C.~Dominguez-Tagle\inst{\ref{aff1},\ref{aff2}}
\and S.~Tsilia\orcid{0000-0002-5378-2240}\inst{\ref{aff1},\ref{aff2}}
\and E.~L.~Mart\'in\orcid{0000-0002-1208-4833}\inst{\ref{aff1},\ref{aff2}}
\and N.~Lodieu\orcid{0000-0002-3612-8968}\inst{\ref{aff1},\ref{aff2}}
\and R.~Tata\orcid{0009-0005-1055-5848}\inst{\ref{aff6}}
\and B.~Riaz\orcid{0000-0003-3863-4052}\inst{\ref{affbasmah}}
\and N.~Hu{\' e}lamo\orcid{0000-0002-2711-8143}\inst{\ref{aff.nuria}}
\and S.~Mu\~{n}oz~Torres\orcid{0000-0003-4269-4779}\inst{\ref{aff1}, \ref{aff2}}
\and N.~Sedighi\inst{\ref{aff1},\ref{aff2}}
\and N.~Phan-Bao\orcid{0000-0002-4481-0094}\inst{\ref{aff4},\ref{aff5}}
\and J.-Y.~Zhang\orcid{0000-0001-5392-2701}\inst{\ref{affjerry1}, \ref{affjerry2}}
}

\institute{Instituto de Astrof\'{\i}sica de Canarias, E-38205 La Laguna, Tenerife, Spain\label{aff1}
\and
Universidad de La Laguna, Dpto. Astrof\'\i sica, E-38206 La Laguna, Tenerife, Spain\label{aff2}
\and 
Departamento de Inteligencia Artificial, Universidad Nacional de Educación a Distancia (UNED), c/Juan del Rosal 16, E-28040, Madrid, Spain\label{aff3}
\and 
Department of Physics and Astronomy, Ohio University, Athens, OH 45701, USA\label{aff6}
\and
I. Physikalisches Institut der Universität zu Köln, Zuelpicher Str. 77, D-50937 Köln, Germany\label{affbasmah}
\and
Centro de Astrobiolog\'ia (CAB), CSIC-INTA, ESAC Campus, Camino Bajo del Castillo s/n, 28692 Villanueva de la Ca\~{n}ada, Madrid, Spain\label{aff.nuria}
\and
Department of Physics, International University, VNU-HCM, Ho Chi Minh City, Vietnam\label{aff4}
\and Viet Nam National University Ho Chi Minh City, Vietnam\label{aff5}
\and
Department of Physics and Astronomy, The University of Western Ontario, 1151 Richmond St, London, ON N6A 3K7, Canada\label{affjerry1}
\and
Institute for Earth and Space Exploration, The University of Western Ontario, 1151 Richmond St, London, ON N6A 3K7, Canada\label{affjerry2}
}

\abstract{We present the first photometric catalogue of ultracool dwarf (UCD) candidates from the Euclid Wide Survey (EWS), covering about 1900\,deg$^2$ in \textit{Euclid} Data Release 1 (DR1). It contains 26\,577 L and 1487 T dwarf candidates, most of which are new: 84\% of the L dwarfs and 73\% of the T dwarfs have no counterpart in the literature. We selected the candidates with Gaussian mixture models of UCDs and of background sources in the colour--colour space of all four \textit{Euclid} bands, $I_\mathrm{E}$, $Y_\mathrm{E}$, $J_\mathrm{E}$, and $H_\mathrm{E}$, trained on known UCDs with spectral types from \textit{Euclid} spectra and from the literature, and estimated photometric spectral types from the same colours. The catalogue reaches about 1\,kpc for early L dwarfs and 200\,pc for early T dwarfs. In the 53\,deg$^2$ of the deeper Euclid Deep Survey (EDS), we found a further 5326 L dwarf and 1423 T dwarf candidates, which reach about 2\,kpc for early L dwarfs and 500\,pc for T dwarfs. We derived scale heights of the Galactic thin disc of $317\pm9$\,pc for M7--M9 dwarfs, $263\pm16$\,pc for L0--L3 dwarfs, and $190\pm24$\,pc for L4--L9 dwarfs. We also derived improved spectral type--colour relations in the \textit{Euclid} bands. The size of the sample allowed us to characterise structure in the UCD sequence with much better statistics than before: a sharp drop in the number of objects later than L3 at the stellar/substellar boundary, a population of unusually red L dwarfs, and a gap in the mid-T dwarf sequence that suggests a rapid evolutionary phase after the clouds clear. 
}


\titlerunning{Ultracool dwarfs in Euclid DR1}
\authorrunning{M.~{\v Z}erjal et al.}

\maketitle

\section{\label{sec.intro}Introduction}
The bottom of the main sequence is populated by the lowest-mass stars and extends across the stellar/substellar boundary at $\sim\!0.075\,M_\odot$ \citep{2000ARA&A..38..337C} to brown dwarfs, which cannot sustain hydrogen fusion in their cores, and further to planetary-mass objects below the deuterium-burning limit of $\sim\!13\,M_\mathrm{Jup}$ \citep{2011ApJ...727...57S}. Together, the latest-type stars and the substellar objects are referred to as ultracool dwarfs (UCDs), i.e. objects of spectral type M7 and later \citep{1997AJ....113.1421K}, a boundary that corresponds to the substellar limit at the age of the benchmark Pleiades cluster \citep{1996Martin}. Although UCDs are abundant in the solar neighbourhood -- brown dwarfs alone make up about one fifth of all objects within 20\,pc, with a star-to-brown-dwarf number ratio of 4:1 \citep{2024ApJS..271...55K} -- their intrinsic faintness makes them difficult to find and study, and many questions remain open. The substellar census and the initial mass function are now well constrained within 20--25\,pc \citep{2019ApJ...883..205B, 2021ApJS..253....7K, 2024ApJS..271...55K, 2024ApJ...967..115B}, yet even this census is not complete, and beyond it the samples thin out rapidly: the known L dwarfs reach only $\sim\!100$\,pc, and the T dwarfs considerably less \citep{best_2025_15802304}. Moreover, most known L and T dwarfs lack parallaxes. \textit{Gaia} measures them only for the nearest and brightest objects, mostly late-M and early-L dwarfs \citep{2017MNRAS.469..401S, 2018A&A...619L...8R, 2019MNRAS.485.4423S, 2023A&A...669A.139S, 2023A&A...674A..39G, 2026arXiv261203434G}, and dedicated infrared parallax programmes \citep{2012ApJS..201...19D, 2020AJ....159..257B} were needed to build the first volume-limited sample of L0--T8 dwarfs defined entirely by parallaxes, out to 25\,pc \citep{2021AJ....161...42B}. Other open questions concern the multiplicity of UCDs and its dependence on mass \citep{2007prpl.conf..427B, 2018MNRAS.479.2702F}, the old and metal-poor UCDs of the thick disc and halo, which are rare in current samples \citep{2017MNRAS.464.3040Z}, the ages of UCDs, which for field objects can be inferred mainly statistically from their kinematics \citep{2009AJ....137....1F, 2009ApJ...705.1416R, 2010A&A...512A..37S, 2015ApJS..220...18B, 2021ApJS..257...45H, 2024ApJS..274...40H, 2024ApJ...967..115B}, and their distribution in the Milky Way \citep{2019MNRAS.489.5301C, 2022ApJ...924..114A}. Addressing these questions requires a large census of UCDs that extends to kiloparsec distances, well beyond the scale height of the thin disc.

The first large samples of UCDs were discovered in wide-field surveys such as DENIS
\citep[][e.g. \citealp{1997Delfosse,1997Martin,1999Delfosse,1999Martin}]{1999Epchtein}, 2MASS \citep[][e.g. \citealp{1999ApJ...519..802K,1999ApJ...522L..65B}]{2006AJ....131.1163S}, SDSS \citep[][e.g. \citealp{2002AJ....123.3409H}]{2000AJ....120.1579Y} and UKIDSS \citep[][e.g. \citealp{2010MNRAS.406.1885B,2013MNRAS.433..457B}]{2007MNRAS.379.1599L}. Since then, deeper near-infrared surveys from the ground, such as VHS \citep[][e.g. \citealp{2012A&A...548A..53L}]{2013Msngr.154...35M} and UHS \citep[][e.g. \citealp{2023AJ....166..103S,2025AJ....170..277Z}]{2018MNRAS.473.5113D}, together with multi-epoch observations from space, in particular with WISE \citep[][e.g. \citealp{2011ApJS..197...19K,2011ApJ...743...50C}]{2010AJ....140.1868W}, have enabled the discovery of thousands of UCDs through their colours and large proper motions; for example, the Backyard Worlds: Planet 9 citizen science project has identified $\sim\!3000$ motion-confirmed L and T dwarf candidates \citep{2026AJ....171..341S}. Deep optical photometry from the Dark Energy Survey (DES; \citealp{2016MNRAS.460.1270D}), combined with VHS and WISE photometry and calibrated on known UCDs, yielded catalogues of more than 19\,000 photometric L and T dwarf candidates in the southern sky \citep{2019MNRAS.489.5301C,2023MNRAS.522.1951D}. The recently started Legacy Survey of Space and Time (LSST) at the Vera C. Rubin Observatory is expected to yield a large number of new UCDs \citep{2026ApJ..1004..214H}, as is the upcoming \textit{Nancy Grace Roman} Space Telescope \citep{2019arXiv190205569A,2023arXiv230612363H}.

The \textit{Euclid} space telescope \citep{2025A&A...697A...1E}, now at the beginning of its mission, is particularly well suited to finding UCDs. It combines near-infrared imaging in three bands, $Y_\mathrm{E}$, $J_\mathrm{E}$ and $H_\mathrm{E}$, with the Near-Infrared Spectrometer and Photometer (NISP), with deep optical imaging in the broad $I_\mathrm{E}$ band with the Visible Camera (VIS). UCDs emit most of their flux in the near-infrared and are extremely faint in the optical, so the very red $I_\mathrm{E}-Y_\mathrm{E}$ colour, together with the near-infrared colours, separates them efficiently from other point sources, while the high spatial resolution of VIS helps to separate stars from galaxies. In addition, NISP provides slitless near-infrared spectra of the brighter sources. The first data release, DR1-Foundation, covers $\sim\!2000$\,deg$^2$ \citep{2026arXiv261116510E}, a roughly thirty-fold increase over the Quick Data Release (Q1; \citealp{2026A&A...711A...1E}), while the full \textit{Euclid} Wide Survey will cover $\sim\!14\,000$\,deg$^2$, about a third of the sky.


In \citet[hereafter \citetalias{2026A&A...711A..37Z}]{2026A&A...711A..37Z}, we presented a photometric selection of UCDs in the \textit{Euclid} Quick Data Release (Q1), and \citet{carlos25} and \citet{2026A&A...715A.470V} identified and characterised UCDs spectroscopically in the same data, demonstrating \textit{Euclid}'s capability to find them. \citet{2026arXiv261135138D} and \cite{vitasDR1} subsequently identified UCDs spectroscopically in DR1. In this work, we built on these studies and analysed the DR1-Foundation data. Our aims were (i) to build a catalogue of photometric UCD candidates with photometric spectral types; (ii) to validate it against \textit{Euclid} spectroscopy and existing UCD catalogues, and to assess its completeness and contamination; (iii) to study the colour sequences of L and T dwarfs in \textit{Euclid}; and (iv) to showcase the science that such a large dataset enables, including the location of the stellar/substellar boundary, substructure in the early-T sequence, unusually red L dwarfs, and the vertical distribution of UCDs in the Milky Way.

The structure of this paper is as follows. In Sect.\,\ref{sec.data}, we describe the \textit{Euclid} DR1-Foundation data and the reference set used to guide the selection. Section\,\ref{sec.selection} presents the selection criteria for UCD candidates and the determination of their photometric spectral types. In Sect.\,\ref{sec.discussion}, we evaluate the candidate sample: we validate it against \textit{Euclid} spectroscopy and previously known UCD catalogues and discuss its completeness and contamination; we then explore the colour sequences of L and T dwarfs, the stellar/substellar boundary, the substructure in the early-T sequence, unusually red L dwarfs, and the Galactic distribution of the candidates. We summarise our conclusions in Sect.\,{\color{red}\ref{sec.conclusions}}.



\section{\label{sec.data}Data}
\textit{Euclid}'s DR1-Foundation covers $\sim\!2000$\,deg$^2$ and combines observations from four different programmes \citep{2026arXiv261116510E}. Our work is based mainly on the Euclid Wide Survey (EWS), which forms the backbone of DR1 and contributes 1975\,deg$^2$ \citep{2026arXiv261116510E}. Across the DR1 EWS, the median $5\sigma$ depths measured in 2\arcsec\ apertures are 24.14, 24.30, and 24.29\,mag in $Y_\mathrm{E}$, $J_\mathrm{E}$, and $H_\mathrm{E}$, respectively, and 25.69\,mag in $I_\mathrm{E}$, about 1.5\,mag deeper, with a scatter below 0.2\,mag \citep{2026arXiv261116602E}.

The EWS is complemented by the Euclid Deep Survey (EDS), whose fields are revisited repeatedly throughout the mission to build up depth and reveal ever fainter objects. The EDS consists of three regions, the Euclid Deep Field South (EDFS), Euclid Deep Field Fornax (EDFF), and Euclid Deep Field North (EDFN), which together cover 77\,deg$^2$ in DR1 \citep{2026arXiv261116510E}. These fields were selected for cosmological and extragalactic science, as they overlap with existing deep multi-wavelength surveys. By DR1, they had been visited 10, 2, and 11 times, respectively, with each visit reaching the depth of a single EWS observation \citep{2026arXiv261116510E}. The \textit{Euclid} archive provides catalogues from both the individual visits and the stacked images. We used the stacked catalogues, which are about 1\,mag deeper than the EWS in EDFS and EDFN, and about 0.4\,mag deeper in EDFF \citep{2026arXiv261116444E}. By design, the EDS will reach at least 2\,mag deeper than the EWS by the end of the mission \citep{2026arXiv261116546E}. Because of their different depths, we treated the EWS and EDS data separately throughout this work.

Because the EWS is designed to observe the extragalactic sky, it avoids regions of high Galactic extinction. The EDS fields are centred on regions of particularly low extinction, while the EWS reaches somewhat higher values.
These extinction values are derived from \textit{Planck} dust maps \citep{2014A&A...571A..11P}, which integrate along the entire line of sight and therefore represent upper limits for Galactic sources. \citetalias{2026A&A...711A..37Z} found a small colour offset between EDFN and EDFS, likely caused by slightly different $E(B-V)$ values, but concluded that this effect is smaller than the typical photometric uncertainty. Since extinction across the footprint is low, and particularly small at near-infrared wavelengths, we assumed throughout this work that the UCDs are unaffected by extinction.

\subsection{Point-source catalogue}\label{sec.point_source}
\textit{Euclid} was designed for extragalactic science, and the vast majority of sources in its catalogues are galaxies. At the faint magnitudes probed by \textit{Euclid}, galaxies outnumber stars by a large factor, particularly at the high Galactic latitudes covered by the EWS. Moreover, several classes of extragalactic objects can mimic the colours of UCDs: high-redshift quasars and compact high-redshift galaxies, whose Lyman break or other redshifted spectral features produce very red optical--near-infrared colours, and dusty or passive galaxies with red near-infrared colours \citep{2019A&A...631A..85E}. UCDs are rare compared with these contaminants, and a larger survey area increases both populations alike, so even a small contamination fraction among the extragalactic sources can rival the number of genuine UCDs. Separating Milky Way objects from extragalactic sources is therefore the main challenge in selecting UCDs from \textit{Euclid} data.

The first step was to build a point-source catalogue that excludes extended sources, taking advantage of the high spatial resolution of VIS. This removed most galaxies, but not all: point-like extragalactic sources, such as quasars and distant compact galaxies, as well as extended sources with problematic photometry or morphology measurements, can still enter the selection. We address these remaining contaminants with colour criteria in Sec.\,{\color{red}\ref{sec.selection}}.

We built two separate point-source catalogues, one from the EWS and one from the EDS data, using filtering criteria similar to those of \citetalias{2026A&A...711A..37Z}, with a few modifications guided by the distribution of the reference objects (Sec.\,\ref{sec.reference_objects}). The criteria are described below and summarised in Table\,\ref{tab.filters}; the main changes with respect to \citetalias{2026A&A...711A..37Z} are a bluer colour limit, a wider point-source criterion, and an S/N requirement in $J_\mathrm{E}$ instead of $I_\mathrm{E}$.

Following the recommendation of \citet{2026A&A...713A.245M}, we used aperture photometry within an aperture of twice the full width at half maximum (FWHM). We required a detection in all three NISP bands, that is, a positive flux in $Y_\mathrm{E}$, $J_\mathrm{E}$, and $H_\mathrm{E}$, but did not require a detection in VIS, because UCDs are so red that the faintest of them are only marginally detected or undetected in VIS. We therefore kept sources with very low, negative, or missing VIS fluxes. As a first, loose colour selection, we required the $Y_\mathrm{E}$ flux to be at least 6.3 times the $I_\mathrm{E}$ flux, which corresponds to $I_\mathrm{E}-Y_\mathrm{E}>2.0$. This limit is deliberately bluer than both the limit of \citetalias{2026A&A...711A..37Z} ($I_\mathrm{E}-Y_\mathrm{E}>2.5$) and our final colour cut at $I_\mathrm{E}-Y_\mathrm{E}=2.3$ (see the end of this section), so that faint sources with uncertain colours are not lost before their colours are properly estimated. In the ADQL query in the \Euclid archive, this requirement was written as
\begin{verbatim}
WHERE (flux_y_2fwhm_aper>6.3*flux_vis_2fwhm_aper
OR flux_y_2fwhm_aper/flux_vis_2fwhm_aper>6.3)
\end{verbatim}

A cross-match of the \citetalias{2026A&A...711A..37Z} UCD candidates with the DR1 data in the EDS revealed a systematic blueward shift in their colours, caused by differences in the flux calibration between the two data releases: the Q1 fluxes include zero-point corrections that are not applied in DR1 \citep{2026A&A...711A...5E, 2026arXiv261115987E}; see Appendix\,\ref{app.q1_dr1_flux_shift} for details. With their DR1 colours, nearly half of the \citetalias{2026A&A...711A..37Z} candidates, including 45\% of those spectroscopically confirmed with \textit{Euclid} spectra, would not pass the colour limit of \citetalias{2026A&A...711A..37Z}, $I_\mathrm{E}-Y_\mathrm{E}>2.5$. We therefore lowered the colour limit of the input catalogue to $I_\mathrm{E}-Y_\mathrm{E}>2.3$, which includes all spectroscopically confirmed Q1 UCDs in DR1 (Appendix\,\ref{app.q1_dr1_flux_shift}). It is applied in two steps: the query above, followed by a probabilistic cut on the Monte Carlo colours (see the last paragraph of this section). 

\begin{figure}
\includegraphics[width=\linewidth]{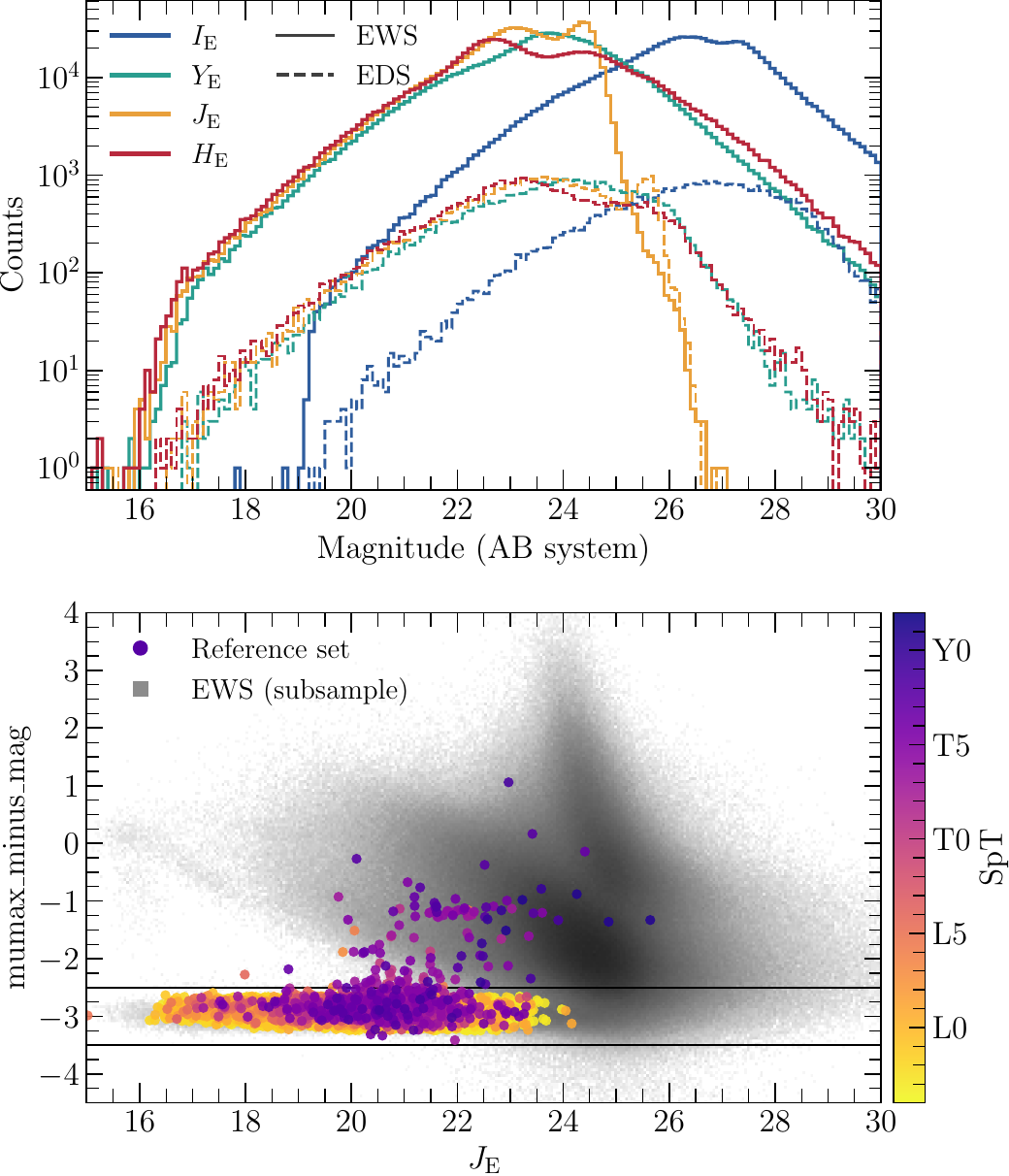} 
\caption{\textit{Top}: Distributions of the $I_\mathrm{E}$, $Y_\mathrm{E}$, $J_\mathrm{E}$, and $H_\mathrm{E}$ magnitudes in the point-source catalogues of the EWS (solid lines) and EDS (dashed lines). Except for $Y_\mathrm{E}$, the distributions are double-peaked. The fainter $J_\mathrm{E}$ peak lies just beyond 24\,mag in the EWS and at 25.5--26\,mag in the EDS; in the EWS, this is where extragalactic sources are densest (bottom panel).
\textit{Bottom}: Morphology parameter \texttt{mumax\_minus\_mag} against $J_\mathrm{E}$ for a random subsample of 5 million EWS sources (grey) and for the reference set, colour-coded by spectral type. The horizontal lines mark the point-source selection, $-3.5<\texttt{mumax\_minus\_mag}<-2.5$. Around 17\% of the T dwarfs in the reference set lie outside this range, most of them at $\texttt{mumax\_minus\_mag}\approx-1.2$.}
\label{fig.magnitude_distribution}
\end{figure}

To select point sources, we slightly widened the criterion of \citetalias{2026A&A...711A..37Z}, $-3.25<\texttt{mumax\_minus\_mag}<-2.65$, to $-3.5<\texttt{mumax\_minus\_mag}<-2.5$. Figure\,\ref{fig.magnitude_distribution} shows that most of the reference objects fall within this range, whereas extragalactic sources typically have higher values, as expected for extended sources. The exception is a group of T dwarfs, around 17\% of those in the reference set, whose values overlap with those of the galaxies and cluster around $\texttt{mumax\_minus\_mag}\approx-1.2$. Separating them from the much more numerous galaxies would require a more advanced approach, which we leave for future work (Sec.\,\ref{sec.ydwarfs_subdwarfs}). At the faint end, however, the morphological criterion does not exclude all extragalactic sources: the magnitude distributions of the point-source catalogues are double-peaked in most bands, and the fainter peak corresponds to the extragalactic population (top panel of Fig.\,\ref{fig.magnitude_distribution}). We partly mitigate this contamination in Sec.\,\ref{sec.decontamination}. We excluded sources with photometric problems by requiring $\texttt{det\_quality\_flag}<3$. This limit keeps sources that have only one of the two lowest bits set: bit 1 (the source is contaminated by close neighbours or has bad pixels) or bit 2 (the source is blended with another one). It excludes all other flags, including saturated sources. We did not require $\texttt{det\_quality\_flag}=0$, because about 10\% of the reference objects (Sec.\,\ref{sec.reference_objects}) have a flag of 1 or 2, most of them 2. Keeping blended sources may also retain some unresolved or close UCD binaries. 

Our S/N requirement was less restrictive than that of \citetalias{2026A&A...711A..37Z}: we required only $\mathrm{S/N}(J_\mathrm{E})>3$, because UCDs are brightest in the near-infrared, and applied no cut in the other bands. In particular, we dropped the S/N requirement in VIS, which was the most restrictive criterion in \citetalias{2026A&A...711A..37Z}. Among sources with $I_\mathrm{E}-Y_\mathrm{E}>2.5$ and $J_\mathrm{E}<24.5$, our $\mathrm{S/N}(J_\mathrm{E})>3$ requirement removed only 3.3\%, whereas $\mathrm{S/N}(I_\mathrm{E})>2$ would have removed 55.7\% (Appendix\,\ref{app.snr_tests} and Fig.\,\ref{fig.iy_jdist}). 
As a result, about 50\% of the selected sources have $\mathrm{S/N}(I_\mathrm{E})<2$ and 30\% have $\mathrm{S/N}(I_\mathrm{E})<1$, as expected for the very red colours of late-type UCDs. We kept these sources because genuine T dwarfs fall in this regime.

We converted the fluxes into AB magnitudes and propagated their uncertainties with a Monte Carlo approach. For each source, we drew 300 realisations of each flux from a normal distribution centred on the measured value, with a standard deviation equal to its uncertainty. The magnitude was computed from the median flux of the realisations, and its uncertainties from the 16th and 84th percentiles; when the 16th-percentile flux was not positive, the faint-side uncertainty was unbounded. Colours were computed in the same way from the flux ratios of the realisations, using only realisations with a positive flux in the redder band. For sources whose median $I_\mathrm{E}$ flux is not positive (12\% in the EWS and 4\% in the EDS), we report the magnitude corresponding to the 84th-percentile flux as a lower limit on $I_\mathrm{E}$, together with the corresponding lower limits on the colours involving $I_\mathrm{E}$. A small fraction of the sources, 0.4\% in the EWS and 0.6\% in the EDS, have no $I_\mathrm{E}$ flux at all. Surprisingly, their $J_\mathrm{E}$ distribution follows that of the whole sample and is not concentrated at the faint end, which suggests that the missing values are not caused by the detection limit but by something else. As these sources are few and their UCD membership is hard to assess, we excluded them from both the EWS and the EDS samples.

Finally, we applied the colour cut at $I_\mathrm{E}-Y_\mathrm{E}=2.3$. Instead of applying it to the median colours, we computed for each source the probability $P(I_\mathrm{E}-Y_\mathrm{E}>2.3)$ that it is redder than this limit, defined as the fraction of Monte Carlo realisations with $I_\mathrm{E}-Y_\mathrm{E}>2.3$, and kept sources with $P(I_\mathrm{E}-Y_\mathrm{E}>2.3)>0.5$. These sources make up the input catalogue. Realisations with a non-positive $I_\mathrm{E}$ flux and a positive $Y_\mathrm{E}$ flux count as redder than the limit, so sources that are faint or undetected in VIS are treated consistently, without relying on their magnitudes or lower limits. This two-step selection, a loose cut on the catalogued flux ratio followed by a stricter probabilistic cut on the Monte Carlo colours, preserves faint candidates, whose large flux uncertainties could otherwise scatter genuine UCDs across the colour boundary. The input catalogue contains 926\,765 sources in the EWS and 33\,958 in the EDS.

\begin{table}
\caption{Filters applied to select red point sources.}
\label{tab.filters}
\centering
\begin{tabular}{lc}
\hline\hline \noalign{\vskip 2pt}
Parameter & Value \\
\hline\noalign{\vskip 1pt}
Flux in $Y_\mathrm{E}$, $J_\mathrm{E}$, $H_\mathrm{E}$ & $>0$ \\
\texttt{mumax\_minus\_mag} & $-3.5$ to $-2.5\,\mathrm{mag\,arcsec^{-2}}$ \\
S/N($J_\mathrm{E}$) & $>3$ \\
\texttt{det\_quality\_flag} & $<3$ \\
$I_\mathrm{E}-Y_\mathrm{E}$ (query)\tablefootmark{a} & $>2.0$ \\
$P(I_\mathrm{E}-Y_\mathrm{E}>2.3)$\tablefootmark{b} & $>0.5$ \\
\hline
\end{tabular}
\tablefoot{
\tablefoottext{a}{ADQL query on the catalogued fluxes: \texttt{flux\_y\_2fwhm\_aper>6.3*flux\_vis\_2fwhm\_aper} \texttt{OR} \texttt{flux\_y\_2fwhm\_aper/flux\_vis\_2fwhm\_aper>6.3}; sources with very low, negative, or missing VIS fluxes are kept.}
\tablefoottext{b}{Fraction of the Monte Carlo realisations of the fluxes with $I_\mathrm{E}-Y_\mathrm{E}>2.3$.}
}
\end{table}

\begin{table*}
\begin{threeparttable}
\caption{Known Y dwarfs in \Euclid}
\label{tab.Ydwarfs}
\centering
\begin{tabular}{lclc|cccc}
\hline\hline \noalign{\vskip 2pt}
Name & SpT & Ref & W2 & \Euclid ID & $J_\mathrm{E}$ & $I_\mathrm{E}-Y_\mathrm{E}$ & $Y_\mathrm{E}-H_\mathrm{E}$\\
\hline\noalign{\vskip 1pt}
 &  &  & mag & DR1 & mag & mag & mag\\
\hline\noalign{\vskip 1pt}
WISEA J030237.52$-$581740.3 & Y0 & 1 & $15.81\pm0.09$ & $-$456564167582948574 & $22.84_{-0.08}^{+0.08}$ & $3.67_{-0.61}^{+0.99}$ & $-0.26_{-0.17}^{+0.16}$ \\
WISE J035000.32$-$565830.2  & Y1 & 2 & $14.73\pm0.06$ &$-$574999749569772762 & $23.23_{-0.08}^{+0.08}$ & $1.96_{-0.36}^{+0.46}$ & $-0.07_{-0.14}^{+0.14}$ \\
WISE J035934.06$-$540154.6  & Y0 & 2 & $15.42\pm0.07$ & Not detected in Euclid & & &   \\
WISE J125721.02$+$715349.7  & Y1 & 3 & $16.11\pm0.06$ & Not detected in Euclid & & &  \\
\hline
\end{tabular}
    \begin{tablenotes}
      \small
      \item The spectroscopy of the two Y dwarfs in \Euclid is discussed in \cite{2026arXiv261135138D}. Two more Y dwarfs lie within the \Euclid field of view, but they have no \Euclid spectra and, because of their high proper motions, we could not match them to \Euclid sources with confidence.
      \item References: 1: \cite{2018ApJS..236...28T}, 2: \cite{2012ApJ...753..156K}, 3: \cite{2020ApJ...899..123M}.
    \end{tablenotes}
\end{threeparttable}
\end{table*}

\subsection{The reference set}\label{sec.reference_objects}
The spectroscopically confirmed UCDs presented in \citetalias{2026A&A...711A..37Z} delineate the region of colour--colour space occupied by L dwarfs, but that sample is incomplete for cooler objects. Taking advantage of the roughly 30 times larger area covered by \textit{Euclid} DR1, we built a much larger reference set, which we used to define the UCD locus, that is, the regions of colour--colour space that UCDs of each spectral type occupy. All reference objects have spectral types (SpT) determined from spectra, 
and the great majority of them (98\%) were identified with \textit{Euclid} spectroscopy. The reference set combines the following samples:
\begin{itemize}
\item[(i)] UCDs identified by \cite{vitasDR1} in the \textit{Euclid} spectra of sources with $\texttt{det\_quality\_flag}=0$ and $I_\mathrm{E}-Y_\mathrm{E}>2.5$, a redder limit than that of our point-source catalogue ($I_\mathrm{E}-Y_\mathrm{E}>2.3$), using the $k$-means method that \citet{2026A&A...715A.470V} developed for Q1. We selected objects with $\mathrm{gk}<3$, where gk is the $\chi^2$ of the fit including degrees of freedom, 
which yielded 19\,751 objects before the cleaning described below. They cover the spectral types M7--T5, but not the blue late-T dwarfs, nor the colour range $2.3<I_\mathrm{E}-Y_\mathrm{E}<2.5$ of our catalogue.
\item[(ii)] UCDs confirmed with \textit{Euclid} spectroscopy by \citet{carlos25}, \citet{2026arXiv261135138D}, \citet{2026arXiv261134388Z}, and \citet{2026AJ....171..108K}, including two previously known Y dwarfs whose \textit{Euclid} spectra were presented by \citet{2026arXiv261135138D} (Table\,\ref{tab.Ydwarfs}; first identified by \citealp{2012ApJ...753..156K} and \citealp{2018ApJS..236...28T}).
\item[(iii)] 55 objects in common with the UltracoolSheet\footnote{\url{http://bit.ly/UltracoolSheet}} \citep{best_2025_15802304}, a compilation of well-studied UCDs from the literature.
\item[(iv)] 229 objects in common with the SPHEREx samples of \citet{2026ApJ..1009...15G} and \citet{2026arXiv261137777C}, including 8 Y dwarfs identified by \citet{2026arXiv261137777C}.
\end{itemize}
The cross-match with large photometric UCD catalogues is discussed separately in Sec.\,\ref{sec.crossmatch}.

We cross-matched samples (iii) and (iv) with all DR1 MER tables, that is, those of the wide and deep surveys and of all observing modes, including the special fields, using TOPCAT \citep{2005ASPC..347...29T}. Before matching, we propagated the positions to epoch 2024 with their proper motions, and we used a matching radius of 2\arcsec\ to account for astrometric uncertainties. For the UltracoolSheet objects, we used the proper motions listed there, which come from various sources, and for \citet{2026arXiv261137777C}, the CatWISE proper motions. The positions of the SPHEREx objects from \citet{2026ApJ..1009...15G} were not propagated, because SPHEREx observed them at about the same time as Euclid, so their positions differ little. We did not inspect the matches individually, so the reference set may contain a small fraction of mismatches. Since our goal is a statistically robust sample to define the UCD locus, a contamination of a few per cent does not affect our results.

\begin{figure}
\includegraphics[width=\linewidth]{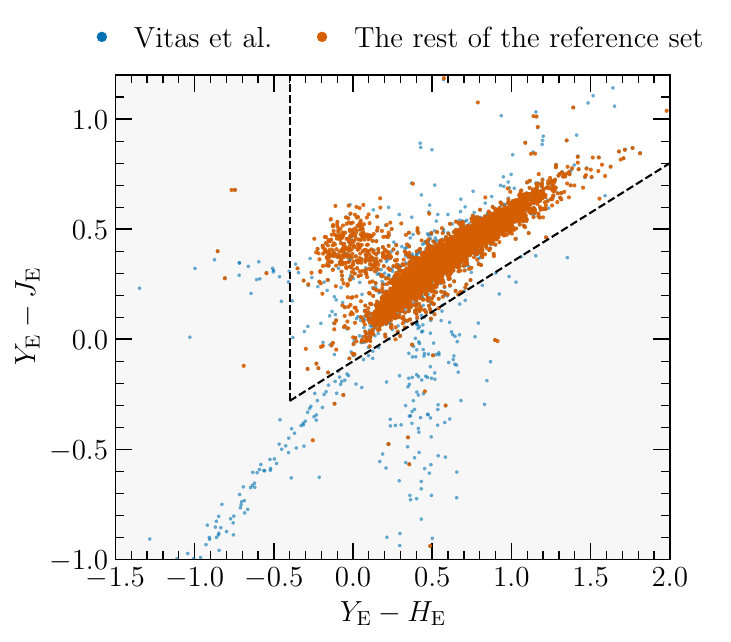} 
\caption{The spectroscopically confirmed sample of \citet{vitasDR1} (blue dots) extends beyond the colours of the rest of the reference set (Sec.\,\ref{sec.reference_objects}). We removed these outliers with two simple colour cuts (dashed lines).}
\label{fig.nikola_cleaning}
\end{figure}

\begin{figure*}
\includegraphics[width=\linewidth]{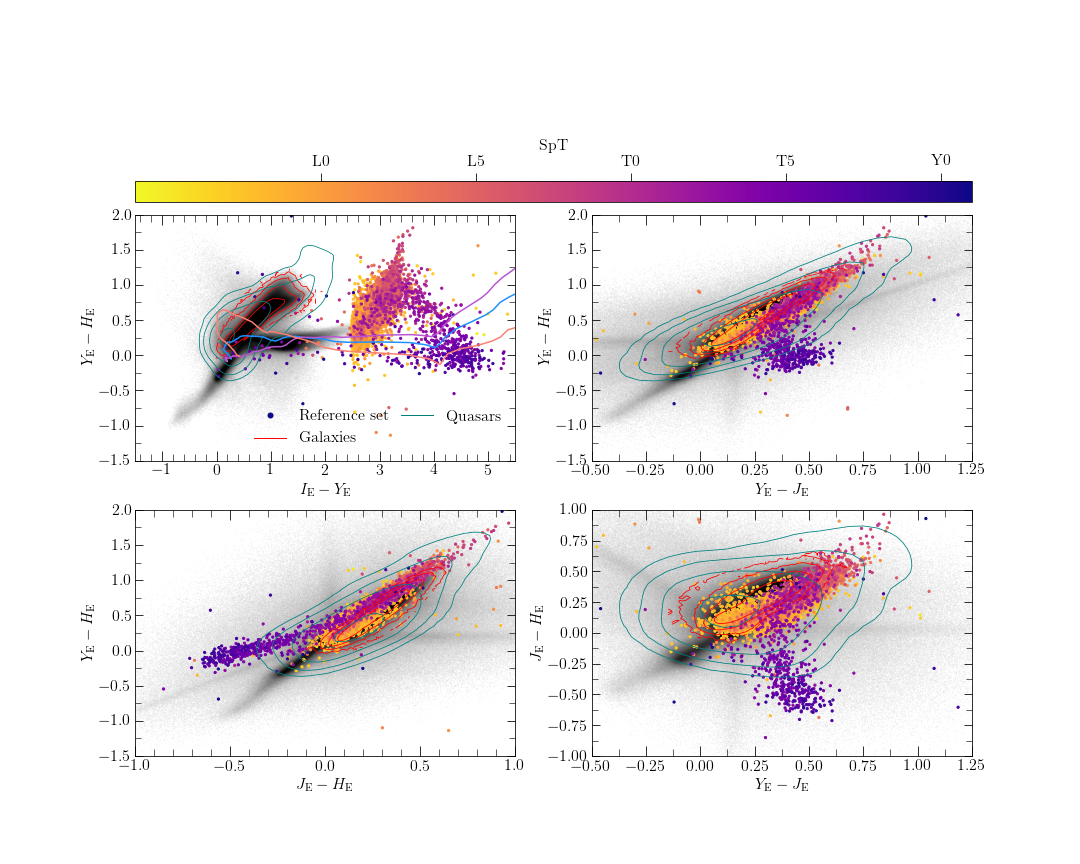}
\caption{Optical and near-infrared colour--colour diagrams in the \textit{Euclid} bands. In the NISP colours alone, UCDs largely overlap with extragalactic objects, except for the late-T dwarfs; including the VIS band breaks this degeneracy. The exception is high-redshift and reddened quasars, which cover the entire UCD region of the parameter space. The grey density map shows objects with $\mathrm{S/N}(I_\mathrm{E})>100$ and reveals unusual linear overdensities in the NISP colours, probably caused by saturation.}
\label{fig.colours}
\end{figure*}

The reference set also revealed a pattern of planes in colour space that likely consists of objects with saturated photometry (Fig.\,\ref{fig.nikola_cleaning}); these objects also appear as linear overdensities in the near-infrared colour--colour diagrams in Fig.\,\ref{fig.colours}. Since all objects of sample (i) have $\texttt{det\_quality\_flag}=0$, the flag does not identify all saturated objects, and our requirement $\texttt{det\_quality\_flag}<3$ cannot remove them either. We therefore removed the objects of sample (i) that lie in unexpected regions of colour--colour space, that is, regions where the rest of the reference set contains few or no objects, with two cuts. First, we kept only objects with $Y_\mathrm{E}-H_\mathrm{E}>-0.4$ and $Y_\mathrm{E}-J_\mathrm{E}>0.45\,(Y_\mathrm{E}-H_\mathrm{E})-0.1$, which removed 2\,722 objects (13.8\%). Second, among objects with $I_\mathrm{E}-Y_\mathrm{E}<3.5$, that is, late-M and early-L dwarfs, we removed those with $Y_\mathrm{E}-J_\mathrm{E}>0.55\,(Y_\mathrm{E}-H_\mathrm{E})+0.15$, a further 156 objects. In total, the cleaning removed 2\,878 objects (14.6\%), leaving 16\,873 objects in sample (i).

\begin{figure}
\includegraphics[width=\linewidth]{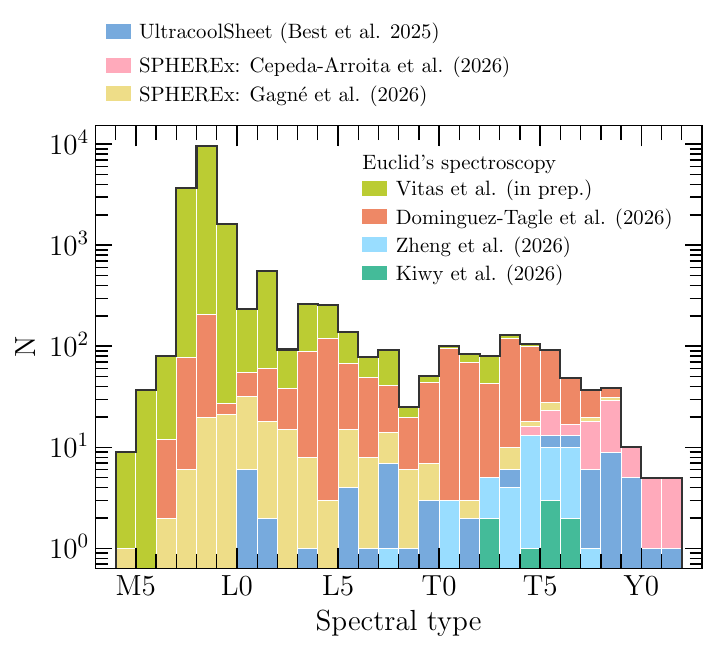} 
\caption{Histogram of spectral types of the reference objects. Some objects were identified by more than one source; we colour code them by the paper that first identified it: the UltracoolSheet \citep{best_2025_15802304}, \cite{2026arXiv261135138D}, \cite{2026AJ....171..108K}, \cite{2026ApJ..1009...15G}, \cite{2026arXiv261137777C}, \cite{2026arXiv261134388Z}, and \cite{vitasDR1}.}
\label{fig.compilation_spt_histogram}
\end{figure}

\begin{figure*}
\includegraphics[width=\linewidth]{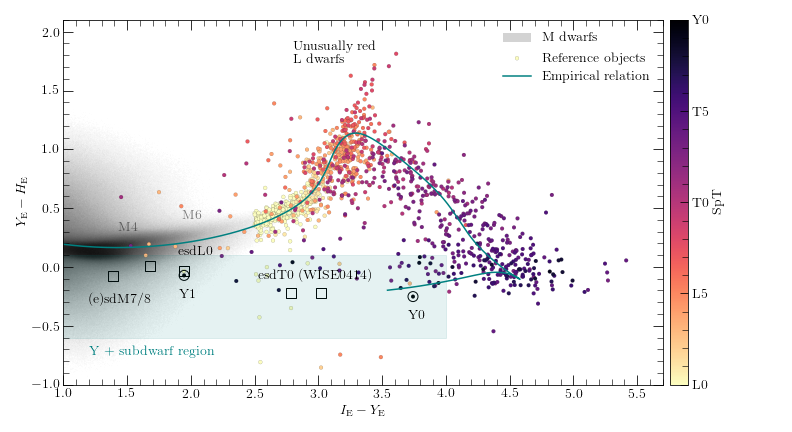} 
\caption{Reference objects in the $I_\mathrm{E}-Y_\mathrm{E}$ versus $Y_\mathrm{E}-H_\mathrm{E}$ diagram, colour-coded by spectral type. The UCDs occupy a triangular region of colour--colour space: late-T and Y dwarfs (open circles) turn blue in $I_\mathrm{E}-Y_\mathrm{E}$, and the latter overlap with extremely metal-poor objects (open squares) in the shaded Y + subdwarf region. WISE0414 is a binary candidate (Sec.\,\ref{sec.ydwarfs_subdwarfs}) and plotted with two squares of similar colours. Unusually red L dwarfs have near-infrared colours redder than expected for their spectral types. The grey density map shows the M-dwarf branch, and the teal line the empirical colour relation of Sec.~\ref{sec.spt_colour}.}
\label{fig.reference_objects}
\end{figure*}

After the cleaning, the reference set includes 17\,625 UCDs in the \textit{Euclid} fields, 
listed in Appendix\,\ref{app.reference_objects}. Every spectral type from M6 to T8 is represented by at least 30 objects; Fig.\,\ref{fig.compilation_spt_histogram} shows the spectral-type distribution of each sample. Figure\,\ref{fig.reference_objects} shows the reference set in the $I_\mathrm{E}-Y_\mathrm{E}$ versus $Y_\mathrm{E}-H_\mathrm{E}$ diagram, colour-coded by spectral type. The T-dwarf sequence is wider than that of the L dwarfs, as also found in \citetalias{2026A&A...711A..37Z}. Atmospheric models such as ATMO \citep{2020Phillips} and Sonora \citep{2021ApJ...920...85M} predict such a spread, because the \textit{Euclid} passbands are sensitive to the age and metallicity of T dwarfs. The width of the observed sequence therefore suggests that the reference set spans a range of physical properties and samples the UCD locus well, although its edges, where objects are rare, might be less well constrained.



\section{\label{sec.selection}Photometric selection of UCDs}
The selection proceeded in four steps, after a discussion of the colour--colour space of UCDs (Sec.\,\ref{sec.colour_selection}). First, we assigned each object in the input catalogue a probability of being a UCD, based on its colours and $J_\mathrm{E}$ magnitude (Sec.\,\ref{sec.ucd_probability}). Second, we estimated the spectral types of the objects from their photometry (photometric types; Sec.\,\ref{sec.pht}). Third, we used the probabilities and photometric types to define the selection criteria for the catalogue of UCD candidates (Sec.\,\ref{sec.candidates}). Finally, we decontaminated the catalogue (Sec.\,\ref{sec.decontamination}).

\subsection{Selection of colours}\label{sec.colour_selection}
The selection of UCD candidates is based on a combination of near-infrared and optical magnitudes. Including the optical band is the most restrictive requirement, because UCDs are intrinsically red and therefore faint in the optical. We nevertheless included it, because it discriminates better between UCDs and extragalactic sources, as well as between the spectral types of the UCDs themselves. Optical detection is also crucial for determining the PhT: L and early-T dwarfs overlap in the near-infrared colours of the Euclid passbands, and only the optical breaks this degeneracy. Figure\,\ref{fig.colours} shows that known UCDs largely overlap with extragalactic sources in the near-infrared colour--colour diagrams, with the exception of late-T dwarfs, and that the different UCD spectral types overlap with each other. In contrast, the $I_\mathrm{E}-Y_\mathrm{E}$ colour separates UCDs from low-redshift galaxies and quasars. The exceptions are high-redshift objects ($z \gtrsim 7$), which are rarer than low-redshift ones \citep{2019A&A...631A..85E}. Because extinction within the extragalactic sources reddens their colours, contaminants are present at all UCD spectral types.

\subsection{\label{sec.ucd_probability}UCD probability}
Our photometric selection is based on the colour--magnitude space defined by $I_\mathrm{E}-Y_\mathrm{E}$, $Y_\mathrm{E}-J_\mathrm{E}$, $Y_\mathrm{E}-H_\mathrm{E}$, and $J_\mathrm{E}$. As a training set, we used the reference catalogue described in Sec.\,\ref{sec.reference_objects}. We modelled the distribution of UCDs in this four-dimensional space with a Gaussian mixture model (GMM), fitted using the extreme deconvolution algorithm \citep{2011AnApS...5.1657B}. Unlike a standard GMM, extreme deconvolution takes the measurement uncertainties of each source into account and recovers the underlying, noise-free distribution, which can then be convolved with the uncertainties of any individual source. This is essential for our sample, because the photometric uncertainties grow rapidly towards faint magnitudes, particularly in $I_\mathrm{E}$. Since $Y_\mathrm{E}$ enters all three colours, their uncertainties are correlated, and we included these correlations in the full covariance matrix of each source. The number of Gaussian components, $N_\mathrm{UCD} = 15$, was chosen by minimising the Bayesian information criterion (BIC). We give more details in Appendix\,\ref{app.gmm}.

The background population, which we expect to consist mainly of high-redshift extragalactic objects, late-M dwarfs, and noise, was modelled in the same way, with $N_\mathrm{bg} = 11$ components for the EWS and 8 for the EDS; we describe how we chose their number in Appendix\,\ref{app.gmm}. In \citetalias{2026A&A...711A..37Z}, we applied only the colour cut $I_\mathrm{E}-Y_\mathrm{E}>2.5$. Here, the reference set (Fig.\,\ref{fig.reference_objects}) shows that no UCDs are expected outside the box $I_\mathrm{E}-Y_\mathrm{E}<6.0$, $-0.75<Y_\mathrm{E}-J_\mathrm{E}<1.25$, and $-0.5<Y_\mathrm{E}-H_\mathrm{E}<2.5$, which encloses the UCD locus with some margin. We therefore restricted the analysis to this colour box, which also substantially reduced the computing time of the fit. A UCD with measured colours outside the box would need very large photometric uncertainties, so the box removes few, if any, real UCDs. With the shapes of the UCD components fixed, we fitted the background components, together with the amplitudes of the UCD components, to all sources of the input catalogue within the box extended by $0.5$\,mag in each colour, to avoid edge effects; we selected UCD candidates only within the box itself. For each source with measurements $\mathbf{x}$ and covariance matrix $\mathbf{C}$, we then computed the probability of being a UCD as
\begin{equation}
P(\mathrm{UCD}\,|\,\mathbf{x}) = \frac{f\,\mathcal{L}_\mathrm{UCD}(\mathbf{x}\,|\,\mathbf{C})}{f\,\mathcal{L}_\mathrm{UCD}(\mathbf{x}\,|\,\mathbf{C}) + (1-f)\,\mathcal{L}_\mathrm{bg}(\mathbf{x}\,|\,\mathbf{C})},
\end{equation}
where $\mathcal{L}_\mathrm{UCD}$ and $\mathcal{L}_\mathrm{bg}$ are the UCD and background models convolved with the uncertainties of the source, and $f$ is the fraction of UCDs among the fitted sources, given by the total amplitude of the UCD components in the fit. We describe how we selected UCD candidates based on $P(\mathrm{UCD}\,|\,\mathbf{x})$, hereafter $P_\mathrm{UCD}$, in Sec.\,\ref{sec.candidates}.


\subsection{Photometric type determination}\label{sec.pht}
Photometric types (PhT; spectral types estimated from photometry alone) were estimated for all sources inside the colour box with $P_\mathrm{UCD} > 0.05$. We used a variant of the $k$-nearest-neighbour approach that takes the photometric errors into account. Our method is related to the $k$-nearest-neighbour classification of \citet{2016ApJ...817..112S}, but instead of a fixed number of neighbours and distances that ignore the photometric errors, every reference object contributes with a weight set by the source's uncertainties. Each source was compared, in the space of the colours $I_\mathrm{E}-Y_\mathrm{E}$, $Y_\mathrm{E}-J_\mathrm{E}$, and $Y_\mathrm{E}-H_\mathrm{E}$, with every object in the reference set (Sec.\,\ref{sec.reference_objects}). Instead of counting the $k$ nearest objects, every reference object cast a vote for its spectral type, with a weight that depended on how well its colours agreed with those of the source given the source's uncertainties (a Gaussian in the colour difference, with the source's colour covariance). Reference objects within the error bars therefore counted fully, and distant ones hardly at all. A precise source was thus typed by its few closest neighbours, while a noisy one was typed by a wider neighbourhood. 
The reference spectral types were taken from the clean reference sample of Sec.\,\ref{sec.spt_colour}, where we fitted spectral type--colour relations and measured how far each object lies from them. These deviations were used as additional weights, so that reference objects far from the relations counted less. We summed the votes per type and divided them by the number of reference objects of that type, so that types that are common in the reference set were not favoured (a flat prior). The normalised votes formed a probability distribution over PhT.

\begin{figure}
\includegraphics[width=\linewidth]{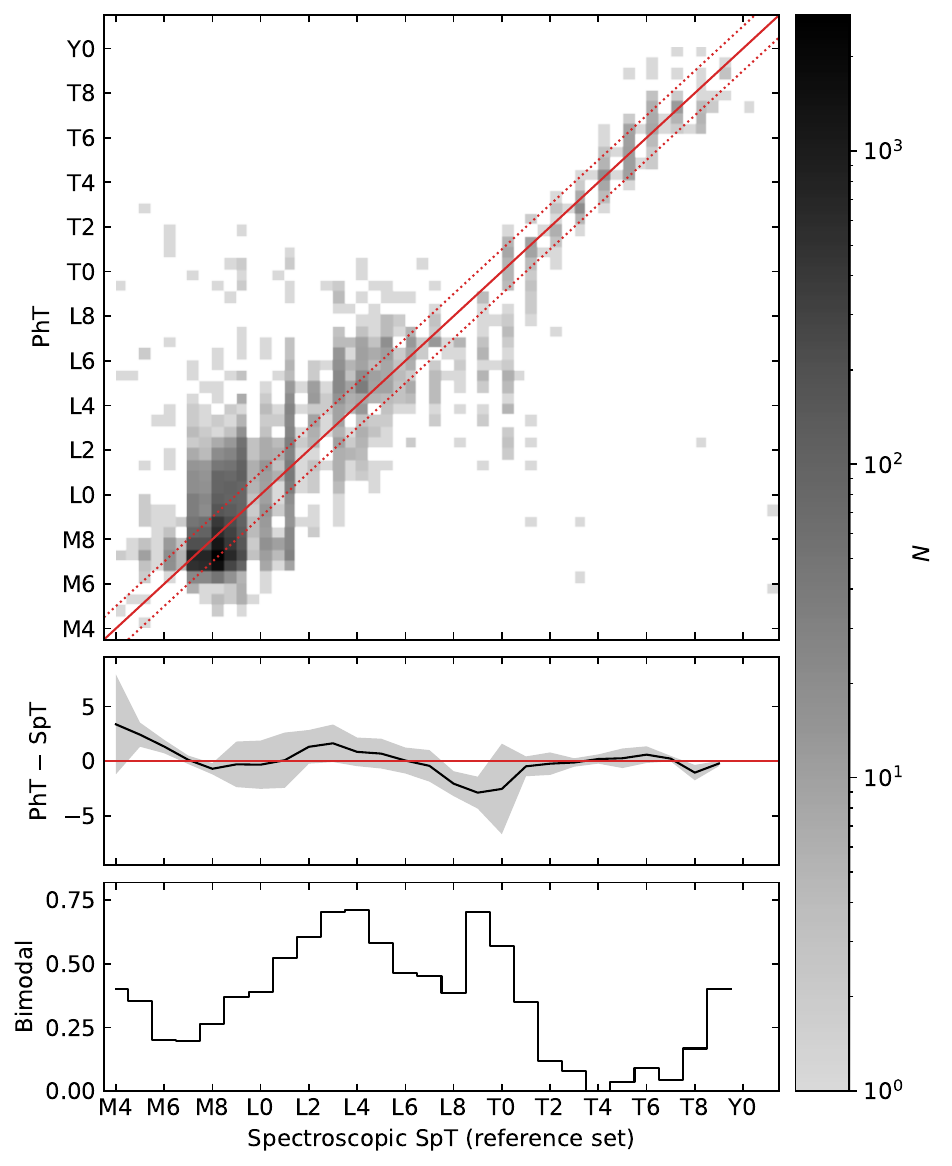} 
\caption{Comparison between the reference spectral types (SpT) and photometric types (PhT) from this work. The red lines show 1:1 relation and $\pm1$ subtype. The bottom plot shows the difference between the computed and the literature values. 
} 
\label{fig.spt_vs_pht}
\end{figure}

We adopted the median of this distribution as the PhT and its 16th and 84th percentiles as the uncertainty. To test the method, we split the reference set into five parts and computed the PhT of the objects in each part using only the other four ($k$-fold cross-validation), so that no object was typed with itself among its neighbours, which would give an optimistic estimate. Figure\,\ref{fig.spt_vs_pht} compares these PhT with the spectroscopic types of the reference objects. The PhT followed the one-to-one relation, with a small systematic offset: they were on average 0.46 subtypes earlier than the spectroscopic types (median difference). The scatter was 0.87 subtypes (1.4826 times the median absolute deviation), with 62 and 90\% of the objects within one and two subtypes of their spectroscopic type, respectively. These fractions are lower than expected for a Gaussian distribution with this scatter, so the errors have extended wings. Many of these outliers have a bimodal PhT distribution, in which the method hesitates between two types: this is the case for 30\% of the reference objects, and the spectral types with more bimodal distributions also have a larger scatter. 
Part of the scatter originates from the spectroscopic classifications themselves, which are typically uncertain by 0.5--1 subtype.

\begin{figure}
\includegraphics[width=\linewidth]{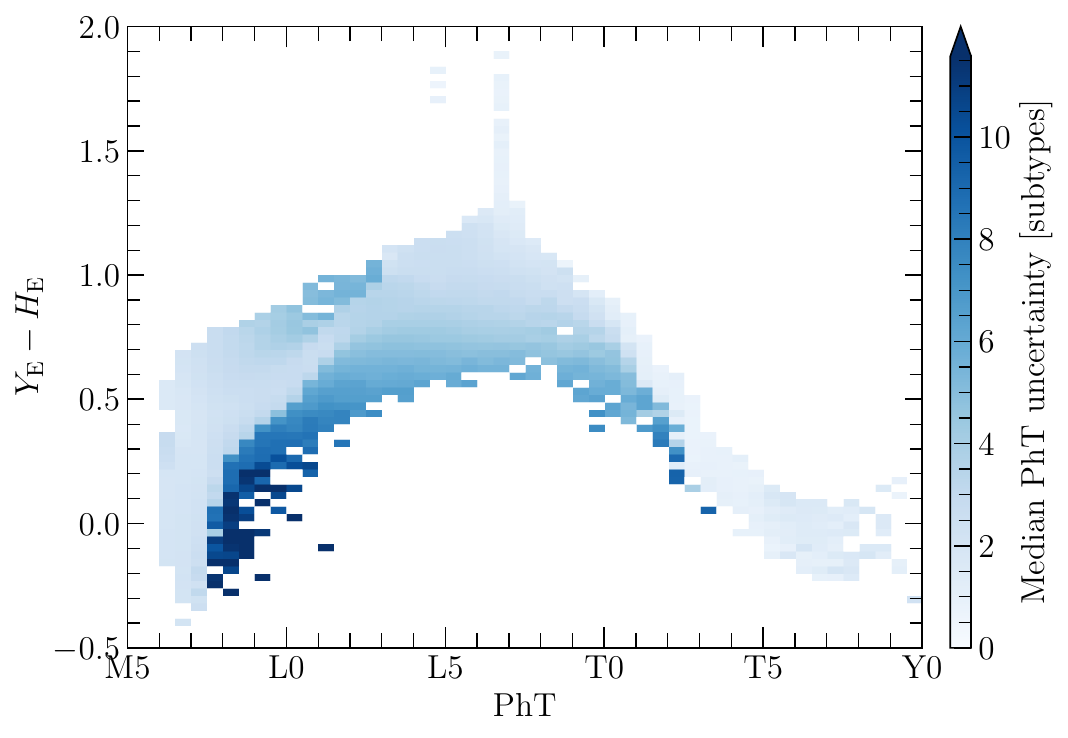} 
\caption{$Y_\mathrm{E}-H_\mathrm{E}$ as a function of PhT, colour-coded by the PhT uncertainty. T dwarfs have smaller uncertainties than L dwarfs, because their colours change more steeply with spectral type, whereas the colours of L dwarfs change only slowly, so that neighbouring subtypes are hard to tell apart.}
\label{fig.pht_uncertainty}
\end{figure}

The deviations are largest at the L/T transition, where the PhT of L8--T1 dwarfs are on average 2--3 subtypes too early (Fig.\,\ref{fig.spt_vs_pht}). The \textit{Euclid} colours of late-L and early-T dwarfs are very similar, so the neighbours of these objects in colour space are dominated by the more numerous late-L dwarfs. A similar effect was reported by \citet{2016ApJ...817..112S} for a nearest-neighbour classification. For 51\% of the L8--T1 reference objects, the PhT distribution is bimodal, compared with 30\% elsewhere, and among the UCD candidates in the same PhT range the fraction rises to about 70\%. The median of such a distribution can fall between the two solutions, so for these sources the catalogue also lists both peaks of the distribution and their probabilities. Since the reference objects are relatively bright, these values represent the accuracy at high signal-to-noise ratio. 
Figure\,\ref{fig.pht_uncertainty} shows the PhT against $Y_\mathrm{E}-H_\mathrm{E}$ for the UCD candidates with $\mathrm{S/N}(I_\mathrm{E}) \geq 2$ (Sec.\,\ref{sec.candidates}), colour-coded by the median PhT uncertainty. Along the main sequence, the uncertainties are smallest for T dwarfs, typically below two subtypes, because their colours change steeply with spectral type. L dwarfs have larger uncertainties, because their colours change little from one subtype to the next. The uncertainty also depends on where a source lies relative to the sequence: candidates that are bluer in $Y_\mathrm{E}-H_\mathrm{E}$ than typical UCDs of their PhT have much larger uncertainties, of up to ten subtypes for late-M and early-L PhT with $Y_\mathrm{E}-H_\mathrm{E}\lesssim0.3$.
%

\subsection{Candidate UCD selection criteria}\label{sec.candidates}
The selection algorithm assigned a UCD probability, $P_\mathrm{UCD}$, to every object within the colour box. A single threshold in $P_\mathrm{UCD}$ would have given a completeness that depended strongly on magnitude: $P_\mathrm{UCD}$ is systematically lower for faint sources, whose larger uncertainties make their colours less distinctive, and for the latest types, which are fainter on average and rare compared with background sources of similar colours. A single threshold would have selected nearly all bright early-L dwarfs but only a small fraction of faint T dwarfs. We therefore let the threshold vary with $J_\mathrm{E}$ magnitude, calibrated with artificial UCDs injected into the catalogue (Appendix\,\ref{app.thresholds}). In each magnitude bin, we required a completeness of at least 90\%, and raised it, up to 99\%, where the expected contamination of the candidates remained below 2\%, mostly at bright magnitudes. We did not bin the thresholds in PhT, because the PhT of faint sources and L dwarfs are themselves uncertain.

UCDs are faintest in the optical $I_\mathrm{E}$ band, so many faint candidates are only marginally detected there, and their $I_\mathrm{E}-Y_\mathrm{E}$ colour, one of the most important for separating UCDs from other sources, is poorly constrained. Such sources can still be selected as candidates: even with uncertainties in $I_\mathrm{E}$ of up to $\sim$0.5\,mag, their colours are red enough to distinguish them from most blue extragalactic sources. These sources include many of the most distant and latest-type UCDs, so we did not discard them but placed them in a separate table. Table\,\ref{tab.UCD_candidates_EWS_main} contains the candidates with S/N$(I_\mathrm{E}) \geq 2$, and Table\,\ref{tab.UCD_candidates_EWS_low_snr_I} those with S/N$(I_\mathrm{E}) < 2$. For the latter, the PhT are less reliable, because their $I_\mathrm{E}-Y_\mathrm{E}$ colour is poorly constrained; their larger uncertainties are reflected in the PhT percentiles given in the catalogue. The thresholds were determined separately for the two tables, and the completeness of each table refers to the UCDs within the colour box in its own S/N class.


A source was selected as a candidate if its $P_\mathrm{UCD}$ exceeded the threshold of its $J_\mathrm{E}$ bin and if it passed the additional cuts described in Sec.\,\ref{sec.decontamination}. The candidates are listed in Table\,\ref{tab.UCD_candidates_EWS_main}, and the candidates with low $S/N$ in $I_\mathrm{E}$ in Table\,\ref{tab.UCD_candidates_EWS_low_snr_I}, separately for the EWS and the EDS. The full tables are available in electronic form; the printed versions list the first few candidates. We discuss the completeness of the catalogue in Sec.\,\ref{sec.completeness}.

Throughout this paper, we use the candidates with S/N$(I_\mathrm{E})\geq2$ (Table\,\ref{tab.UCD_candidates_EWS_main}). Some science cases may require different selection criteria. For this reason, we provide $P_\mathrm{UCD}$ and the PhT for all 312\,030 sources (30\,681 in EDS) in the colour box, together with a selection script, described in Appendix\,\ref{app.users}, that allows users to construct their own catalogues.

\begin{figure*}
\includegraphics[width=\linewidth]{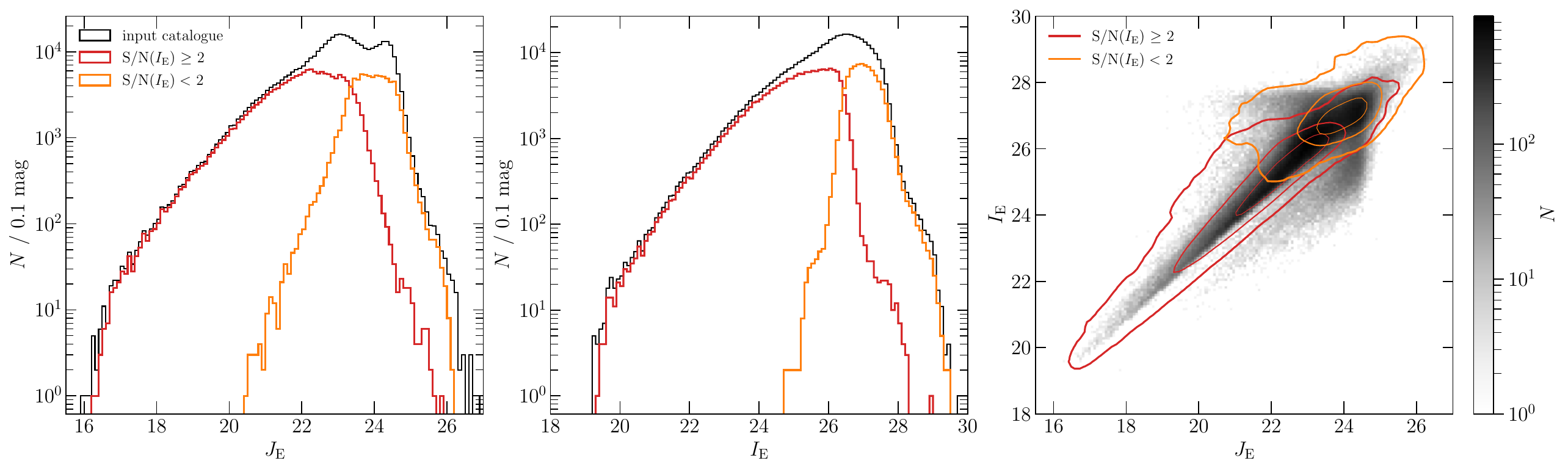} 
\caption{Magnitude distributions of the EWS candidates with $\mathrm{S/N}(I_\mathrm{E})\geq2$ and $<2$, and of the input catalogue: $J_\mathrm{E}$ (left) and $I_\mathrm{E}$ (middle). Right: $J_\mathrm{E}$ against $I_\mathrm{E}$ for the same three samples. At the faint end, the input catalogue shows wings that may partly cause the bimodal shape of its magnitude distribution.}
\label{fig.magnitude_histograms}
\end{figure*}

\subsection{Decontamination}\label{sec.decontamination}
\begin{figure*}
\includegraphics[width=\linewidth]{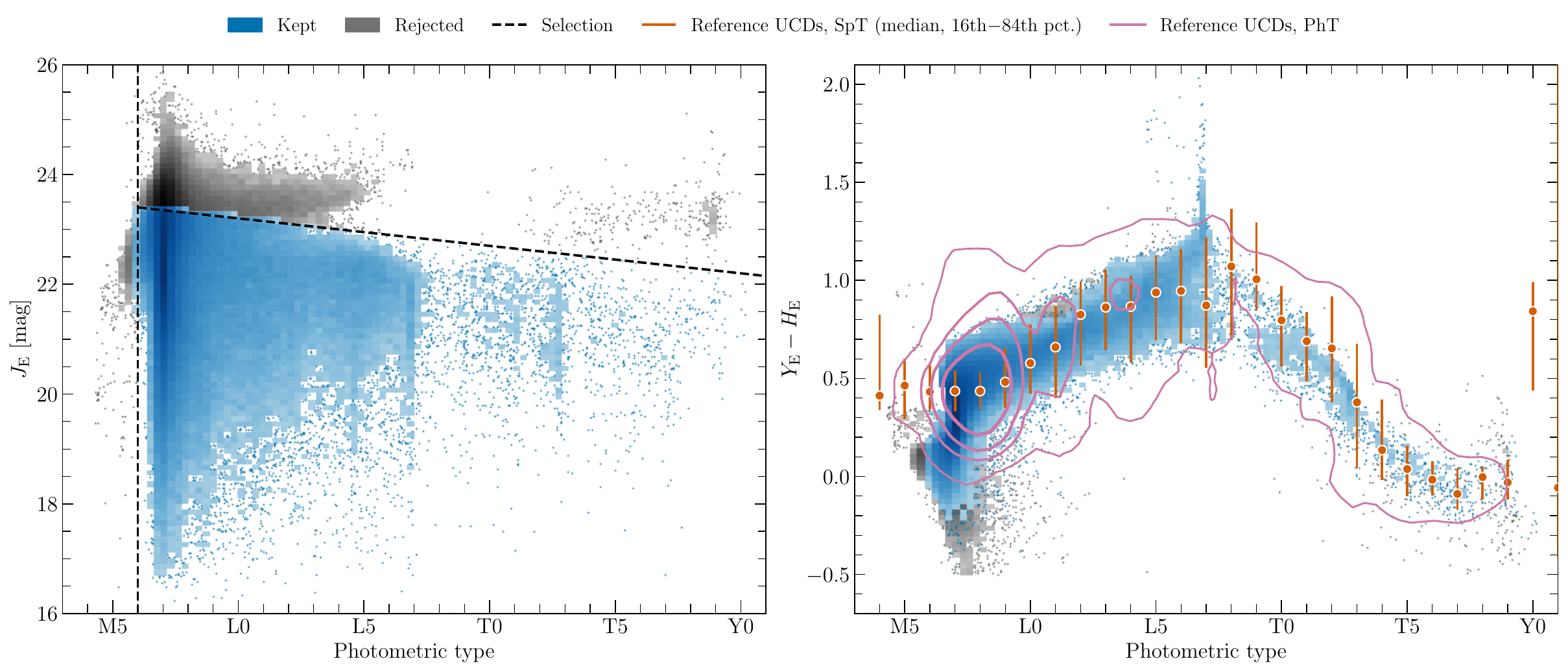} 
\caption{Photometric type of UCD with respect to their brighthess and colour reveals a faint contaminating population. The $J_\mathrm{E}$ magnitude distribution is clearly bimodal for late M and early Ls, as well as the T population. We removed this objects with a linear cut. The candidates are consistent with the typical $Y_\mathrm{E}-H_\mathrm{E}$ colour for their spectral type (the reference set is shown with orange dots). An exception are late M and early L objects that extend to bluer colours and might be contaminants.
} 
\label{fig.decontamination}
\end{figure*}

The magnitude distribution of the UCD candidates turned out to be bimodal, with the second peak corresponding to a fainter population. Figure\,\ref{fig.decontamination} shows that the bright and faint populations are separated by a gap whose position depends on the photometric spectral type. The faint population appears both at M and early-L types and at T types. Its members would lie at considerably larger photometric distances than the rest of the sample, which led us to consider them contaminants. We removed this population by requiring $J_\mathrm{E}<-0.05\,\mathrm{PhT}+26.7$ and $\mathrm{PhT}>\mathrm{M6}$, where the linear boundary was placed by visual inspection along the gap between the two populations. These criteria eliminated 10.4\% of the objects. As many as 96\% of the eliminated objects have $I_\mathrm{E}-Y_\mathrm{E}<3$, and thus lie in the most crowded region of the parameter space. This is consistent with the faint population being concentrated at M and early-L types, which occupy this colour range, with T types being a partial exception. Injected UCDs that were removed by these cuts were counted as lost, so our completeness estimates include these losses. While the cut effectively cleans the population around the M/L transition, the $Y_\mathrm{E}-H_\mathrm{E}$ versus PhT diagram in Fig.\,\ref{fig.decontamination} reveals a significant population of objects that are much bluer than expected for their PhT. However, the spectroscopically confirmed \textit{Euclid} sample also populates this region, even though UCDs observed with other instruments are largely absent from it. We therefore retain these objects in the catalogue, but note that their nature remains to be established. The EDS sample did not show a bimodal distribution, so no such correction was applied there.

A second type of contamination appears in the sky distribution of the candidates: some candidates cluster in compact groups, arcs, and rings. We searched for such groups with a friends-of-friends algorithm and found that the significant ones lie on nearby bright galaxies, such as NGC\,1316, NGC\,1399, and M\,82 (Appendix\,\ref{app.contaminants}). Their members have near-infrared colours like those of UCDs, but many of them are detected in the optical $g$ and $r$ bands, which is not expected for UCDs at these magnitudes. We therefore consider them compact sources in these galaxies, such as star clusters, luminous cool stars, or blends, rather than UCDs. We flag 1488 such candidates (0.65\% of the EWS sample) as likely contaminants and exclude them from the analysis. They include 424 of the 1911 T-dwarf candidates (22\%), so this step matters most for the T dwarfs.

\begin{figure}
\includegraphics[width=\linewidth]{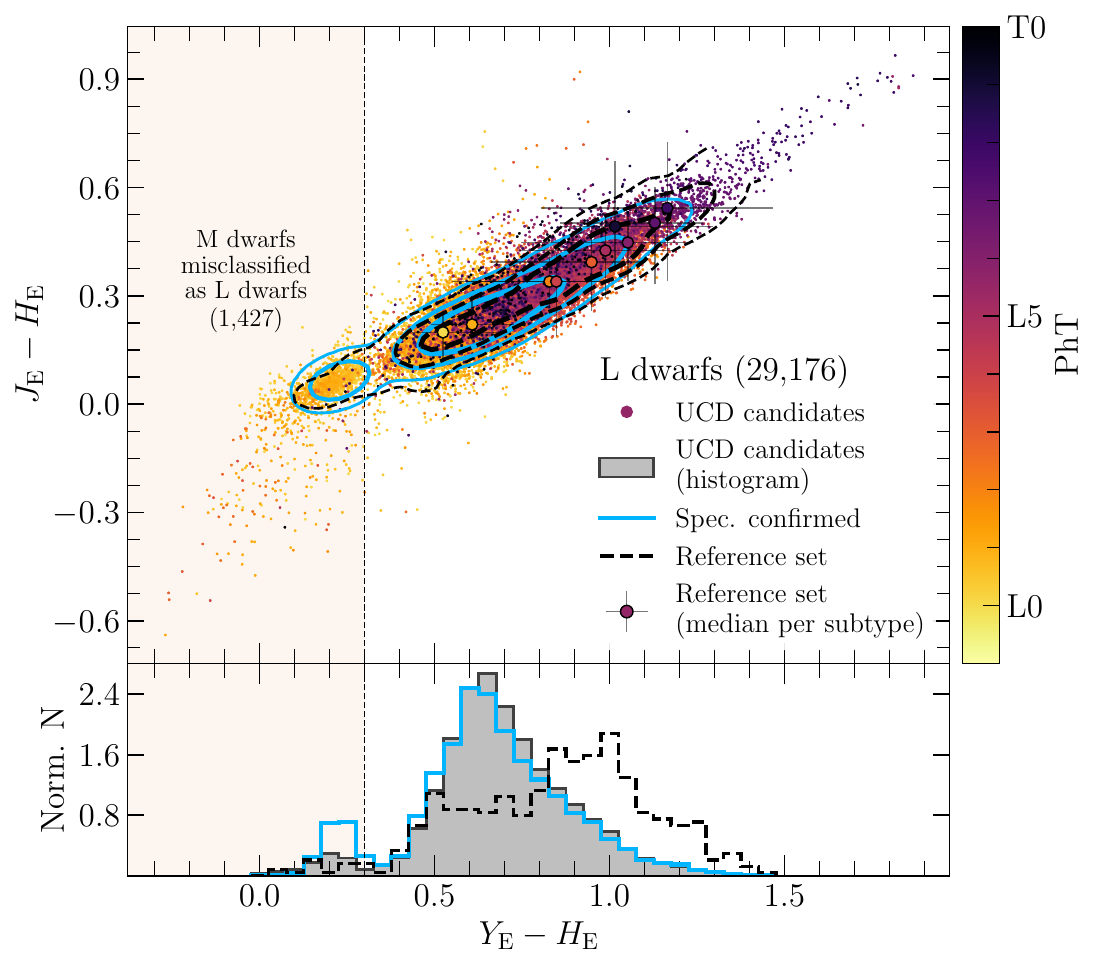} 
\caption{Distribution of the L dwarf candidates in the $Y_\mathrm{E}-H_\mathrm{E}$ versus $J_\mathrm{E}-H_\mathrm{E}$ plane. The group on the left, at $Y_\mathrm{E}-H_\mathrm{E}<0.3$, consists of M dwarfs that were photometrically misclassified as L dwarfs. It appears among the candidates and in the spectroscopically confirmed sample, whose spectra show that these objects are M dwarfs, but not in the rest of the reference set. Their colours of $Y_\mathrm{E}-J_\mathrm{E}\lesssim0.3$ also correspond to M dwarfs (Fig.\,\textcolor{red}{\ref{fig.spt_colour}}).}
\label{fig.cc_L}
\end{figure}

\section{\label{sec.discussion}Discussion}
In this section, we first compare our candidates with published UCD catalogues and assess the discovery power of \textit{Euclid} for UCDs (Sec.\,\ref{sec.crossmatch}). We then estimate the completeness (Sec.\,\ref{sec.completeness}) and contamination (Sec.\,\ref{sec.contamination}) of our sample, and compare the candidates in the \textit{Euclid} Deep Fields with those of Q1 (Sec.\,\ref{sec.deep}). Next, we describe the photometric properties of UCDs in the \textit{Euclid} bands (Sec.\,\ref{sec.photometric_properties}): the empirical relations between spectral type and colour, and the absolute magnitudes used to estimate distances. With these distances, we present the census of UCDs in \textit{Euclid} (Sec.\,\ref{sec.census}), including new UCD candidates within 20\,pc. The large sample, which reaches much further than earlier samples, allows us to estimate the thin-disc scale height of late-M and L dwarfs (Sec.\,\ref{sec.scale_height}). We then discuss features that only become visible in such large and well-characterised samples (Sec.\,\ref{sec.substructure}): the colour--magnitude diagram, the stellar/substellar boundary, unusually red L dwarfs, the substructure of the early-T dwarf sequence, and Y dwarfs and subdwarfs. Finally, we discuss the synergy with current and upcoming surveys (Sec.\,\ref{sec.synergy}).

\subsection{\label{sec.crossmatch}Comparison with published UCD catalogues}
Cross-matches with the spectroscopic \textit{Euclid} catalogues, SPHEREx, and the UltracoolSheet were presented in Sec.\,\ref{sec.reference_objects}. Here, we extend this comparison to other major UCD catalogues from the literature, which are photometric. Our aim is to compare the UCD censuses, that is, to find which objects are common to both catalogues and which are unique to each, rather than to combine their measurements. We ask how many known UCDs we recover, which ones we miss and why, and how many of our candidates are new. We cross-matched the catalogues with our input catalogue using a radius of 2\arcsec, after moving the literature positions to the \textit{Euclid} epoch with their proper motions where available. Individual mismatches are therefore possible, and objects with high proper motions but without a measured proper motion can be missed. A full cross-match with photometric and astrometric catalogues, which takes proper motions into account and aims to measure them, will be presented in {\v Z}erjal et al. (in prep.).

\begin{figure*}
\includegraphics[width=\linewidth]{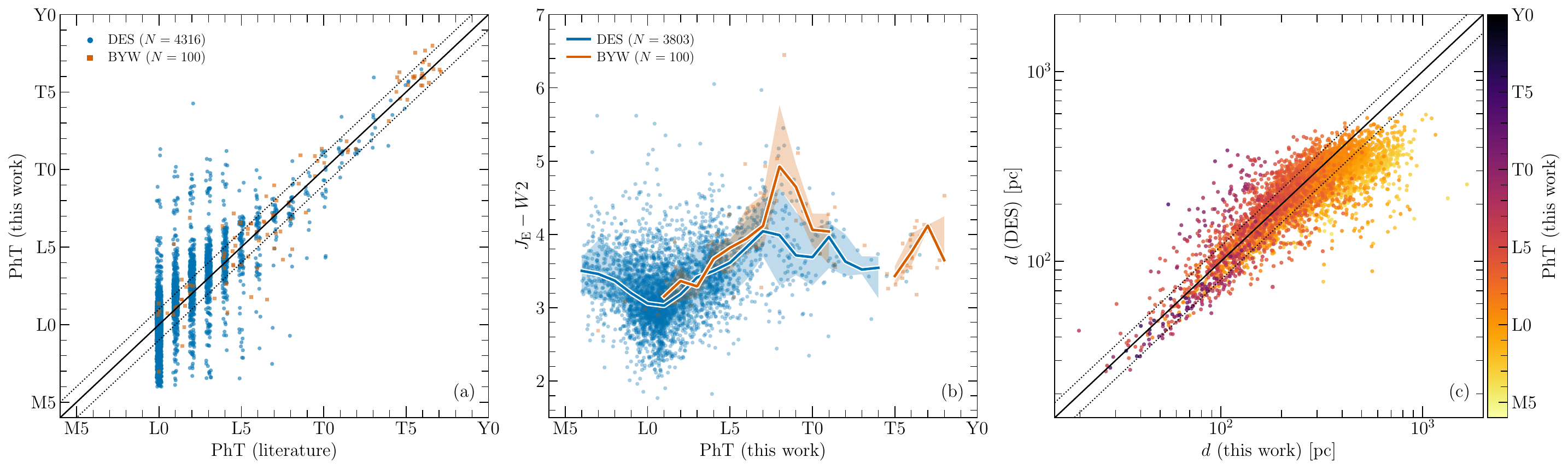}
\caption{Recovered DES \citep{2023MNRAS.522.1951D} and Backyard Worlds \citep{2026AJ....171..341S} objects compared with the literature. (a) Our PhTs against the literature types; the dotted lines mark $\pm1$ subtype. (b) $J_\mathrm{E}-W2$ against our PhT, with the median (lines) and the 16th--84th percentile range (shaded). (c) Our photometric distances against those of DES, colour-coded by our PhT; the dotted lines mark ratios of 0.8 and 1.2.}
\label{fig.literature_comparison}
\end{figure*}

The catalogue of L and T dwarfs in the Dark Energy Survey (DES) was first compiled by \citet{2019MNRAS.489.5301C} from the first three years of DES data, and later superseded by \citet{2023MNRAS.522.1951D}, based on the full six-year data set. Of the 5596 objects from \citet{2023MNRAS.522.1951D} that lie in the \textit{Euclid} DR1 EWS footprint, we recover 4354 (78\%), taking their proper motions into account. Of the remaining objects, 11\% do not meet the criteria of our point-source input catalogue (mostly because they are not point-like or have a quality flag of 3 or higher), and only 0.5\% have no \textit{Euclid} counterpart within 2\arcsec. Another 11\% are in the input catalogue but were not selected by our method. These may be contaminants in the DES catalogue, or they may reflect a bias in our selection. Figure\,\ref{fig.literature_comparison} compares the photometric types of the recovered objects with ours. The two generally agree, with a larger spread for L dwarfs ($\sigma_\mathrm{MAD}=1.9$ subtypes), as expected from the colour degeneracy in this spectral range. 
For the remaining objects, \textit{Euclid} spectra are either unavailable or too noisy for a classification.

The Backyard Worlds: Planet 9 citizen science project \citep{2026AJ....171..341S} identified 3000 motion-confirmed L and T dwarf candidates, but only 182 of them lie in the \textit{Euclid} DR1 EWS footprint. Taking their proper motions into account, we recover 142 of them (78\%). Of the remaining objects, 10\% do not meet the criteria of our point-source input catalogue (mostly because they are not point-like), 6\% have no \textit{Euclid} counterpart within 2\arcsec, probably because of their large proper motions or uncertain positions, and 5\% are in the input catalogue but were not selected by our method. The photometric types of the recovered objects agree better with ours than those from DES ($\sigma_\mathrm{MAD}=1.5$ vs 1.9 subtypes), partly because the BYW sample contains a larger fraction of T dwarfs, whose types are better constrained.


A cross-match with \textit{Gaia} DR3, whose identifiers are available in the \textit{Euclid} catalogue, yields only a small number of late-M and early-L dwarfs at the bright end. We include the \textit{Gaia} identifiers in our catalogue, but do not present a comparison here because of the small numbers. There is no overlap with the UCDs from LAMOST DR7 \citep{2022A&A...660A..38W}, because the footprints of the two surveys do not overlap.


\begin{figure*}
\includegraphics[width=\linewidth]{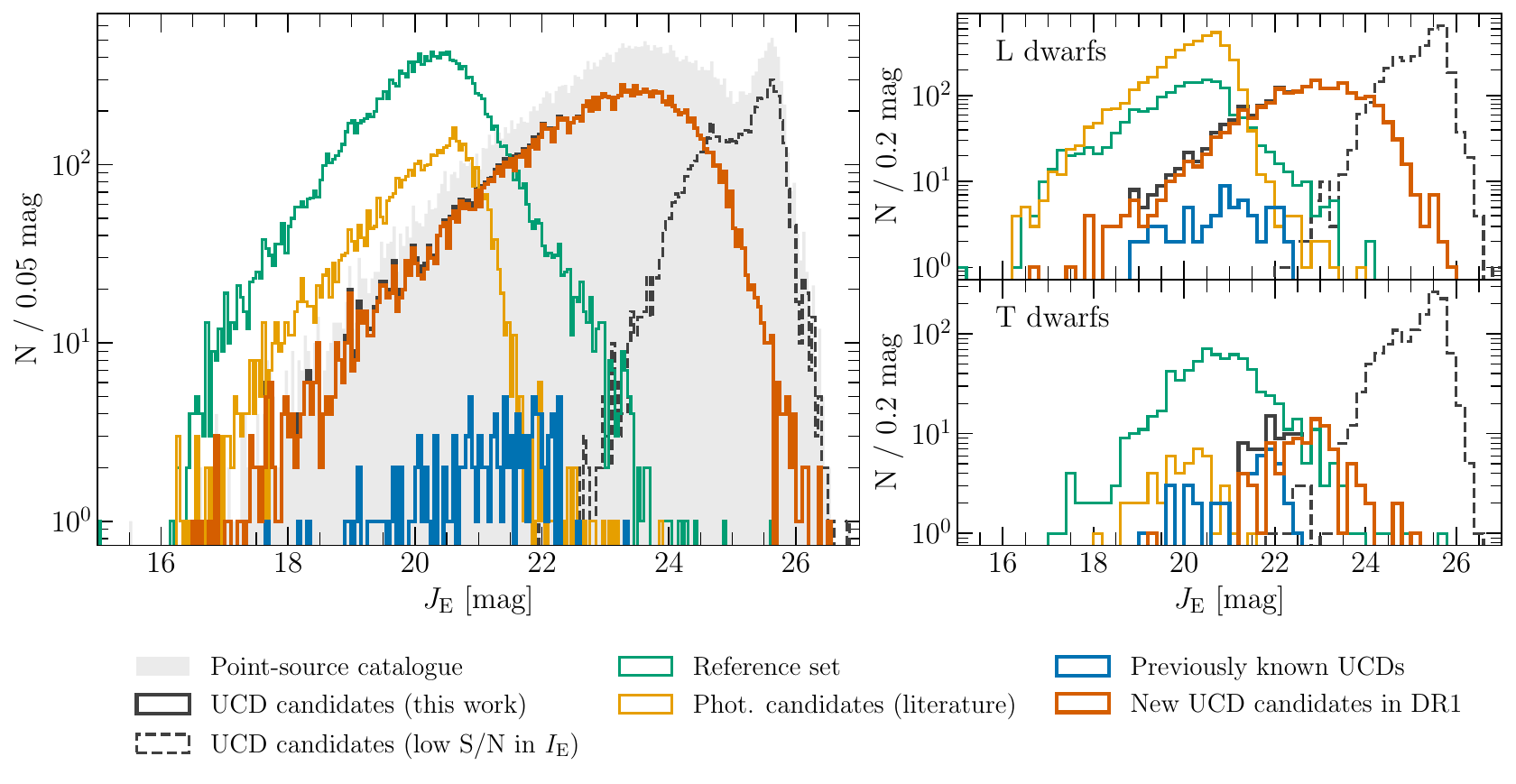}
\caption{Magnitude distributions of the photometric UCD candidates in the EWS, compared with spectroscopically confirmed UCDs and photometric candidates from the literature. Our catalogue recovers most of the known UCDs at the bright end ($J_\mathrm{E}<20$), but most of our candidates are fainter than those in previous catalogues, so the two are complementary.}
\label{fig.known_UCDs}
\end{figure*}

Combining the objects in common with DES, Backyard Worlds, SPHEREx, and the UltracoolSheet with those identified spectroscopically in \textit{Euclid} \citep{2026arXiv261135138D, vitasDR1}, 18\,373 of our 229\,428 candidates (8\%) are already known UCDs, of which 4565 were known before \textit{Euclid}. Figure\,\ref{fig.known_UCDs} compares the $J_\mathrm{E}$ distribution of these known UCDs, many of which were confirmed spectroscopically with \textit{Euclid} (e.g. those from DES), with that of the new photometric candidates in the \textit{Euclid} footprint. At the bright end, most of our candidates were already known, largely thanks to \textit{Euclid} spectroscopy. The discovery power of \textit{Euclid} photometry lies at $J_\mathrm{E}\gtrsim20$, where the new photometric candidates outnumber the known UCDs, as spectroscopy becomes increasingly limited at fainter magnitudes. Nevertheless, 4485 of our new candidates are brighter than $J_\mathrm{E}=20$, within the reach of previous surveys, but had not been identified before. They increase the number of known UCDs at these magnitudes in the \textit{Euclid} footprint by 60\%; compared with the UCDs known before \textit{Euclid} alone, the number triples.

\subsection{Completeness}\label{sec.completeness}
\begin{figure}
\includegraphics[width=\linewidth]{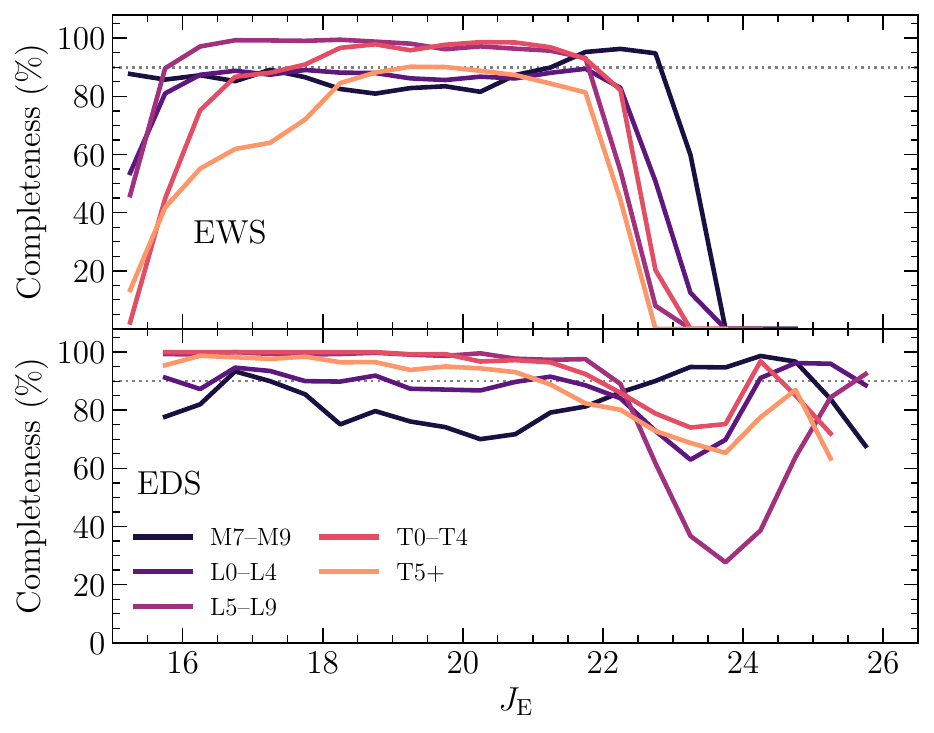} 
\caption{Completeness of the candidates with S/N$(I_\mathrm{E}) \geq 2$ as a function of $J_\mathrm{E}$ for different photometric types, in the EWS (top) and the EDS (bottom). The completeness was estimated from artificial UCDs injected into the catalogue (Appendix\,\ref{app.thresholds}). The dotted lines show the required completeness of 90\%. The EDS reaches fainter magnitudes than the EWS.}
\label{fig.completeness_pht}
\end{figure}

Estimating the completeness of the UCD candidates is not trivial, because it depends on many factors: the photometric-quality and morphology criteria that define the input catalogue, the colour box, the required detection in $I_\mathrm{E}$, and the selection thresholds. Figure\,\ref{fig.completeness_pht} shows the formal completeness of the selection per photometric type for the candidates with S/N$(I_\mathrm{E})\geq2$, derived from the injected UCDs. For M and L dwarfs, it is above 80\% up to $J_\mathrm{E}\approx22$. M dwarfs remain complete to slightly fainter magnitudes ($J_\mathrm{E}\approx22.75$), because they are bluer in $I_\mathrm{E}-Y_\mathrm{E}$ and therefore stay detected in $I_\mathrm{E}$ for longer. This formal completeness, however, refers only to UCDs that are in the input catalogue and inside the colour box (Sec.\,\ref{sec.candidates}), so the true completeness is lower.

The reference set shows where known UCDs were lost (Appendix\,\ref{sec.reference_why_excluded}). More than 90\% of the 17\,418 reference objects in the EWS were recovered in our UCD catalogue. Most of the losses occurred in the GMM selection itself, where 6\% had $P_\mathrm{UCD}$ below the threshold. Since these objects were part of the training set of the UCD model, this fraction underestimates the losses for UCDs that are not in the reference set. The input catalogue excluded only 1.4\% of the reference objects, mostly faint T dwarfs that failed the point-source criterion. In addition, many objects are lost in the wings of saturated objects (Fig.\,\ref{fig.nikola_cleaning}),
and the brightest UCDs may themselves be saturated.

At the faint end, the S/N requirements dominate the losses (Fig.\,\ref{fig.known_UCDs} and Appendix\,\ref{app.snr_tests}). No reference object failed the S/N requirements without also failing another criterion, but these objects are bright, since most of them have spectra. 
Among fainter sources, the detection in $I_\mathrm{E}$ is much more restrictive than the NISP depth: at $J_\mathrm{E}\approx23.75$, $\mathrm{S/N}(J_\mathrm{E})>3$ removes only 2\% of the injected UCDs, whereas 71\% of them have $\mathrm{S/N}(I_\mathrm{E})<2$.
The redder an object is between $I_\mathrm{E}$ and the NISP bands, the brighter it is in the NISP bands when it reaches the detection limit in $I_\mathrm{E}$. The optical detection, rather than the NISP depth, therefore limits the catalogue of L and T dwarfs to $J_\mathrm{E}\approx22$. A selection based on NISP colours alone would avoid this, but at the cost of a much higher contamination, because the near-infrared colours of UCDs largely overlap with those of extragalactic sources (e.g. Fig.\,\ref{fig.colours}). 

T dwarfs are probably the least complete. Many of them have \texttt{mumax\_minus\_mag} values outside the point-source regime (Fig.\,\ref{fig.magnitude_distribution}): 17\% of all T dwarfs cluster just below $-1$, deep in the extragalactic regime, partly because this parameter becomes noisy for faint sources. With our \texttt{mumax\_minus\_mag} and \texttt{det\_quality\_flag} criteria, we recovered only 8 of the 15 spectroscopically characterised T dwarfs of \citet{2026AJ....171..108K}. Figure\,\ref{fig.substellar_boundary} points the same way: for the $I_\mathrm{E}-Y_\mathrm{E}$ colours of mid- and late-T dwarfs, the ratio between the candidates and the spectroscopically confirmed objects approaches unity, i.e. we found few T dwarfs beyond those already confirmed. Our colour box also misses unusually blue T dwarfs, such as those with $I_\mathrm{E}-H_\mathrm{E}<2.5$ identified by \citet{2026arXiv261134388Z}, which fall outside our $I_\mathrm{E}-Y_\mathrm{E}>2.3$ limit. Since the near-infrared colours of late-T dwarfs overlap less with those of extragalactic sources (e.g. Fig.\,\ref{fig.colours}), a dedicated selection with a wider range of optical--near-infrared colours, and with proper motions to confirm faint candidates, could recover many of them. We plan to address this, together with Y dwarfs and subdwarfs, in a follow-up paper.

\begin{figure}
\includegraphics[width=\linewidth]{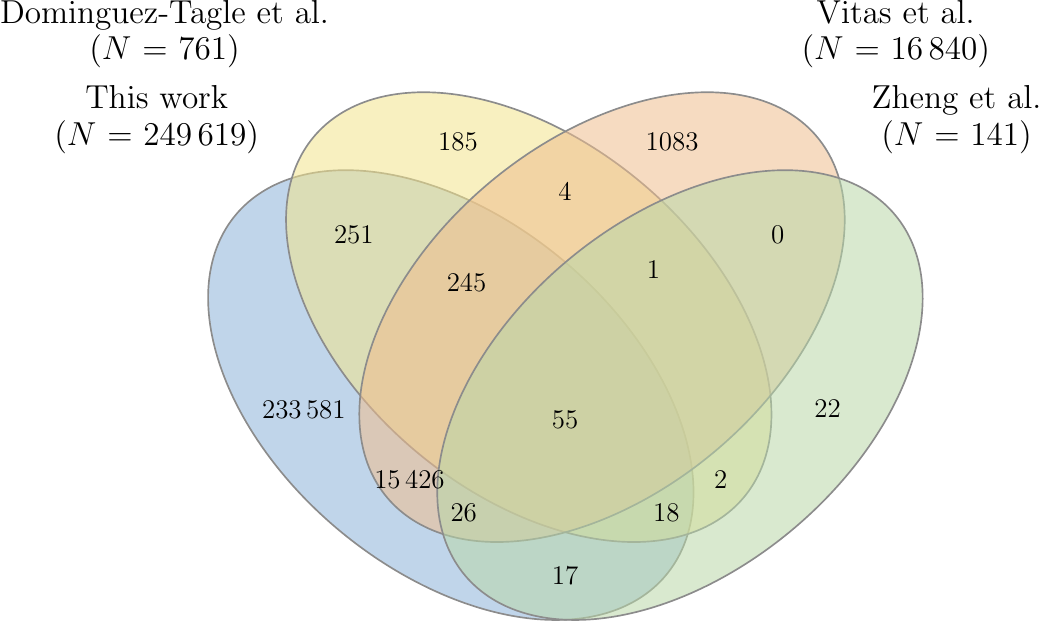} 
\caption{Venn diagram of the UCDs identified in \textit{Euclid} DR1 by three spectroscopic methods (\citealp{2026arXiv261135138D}, \citealp{vitasDR1}, and \citealp{2026arXiv261134388Z}) and by the photometric selection of this work (Tables\,\ref{tab.UCD_candidates_EWS_main} and \ref{tab.UCD_candidates_EWS_low_snr_I}). The numbers give the objects in each region, matched by their \textit{Euclid} object ID. The four methods are complementary: some objects are found by several methods, but many are found by only one.}
\label{fig.venn}
\end{figure}

Finally, the selection method itself plays a role. Our photometric method and three spectroscopic methods in \textit{Euclid} are complementary: each identifies objects that the others miss (Fig.\,\ref{fig.venn}). Many more UCDs therefore remain to be identified in the data.

\subsection{\label{sec.contamination}Contamination}
The majority of sources in the \textit{Euclid} catalogue are of extragalactic origin. Although we used only the point-source catalogue, quasars and galaxies distant enough to appear point-like still contaminate our sample, especially at the faint end. Given the very large number of sources in the EWS (about 850 million), even a small fraction falling into the UCD region of colour space leads to considerable contamination. This is aggravated by the similar near-infrared properties of UCDs and certain extragalactic sources, which are often mistaken for one another \citep[e.g.][]{2023ApJ...957L..27L,2026ApJ..1010L..13B}.

Most quasars detected by \textit{Euclid} are at low redshift \citep[e.g.][]{2026A&A...711A.285E}, and their optical properties differ from those of UCDs. However, as discussed by \cite{2026A&A...713A.245M}, quasar models predict a significant overlap with UCDs at redshifts between 7 and 9, depending on the level of intrinsic reddening. In Fig.\,\ref{fig.colours}, we show the \texttt{qsogen}\footnote{\url{https://github.com/MJTemple/qsogen}} models of \cite{2021MNRAS.508..737T,2022ascl.soft05003T}. \cite{2019A&A...631A..85E} predicted a yield of $>130$ quasars at $7<z<9$ in the full EWS, and 31 quasars at $6.6<z<7.8$ have already been found in the \textit{Euclid} Q1 data release \citep{2026A&A...711A.104Y}. The \texttt{mumax\_minus\_mag} values of these quasars, however, fall outside our point-source criteria. Similarly, all little red dots (LRDs) at $z>4$ found in \textit{Euclid} have $J_\mathrm{E}>25$ \citep{2026arXiv260416178E}, which is fainter than our UCDs in the EWS, but within the range of the EDS sample.

As discussed in Sec.\,\ref{sec.selection}, the $J_\mathrm{E}$ distribution of the point-source catalogue is double-peaked, with the fainter peak dominated by contaminants. This contamination was reduced by the GMM selection and by additional cuts, at the cost of depth, as described in Sec.\,\ref{sec.decontamination}.

At the bright end, spectroscopy allows a more reliable investigation. In their classification of \textit{Euclid} spectra, \cite{2026A&A...715A.470V} found that many spectra show a non-UCD morphology that could not be attributed to any known Galactic or extragalactic source, even when a range of redshifts was considered. However, many of these spectra show the drop in flux at $1.33\,\mu\mathrm{m}$ caused by water absorption, typical of early-type UCDs, although the rest of the spectrum does not resemble that of a UCD. 

Red giants are unlikely to contaminate our sample. Most are too blue: red-clump stars (G8--K2\,III; \citealp{2018A&A...609A.116R}) and early-M giants do not pass our $I_\mathrm{E}-Y_\mathrm{E}>2.3$ cut, which only the coolest M giants and Miras can satisfy. Even these reach only $T_\mathrm{eff}\approx2400$\,K \citep{2016ApJ...823...59L}, i.e. they overlap only with the warm end of the UCD temperature range (late-M and early-L dwarfs). These are, however, among the most luminous giants ($M_J\approx-3$ to $-6$\,mag; \citealp{2016ApJ...823...59L}). With NISP saturating at $\approx$16.5\,mag (AB; \citealp{2026A&A...711A...3E}), they remain saturated out to $\gtrsim$50--150\,kpc. Since \textit{Euclid} observes away from the Galactic plane, all thin- and thick-disc giants in the footprint are expected to be saturated, and unsaturated ones would have to lie far out in the halo, where M giants are rare: the halo is dominated by metal-poor populations, and most of its M giants belong to the Sagittarius stream \citep{2003ApJ...599.1082M}. The stream, however, lies outside the DR1 footprint, apart from a few individual members near its edge \citep{2022A&A...666A..64R}.


\subsection{\label{sec.deep}Deep fields and comparison with Q1}
The EDS fields were observed several times by DR1 (Sec.\,\ref{sec.data}), so their photometry is deeper than that of the EWS, and its depth varies from field to field. Figure\,\ref{fig.magnitude_distribution} shows that the EDS input catalogue reaches $J_\mathrm{E}\approx25.5$, and that its distribution peaks at $J_\mathrm{E}\approx23.5$, compared with $J_\mathrm{E}\approx22$ for the 5306 UCD candidates of \citetalias{2026A&A...711A..37Z}. Part of this difference comes from the selection: \citetalias{2026A&A...711A..37Z} required $\mathrm{S/N}(I_\mathrm{E})>4$, whereas we required only $\mathrm{S/N}(I_\mathrm{E})\geq2$.

Of the 5306 UCD candidates of \citetalias{2026A&A...711A..37Z}, 5190 (98\%) have a DR1 counterpart within 1\arcsec, and 3445 (65\%) are recovered as candidates in our DR1 catalogue of the EDS. Of the 1861 candidates that are not recovered, 817 (15\% of all Q1 candidates) are in our input catalogue but have $P_\mathrm{UCD}$ below the threshold, 928 (17\%) are not in our point-source input catalogue, and 116 (2\%) have no DR1 counterpart within 1\arcsec. Two reasons dominate among those not in the input catalogue. First, 67\% of them have DR1 colours outside the colour box. This has three causes. The colour box itself was not applied in Q1, where some candidates reach very blue $Y_\mathrm{E}-H_\mathrm{E}$ colours; our reference set shows that UCDs do not populate this region (Fig.\,\ref{fig.reference_objects}). In addition, the different flux calibration of the two data releases makes the DR1 colours bluer in $I_\mathrm{E}-Y_\mathrm{E}$ (Appendix\,\ref{app.q1_dr1_flux_shift}), and the deeper and more precise DR1 photometry may move contaminants away from the UCD locus. Second, 38\% of them fail our requirement on the detection quality flag.

The quality and morphological criteria behave differently in the EDS. Only 30\% of the sources in the EDS have $\texttt{det\_quality\_flag}=0$, compared with 60\% in the EWS, whereas 50\% meet our $\texttt{mumax\_minus\_mag}$ criterion, compared with 28\% in the EWS. Part of this difference arises from the bright-star masks: the EDF-N and EDF-S were observed at several roll angles, and the diffraction spikes from each roll angle add to the mask. This increases the masked area from about 1--5\% in the EWS to 2--10\% in the EDF-S and 3--15\% in the EDF-N \citep{2026arXiv261117832E}. The $\texttt{det\_quality\_flag}$ requirement, combined with this masking, may therefore have affected our EDS selection significantly, in particular by removing the bright part of the population.

Most of the Q1 candidates are thus confirmed by the deeper DR1 photometry. The 35\% that are not recovered set an upper limit on the contamination of the Q1 sample, because many of them were lost for reasons unrelated to their nature, such as the new colour box, the calibration change, the stricter quality flags in the deep fields, or $P_\mathrm{UCD}$ values just below the threshold. 




\subsection{Photometric properties of UCDs}\label{sec.photometric_properties}
In this section we present the photometric properties of the UCD candidates. We first establish relations between spectral type and colour in the Euclid bands. These relations are considerably more robust than those derived from Q1 \citepalias{2026A&A...711A..37Z}, thanks to the much larger sample of objects with spectroscopic spectral types available in DR1. We then combine our photometric spectral types with the relation between spectral type and absolute magnitude from \citet{2024RNAAS...8..137S} to estimate absolute magnitudes and distances.

\subsubsection{Empirical SpT-colour relations in Euclid}\label{sec.spt_colour}
\begin{figure*}
\includegraphics[width=\linewidth]
{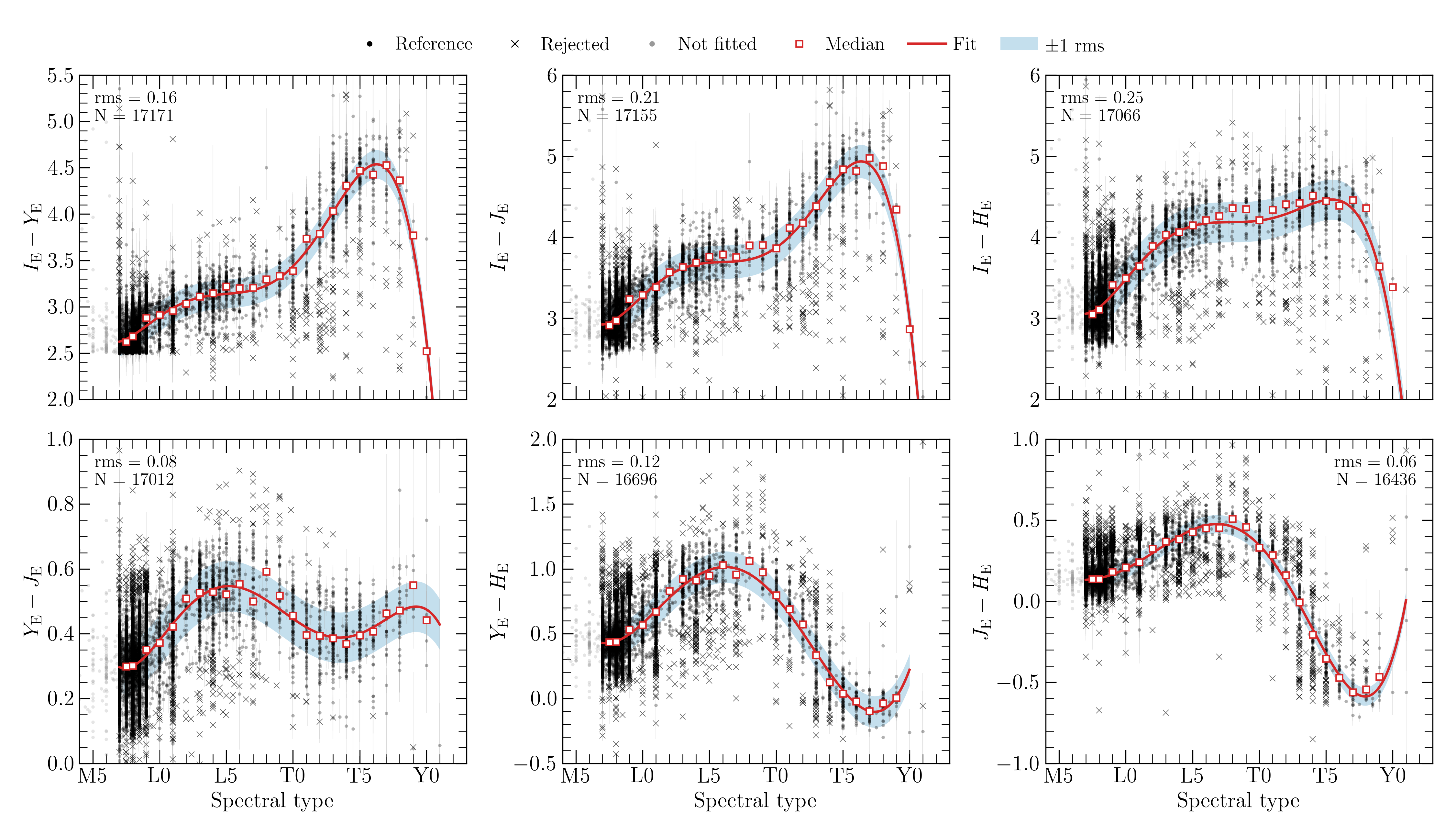} 
\caption{SpT-colour relations in Euclid using objects from the reference set. The coefficients of the fitted polynomials are presented in Table\,\ref{tab.spt_colour}.
} 
\label{fig.spt_colour}
\end{figure*}

The larger and improved sample of UCDs with spectroscopic spectral types (the reference set) allowed us to revise the SpT--colour relations in the \textit{Euclid} passbands (Fig.\,\ref{fig.spt_colour}) with respect to \citetalias{2026A&A...711A..37Z}. For each of the six colours, we fitted a polynomial to the colour as a function of SpT in the reference set. Each object was weighted by its colour uncertainty combined in quadrature with the intrinsic scatter of the relation, which was re-estimated at each iteration, so that the fit is not dominated by the brightest objects. Outliers were removed with iterative $3\sigma$ clipping, and objects with $\mathrm{S/N}<1$ in one of the bands were excluded. The polynomial order (at most five) was chosen with the Bayesian information criterion. The coefficients, the rms of the residuals, and the number of objects used are given in Table\,\ref{tab.spt_colour}. The polynomials are expressed in $x=\mathrm{SpT}-70$, where M0, L0, and T0 correspond to 60, 70, and 80, respectively, and are valid over the SpT range of the reference set, M7--T9.

The behaviour of L dwarfs is driven by condensate clouds. Through the L sequence, the near-infrared colours become redder because condensate opacity increasingly suppresses the flux emerging from the deep near-infrared windows, in particular in the $Y$ and $J$ bands \citep{2001ApJ...556..872A, 2002ApJ...571L.151B, 2006ApJ...640.1063B}. As the clouds dissipate across the L/T transition, these windows clear and flux emerges from deeper, hotter layers \citep{2012ApJ...756..172M}: the $Y$- and $J$-band fluxes increase, while the $H$-band flux declines monotonically \citep{2012ApJS..201...19D}. The $Y_\mathrm{E}J_\mathrm{E}H_\mathrm{E}$ colours therefore move back and forth along nearly the same path, and early-T dwarfs return to colours similar to those of L dwarfs (Figs.\,\ref{fig.colours} and \ref{fig.spt_colour}). Methane, which defines the T class, appears in the $K$ band already at about L8, but in the $H$ band only at T0 \citep{2002ApJ...564..466G}, and in early-T dwarfs its effect on the broad $H_\mathrm{E}$ filter is still small.

In T dwarfs, molecular absorption takes over. Absorption by methane and water in the 1--2.2\,$\mu$m region becomes progressively stronger \citep{2006ApJ...637.1067B, 2006asup.book....1L}, and together with $\mathrm{H_2}$ collision-induced absorption it increasingly suppresses the $H$- and $K$-band flux relative to $J$ \citep{2002ApJ...564..421B, 2002ApJ...564..452L}. This makes $Y_\mathrm{E}-H_\mathrm{E}$ and $J_\mathrm{E}-H_\mathrm{E}$ progressively bluer and $J_\mathrm{E}-H_\mathrm{E}$ negative, which breaks the degeneracy with L dwarfs, all of which have positive $J_\mathrm{E}-H_\mathrm{E}$. In our data, the T-dwarf sequence leaves the L-dwarf locus between T3 and T4 (Sec.\,\ref{sec.Tgap}). In ground-based near-infrared systems such as 2MASS and MKO, the near-infrared colours turn around only in the Y-dwarf regime; in the \textit{Euclid} system, this happens already among the late-T dwarfs. The \textit{Euclid} passbands are considerably broader: they include not only the flux peaks of the T-dwarf spectra, but also the deep H$_2$O and CH$_4$ absorption bands between them, which strengthen rapidly with decreasing temperature. The blueward turn of the latest T dwarfs in the colours that include $I_\mathrm{E}$ has a different origin. A similar turn is known in the ground-based $Y_\mathrm{MKO}-J_\mathrm{MKO}$ colour, where it is most pronounced at the T/Y transition \citep{2012ApJ...758...57L, 2015ApJ...799...37L}, and in the optical $i-z$ and $z-J_\mathrm{MKO}$ colours of Y dwarfs \citep{2024A&A...686A..73M}. It is caused by the condensation of potassium into KCl \citep{2014ApJ...787...78M}, which weakens the broad K\,\textsc{i} resonance doublet at 0.77\,$\mu$m \citep{2014ApJ...780...62L}. Because $I_\mathrm{E}$ covers this doublet, the turn appears in the \textit{Euclid} colours already among the late-T dwarfs.

The shapes of the relations determine how well a spectral type can be estimated from the colours (Fig.\,\ref{fig.spt_colour}). Where a relation is steep compared with its scatter, the colour changes by more than its uncertainty from one subtype to the next, and the spectral type is well constrained. Where a relation is flat or turns around, several subtypes share nearly the same colour, and the spectral type is degenerate. The T dwarfs are the best constrained: through the T sequence, $I_\mathrm{E}-Y_\mathrm{E}$ and $I_\mathrm{E}-J_\mathrm{E}$ redden steeply, while $Y_\mathrm{E}-H_\mathrm{E}$ and $J_\mathrm{E}-H_\mathrm{E}$ become rapidly bluer, so that, for example, T3 and T4 dwarfs can be told apart. $I_\mathrm{E}-H_\mathrm{E}$ and $Y_\mathrm{E}-J_\mathrm{E}$ change much less across the T sequence and carry less information there. The L dwarfs are harder: the colours that include $I_\mathrm{E}$ redden only slowly, by a few tenths of a magnitude across the whole L sequence, comparable to the rms of the relations (Table\,\ref{tab.spt_colour}), while the near-infrared colours redden up to a maximum at mid- to late-L types, so that the same colour corresponds to a type on either side of the peak. Two more degeneracies arise where the relations turn around. Early-T dwarfs have near-infrared colours similar to those of L dwarfs (see above). Among the latest T dwarfs, $I_\mathrm{E}-Y_\mathrm{E}$, $I_\mathrm{E}-J_\mathrm{E}$, and $I_\mathrm{E}-H_\mathrm{E}$ become bluer again, while $Y_\mathrm{E}-J_\mathrm{E}$, $Y_\mathrm{E}-H_\mathrm{E}$, and $J_\mathrm{E}-H_\mathrm{E}$ become redder, so that these objects overlap with mid-T dwarfs. Besides separating UCDs from extragalactic objects (Sec.\,\ref{sec.colour_selection}), $I_\mathrm{E}$ therefore helps to break these degeneracies. We require a detection in $I_\mathrm{E}$ and determine the photometric spectral types from all colours, among which those that include $I_\mathrm{E}$, in particular $I_\mathrm{E}-Y_\mathrm{E}$ and $I_\mathrm{E}-J_\mathrm{E}$, keep rising across the L/T transition and thus separate early-T from L dwarfs.


\begin{table*}
\caption{Polynomial fits of the empirical spectral type--colour relations for Euclid photometry.}
\label{tab.spt_colour}
\centering
\begin{tabular}{lrrrrrrcr}
\hline\hline
Colour & $c_0$ & $c_1$ & $c_2$ & $c_3$ & $c_4$ & $c_5$ & rms & $N$ \\
\hline
$I_\mathrm{E}-Y_\mathrm{E}$ & $2.8946$ & $0.099554$ & $-7.0588\times10^{-3}$ & $-2.1359\times10^{-3}$ & $3.6709\times10^{-4}$ & $-1.2835\times10^{-5}$ & $0.16$ & 17171 \\
$I_\mathrm{E}-J_\mathrm{E}$ & $3.2755$ & $0.15155$ & $-5.2472\times10^{-3}$ & $-3.8730\times10^{-3}$ & $5.0942\times10^{-4}$ & $-1.6169\times10^{-5}$ & $0.21$ & 17155 \\
$I_\mathrm{E}-H_\mathrm{E}$ & $3.4798$ & $0.19436$ & $5.3122\times10^{-6}$ & $-4.4417\times10^{-3}$ & $4.5106\times10^{-4}$ & $-1.2880\times10^{-5}$ & $0.25$ & 17066 \\
$Y_\mathrm{E}-J_\mathrm{E}$ & $0.37969$ & $0.050692$ & $1.6736\times10^{-3}$ & $-1.5944\times10^{-3}$ & $1.2756\times10^{-4}$ & $-2.8882\times10^{-6}$ & $0.08$ & 17012 \\
$Y_\mathrm{E}-H_\mathrm{E}$ & $0.57968$ & $0.092973$ & $6.9739\times10^{-3}$ & $-2.1896\times10^{-3}$ & $7.4544\times10^{-5}$ & $1.8204\times10^{-7}$ & $0.12$ & 16696 \\
$J_\mathrm{E}-H_\mathrm{E}$ & $0.2002$ & $0.04045$ & $5.097\times10^{-3}$ & $-4.875\times10^{-4}$ & $-5.931\times10^{-5}$ & $3.124\times10^{-6}$ & $0.06$ & 16436 \\
\hline
\end{tabular}
\tablefoot{colour $= \sum_i c_i\,x^i$, with $x = \mathrm{SpT} - 70$ and numeric spectral types M0 = 60, L0 = 70, T0 = 80. The rms is in mag.}
\end{table*}

\subsubsection{Absolute magnitude and distance estimation}\label{sec.absolute_magnitudes}
The SpT--colour relations presented above are independent of distance and therefore carry no information on the intrinsic brightness of the objects. Relations between absolute magnitude and spectral type for UCDs, however, are well established in the literature \citep[e.g.][]{2002AJ....124.1170D, 2002AJ....123.3409H, 2012ApJS..201...19D, 2015ApJ...810..158F, 2016ApJS..225...10F, 2021ApJS..253....7K}, and \cite{2024RNAAS...8..137S} provides relations for field-age UCDs in the \textit{Euclid} passbands, with an rms scatter of 0.47, 0.45, and 0.44\,mag in $Y_\mathrm{E}$, $J_\mathrm{E}$, and $H_\mathrm{E}$, respectively. We used these relations to estimate the distances and absolute magnitudes of our candidates. In doing so, we assumed that all candidates are field-age objects. This is not the case for all of them: some of the unusually red L dwarfs are known to be young, and subdwarfs are old (Secs.\,\ref{sec.redL} and \ref{sec.ydwarfs_subdwarfs}). The absolute magnitudes of such objects can differ from those of field dwarfs of the same spectral type \citep[e.g.][]{2016ApJS..225...10F}, so that their distances are less reliable. For each NISP band, we obtained the absolute magnitude from the PhT via these relations and propagated the uncertainties with a Monte Carlo approach using 1000 realisations per object. Each realisation samples the flux uncertainties, the intrinsic scatter of the relations, and the asymmetric PhT uncertainties. For each object, we excluded bands with a signal-to-noise ratio below 3. In each realisation, we combined the remaining bands into a single distance by taking the inverse-variance weighted mean of their distance moduli. Because the residuals from the relations are expected to be correlated between bands (e.g. for unresolved binaries), we treated the intrinsic scatter as fully correlated across bands. The quoted distances are the medians of the resulting distributions, with uncertainties given by the 16th and 84th percentiles. Finally, we derived the absolute magnitudes in all four bands, including $I_\mathrm{E}$, from the apparent magnitudes and the combined distance. The results are given in Tables\,\ref{tab.UCD_candidates_EWS_main} and \ref{tab.UCD_candidates_EWS_low_snr_I}. 

\subsection{\label{sec.census}Photometric ultracool dwarf census in Euclid}
\begin{figure}
\includegraphics[width=\linewidth]{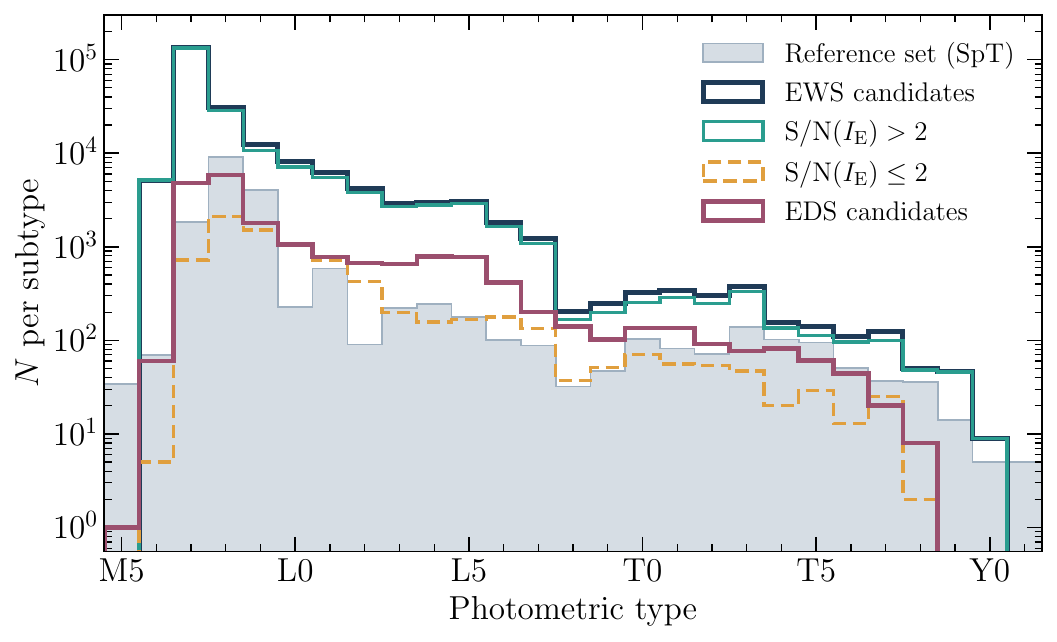}
\caption{Photometric-type distribution of the UCD candidates (navy), compared with the spectral types of the reference set (grey filled histogram), in bins of one subtype. The candidates are also shown split by the signal-to-noise ratio in $I_\mathrm{E}$: S/N$(I_\mathrm{E}) > 2$ (teal) and S/N$(I_\mathrm{E}) \leq 2$ (dashed ochre). The reference set contains many T dwarfs, because a large number of them have already been confirmed spectroscopically with \Euclid (see Sec.\,\ref{sec.reference_objects}). The photometric types of L dwarfs are less certain than those of T dwarfs. The apparent excess around L5 and the sharp drop at L7--L8 may therefore be artefacts, although fewer objects are expected in the L/T transition \citep{2021AJ....161...42B}.}
\label{fig.spt_distribution}
\end{figure}

Altogether, our catalogue contains 249\,619 candidates, 227\,940 in the EWS and 21\,679 in the EDS (Table\,\ref{tab.counts}). Of these, 146\,720 have M7--M9 photometric types and 34\,813 have L or T photometric types: 31\,903 L dwarfs and 2910 T dwarfs. The remaining candidates have photometric types earlier than M7. In the EWS, there are 26\,577 L and 1487 T dwarfs, and in the EDS 5326 L and 1423 T dwarfs. Table\,\ref{tab.counts} lists the counts per survey, S/N($I_\mathrm{E}$) table, and photometric spectral type.
In the EWS, 22\,405 L dwarfs (84\%) and 1084 T dwarfs (73\%) are new, i.e. they are neither in the reference set nor in the DES or Backyard Worlds catalogues. Some of them may be listed in catalogues that we did not check, but because \textit{Euclid} reaches much fainter magnitudes than previous surveys, we expect such objects to be few compared with the size of the \textit{Euclid} sample. Figure\,\ref{fig.spt_distribution} shows the PhT distribution of the candidates.

\begin{table*}
\caption{Number of UCD candidates by survey, S/N($I_\mathrm{E}$) table, and photometric spectral type.}
\label{tab.counts}
\centering
\begin{tabular}{llrrrrr|rrr|r}
\hline\hline
Survey & Table & M7--M9 & L0--L3 & L4--L9 & T0--T4 & T5--T9 & L & T & Y & Total \\
\hline
EWS & $\mathrm{S/N}(I_\mathrm{E})\geq2$ & 130\,783 & 16\,516 & 7522 & 891 & 341 & 24\,038 & 1232 & 4 & 219\,853 \\
 & $\mathrm{S/N}(I_\mathrm{E})<2$ & 5193 & 1892 & 647 & 191 & 64 & 2539 & 255 & 0 & 8087 \\
 & all & 135\,976 & 18\,408 & 8169 & 1082 & 405 & 26\,577 & 1487 & 4 & 227\,940 \\ \hline
EDS & $\mathrm{S/N}(I_\mathrm{E})\geq2$ & 9114 & 1410 & 653 & 92 & 43 & 2063 & 135 & 0 & 15\,492 \\
 & $\mathrm{S/N}(I_\mathrm{E})<2$ & 1630 & 1299 & 1964 & 1181 & 107 & 3263 & 1288 & 2 & 6187 \\
 & all & 10\,744 & 2709 & 2617 & 1273 & 150 & 5326 & 1423 & 2 & 21\,679 \\ \hline
EWS+EDS & all & 146\,720 & 21\,117 & 10\,786 & 2355 & 555 & 31\,903 & 2910 & 6 & 249\,619 \\ \hline
\end{tabular}
\tablefoot{The L and T columns are the sums of their two subclasses. The total also includes 68\,080 candidates with photometric spectral types earlier than M7, which are not listed in the spectral-type columns, so the columns do not add up to the total.}
\end{table*}

Figure\,\ref{fig.known_UCDs} shows the $J_\mathrm{E}$ distribution of our UCD candidates in the EWS and compares it with spectroscopically confirmed UCDs and photometric candidates from the literature. Of our 26\,577 L and 1487 T dwarf candidates, 4172 L and 403 T dwarfs were previously known, either from the reference set or from the DES and Backyard Worlds catalogues, most of them from the \textit{Euclid} spectroscopic search \citep{2026arXiv261135138D, vitasDR1}. The remaining 22\,405 L dwarfs (84\%) and 1084 T dwarfs (73\%) are new. Spectroscopically classified UCDs account for 11\% of our L and T dwarf candidates (10\% of the L and 26\% of the T dwarfs), compared with 10\% in \citetalias{2026A&A...711A..37Z}. At the bright end ($J_\mathrm{E}<20$), most of our candidates (7468 of 11\,953, 62\%) were already known, mostly from \textit{Euclid} spectroscopy, while at $J_\mathrm{E}\gtrsim20.25$ the new candidates outnumber the known ones. Even at $J_\mathrm{E}<20$, our catalogue increases the number of known UCDs by a factor of 1.6, and by a factor of 3.1 compared with those known before \textit{Euclid}. The main discovery potential of \textit{Euclid}'s photometry therefore lies in its depth, which extends the census of UCDs to distances of about 1\,kpc for early-L dwarfs and 200\,pc for early-T dwarfs. Figure\,\ref{fig.distance} compares the distance distributions per spectral type with those of the major catalogues (DES, Backyard Worlds, the UltracoolSheet, and \textit{Gaia}). The \textit{Euclid} sample is complementary to the existing data sets: it partly overlaps with them in magnitude and distance, but it does not include the nearest objects, which are saturated in \textit{Euclid}, and instead reaches much further, so that the volume it probes is a shell rather than a sphere.

\begin{figure*}
\includegraphics[width=\linewidth]{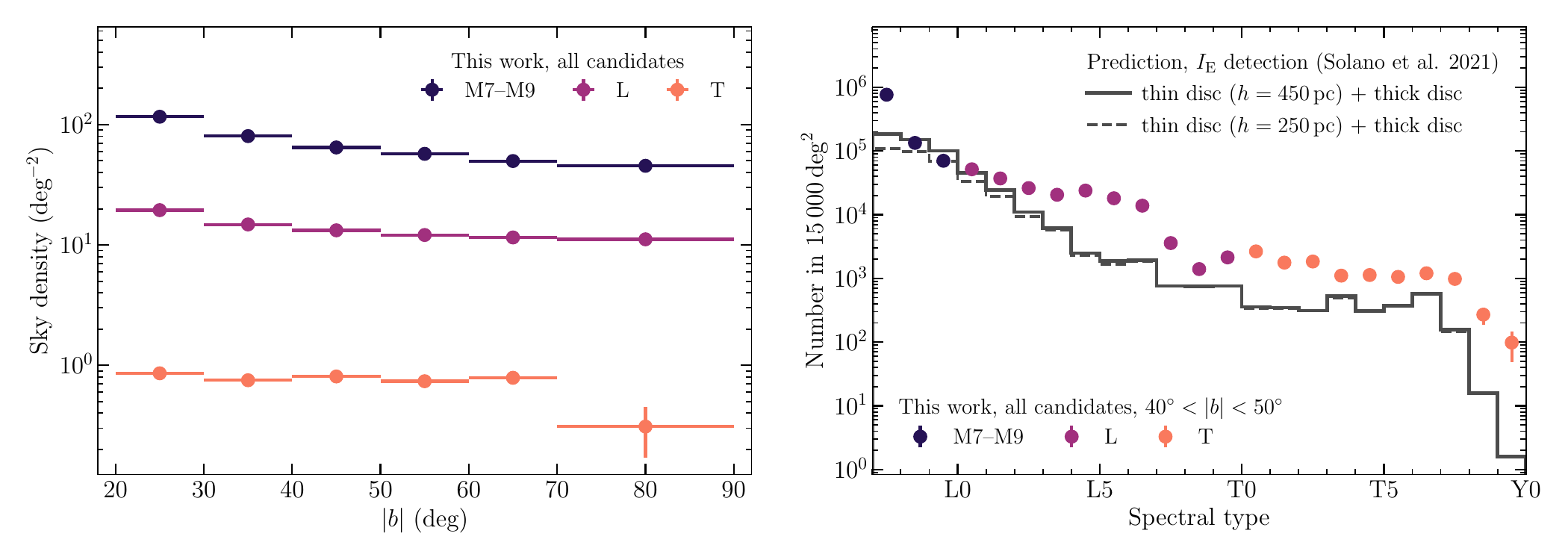}
\caption{Sky density of the UCD candidates in the EWS. \textit{Left}: sky density of M7--M9, L, and T dwarfs as a function of Galactic latitude. \textit{Right}: number of candidates per photometric subtype at $40^\circ<|b|<50^\circ$, scaled to 15\,000\,deg$^2$ (symbols), compared with the prediction of \cite{2021MNRAS.501..281S} for objects detected in $I_\mathrm{E}$, for a survey of 15\,000\,deg$^2$ at $|b|=45^\circ$ and a thin disc with a scale height of 450\,pc (solid line) or 250\,pc (dashed line), plus a thick disc. The predicted numbers were read off their figure 12 and are therefore approximate.}
\label{fig.sky_density}
\end{figure*}

\begin{figure*}
\includegraphics[width=\linewidth]{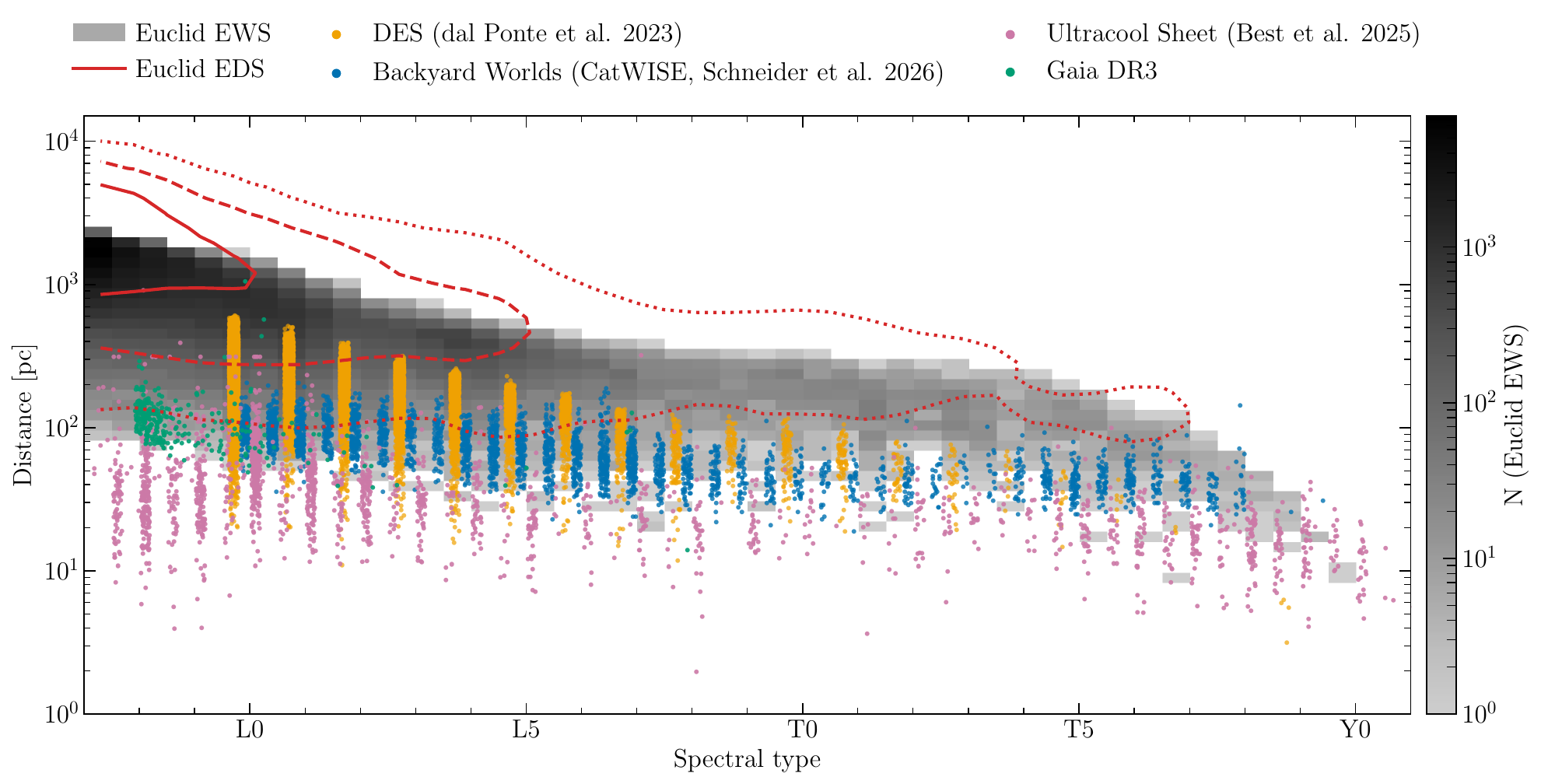} 
\caption{Photometric distances as a function of spectral type, estimated with the relation of \citet{2024RNAAS...8..137S}, for the EWS (grey 2D histogram) and the EDS (red contours). For each spectral type, the distribution peaks close to the largest distances, because the volume, and with it the number of objects, grows with distance. The peak is less clear for T dwarfs, which are few and for which the catalogue is incomplete at large distances. T dwarfs reach about 200\,pc in the EWS and 500\,pc in the EDS.}
\label{fig.distance}
\end{figure*}

The EWS in DR1 covers about 1900\,deg$^2$, which gives a mean sky density of about 120 candidates per square degree, of which about 86 are of type M7 or later, 14 are L and 0.8 are T dwarfs (Fig.\,\ref{fig.sky_density}). This is consistent with the density of about 100 candidates per square degree found in Q1 \citepalias{2026A&A...711A..37Z}, which, as here, is dominated by late-M dwarfs. The density of late-M and L dwarfs decreases with Galactic latitude, as expected for a disc population that \textit{Euclid} samples out to several hundred parsecs, whereas the density of T dwarfs, which we detect only within about 200\,pc, is nearly independent of latitude. \citet{2021MNRAS.501..281S} predicted the number of UCDs that \textit{Euclid} would detect in the EWS, assuming an area of 15\,000\,deg$^2$ at a constant Galactic latitude of $45^\circ$ and limiting magnitudes of 24.5 in $I_\mathrm{E}$ and 24 in the NISP bands. For a thin disc with a scale height of 450\,pc, they expected about two million L and one million T dwarfs to be detected in $J_\mathrm{E}$, but far fewer in $I_\mathrm{E}$: about 20 times fewer L dwarfs and more than 300 times fewer T dwarfs. Because our selection requires a detection in $I_\mathrm{E}$, we compare our numbers with the latter. At Galactic latitudes of $40$--$50^\circ$, we find 13.2 L and 0.81 T dwarfs per square degree, which, scaled to 15\,000\,deg$^2$, gives about 200\,000 L and 12\,000 T dwarfs, 2.1 and 4.1 times their $I_\mathrm{E}$ prediction of about 96\,000 L and 3000 T dwarfs for a thin disc with a scale height of 450\,pc plus a thick disc (Fig.\,\ref{fig.sky_density}, right). We read the predicted numbers off their figure 12, so they are accurate to only about 10--20\%. Integrating our latitude-dependent sky densities over the 14\,000\,deg$^2$ of the full EWS \citep{2022A&A...662A.112E}, we expect about 1.2 million candidates of type M7 or later, including 200\,000 L and 10\,000 T dwarfs, in the final data release. This estimate is approximate, because the shape of the full EWS footprint in Galactic latitude is only approximately known to us, and the DR1 footprint is not representative of the full survey. It is also conservative: it applies to UCDs detected in all four \textit{Euclid} bands, and dropping the requirement of a detection in $I_\mathrm{E}$ would increase the numbers considerably, in particular for the late-T dwarfs, which are faintest in $I_\mathrm{E}$. Even so, the final EWS will provide a homogeneous sample of more than a million UCD candidates, including some 200\,000 L and 10\,000 T dwarfs, with photometry in all four \textit{Euclid} bands.

\begin{figure*}
\includegraphics[width=\linewidth]{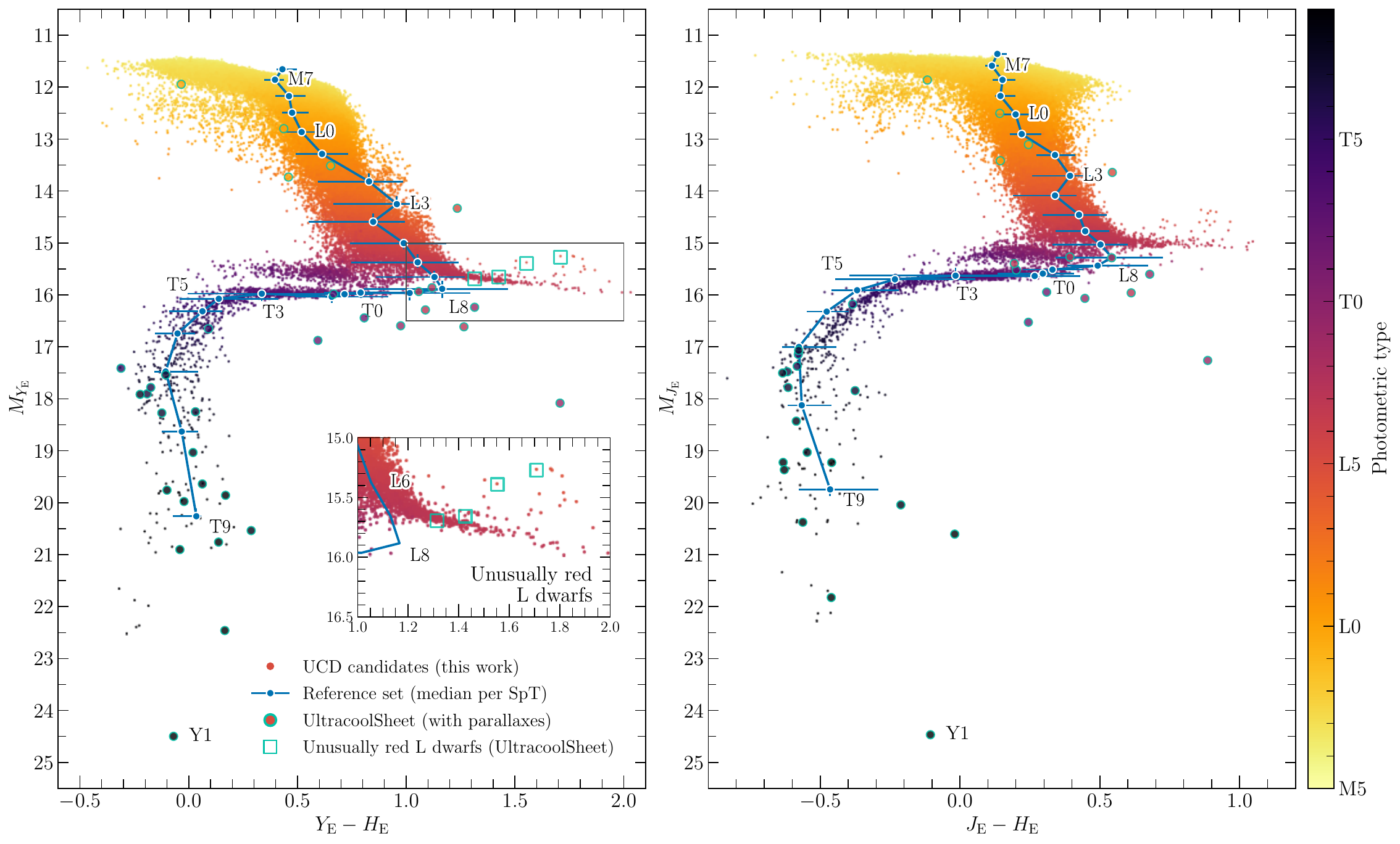} 
\caption{Colour--magnitude diagrams of the UCD candidates: $M_{Y_\mathrm{E}}$ against $Y_\mathrm{E}-H_\mathrm{E}$ (left) and $M_{J_\mathrm{E}}$ against $J_\mathrm{E}-H_\mathrm{E}$ (right). For the candidates and the reference set, the absolute magnitudes are based on distances from the spectral type--absolute magnitude relation of \citet{2024RNAAS...8..137S}; for the objects from the UltracoolSheet (large dots), they are based on the parallaxes listed there. The population of unusually red L dwarfs is clearly visible in $Y_\mathrm{E}-H_\mathrm{E}$. Compared with the UltracoolSheet, the absolute magnitudes of late L and early T dwarfs may be underestimated. The blue line shows the median absolute magnitude of the reference set as a function of colour.}
\label{fig.CMD}
\end{figure*}

\subsection{Thin-disc scale height of UCDs}\label{sec.scale_height}
\begin{figure*}
\includegraphics[width=\linewidth]{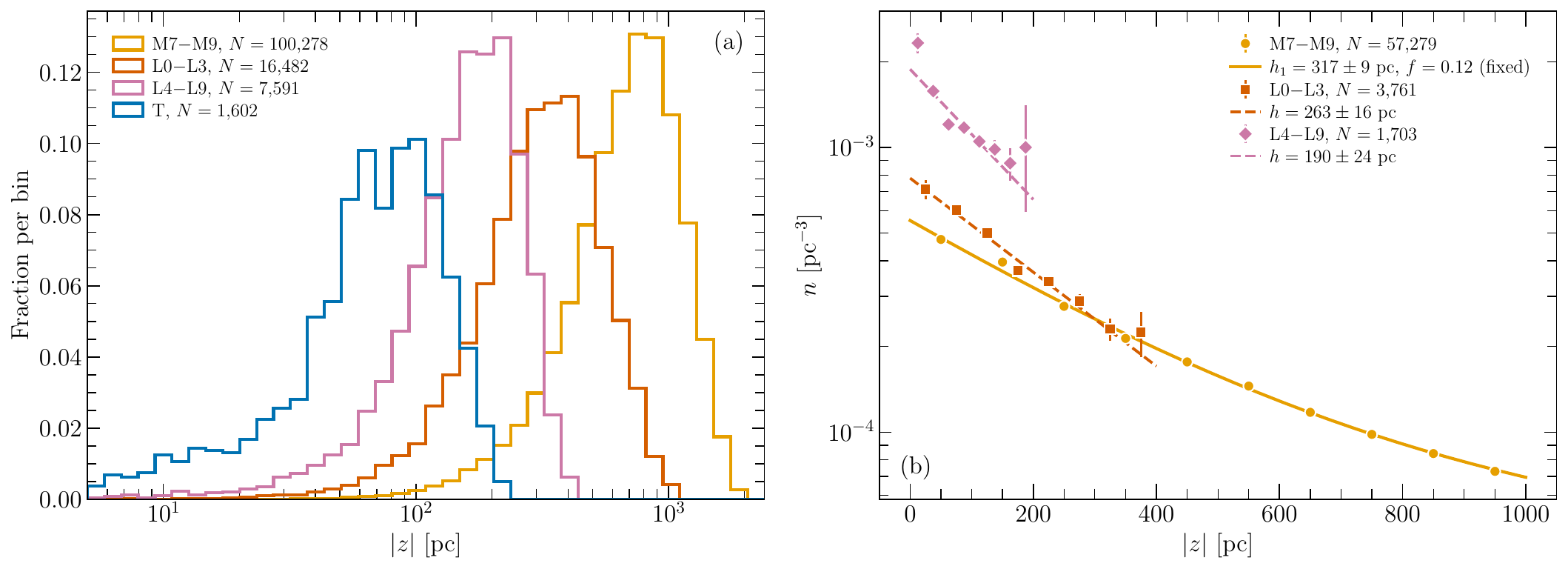}
\caption{Height above the Galactic plane of the UCD candidates with $I_\mathrm{E}-Y_\mathrm{E}>2.5$. (a) Distribution of $|z|$ for the M7--M9, L0--L3, L4--L9, and T candidates, normalised to the number of objects in each group. (b) Vertical number density of volume-complete subsamples of M7--M9, L0--L3, and L4--L9 dwarfs, with Poisson uncertainties. The dashed lines are single exponential fits. The solid line is a fit with two exponential components, in which the fraction of the more extended component in the plane is fixed to 12\% \citep{2008ApJ...673..864J}. The legends give the number of objects and the fitted scale heights.}
\label{fig.z_hist}
\end{figure*}

We estimated the height above the Galactic plane, $|z|$, of our UCD candidates with $I_\mathrm{E}-Y_\mathrm{E}>2.5$ (Fig.\,\ref{fig.z_hist}). As expected, late M dwarfs reach the largest heights, with a median of 708\,pc, and a few reach about 2\,kpc. L0--L3 and L4--L9 dwarfs have medians of 318\,pc and 162\,pc and reach about 1\,kpc and 400\,pc, respectively, and T dwarfs have a median of 69\,pc and reach about 200\,pc. 
We derived thin-disc scale heights by fitting the vertical density profiles of distance-limited subsamples, in which each spectral subtype is used only between the distances at which it is complete, from an inner limit set by saturation to an outer limit set by $J_\mathrm{E}<23.3$ (M7--M9) and $J_\mathrm{E}<22.0$ (L dwarfs; Fig.\,\ref{fig.z_hist}). 
The profiles of the L dwarfs are well described by single exponentials, with scale heights of $263\pm16$\,pc for L0--L3 and $190\pm24$\,pc for L4--L9. The profile of the M7--M9 dwarfs is not a single exponential, because it flattens at large $|z|$. We therefore fitted two exponential components and fixed the fraction of the more extended one in the plane to 12\% \citep{2008ApJ...673..864J}. This gives a thin-disc scale height of $317\pm9$\,pc for the late M dwarfs. The uncertainty is statistical only. The value depends on the adopted fraction, rising to 416\,pc for a fraction of 5\%, and on the magnitude limit, rising to about 430\,pc for $J_\mathrm{E}<22.0$. The scale height of the second component is much larger than the 0.7--1\,kpc typically found for the thick disc and depends strongly on the adopted fraction, so we do not interpret it. We did not fit the T dwarfs, because they are complete only out to about 130\,pc (T0) or less, which is less than one scale height.

Our scale height for late M dwarfs agrees with the canonical thin-disc value of about 300\,pc measured from M dwarfs in the Sloan Digital Sky Survey \citep[$300\pm60$\,pc and $300\pm15$\,pc;][]{2008ApJ...673..864J, 2010AJ....139.2679B}. It is slightly larger than the $269^{+7}_{-6}$\,pc that \citet{2021OJAp....4E...4W} derived with an exponential profile for M7--L2.5 dwarfs within 350\,pc of the plane, and than the $249^{+48}_{-61}$\,pc that \citet{2022ApJ...934...73A} found for late M dwarfs in deep \textit{HST} fields. For early L dwarfs, our value is lower than the $350\pm50$\,pc of \citet{2005ApJ...631L.159R}, based on 28 L and T dwarfs in \textit{HST} parallel fields, the 380\,pc (90\% confidence interval 320--520\,pc) of \citet{2019ApJ...870..118S}, based on 3665 L dwarfs in the Hyper Suprime-Cam Subaru Strategic Program, and the value of about 450\,pc that \citet{2019MNRAS.489.5301C} found for L0--L3 dwarfs in DES, although that value has no formal uncertainty. Our scale height for late L dwarfs is consistent with the $153^{+56}_{-30}$\,pc that \citet{2022ApJ...934...73A} found for L dwarfs from a small spectroscopic sample. These comparisons should be treated with some caution, because the scale heights depend on the assumed vertical profile (e.g. exponential or sech$^2$), on the treatment of the thick disc, and on the spectral-type ranges of the samples.

The dependence of the scale height on spectral type can be understood from the ages of the populations. For stars, the scale height reflects the age of the population: stars are born in a thin layer close to the plane, and their vertical velocity dispersion, and with it their scale height, grows with time as their orbits are scattered \citep{1977A&A....60..263W, 2009A&A...501..941H}. Earlier-type M dwarfs live much longer than the age of the disc, so a sample of a given spectral type contains stars of all ages, and its scale height follows the star formation history of the disc. For UCDs this is no longer true. Brown dwarfs never reach a stable hydrogen-burning phase. They are hottest when young and cool as they age, so they move to later spectral types with time, and the lowest-mass ones start their lives already at late-M or L temperatures. A given spectral type therefore mixes objects of different masses and ages \citep{2004ApJS..155..191B}. Late M and early L types contain both the lowest-mass stars, which take several hundred million years to settle on the main sequence, and young, massive brown dwarfs, while late L, T and Y dwarfs are all substellar \citep{2019MNRAS.489.5301C}. Because brown dwarfs spend only a limited time at L-type temperatures, simulations predict that the L dwarfs are, on average, a younger population with a smaller vertical velocity dispersion and scale height than the late M dwarfs \citep{2017ApJ...847...53R, 2022ApJ...934...73A}. Our results agree with this picture. For the adopted fraction of the extended component, the early L dwarfs have a smaller thin-disc scale height than the late M dwarfs, and the late L dwarfs, which are all brown dwarfs, have the smallest thin-disc scale height of our samples. Early L dwarfs lie in between because they also include the lowest-mass stars, whose main sequence ends at about L2--L3 (\citealp{2014AJ....147...94D}, also see Sec.\,\ref{sec.stellar_substellar_boundary}). Once on the main sequence, these stars keep their early-L temperatures for longer than the age of the disc, so they include objects of all ages, which makes the early L dwarfs older on average than the late L dwarfs \citep{2025ApJ...985...48H}.

\subsection{Substructure in the UCD sequence}\label{sec.substructure}
In this section we illustrate what a large, homogeneous sample of UCDs reveals when it is analysed with robust statistics. We begin with a colour–magnitude diagram and outline the populations of interest described in the subsequent sections (Sec.\,\ref{sec.cmd}). In Sec.\,\ref{sec.stellar_substellar_boundary} we show that the boundary between stellar and substellar objects is clearly imprinted in the source density of the colour–colour diagram. Sec.\,\ref{sec.redL} discusses unusually red L dwarfs. In Sec.\,\ref{sec.Tgap} we identify a clear, narrow gap in the T dwarf sequence, distinct from the one at the L/T transition. Finally, Sec.\,\ref{sec.ydwarfs_subdwarfs} covers Y dwarfs and subdwarfs.

\subsubsection{A colour-magnitude diagram}\label{sec.cmd}
Using the absolute magnitudes derived in Sec.\,\ref{sec.absolute_magnitudes}, we constructed colour-magnitude diagrams (CMDs) in the Euclid passbands. Figure\,\ref{fig.CMD} shows two diagrams: $Y_\mathrm{E}-H_\mathrm{E}$ versus $\mathrm{M}_{Y_\mathrm{E}}$, and $J_\mathrm{E}-H_\mathrm{E}$ versus $\mathrm{M}_{J_\mathrm{E}}$, each of them emphasizing different features.
The L sequences in both cases are wide and show substructure, most likely due to larger PhT uncertainty in Euclid in this temperature range and pixelisation effects in the PhT determination. The exception are unusually red L dwarfs, discussed below.
In contrast, the T dwarf sequence is narrow, thanks to their low PhT uncertainties. Its width varies with PhT, it changes from the narrow sequence for early Ts to an intrinsically wider sequence for the late Ts. The late T sequence overlaps well with the Ultracool Sheet objects that have independently measured parallaxes. On the other hand, the L/T transition seems to have their absolute magnitudes slightly underestimated, according to the Ultracool Sheet.

\subsubsection{Stellar/Substellar boundary}\label{sec.stellar_substellar_boundary}
\begin{figure}
\includegraphics[width=\linewidth]{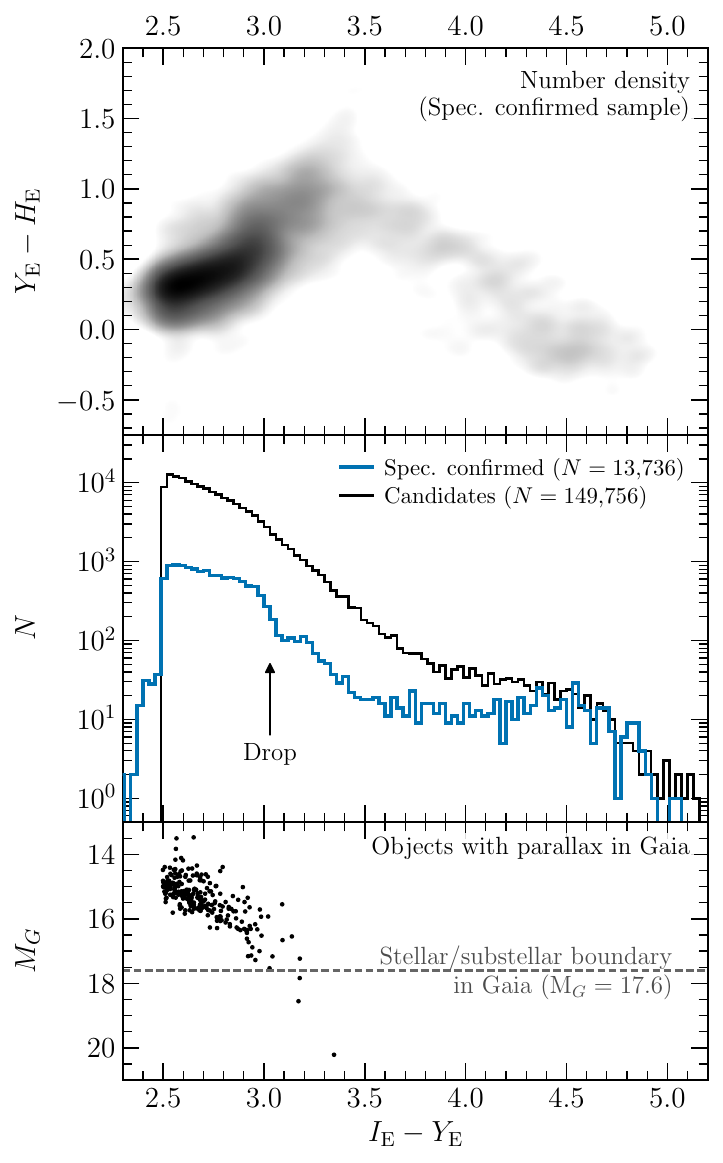} 
\caption{Stellar/substellar boundary is clearly visible as a drop in the number density at $I_\mathrm{E}-Y_\mathrm{E}\approx3$. The drop is pronounced in the spectroscopically confirmed sample (\citealp{vitasDR1}; $5\times$ drop), and visible as a change of a slope (a knee) in the UCD candidate sample. This limit corresponds to spectral type L3, and marks the hydrogen burning minimum mass. The absolute Gaia G magnitude of objects at $I_\mathrm{E}-Y_\mathrm{E}=3$ is around 17.5, which is consistent with the stellar/substellar gap in Gaia \citep{2021A&A...649A...6G,2026arXiv261203434G}. 
} 
\label{fig.substellar_boundary}
\end{figure}

Robust statistics revealed a substructure in the UCD sequence using Euclid's colours. There is a clear signature of the stellar--substellar boundary in colour--colour space. In the spectroscopically confirmed sample of \cite{vitasDR1}, shown in Fig.\,\ref{fig.substellar_boundary}, the density of objects drops by a factor of about four at $I_\mathrm{E}-Y_\mathrm{E}\approx3$. For the objects with Gaia DR3 parallaxes \citep{2023A&A...674A...1G} available in the \textit{Euclid} tables, 
we computed absolute magnitudes $M_G$. The drop occurs at $M_G\approx17.5$, consistent with the value of 17.6 determined by \cite{2021A&A...649A...6G} and the value of 17.7 found by \cite{2023A&A...670A..19G} and confirmed by \cite{2026arXiv261203434G}, which corresponds to spectral type L3 \citep{2019MNRAS.485.4423S}. The break in the slope of the I-Y distribution at 3 is visible in the distribution of our UCD candidates as well. It's marginal due to the smear due to uncertainties in PhTs, but the break of the slope is there.

\subsubsection{Unusually red L dwarfs}\label{sec.redL}
Another group of objects that stands out in colour are the unusually red L dwarfs (URLDs). \citet{2017AJ....153..196S} searched 2MASS and AllWISE for L dwarfs with unusually red colours and found several likely members of young moving groups, such as $\beta$\,Pictoris, AB\,Doradus, Tucana-Horologium and Argus \citep{2004ARA&A..42..685Z, 2008hsf2.book..757T}, as well as of the Hyades. Red near-infrared colours are often attributed to thick clouds in the low-gravity atmospheres of young brown dwarfs \citep{2016ApJS..225...10F}, but not all URLDs are young \citep[e.g.][]{2008ApJ...686..528L, 2010ApJS..190..100K, 2014MNRAS.439..372M}; they span a range of ages, surface gravities and kinematic properties.

Figure\,\ref{fig.decontamination} shows that $Y_\mathrm{E}-H_\mathrm{E}$ reddens along the L sequence, reaching $\approx\!1.2$ for mid- to late-L dwarfs, before turning bluer at later types. Superimposed on this sequence is a group of L7--L9 dwarfs that are markedly redder. These objects also stand out in the colour--magnitude diagram (Fig.\,\ref{fig.CMD}), although their distances, and hence absolute magnitudes, are only rough estimates based on the spectral type--absolute magnitude relation. In total, 404 of our candidates have $Y_\mathrm{E}-H_\mathrm{E}>1.2$. Our cross-match with the UltracoolSheet yields five objects flagged as red L dwarfs, which overlap with these red candidates in the colour--magnitude diagram. These candidates are analysed in detail by \cite{2026arXiv261117519L}.

\subsubsection{Substructure in the early-T dwarf sequence}\label{sec.Tgap}



\begin{figure*}
\includegraphics[width=\linewidth]{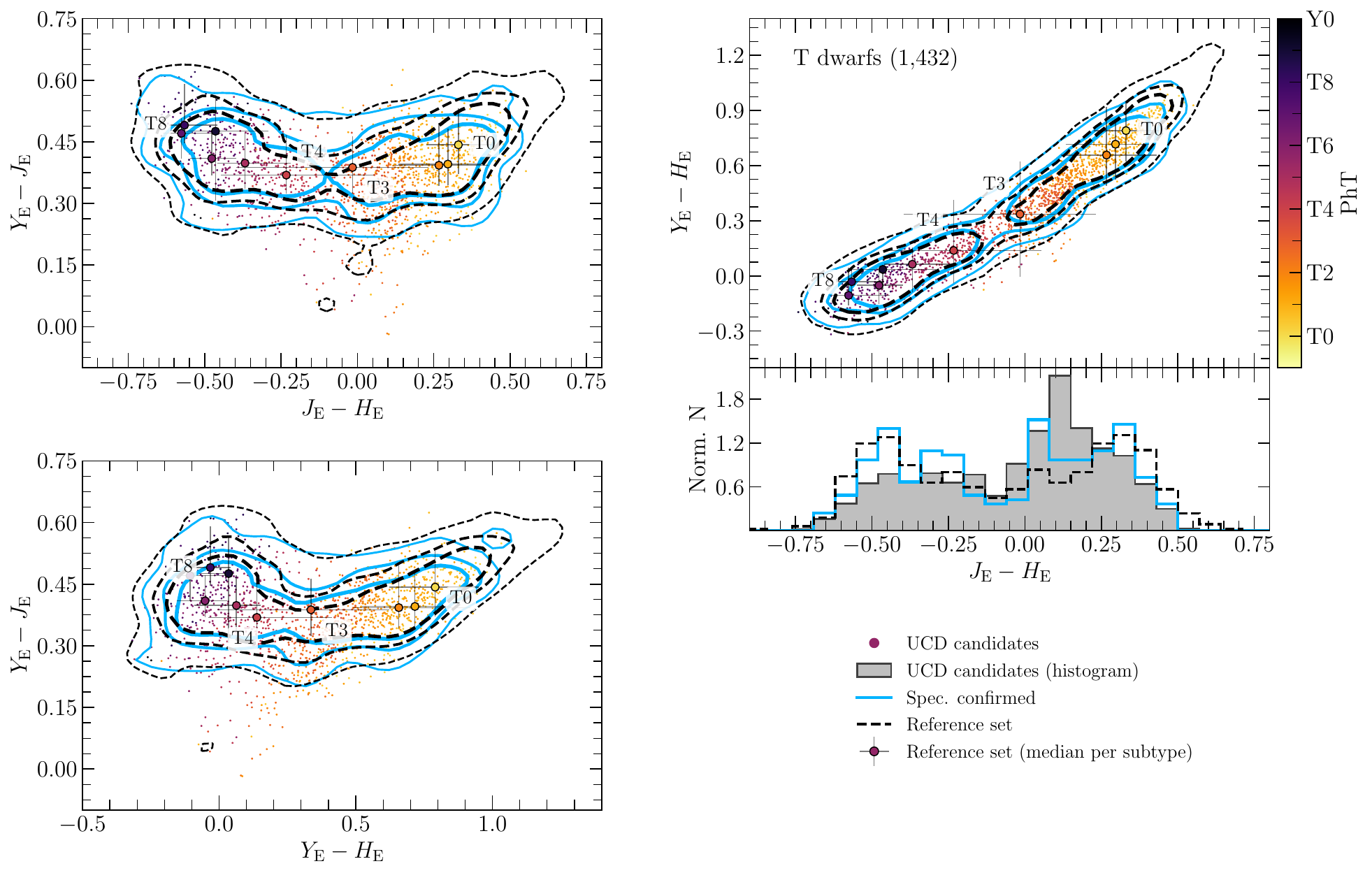} 
\caption{There is a gap and a T3/T4 break in the T dwarf sequence in the $J_\mathrm{E}-H_\mathrm{E}$ versus $Y_\mathrm{E}-H_\mathrm{E}$ space. The $J_\mathrm{E}-H_\mathrm{E}$ histogram of the candidate T dwarfs is bimodal, as well as the one for the spectroscopically confirmed sample and the reference set. 
} 
\label{fig.Tgap}
\end{figure*}

The third striking feature is a gap in the early-T dwarf population. The colour--magnitude diagram of $J_\mathrm{E}-H_\mathrm{E}$ versus $\mathrm{M}_{J_\mathrm{E}}$ (Fig.\,\ref{fig.CMD}) reveals a narrow gap between the T3 and T4 dwarfs at $J_\mathrm{E}-H_\mathrm{E}=-0.12$. The $Y_\mathrm{E}-H_\mathrm{E}$ and $J_\mathrm{E}-H_\mathrm{E}$ distribution of T dwarfs (Fig.\,\ref{fig.Tgap}) shows a pronounced peak at $J_\mathrm{E}-H_\mathrm{E}\approx0.1$--$0.15$, followed by a dip on its blue side, at $Y_\mathrm{E}-H_\mathrm{E}\approx0.23$ and $J_\mathrm{E}-H_\mathrm{E}=-0.15\pm0.03$. Although part of this dip may reflect the contrast between the peak and the underlying population, the gap in the colour--magnitude diagram lies in the same colour range and is very narrow, which suggests that the gap is real and that the transition takes place over a very narrow range of colours. The gap is not visible in $Y_\mathrm{E}-J_\mathrm{E}$, appears in $Y_\mathrm{E}-H_\mathrm{E}$, and is most pronounced in $J_\mathrm{E}-H_\mathrm{E}$, indicating that the change occurs predominantly in the redder Euclid passbands, in particular in $H_\mathrm{E}$. Moreover, the slope of the $Y_\mathrm{E}-H_\mathrm{E}$ versus $J_\mathrm{E}-H_\mathrm{E}$ relation changes close to the gap: a two-line fit places the knee at $J_\mathrm{E}-H_\mathrm{E}=-0.035\pm0.031$, slightly redward of the gap.

The gap is present not only in our candidates, but also in the spectroscopically confirmed sample and in the reference set. Since both have selection functions different from ours, it is unlikely to be an artefact of our selection. Moreover, a paucity of early-T dwarfs at $(J-H)_\mathrm{MKO}=0.1$--$0.3$\,mag and $(J-K)_\mathrm{MKO}=0.0$--$0.4$\,mag was reported by \citet{2012ApJS..201...19D} and supported by \citet{2015ApJ...814..118B}, both using the standard MKO filters. In their volume-limited 25\,pc sample, \citet{2021AJ....161...42B} found it to be only a minor underdensity, possibly reflecting a phase of mildly accelerated evolution, in addition to a significant gap at redder colours, $(J-K)_\mathrm{MKO}\approx0.9$--$1.4$\,mag. According to their $(J-K)_\mathrm{MKO}$ versus spectral type relation \citep[Fig.\,6 of][]{2021AJ....161...42B}, this bluer underdensity corresponds roughly to T2--T4, and thus coincides with the gap we observe between T3 and T4, rather than with the main L/T transition gap. Together with the main gap, this implies two distinct gaps in the L/T transition. Our data also show a weak, broad dip across the L/T transition (e.g. Fig.\,\ref{fig.spt_distribution}), which may correspond to the main gap; here, however, we address only the bluer one. Its presence in the standard MKO filters suggests that it is intrinsic to the population and not a consequence of the Euclid passbands. Since the gap appears in three samples with different selection functions, it is unlikely to be a selection effect, as \citet{2008ApJ...689.1327S} proposed for the paucity of transition objects.

The peak at $J_\mathrm{E}-H_\mathrm{E}\approx0.1$--$0.15$ likely corresponds to the spike in the space density at $1200<T_\mathrm{eff}<1350$\,K reported by \citet{2021ApJS..253....7K}. This spike is attributed to longer cooling times across the L/T transition, as the silicate and iron clouds disperse and the effective temperature remains nearly constant while the interior continues to cool \citep{2008ApJ...689.1327S}. The objects in our peak have a median PhT of T3, i.e. $T_\mathrm{eff}\approx1130$\,K using the relation of \cite{2023ApJ...959...63S}, which is slightly cooler than the spike. The difference may stem from a bias in our photometric types or from the PhT--$T_\mathrm{eff}$ conversion, whose uncertainty for T3 ($\sim\!950$--$1300$\,K) overlaps with the spike. The gap thus lies immediately on the cooler side of the peak, between the T3 and T4 dwarfs ($T_\mathrm{eff}\approx1130$ and $1090$\,K, respectively).
Whereas the peak shows where objects linger, a gap implies the opposite: objects that pass quickly through a given colour range are rarely observed within it. The gap just blueward of the peak therefore suggests that, once objects leave this phase, their near-infrared colours change rapidly over a narrow temperature range, in line with the phase of accelerated evolution inferred by \citet{2021AJ....161...42B}, but in contrast to the hybrid models of \citet{2008ApJ...689.1327S}, which predict a pile-up of objects across the transition and attribute the observed paucity of transition objects to a selection effect. In addition to the gap, the break in the $Y_\mathrm{E}-H_\mathrm{E}$ versus $J_\mathrm{E}-H_\mathrm{E}$ relation indicates that the rapid transition is accompanied by a change in the atmospheric processes that shape the colours. 


\begin{figure*}
\includegraphics[width=\linewidth]{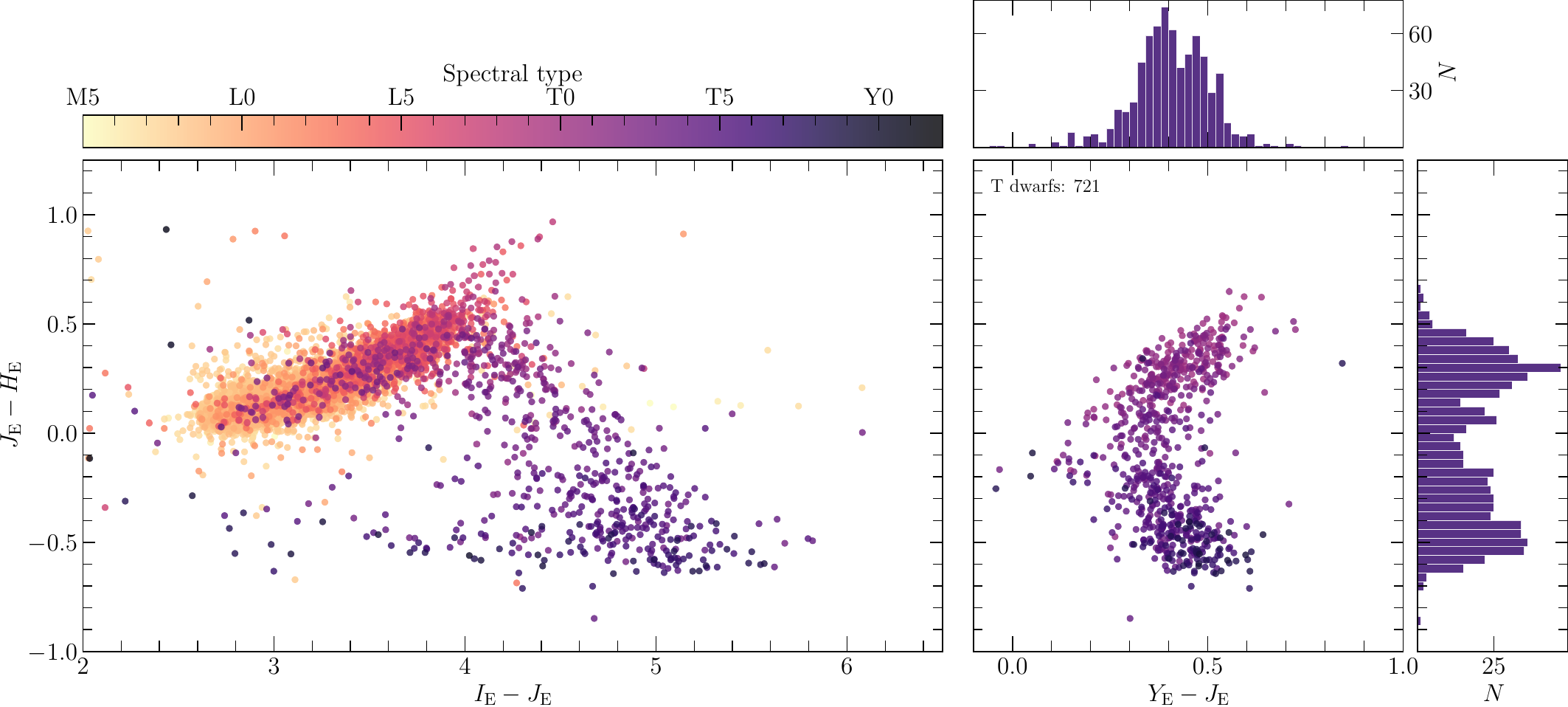} 

\caption{$J_\mathrm{E}-H_\mathrm{E}$ against $I_\mathrm{E}-J_\mathrm{E}$ for the reference set, with the histograms of both colours for the T dwarfs, which show bimodal distributions. The reference set consists of spectroscopically classified objects, and it shows that the gap in the T dwarf sequence is a void in the colour--colour plane, centred at $(I_\mathrm{E}-J_\mathrm{E}, J_\mathrm{E}-H_\mathrm{E})\approx(4.5, -0.2)$.}
\label{fig.void}
\end{figure*}

\subsubsection{Y dwarfs and subdwarfs}\label{sec.ydwarfs_subdwarfs}
Figures\,\ref{fig.reference_objects} and \ref{fig.colours} show that Y dwarfs and metal-poor UCDs (subdwarfs) occupy a similar region of the \textit{Euclid} colour space, roughly at $1<I_\mathrm{E}-Y_\mathrm{E}<4$ and $-0.6<Y_\mathrm{E}-H_\mathrm{E}<0.1$. We therefore discuss them together.

\begin{figure*}
\centering
\includegraphics[width=\linewidth]{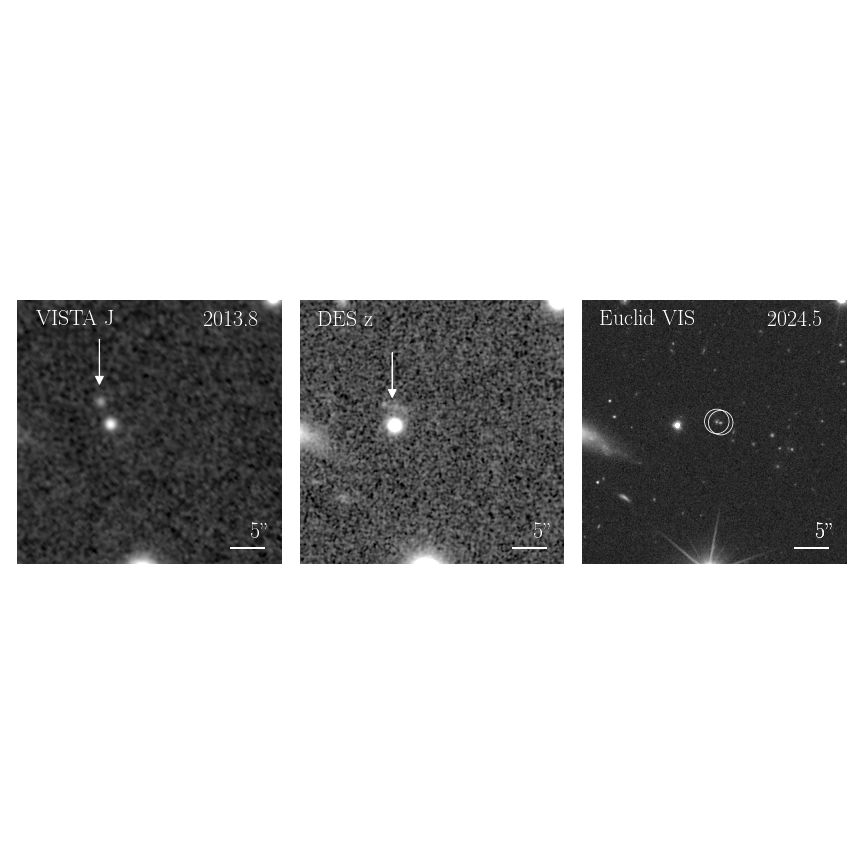}
\caption{An esdT0 object: WISE0414: a binary candidate? We include images from different epochs, VISTA, DES (many epochs stacked together), and Euclid. High proper motion is clear. VIS image in Euclid reveals two objects of similar brightness, and they have similar colours. Detailed follow-up observations will test the binarity. 
}
\label{fig.esdT0}
\end{figure*}

Our cross-match with known metal-poor UCDs yielded 6 subdwarfs in the \textit{Euclid} fields (Table\,\ref{tab.subdwarfs}): three late-M dwarfs, one L0, and one T0, which is a potential binary. All but one of them are very metal-poor, namely extreme subdwarfs (esd; $\mathrm{[Fe/H]}=-1.5\pm0.5$\,dex) or ultra-subdwarfs (usd; $\mathrm{[Fe/H]}=-2.0\pm0.5$\,dex), following the classification summarised by \citet{2022A&A...663A..84L}. These objects stand out clearly from the main UCD locus (Fig.\,\ref{fig.reference_objects}) and overlap with the Y dwarfs. In contrast, mildly metal-poor subdwarfs, such as those identified spectroscopically by \citet{2026arXiv261135138D}, have colours that overlap with the main UCD locus and are therefore difficult to identify photometrically. The esdT0 dwarf WISEA\,J041451.67$-$585456.7 (WISE0414), first identified by \cite{2020ApJ...898...77S}, turned out to be a binary candidate. Thanks to the high spatial resolution of VIS (0.1\arcsec\,pixel$^{-1}$), the VIS image (Fig.\,\ref{fig.esdT0}) resolves two sources separated by only $\sim\!0.5$\arcsec, which have very similar colours (Fig.\,\ref{fig.reference_objects}). We will analyse this system in a separate paper (Lodieu et al., in prep.). 

Our reference set includes the two Y dwarfs confirmed spectroscopically with \textit{Euclid} by \citet{2026arXiv261135138D}. Two further known Y dwarfs lie within the \textit{Euclid} fields (Table\,\ref{tab.Ydwarfs}), but they were not detected spectroscopically, most likely because they are too faint: their W2 magnitudes are fainter than $\sim$16\,mag, which appears to be the limit for spectroscopic detection with \textit{Euclid}. Y dwarfs emit most of their flux at wavelengths longer than those covered by \textit{Euclid}, and within the \textit{Euclid} range they are brightest in $J_\mathrm{E}$. Being intrinsically faint, most Y dwarfs are therefore expected at faint \textit{Euclid} magnitudes, where our catalogue is largely incomplete.

The region occupied by Y dwarfs and subdwarfs was not included in our GMM model (Sec.\,\ref{sec.selection}). It also coincides with the colours of high-redshift quasars, so photometry alone cannot distinguish these populations, and proper motions are required for confirmation. In general, the VIS photometry is essential for separating UCDs from quasars and galaxies, even though requiring it limits the completeness of our catalogue at faint near-infrared magnitudes. Late-T and Y dwarfs are an exception: in the NISP colour--colour diagrams (Fig.\,\ref{fig.colours}), they overlap much less with extragalactic sources than earlier-type UCDs. A dedicated search for late-T and Y dwarfs and for subdwarfs, combining \textit{Euclid} NISP photometry with WISE photometry and proper motions, is therefore promising, and we will present it in a follow-up paper.



\begin{sidewaystable*}
\caption{Known subdwarfs in \Euclid.}
\label{tab.subdwarfs}
\centering
\begin{tabular}{lcl|rlllll}
\hline\hline \noalign{\vskip 2pt}
Name & SpT & Ref & \Euclid ID & $J_\mathrm{E}$ & $I_\mathrm{E}-Y_\mathrm{E}$ & $Y_\mathrm{E}-J_\mathrm{E}$ & $Y_\mathrm{E}-H_\mathrm{E}$ & $J_\mathrm{E}-H_\mathrm{E}$\\
\hline\noalign{\vskip 1pt}
 &  &  & DR1 & mag & mag & mag & mag\\
\hline\noalign{\vskip 1pt}
2MASS J04470652$-$1946392 & sdM7.5\tnote{c} & 4 & $-$717807054197802449\tnote{s}
& $16.60\pm0.00$ & $1.68\pm0.00$ & $0.11\pm0.00$ & $0.01\pm0.00$ & $-0.10\pm0.00$ \\
APMPM0559$-$2903 & esdM7 & 5 & $-$897485346290570603\tnote{s} & $16.20\pm0.00$ & $1.39\pm0.00$ & $-0.04\pm0.00$ & $-0.08\pm0.00$ & $-0.04\pm0.00$ \\
LSR 1425+7102 & sdM8 & 3 & 2162578493710347982\tnote{s} & $16.31\pm0.00$ & $-0.76\pm0.01$ & $2.18\pm0.01$ & $2.17\pm0.01$ & $-0.01\pm0.00$ \\
Gaia\,DR2\,4818823808553134592\tnote{a} & esdL0 & 2 & $-$731915839361459251 & $17.67\pm0.00$ & $1.95\pm0.01$ & $0.08\pm0.01$ & $-0.03\pm0.01$ & $-0.12\pm0.01$ \\
WISEA\,J041451.67$-$585456.7 A & esdT0 & 1 & $-$637176047589132766 & $21.06\pm0.02$ & $3.02\pm0.07$ & $0.21\pm0.03$ & $-0.22\pm0.03$ & $-0.43\pm0.03$ \\
WISEA\,J041451.67$-$585456.7 B & esdT0\tnote{b} &  & $-$637177543589131249 & $21.59^{+0.03}_{-0.02}$ & $2.79\pm0.09$ & $0.19\pm0.04$ & $-0.22^{+0.04}_{-0.05}$ & $-0.42\pm0.04$ \\
\hline
\end{tabular}
    \begin{tablenotes}
      \small
      \item[s] Saturated in Euclid.
      \item[a] A wide esdM1+L0 binary from \cite{2019MNRAS.489.1423Z}. We only include the L component, because the M is outside of our temperature range of interest.
        \item[b] We assume the same spectral type as the primary due to similar colours, but a more detailed analysis is needed.
      \item[c] Spectral type from \cite{2017MNRAS.464.3040Z}.
      \item References: 1: \cite{2020ApJ...898...77S}, 
      2: \cite{2019MNRAS.489.1423Z}, 
      3: \cite{2003ApJ...585L..69L}, 
      4: \cite{Kirkpatrick_2010}, 
      5: \cite{Burgasser_2006}. 
    \end{tablenotes}
\end{sidewaystable*}

\subsection{Synergy with upcoming surveys}\label{sec.synergy}
\begin{figure*}
\includegraphics[width=\linewidth]{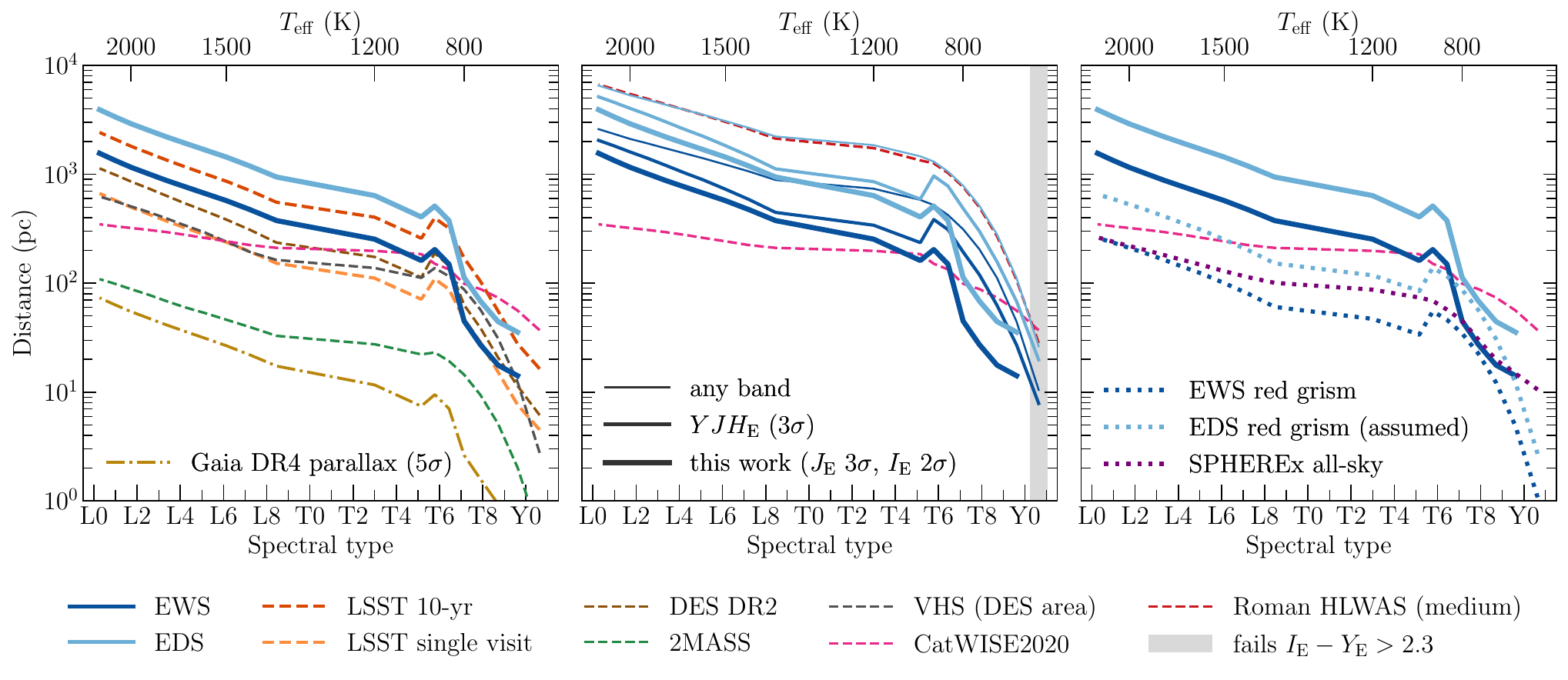} 
\caption{Maximum distance at which UCDs of each spectral type are detected at 5$\sigma$, based on synthetic photometry of model atmospheres. Left: theoretical depth of the sample in this work (Euclid EWS and EDS with the catalogue selection: $YJH_{\rm E}$ + VIS detection and $I_{\rm E}-Y_{\rm E}>2.3$), compared with LSST (single visit and 10-year survey), DES DR2, 2MASS, VHS, CatWISE2020, Roman HLWAS, and Gaia DR4 (5$\sigma$ parallax). Middle: Euclid detection criteria of increasing strictness (line width); the grey band marks models that fail the colour cut. Right: spectroscopy with the Euclid red grism and SPHEREx.}
\label{fig.horizons}
\end{figure*}

Although Euclid has great discovery power for UCDs, other large ongoing surveys complement it, and combining them will make possible science that no single survey can do alone. Fig.~\ref{fig.horizons} compares the distances to which our catalogue can detect UCDs with those of other surveys. 
The distances are computed from models (see Appendix~\ref{app.depths}). With our selection (S/N\,$>$\,3 in $J_{\rm E}$ and S/N\,$>$\,2 in $I_{\rm E}$), the Euclid Wide Survey reaches about 1.6\,kpc for L0 dwarfs, 0.7\,kpc for L5 dwarfs and 200--250\,pc for early- to mid-T dwarfs. By the end of the mission, the Euclid Deep Survey will reach about 2.5 times further. The deep fields in DR1 [are not reaching this depth yet because their depth increases over time through accumulated repeated observations], and their depth differs from field to field, because the fields were visited a different number of times (Sec.\,\ref{sec.data}). Our catalogue reaches further than DES DR2, VHS and 2MASS for all spectral types, and about as far as the 10-year LSST for L dwarfs. Only Roman's High Latitude Wide Area Survey (HLWAS) goes deeper.

\begin{figure}
\includegraphics[width=\linewidth]{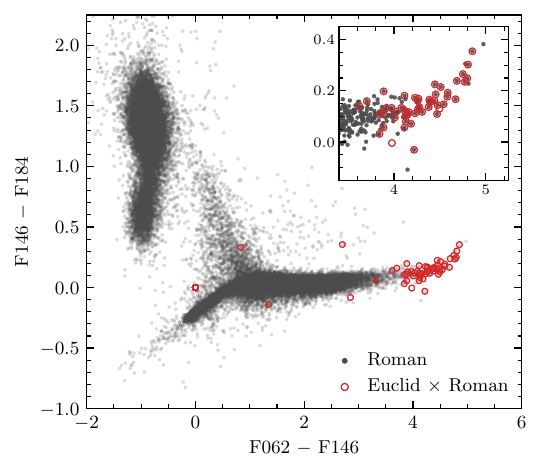} 
\caption{Colour–colour diagram from Roman Space Telescope photometry. The overdensity in the upper left consists of extragalactic objects, while the horizontal sequence starting in the lower left and continuing at $\mathrm{F146 - F184} \approx 0$ is the stellar sequence, which ends in the red substellar tip. We overplot the ultracool dwarfs common to Roman and Euclid Q1 \citepalias{2026A&A...711A..37Z}. The inset zooms in on the UCD tip and reveals new objects that were not identified in Euclid Q1.} 
\label{fig.roman}
\end{figure}

The Nancy Grace Roman Space Telescope \citep{2019arXiv190205569A}, which also observes in the NIR, is at the beginning of its mission and is already delivering its first data. Its HLWAS will cover about 2400\,deg$^2$ in three NIR bands to about 27.5\,mag, roughly 3\,mag deeper than the Euclid Wide Survey, and a further 2200\,deg$^2$ in the $H$ band alone to 26.2\,mag \citep{2025arXiv250510574O}. By the end of the mission, the Euclid Deep Survey will reach the depth of the Roman wide tier, but only over about 50\,deg$^2$. Joining Roman and Euclid will therefore be essential to obtain deep photometry over a broad wavelength range, from the optical $I_{\rm E}$ band to the NIR, and only a joint catalogue will be able to find and confirm the faintest and most distant UCDs in Euclid. Unlike Euclid, Roman also observes in the $K$ band (F213 filter), although only in its deepest fields. The $K$ band will help to identify metal-poor UCDs, whose $K$-band flux is strongly suppressed by collision-induced absorption (CIA) of H$_2$ \citep{2003ApJ...592.1186B, 2017MNRAS.464.3040Z}. It will also help to classify and characterise L dwarfs, whose $J-K$ colours are sensitive to clouds and surface gravity \citep{2005ARA&A..43..195K}. The Euclid Wide Survey has only one epoch, so multi-epoch observations, by Roman alone and combined with Euclid, will make proper-motion measurements and variability studies possible. Figure~\ref{fig.roman} shows a colour--colour diagram of Roman data from the commissioning phase, with the UCDs in common with Euclid Q1 overplotted. We used the Roman WFI single-exposure photometric catalogues in the F062, F146 and F184 filters from commissioning programme 1042, obtained from MAST, which overlap with part of the EDF-N. We already find several late-M and early-L UCD candidates that were not identified in Euclid Q1 and may be new discoveries.

The Legacy Survey of Space and Time (LSST; \citealt{2019ApJ...873..111I}) at the Vera C. Rubin Observatory also has strong synergies with \textit{Euclid}. It is ground-based and observes mainly at optical wavelengths, bluer than the NISP bands, but it will observe the southern sky repeatedly over ten years, which will be essential for measuring proper motions. Its early commissioning data have already demonstrated its ability to identify both known and new UCDs \citep{2026ApJ..1004..214H, 2026arXiv261227105G}. LSST proper motions will be most useful for the subpopulations that stand out in the colour--magnitude diagram (Sec.\,\ref{sec.cmd}), where kinematics can separate young objects from old ones, and where a measurable proper motion would show that a source is a nearby star rather than a galaxy.

The depth of our catalogue is set by the $I_{\rm E}$ detection, not by the NISP bands. If we required a detection in any one Euclid band only, the Wide Survey would reach about 1.7 times further for L dwarfs and up to seven times further for late-T dwarfs. Beyond about T7, UCDs become too faint in $I_{\rm E}$, and our catalogue reaches only about 45\,pc (Wide) and 110\,pc (Deep), whereas CatWISE2020 already reaches about 100\,pc \citep{2021ApJS..253....8M}. For the coldest objects (late T and Y dwarfs), mid-infrared surveys therefore remain more efficient than our optical--NIR selection. A selection based on the NISP bands alone would reach much further, but it is also much harder: most sources in the input catalogue are not UCDs, 
and without $I_{\rm E}$ the colours of UCDs and contaminants overlap more. Improving the NISP-only selection, for example by adding bands from Roman, WISE or LSST, will be an important next step towards the coldest and most distant UCDs.

Only a small fraction of our candidates have Gaia parallaxes, as Gaia measures 5$\sigma$ parallaxes only out to about 70\,pc for L0 dwarfs and 10\,pc for T dwarfs. Most of our candidates are much further away, so their distances must come from photometry. Euclid spectroscopy, on the other hand, goes deeper than any previous spectroscopic survey of UCDs: in the Wide Survey, the red grism gives useful UCD spectra out to about 250\,pc for early-L dwarfs and 50\,pc for T dwarfs. This has already produced the largest sample of spectroscopically confirmed UCDs, and a uniform one, as it comes from a single survey \citep{2026arXiv261135138D, vitasDR1}. SPHEREx reaches similar distances over the whole sky and complements Euclid with a much wider wavelength range, 0.75--5.0\,$\mu$m at a resolving power of 35--130, and with several epochs, as it maps the whole sky four times in two years \citep{2026ApJ...999..139B}. Still, our photometric catalogue probes a much larger volume than can currently be confirmed with spectra, parallaxes or proper motions. Joint catalogues of Euclid with existing surveys and with Roman will provide proper motions for many more candidates, and LSST will add them gradually over its ten years, although only in the southern sky.

\section{\label{sec.conclusions}Conclusions}
The large volume of data in \textit{Euclid} DR1 enabled the discovery of a large number of UCD candidates from photometry alone. Using UCDs previously identified with \textit{Euclid} spectra and from the literature to train our selection, we compiled a catalogue that extends to much fainter and more distant objects than previous samples, which demonstrates the discovery power of \textit{Euclid} at the faint end. We present this catalogue and demonstrate its use with examples such as the substructure in the UCD sequence. Our main results are as follows:
\begin{enumerate}
    \item We present a catalogue of 227\,940 UCD candidates in the EWS of \textit{Euclid} DR1, covering about 1900\,deg$^2$, of which 26\,577 are L dwarfs and 1487 T dwarfs. 
    The candidates were selected with a Gaussian mixture model of UCDs and of the background population in the colour--magnitude space of $I_\mathrm{E}$, $Y_\mathrm{E}$, $J_\mathrm{E}$, and $H_\mathrm{E}$. Of these, 219\,853 are in the main table, with S/N$(I_\mathrm{E})\geq2$, and 8087 in a separate table of candidates with S/N$(I_\mathrm{E})<2$, which contains many of the faintest and latest-type UCDs but is likely more contaminated. 
    Most of the L and T dwarfs are new: 22\,405 (84\%) of the L dwarfs and 1084 (73\%) of the T dwarfs have no counterpart in the literature. All candidates have photometric spectral types with uncertainties, and the catalogue is accompanied by tools that allow users to select candidates for their own completeness requirements (Appendix\,\textcolor{red}{\ref{app.users}}).
    \item We derived improved empirical relations between spectral type and colour in the \textit{Euclid} bands, based on spectroscopically classified UCDs. 
    \item From photometric distances, based on the relation between spectral type and absolute magnitude of \citet{2024RNAAS...8..137S}, and from distance-limited subsamples that are complete in magnitude, we derived thin-disc scale heights of $317\pm9$\,pc for M7--M9 dwarfs, $263\pm16$\,pc for L0--L3 dwarfs, and $190\pm24$\,pc for L4--L9 dwarfs. The value for late M dwarfs agrees with the canonical thin-disc value of about 300\,pc, but depends on the adopted fraction of the more extended component. The scale height decreases with spectral type, in agreement with simulations: late L dwarfs are all brown dwarfs and are therefore younger on average, whereas early L dwarfs also include the lowest-mass stars, which stay at early-L temperatures on the main sequence and therefore include objects of all ages \citep{2014AJ....147...94D, 2025ApJ...985...48H}.
    \item The large sample reveals structure in the UCD sequence with much better statistics than before: the stellar/substellar boundary, which is marked by a sharp drop, by a factor of four, in the number of objects at $I_\mathrm{E}-Y_\mathrm{E}\approx$\,3.1, corresponding to a spectral type of about L3; a population of unusually red L dwarfs, which is discussed in detail by \citet{2026arXiv261117519L}; and a gap in the mid-T dwarf sequence, which suggests a rapid evolutionary phase just after the clouds clear and the atmosphere starts to cool again.
    \item We defined the typical \textit{Euclid} colours of subdwarfs and Y dwarfs, which will require dedicated follow-up, and identified WISE\,0414 as a potential binary.
    \item The sky densities of our candidates at $|b|=40$--$50^\circ$, 13.2 L dwarfs and 0.81 T dwarfs per deg$^2$, are 2.1 and 4.1 times higher than the predictions of \citet{2021MNRAS.501..281S} for the VIS band. Based on the DR1 sample, we predict that the final \textit{Euclid} data release, covering 14\,000\,deg$^2$, will contain about 1.2 million candidates of type M7 or later detected in all four \textit{Euclid} bands, including about 200\,000 L dwarfs and 10\,000 T dwarfs.
\end{enumerate}



\section{Data availability}
Full Tables \ref{tab.UCD_candidates_EWS_main}, \ref{tab.UCD_candidates_EWS_low_snr_I}, \ref{tab.UCD_candidates_EDS_main}, \ref{tab.UCD_candidates_EDS_low_snr_I}, and \ref{tab.reference_objects} are only available in electronic form at the CDS via anonymous ftp to cdsarc.u-strasbg.fr (130.79.128.5) or via http://cdsweb.u-strasbg.fr/cgi-bin/qcat?J/A+A/.


\begin{acknowledgements}
Funding for M{\v Z}, NV, CDT, ELM, SMT, NS, and ST was provided by the European Union (ERC Advanced Grant, SUBSTELLAR, project number 101054354).

This work is part of grant CEX2025-001609-S, awarded to the Instituto de Astrofísica de Canarias under the Severo Ochoa Centre of Excellence program and funded by MICIU/AEI/10.13039/501100011033.

NPB acknowledges International University, VNU-HCM for supporting this study.
JYZ acknowledges the support from the Western Postdoctoral Fellowship provided by Western University.

NL acknowledges support from the Agencia  Estatal de Investigaci\'on del Ministerio de Ciencia e Innovaci\'on (AEI-MCINN) under grants PID2022-137241NB-C41 and PID2025-176415NB-I00\@.

This work has made use of the Euclid DR1 data from the {\it Euclid} mission of the European Space Agency (ESA), 2026,
\url{[https://doi.org/10.57780/esa-d079c51|https://doi.org/10.57780/esa-d079c51]}.

This research makes use of ESA Datalabs (datalabs.esa.int), an initiative by ESA’s Data Science and Archives Division in the Science and Operations Department, Directorate of Science \citep{2024sdm..book....1N}.

This work has made use of data from the European Space Agency (ESA) mission
{\it Gaia} (\url{https://www.cosmos.esa.int/gaia}), processed by the {\it Gaia}
Data Processing and Analysis Consortium (DPAC,
\url{https://www.cosmos.esa.int/web/gaia/dpac/consortium}). Funding for the DPAC
has been provided by national institutions, in particular the institutions
participating in the {\it Gaia} Multilateral Agreement.

This work is based in part on observations made with the NASA Nancy Grace Roman Space Telescope. Roman is supported by NASA's Science Mission Directorate. The data were obtained from the Mikulski Archive for Space Telescopes at the Space Telescope Science Institute, which is operated by the Association of Universities for Research in Astronomy, Inc., under NASA contract NAS5-26555 for Roman. These observations are associated with the Comissioning Program, PID 1042.

This work has benefited from The UltracoolSheet at \hyperlink{http://bit.ly/UltracoolSheet}{http://bit.ly/UltracoolSheet}, maintained by Will Best, Trent Dupuy, Michael Liu, Aniket Sanghi, Rob Siverd, and Zhoujian Zhang, and developed from compilations by \citet{2012ApJS..201...19D, 2013Sci...341.1492D, 2014ApJ...792..119D, 2016ApJ...833...96L, 2018ApJS..234....1B, 2021AJ....161...42B, 2023ApJ...959...63S, 2023AJ....166..103S}.	

This work made use of the Tool for OPerations on Catalogues And Tables (TOPCAT; \citealp{2005ASPC..347...29T}) and the Starlink Tables Infrastructure Library Tool Set (STILTS; \citealp{2006ASPC..351..666T}).

This research uses services or data provided by the Astro Data Lab, which is part of the Community Science and Data Center (CSDC) Program of NSF NOIRLab. NOIRLab is operated by the Association of Universities for Research in Astronomy (AURA), Inc. under a cooperative agreement with the U.S. National Science Foundation.
The Astro Data Lab is described by \citet{2014SPIE.9149E..1TF} and \citet{2020A&C....3300411N}, and its Jupyter notebook environment by \citet{2021CSE....23b..15J}.

Parts of the analysis code were developed with the assistance of Claude, a large language model by Anthropic, which was also used to improve the grammar and readability of the text. All code and text were reviewed and verified by the authors, who take full responsibility for the content of this paper.

\end{acknowledgements}

\bibliography{my}

@ARTICLE{1999Epchtein,
       author = {{Epchtein}, N. and {Deul}, E. and {Derriere}, S. and {Borsenberger}, J. and {Egret}, D. and {Simon}, G. and {Alard}, C. and {Bal{\'a}zs}, L.~G. and {de Batz}, B. and {Cioni}, M.-R. and et al.},
        title = "{A preliminary database of DENIS point sources}",
      journal = {\aap},
         year = 1999,
        month = sep,
       volume = {349},
        pages = {236-242},
       adsurl = {https://scixplorer.org/abs/1999A&A...349..236E}
}

@ARTICLE{1997Delfosse,
       author = {{Delfosse}, X. and {Tinney}, C.~G. and {Forveille}, T. and {Epchtein}, N. and {Bertin}, E. and {Borsenberger}, J. and {Copet}, E. and {de Batz}, B. and {Fouque}, P. and {Kimeswenger}, S. and et al.},
        title = "{Field brown dwarfs found by DENIS}",
      journal = {\aap},
         year = 1997,
        month = nov,
       volume = {327},
        pages = {L25-L28},
       adsurl = {https://scixplorer.org/abs/1997A&A...327L..25D}
}

@ARTICLE{1999Delfosse,
       author = {{Delfosse}, X. and {Tinney}, C.~G. and {Forveille}, T. and {Epchtein}, N. and {Borsenberger}, J. and {Fouqu{\'e}}, P. and {Kimeswenger}, S. and {Tiph{\`e}ne}, D.},
        title = "{Searching for very low-mass stars and brown dwarfs with DENIS}",
      journal = {\aaps},
         year = 1999,
        month = feb,
       volume = {135},
        pages = {41-56},
          doi = {10.1051/aas:1999158},
       adsurl = {https://scixplorer.org/abs/1999A&AS..135...41D}
}

@ARTICLE{1997Martin,
       author = {{Martin}, E.~L. and {Basri}, G. and {Delfosse}, X. and {Forveille}, T.},
        title = "{Keck HIRES spectra of the brown dwarf DENIS-P J1228.2-1547}",
      journal = {\aap},
         year = 1997,
        month = nov,
       volume = {327},
        pages = {L29-L32},
       adsurl = {https://scixplorer.org/abs/1997A&A...327L..29M}
}

@ARTICLE{1999Martin,
       author = {{Mart{\'\i}n}, Eduardo L. and {Delfosse}, Xavier and {Basri}, Gibor and {Goldman}, Bertrand and {Forveille}, Thierry and {Zapatero Osorio}, Maria Rosa},
        title = "{Spectroscopic Classification of Late-M and L Field Dwarfs}",
      journal = {\aj},
         year = 1999,
        month = nov,
       volume = {118},
       number = {5},
        pages = {2466-2482},
          doi = {10.1086/301107},
       adsurl = {https://scixplorer.org/abs/1999AJ....118.2466M}
}

@ARTICLE{1996Martin,
       author = {{Martin}, Eduardo L. and {Rebolo}, Rafael and {Zapatero-Osorio}, Maria Rosa},
        title = "{Spectroscopy of New Substellar Candidates in the Pleiades: Toward a Spectral Sequence for Young Brown Dwarfs}",
      journal = {\apj},
         year = 1996,
        month = oct,
       volume = {469},
        pages = {706},
          doi = {10.1086/177817},
archivePrefix = {arXiv},
       eprint = {astro-ph/9604080},
 primaryClass = {astro-ph},
       adsurl = {https://scixplorer.org/abs/1996ApJ...469..706M}
}

@ARTICLE{vitasDR1,
author = {{Vitas}, N. and others},
journal = {\aa, in preparation},
year = {2027}
}

@ARTICLE{2014ApJ...787...78M,
       author = {{Morley}, Caroline V. and {Marley}, Mark S. and {Fortney}, Jonathan J. and {Lupu}, Roxana and {Saumon}, Didier and {Greene}, Tom and {Lodders}, Katharina},
        title = "{Water Clouds in Y Dwarfs and Exoplanets}",
      journal = {\apj},
         year = 2014,
        month = may,
       volume = {787},
       number = {1},
          eid = {78},
        pages = {78},
          doi = {10.1088/0004-637X/787/1/78},
archivePrefix = {arXiv},
       eprint = {1404.0005},
 primaryClass = {astro-ph.SR},
       adsurl = {https://scixplorer.org/abs/2014ApJ...787...78M}
}

@ARTICLE{2014ApJ...780...62L,
       author = {{Leggett}, S.~K. and {Liu}, Michael C. and {Dupuy}, Trent J. and {Morley}, Caroline V. and {Marley}, M.~S. and {Saumon}, D.},
        title = "{Resolved Spectroscopy of the T8.5 and Y0-0.5 Binary WISEPC J121756.91+162640.2AB}",
      journal = {\apj},
         year = 2014,
        month = jan,
       volume = {780},
       number = {1},
          eid = {62},
        pages = {62},
          doi = {10.1088/0004-637X/780/1/62},
archivePrefix = {arXiv},
       eprint = {1311.2108},
 primaryClass = {astro-ph.SR},
       adsurl = {https://scixplorer.org/abs/2014ApJ...780...62L}
}

@ARTICLE{2016ApJ...817..112S,
       author = {{Schneider}, Adam C. and {Greco}, Jennifer and {Cushing}, Michael C. and {Kirkpatrick}, J. Davy and {Mainzer}, Amy and {Gelino}, Christopher R. and {Fajardo-Acosta}, Sergio B. and {Bauer}, James},
        title = "{A Proper Motion Survey Using the First Sky Pass of NEOWISE-reactivation Data}",
      journal = {\apj},
         year = 2016,
        month = feb,
       volume = {817},
       number = {2},
          eid = {112},
        pages = {112},
          doi = {10.3847/0004-637X/817/2/112},
archivePrefix = {arXiv},
       eprint = {1512.00318},
 primaryClass = {astro-ph.SR},
       adsurl = {https://scixplorer.org/abs/2016ApJ...817..112S}
}

@ARTICLE{1982ApJ...257..423H,
       author = {{Huchra}, J.~P. and {Geller}, M.~J.},
        title = "{Groups of Galaxies. I. Nearby groups}",
      journal = {\apj},
         year = 1982,
        month = jun,
       volume = {257},
        pages = {423-437},
          doi = {10.1086/160000},
       adsurl = {https://scixplorer.org/abs/1982ApJ...257..423H}
}

@ARTICLE{2021OJAp....4E...4W,
       author = {{Warren}, Stephen J. and {Ahmed}, Saad and {Laithwaite}, Richard C.},
        title = "{The local vertical density distribution of ultracool dwarfs M7 to L2.5 and their luminosity function}",
      journal = {The Open Journal of Astrophysics},
         year = 2021,
        month = jun,
       volume = {4},
       number = {1},
          eid = {4},
        pages = {4},
          doi = {10.21105/astro.2010.11093},
archivePrefix = {arXiv},
       eprint = {2010.11093},
 primaryClass = {astro-ph.GA},
       adsurl = {https://scixplorer.org/abs/2021OJAp....4E...4W}
}

@ARTICLE{2022ApJ...934...73A,
       author = {{Aganze}, Christian and {Burgasser}, Adam J. and {Malkan}, Mathew and {Theissen}, Christopher A. and {Tejada Arevalo}, Roberto A. and {Hsu}, Chih-Chun and {Bardalez Gagliuffi}, Daniella C. and {Ryan}, Russell E. and {Holwerda}, Benne},
        title = "{Beyond the Local Volume. II. Population Scaleheights and Ages of Ultracool Dwarfs in Deep HST/WFC3 Parallel Fields}",
      journal = {\apj},
         year = 2022,
        month = jul,
       volume = {934},
       number = {1},
          eid = {73},
        pages = {73},
          doi = {10.3847/1538-4357/ac7053},
archivePrefix = {arXiv},
       eprint = {2204.07621},
 primaryClass = {astro-ph.GA},
       adsurl = {https://scixplorer.org/abs/2022ApJ...934...73A}
}

@ARTICLE{2019ApJ...870..118S,
       author = {{Sorahana}, Satoko and {Nakajima}, Tadashi and {Matsuoka}, Yoshiki},
        title = "{Evaluation of the Vertical Scale Height of L Dwarfs in the Galactic Thin Disk}",
      journal = {\apj},
         year = 2019,
        month = jan,
       volume = {870},
       number = {2},
          eid = {118},
        pages = {118},
          doi = {10.3847/1538-4357/aaf1a7},
archivePrefix = {arXiv},
       eprint = {1811.07496},
 primaryClass = {astro-ph.GA},
       adsurl = {https://scixplorer.org/abs/2019ApJ...870..118S}
}

@ARTICLE{1977A&A....60..263W,
       author = {{Wielen}, R.},
        title = "{The Diffusion of Stellar Orbits Derived from the Observed Age-Dependence of the Velocity Dispersion}",
      journal = {\aap},
         year = 1977,
        month = sep,
       volume = {60},
       number = {2},
        pages = {263-275},
       adsurl = {https://scixplorer.org/abs/1977A&A....60..263W}
}

@ARTICLE{2009A&A...501..941H,
       author = {{Holmberg}, J. and {Nordstr{\"o}m}, B. and {Andersen}, J.},
        title = "{The Geneva-Copenhagen survey of the solar neighbourhood. III. Improved distances, ages, and kinematics}",
      journal = {\aap},
         year = 2009,
        month = jul,
       volume = {501},
       number = {3},
        pages = {941-947},
          doi = {10.1051/0004-6361/200811191},
archivePrefix = {arXiv},
       eprint = {0811.3982},
 primaryClass = {astro-ph},
       adsurl = {https://scixplorer.org/abs/2009A&A...501..941H}
}

@ARTICLE{2017ApJ...847...53R,
       author = {{Ryan}, Jr., Russell E. and {Thorman}, Paul A. and {Schmidt}, Sarah J. and {Cohen}, Seth H. and {Hathi}, Nimish P. and {Holwerda}, Benne W. and {Lunine}, Jonathan I. and {Pirzkal}, Nor and {Windhorst}, Rogier A. and {Young}, Erick},
        title = "{The Effect of Atmospheric Cooling on Vertical Velocity Dispersion and Density Distribution of Brown Dwarfs}",
      journal = {\apj},
         year = 2017,
        month = sep,
       volume = {847},
       number = {1},
          eid = {53},
        pages = {53},
          doi = {10.3847/1538-4357/aa85ea},
archivePrefix = {arXiv},
       eprint = {1708.02591},
 primaryClass = {astro-ph.SR},
       adsurl = {https://scixplorer.org/abs/2017ApJ...847...53R}
}

@ARTICLE{2025ApJ...985...48H,
       author = {{Honaker}, Easton J. and {Gizis}, John E.},
        title = "{Simulating Solar Neighborhood Brown Dwarfs. I. The Luminosity Function above and below the Galactic Plane}",
      journal = {\apj},
         year = 2025,
        month = may,
       volume = {985},
       number = {1},
          eid = {48},
        pages = {48},
          doi = {10.3847/1538-4357/adc689},
archivePrefix = {arXiv},
       eprint = {2411.06330},
 primaryClass = {astro-ph.SR},
       adsurl = {https://scixplorer.org/abs/2025ApJ...985...48H}
}

@ARTICLE{2005ARA&A..43..195K,
       author = {{Kirkpatrick}, J. Davy},
        title = "{New Spectral Types L and T}",
      journal = {\araa},
         year = 2005,
        month = sep,
       volume = {43},
       number = {1},
        pages = {195-245},
          doi = {10.1146/annurev.astro.42.053102.134017},
       adsurl = {https://scixplorer.org/abs/2005ARA&A..43..195K}
}

@ARTICLE{2025arXiv250510574O,
       author = {{Observations Time Allocation Committee}, Roman and {Community Survey Definition Committees}, Core},
        title = "{Roman Observations Time Allocation Committee: Final Report and Recommendations}",
      journal = {arXiv e-prints},
         year = 2025,
        month = may,
          eid = {arXiv:2505.10574},
        pages = {arXiv:2505.10574},
          doi = {10.48550/arXiv.2505.10574},
archivePrefix = {arXiv},
       eprint = {2505.10574},
 primaryClass = {astro-ph.IM},
       adsurl = {https://scixplorer.org/abs/2025arXiv250510574O}
}

@ARTICLE{2014AJ....147...94D,
       author = {{Dieterich}, Sergio B. and {Henry}, Todd J. and {Jao}, Wei-Chun and {Winters}, Jennifer G. and {Hosey}, Altonio D. and {Riedel}, Adric R. and {Subasavage}, John P.},
        title = "{The Solar Neighborhood. XXXII. The Hydrogen Burning Limit}",
      journal = {\aj},
         year = 2014,
        month = may,
       volume = {147},
       number = {5},
          eid = {94},
        pages = {94},
          doi = {10.1088/0004-6256/147/5/94},
archivePrefix = {arXiv},
       eprint = {1312.1736},
 primaryClass = {astro-ph.SR},
       adsurl = {https://scixplorer.org/abs/2014AJ....147...94D}
}

@ARTICLE{2005ApJ...631L.159R,
       author = {{Ryan}, Jr., R.~E. and {Hathi}, N.~P. and {Cohen}, S.~H. and {Windhorst}, R.~A.},
        title = "{Constraining the Distribution of L and T Dwarfs in the Galaxy}",
      journal = {\apjl},
         year = 2005,
        month = oct,
       volume = {631},
       number = {2},
        pages = {L159-L162},
          doi = {10.1086/497368},
archivePrefix = {arXiv},
       eprint = {astro-ph/0508555},
 primaryClass = {astro-ph},
       adsurl = {https://scixplorer.org/abs/2005ApJ...631L.159R}
}

@ARTICLE{2012ApJ...758...57L,
       author = {{Liu}, Michael C. and {Dupuy}, Trent J. and {Bowler}, Brendan P. and {Leggett}, S.~K. and {Best}, William M.~J.},
        title = "{Two Extraordinary Substellar Binaries at the T/Y Transition and the Y-band Fluxes of the Coolest Brown Dwarfs}",
      journal = {\apj},
         year = 2012,
        month = oct,
       volume = {758},
       number = {1},
          eid = {57},
        pages = {57},
          doi = {10.1088/0004-637X/758/1/57},
archivePrefix = {arXiv},
       eprint = {1206.4044},
 primaryClass = {astro-ph.SR},
       adsurl = {https://scixplorer.org/abs/2012ApJ...758...57L}
}

@ARTICLE{2015ApJ...799...37L,
       author = {{Leggett}, S.~K. and {Morley}, Caroline V. and {Marley}, M.~S. and {Saumon}, D.},
        title = "{Near-infrared Photometry of Y Dwarfs: Low Ammonia Abundance and the Onset of Water Clouds}",
      journal = {\apj},
         year = 2015,
        month = jan,
       volume = {799},
       number = {1},
          eid = {37},
        pages = {37},
          doi = {10.1088/0004-637X/799/1/37},
archivePrefix = {arXiv},
       eprint = {1411.2020},
 primaryClass = {astro-ph.SR},
       adsurl = {https://scixplorer.org/abs/2015ApJ...799...37L}
}

@ARTICLE{2024A&A...686A..73M,
       author = {{Mart{\'\i}n}, E.~L. and {Zhang}, J.-Y. and {Lanchas}, H. and {Lodieu}, N. and {Shahbaz}, T. and {Pavlenko}, Ya. V.},
        title = "{Optical properties of Y dwarfs observed with the Gran Telescopio Canarias}",
      journal = {\aap},
         year = 2024,
        month = jun,
       volume = {686},
          eid = {A73},
        pages = {A73},
          doi = {10.1051/0004-6361/202347581},
archivePrefix = {arXiv},
       eprint = {2403.12464},
 primaryClass = {astro-ph.SR},
       adsurl = {https://scixplorer.org/abs/2024A&A...686A..73M}
}

@ARTICLE{2012ApJS..201...19D,
       author = {{Dupuy}, Trent J. and {Liu}, Michael C.},
        title = "{The Hawaii Infrared Parallax Program. I. Ultracool Binaries and the L/T Transition}",
      journal = {\apjs},
         year = 2012,
        month = aug,
       volume = {201},
       number = {2},
          eid = {19},
        pages = {19},
          doi = {10.1088/0067-0049/201/2/19},
archivePrefix = {arXiv},
       eprint = {1201.2465},
 primaryClass = {astro-ph.SR},
       adsurl = {https://ui.adsabs.harvard.edu/abs/2012ApJS..201...19D}
}

@ARTICLE{2013Sci...341.1492D,
       author = {{Dupuy}, Trent J. and {Kraus}, Adam L.},
        title = "{Distances, Luminosities, and Temperatures of the Coldest Known Substellar Objects}",
      journal = {Science},
         year = 2013,
        month = sep,
       volume = {341},
       number = {6153},
        pages = {1492-1495},
          doi = {10.1126/science.1241917},
archivePrefix = {arXiv},
       eprint = {1309.1422},
 primaryClass = {astro-ph.SR},
       adsurl = {https://ui.adsabs.harvard.edu/abs/2013Sci...341.1492D}
}

@ARTICLE{2014ApJ...792..119D,
       author = {{Deacon}, Niall R. and {Liu}, Michael C. and {Magnier}, Eugene A. and {Aller}, Kimberly M. and {Best}, William M.~J. and {Dupuy}, Trent and {Bowler}, Brendan P. and {Mann}, Andrew W. and {Redstone}, Joshua A. and {Burgett}, William S. and {Chambers}, Kenneth C. and {Draper}, Peter W. and {Flewelling}, H. and {Hodapp}, Klaus W. and {Kaiser}, Nick and {Kudritzki}, Rolf-Peter and {Morgan}, Jeff S. and {Metcalfe}, Nigel and {Price}, Paul A. and {Tonry}, John L. and {Wainscoat}, Richard J.},
        title = "{Wide Cool and Ultracool Companions to Nearby Stars from Pan-STARRS 1}",
      journal = {\apj},
         year = 2014,
        month = sep,
       volume = {792},
       number = {2},
          eid = {119},
        pages = {119},
          doi = {10.1088/0004-637X/792/2/119},
archivePrefix = {arXiv},
       eprint = {1407.2938},
 primaryClass = {astro-ph.SR},
       adsurl = {https://ui.adsabs.harvard.edu/abs/2014ApJ...792..119D}
}

@ARTICLE{2016ApJ...833...96L,
       author = {{Liu}, Michael C. and {Dupuy}, Trent J. and {Allers}, Katelyn N.},
        title = "{The Hawaii Infrared Parallax Program. II. Young Ultracool Field Dwarfs}",
      journal = {\apj},
         year = 2016,
        month = dec,
       volume = {833},
       number = {1},
          eid = {96},
        pages = {96},
          doi = {10.3847/1538-4357/833/1/96},
archivePrefix = {arXiv},
       eprint = {1612.02426},
 primaryClass = {astro-ph.SR},
       adsurl = {https://ui.adsabs.harvard.edu/abs/2016ApJ...833...96L}
}

@ARTICLE{2018ApJS..234....1B,
       author = {{Best}, William M.~J. and {Magnier}, Eugene A. and {Liu}, Michael C. and {Aller}, Kimberly M. and {Zhang}, Zhoujian and {Burgett}, W.~S. and {Chambers}, K.~C. and {Draper}, P. and {Flewelling}, H. and {Kaiser}, N. and {Kudritzki}, R.-P. and {Metcalfe}, N. and {Tonry}, J.~L. and {Wainscoat}, R.~J. and {Waters}, C.},
        title = "{Photometry and Proper Motions of M, L, and T Dwarfs from the Pan-STARRS1 3{\ensuremath{\pi}} Survey}",
      journal = {\apjs},
         year = 2018,
        month = jan,
       volume = {234},
       number = {1},
          eid = {1},
        pages = {1},
          doi = {10.3847/1538-4365/aa9982},
archivePrefix = {arXiv},
       eprint = {1701.00490},
 primaryClass = {astro-ph.SR},
       adsurl = {https://ui.adsabs.harvard.edu/abs/2018ApJS..234....1B}
}

@ARTICLE{2021AJ....161...42B,
       author = {{Best}, William M.~J. and {Liu}, Michael C. and {Magnier}, Eugene A. and {Dupuy}, Trent J.},
        title = "{A Volume-limited Sample of Ultracool Dwarfs. I. Construction, Space Density, and a Gap in the L/T Transition}",
      journal = {\aj},
         year = 2021,
        month = jan,
       volume = {161},
       number = {1},
          eid = {42},
        pages = {42},
          doi = {10.3847/1538-3881/abc893},
archivePrefix = {arXiv},
       eprint = {2010.15853},
 primaryClass = {astro-ph.SR},
       adsurl = {https://ui.adsabs.harvard.edu/abs/2021AJ....161...42B}
}

@ARTICLE{2023ApJ...959...63S,
       author = {{Sanghi}, Aniket and {Liu}, Michael C. and {Best}, William M.~J. and {Dupuy}, Trent J. and {Siverd}, Robert J. and {Zhang}, Zhoujian and {Hurt}, Spencer A. and {Magnier}, Eugene A. and {Aller}, Kimberly M. and {Deacon}, Niall R.},
        title = "{The Hawaii Infrared Parallax Program. VI. The Fundamental Properties of 1000+ Ultracool Dwarfs and Planetary-mass Objects Using Optical to Mid-infrared Spectral Energy Distributions and Comparison to BT-Settl and ATMO 2020 Model Atmospheres}",
      journal = {\apj},
         year = 2023,
        month = dec,
       volume = {959},
       number = {1},
          eid = {63},
        pages = {63},
          doi = {10.3847/1538-4357/acff66},
archivePrefix = {arXiv},
       eprint = {2309.03082},
 primaryClass = {astro-ph.SR},
       adsurl = {https://ui.adsabs.harvard.edu/abs/2023ApJ...959...63S}
}

@ARTICLE{2015ApJ...814..118B,
       author = {{Best}, William M.~J. and {Liu}, Michael C. and {Magnier}, Eugene A. and {Deacon}, Niall R. and {Aller}, Kimberly M. and {Redstone}, Joshua and {Burgett}, W.~S. and {Chambers}, K.~C. and {Draper}, P. and {Flewelling}, H. and et al.},
        title = "{A Search for L/T Transition Dwarfs with Pan-STARRS1 and WISE. II. L/T Transition Atmospheres and Young Discoveries}",
      journal = {\apj},
         year = 2015,
        month = dec,
       volume = {814},
       number = {2},
          eid = {118},
        pages = {118},
          doi = {10.1088/0004-637X/814/2/118},
archivePrefix = {arXiv},
       eprint = {1612.02824},
 primaryClass = {astro-ph.SR},
       adsurl = {https://scixplorer.org/abs/2015ApJ...814..118B}
}

@ARTICLE{2026arXiv261116602E,
       author = {{Euclid Collaboration} and {Odier}, J. and {Macias-Perez}, J.~F. and {Alguero}, G. and {Benoist}, C. and {Radovich}, M. and {Corcho-Caballero}, P. and {Aussel}, H. and {Casenove}, P. and {Ruffenach}, M. and et al.},
        title = "{Euclid Data Release 1 (DR1) Euclid photometric masks}",
      journal = {arXiv e-prints},
         year = 2026,
        month = nov,
          eid = {arXiv:2611.16602},
        pages = {arXiv:2611.16602},
          doi = {10.48550/arXiv.2611.16602},
archivePrefix = {arXiv},
       eprint = {2611.16602},
 primaryClass = {astro-ph.CO},
       adsurl = {https://scixplorer.org/abs/2026arXiv261116602E}
}

@ARTICLE{2026arXiv261116510E,
       author = {{Euclid Collaboration} and {Aussel}, Herve},
        title = "{Euclid First Data Release 1 (DR1) - Data release overview}",
      journal = {arXiv e-prints},
         year = 2026,
        month = nov,
          eid = {arXiv:2611.16510},
        pages = {arXiv:2611.16510},
          doi = {10.48550/arXiv.2611.16510},
archivePrefix = {arXiv},
       eprint = {2611.16510},
 primaryClass = {astro-ph.CO},
       adsurl = {https://scixplorer.org/abs/2026arXiv261116510E}
}

@ARTICLE{2026arXiv261116546E,
       author = {{Euclid Collaboration} and {Schirmer}, M. and {Paterson}, K. and {Alavi}, A. and {Altieri}, B. and {Appleton}, P.~N. and {Auricchio}, N. and {Aussel}, H. and {Azzollini}, R. and {Battaglia}, P. and et al.},
        title = "{Euclid Data Release 1 (DR1): Calibration strategy and observations}",
      journal = {arXiv e-prints},
         year = 2026,
        month = nov,
          eid = {arXiv:2611.16546},
        pages = {arXiv:2611.16546},
          doi = {10.48550/arXiv.2611.16546},
archivePrefix = {arXiv},
       eprint = {2611.16546},
 primaryClass = {astro-ph.IM},
       adsurl = {https://scixplorer.org/abs/2026arXiv261116546E}
}

@ARTICLE{1997AJ....113.1421K,
       author = {{Kirkpatrick}, J. Davy and {Henry}, Todd J. and {Irwin}, Michael J.},
        title = "{Ultra-Cool M Dwarfs Discovered by QSO Surveys.I: The APM Objects}",
      journal = {\aj},
         year = 1997,
        month = apr,
       volume = {113},
        pages = {1421-1428},
          doi = {10.1086/118357},
       adsurl = {https://scixplorer.org/abs/1997AJ....113.1421K}
}

@ARTICLE{2022ApJ...924..114A,
       author = {{Aganze}, Christian and {Burgasser}, Adam J. and {Malkan}, Mathew and {Theissen}, Christopher A. and {Tejada Arevalo}, Roberto A. and {Hsu}, Chih-Chun and {Bardalez Gagliuffi}, Daniella C. and {Ryan}, Russell E. and {Holwerda}, Benne},
        title = "{Beyond the Local Volume. I. Surface Densities of Ultracool Dwarfs in Deep HST/WFC3 Parallel Fields}",
      journal = {\apj},
         year = 2022,
        month = jan,
       volume = {924},
       number = {2},
          eid = {114},
        pages = {114},
          doi = {10.3847/1538-4357/ac35ea},
archivePrefix = {arXiv},
       eprint = {2110.07672},
 primaryClass = {astro-ph.SR},
       adsurl = {https://scixplorer.org/abs/2022ApJ...924..114A}
}

@ARTICLE{2017MNRAS.464.3040Z,
       author = {{Zhang}, Z.~H. and {Pinfield}, D.~J. and {G{\'a}lvez-Ortiz}, M.~C. and {Burningham}, B. and {Lodieu}, N. and {Marocco}, F. and {Burgasser}, A.~J. and {Day-Jones}, A.~C. and {Allard}, F. and {Jones}, H.~R.~A. and et al.},
        title = "{Primeval very low-mass stars and brown dwarfs - I. Six new L subdwarfs, classification and atmospheric properties}",
      journal = {\mnras},
         year = 2017,
        month = jan,
       volume = {464},
       number = {3},
        pages = {3040-3059},
          doi = {10.1093/mnras/stw2438},
archivePrefix = {arXiv},
       eprint = {1609.07181},
 primaryClass = {astro-ph.SR},
       adsurl = {https://scixplorer.org/abs/2017MNRAS.464.3040Z}
}

@ARTICLE{2020ApJ...898...77S,
       author = {{Schneider}, Adam C. and {Burgasser}, Adam J. and {Gerasimov}, Roman and {Marocco}, Federico and {Gagn{\'e}}, Jonathan and {Goodman}, Sam and {Beaulieu}, Paul and {Pendrill}, William and {Rothermich}, Austin and {Sainio}, Arttu and et al.},
        title = "{WISEA J041451.67-585456.7 and WISEA J181006.18-101000.5: The First Extreme T-type Subdwarfs?}",
      journal = {\apj},
         year = 2020,
        month = jul,
       volume = {898},
       number = {1},
          eid = {77},
        pages = {77},
          doi = {10.3847/1538-4357/ab9a40},
archivePrefix = {arXiv},
       eprint = {2007.03836},
 primaryClass = {astro-ph.SR},
       adsurl = {https://scixplorer.org/abs/2020ApJ...898...77S}
}

@ARTICLE{2019MNRAS.489.1423Z,
       author = {{Zhang}, ZengHua},
        title = "{Primeval very low-mass stars and brown dwarfs - VII. The discovery of the first wide M + L extreme subdwarf binary}",
      journal = {\mnras},
         year = 2019,
        month = oct,
       volume = {489},
       number = {1},
        pages = {1423-1435},
          doi = {10.1093/mnras/stz2196},
archivePrefix = {arXiv},
       eprint = {1908.02390},
 primaryClass = {astro-ph.SR},
       adsurl = {https://scixplorer.org/abs/2019MNRAS.489.1423Z}
}

@ARTICLE{2003ApJ...585L..69L,
       author = {{L{\'e}pine}, S{\'e}bastien and {Shara}, Michael M. and {Rich}, R. Michael},
        title = "{Discovery of an Ultracool Subdwarf: LSR 1425+7102, the First Star with Spectral Type sdM8.0}",
      journal = {\apjl},
         year = 2003,
        month = mar,
       volume = {585},
       number = {1},
        pages = {L69-L72},
          doi = {10.1086/374210},
archivePrefix = {arXiv},
       eprint = {astro-ph/0301375},
 primaryClass = {astro-ph},
       adsurl = {https://scixplorer.org/abs/2003ApJ...585L..69L}
}

@ARTICLE{2008ApJ...673..864J,
       author = {{Juri{\'c}}, Mario and {Ivezi{\'c}}, {\v{Z}}eljko and {Brooks}, Alyson and {Lupton}, Robert H. and {Schlegel}, David and {Finkbeiner}, Douglas and {Padmanabhan}, Nikhil and {Bond}, Nicholas and {Sesar}, Branimir and {Rockosi}, Constance M. and et al.},
        title = "{The Milky Way Tomography with SDSS. I. Stellar Number Density Distribution}",
      journal = {\apj},
         year = 2008,
        month = feb,
       volume = {673},
       number = {2},
        pages = {864-914},
          doi = {10.1086/523619},
archivePrefix = {arXiv},
       eprint = {astro-ph/0510520},
 primaryClass = {astro-ph},
       adsurl = {https://scixplorer.org/abs/2008ApJ...673..864J}
}

@ARTICLE{2010AJ....139.2679B,
       author = {{Bochanski}, John J. and {Hawley}, Suzanne L. and {Covey}, Kevin R. and {West}, Andrew A. and {Reid}, I. Neill and {Golimowski}, David A. and {Ivezi{\'c}}, {\v{Z}}eljko},
        title = "{The Luminosity and Mass Functions of Low-mass Stars in the Galactic Disk. II. The Field}",
      journal = {\aj},
         year = 2010,
        month = jun,
       volume = {139},
       number = {6},
        pages = {2679-2699},
          doi = {10.1088/0004-6256/139/6/2679},
archivePrefix = {arXiv},
       eprint = {1004.4002},
 primaryClass = {astro-ph.SR},
       adsurl = {https://scixplorer.org/abs/2010AJ....139.2679B}
}

@ARTICLE{2026arXiv261137777C,
       author = {{Cepeda-Arroita}, Roke and {Rebolo}, Rafael},
        title = "{New cold brown dwarfs with SPHEREx}",
      journal = {arXiv e-prints},
         year = 2026,
        month = nov,
          eid = {arXiv:2611.37777},
        pages = {arXiv:2611.37777},
          doi = {10.48550/arXiv.2611.37777},
archivePrefix = {arXiv},
       eprint = {2611.37777},
 primaryClass = {astro-ph.SR},
       adsurl = {https://scixplorer.org/abs/2026arXiv261137777C}
}

@ARTICLE{2024ApJ...975...59M,
       author = {{Morley}, Caroline V. and {Mukherjee}, Sagnick and {Marley}, Mark S. and {Fortney}, Jonathan J. and {Visscher}, Channon and {Lupu}, Roxana and {Gharib-Nezhad}, Ehsan and {Thorngren}, Daniel and {Freedman}, Richard and {Batalha}, Natasha},
        title = "{The Sonora Substellar Atmosphere Models. III. Diamondback: Atmospheric Properties, Spectra, and Evolution for Warm Cloudy Substellar Objects}",
      journal = {\apj},
         year = 2024,
        month = nov,
       volume = {975},
       number = {1},
          eid = {59},
        pages = {59},
          doi = {10.3847/1538-4357/ad71d5},
archivePrefix = {arXiv},
       eprint = {2402.00758},
 primaryClass = {astro-ph.SR},
       adsurl = {https://scixplorer.org/abs/2024ApJ...975...59M}
}

@software{adam_burgasser_2026_18530144,
  author       = {Adam Burgasser and
                  Brooks, Hunter and
                  Morrissey, Sara J. and
                  Haynes, Julia and
                  Liou, Tiffany},
  title        = {aburgasser/ucdmcmc: v1.4.2},
  month        = feb,
  year         = 2026,
  publisher    = {Zenodo},
  version      = {v1.4.2},
  doi          = {10.5281/zenodo.18530144},
  url          = {https://doi.org/10.5281/zenodo.18530144},
}

@ARTICLE{2020A&A...637A..38P,
       author = {{Phillips}, M.~W. and {Tremblin}, P. and {Baraffe}, I. and {Chabrier}, G. and {Allard}, N.~F. and {Spiegelman}, F. and {Goyal}, J.~M. and {Drummond}, B. and {H{\'e}brard}, E.},
        title = "{A new set of atmosphere and evolution models for cool T-Y brown dwarfs and giant exoplanets}",
      journal = {\aap},
         year = 2020,
        month = may,
       volume = {637},
          eid = {A38},
        pages = {A38},
          doi = {10.1051/0004-6361/201937381},
archivePrefix = {arXiv},
       eprint = {2003.13717},
 primaryClass = {astro-ph.SR},
       adsurl = {https://scixplorer.org/abs/2020A&A...637A..38P}
}

@ARTICLE{2021ApJ...918...11L,
       author = {{Leggett}, S.~K. and {Tremblin}, Pascal and {Phillips}, Mark W. and {Dupuy}, Trent J. and {Marley}, Mark and {Morley}, Caroline and {Schneider}, Adam and {Caselden}, Dan and {Guillaume}, Colin and {Logsdon}, Sarah E.},
        title = "{Measuring and Replicating the 1-20 {\ensuremath{\mu}}m Energy Distributions of the Coldest Brown Dwarfs: Rotating, Turbulent, and Nonadiabatic Atmospheres}",
      journal = {\apj},
         year = 2021,
        month = sep,
       volume = {918},
       number = {1},
          eid = {11},
        pages = {11},
          doi = {10.3847/1538-4357/ac0cfe},
archivePrefix = {arXiv},
       eprint = {2107.00696},
 primaryClass = {astro-ph.SR},
       adsurl = {https://scixplorer.org/abs/2021ApJ...918...11L}
}

@INPROCEEDINGS{2017ASInC..14....7B,
       author = {{Burgasser}, A.~J. and {Splat Development Team}},
        title = "{The SpeX Prism Library Analysis Toolkit (SPLAT): A Data Curation Model}",
    booktitle = {Astronomical Society of India Conference Series},
         year = 2017,
       series = {Astronomical Society of India Conference Series},
       volume = {14},
        month = jan,
        pages = {7-12},
          doi = {10.48550/arXiv.1707.00062},
archivePrefix = {arXiv},
       eprint = {1707.00062},
 primaryClass = {astro-ph.SR},
       adsurl = {https://scixplorer.org/abs/2017ASInC..14....7B}
}

@ARTICLE{2022A&A...662A.112E,
       author = {{Euclid Collaboration} and {Scaramella}, R. and {Amiaux}, J. and {Mellier}, Y. and {Burigana}, C. and {Carvalho}, C.~S. and {Cuillandre}, J.-C. and {Da Silva}, A. and {Derosa}, A. and {Dinis}, J. and et al.},
        title = "{Euclid preparation. I. The Euclid Wide Survey}",
      journal = {\aap},
         year = 2022,
        month = jun,
       volume = {662},
          eid = {A112},
        pages = {A112},
          doi = {10.1051/0004-6361/202141938},
archivePrefix = {arXiv},
       eprint = {2108.01201},
 primaryClass = {astro-ph.CO},
       adsurl = {https://scixplorer.org/abs/2022A&A...662A.112E}
}

@ARTICLE{2025A&A...697A...1E,
       author = {{Euclid Collaboration} and {Mellier}, Y. and {Abdurro'uf} and {Acevedo Barroso}, J.~A. and {Ach{\'u}carro}, A. and {Adamek}, J. and {Adam}, R. and {Addison}, G.~E. and {Aghanim}, N. and {Aguena}, M. and et al.},
        title = "{Euclid: I. Overview of the Euclid mission}",
      journal = {\aap},
         year = 2025,
        month = may,
       volume = {697},
          eid = {A1},
        pages = {A1},
          doi = {10.1051/0004-6361/202450810},
archivePrefix = {arXiv},
       eprint = {2405.13491},
 primaryClass = {astro-ph.CO},
       adsurl = {https://scixplorer.org/abs/2025A&A...697A...1E}
}

@ARTICLE{2013Msngr.154...35M,
       author = {{McMahon}, R.~G. and {Banerji}, M. and {Gonzalez}, E. and {Koposov}, S.~E. and {Bejar}, V.~J. and {Lodieu}, N. and {Rebolo}, R. and {VHS Collaboration}},
        title = "{First Scientific Results from the VISTA Hemisphere Survey (VHS)}",
      journal = {The Messenger},
         year = 2013,
        month = dec,
       volume = {154},
        pages = {35-37},
       adsurl = {https://scixplorer.org/abs/2013Msngr.154...35M}
}

@ARTICLE{2023AJ....166...57M,
       author = {{Meisner}, Aaron M. and {Leggett}, S.~K. and {Logsdon}, Sarah E. and {Schneider}, Adam C. and {Tremblin}, Pascal and {Phillips}, Mark},
        title = "{Exploring the Extremes: Characterizing a New Population of Old and Cold Brown Dwarfs}",
      journal = {\aj},
         year = 2023,
        month = aug,
       volume = {166},
       number = {2},
          eid = {57},
        pages = {57},
          doi = {10.3847/1538-3881/acdb68},
archivePrefix = {arXiv},
       eprint = {2301.09817},
 primaryClass = {astro-ph.SR},
       adsurl = {https://scixplorer.org/abs/2023AJ....166...57M}
}

@ARTICLE{2012RSPTA.370.2765A,
       author = {{Allard}, F. and {Homeier}, D. and {Freytag}, B.},
        title = "{Models of very-low-mass stars, brown dwarfs and exoplanets}",
      journal = {Philosophical Transactions of the Royal Society of London Series A},
         year = 2012,
        month = jun,
       volume = {370},
       number = {1968},
        pages = {2765-2777},
          doi = {10.1098/rsta.2011.0269},
archivePrefix = {arXiv},
       eprint = {1112.3591},
 primaryClass = {astro-ph.SR},
       adsurl = {https://scixplorer.org/abs/2012RSPTA.370.2765A}
}

@ARTICLE{2026arXiv261134388Z,
       author = {{Zheng}, Shilei and {Gu}, Hongrui},
        title = "{T-type brown dwarfs in Euclid DR1: from spectral classification to physical parameters}",
      journal = {arXiv e-prints},
         year = 2026,
        month = nov,
          eid = {arXiv:2611.34388},
        pages = {arXiv:2611.34388},
          doi = {10.48550/arXiv.2611.34388},
archivePrefix = {arXiv},
       eprint = {2611.34388},
 primaryClass = {astro-ph.SR},
       adsurl = {https://scixplorer.org/abs/2026arXiv261134388Z}
}

@ARTICLE{2003ApJ...599.1082M,
       author = {{Majewski}, Steven R. and {Skrutskie}, M.~F. and {Weinberg}, Martin D. and {Ostheimer}, James C.},
        title = "{A Two Micron All Sky Survey View of the Sagittarius Dwarf Galaxy. I. Morphology of the Sagittarius Core and Tidal Arms}",
      journal = {\apj},
         year = 2003,
        month = dec,
       volume = {599},
       number = {2},
        pages = {1082-1115},
          doi = {10.1086/379504},
archivePrefix = {arXiv},
       eprint = {astro-ph/0304198},
 primaryClass = {astro-ph},
       adsurl = {https://scixplorer.org/abs/2003ApJ...599.1082M}
}

@ARTICLE{2022A&A...666A..64R,
       author = {{Ramos}, P. and {Antoja}, T. and {Yuan}, Z. and {Arentsen}, A. and {Oria}, P.-A. and {Famaey}, B. and {Ibata}, R. and {Mateu}, C. and {Carballo-Bello}, J.~A.},
        title = "{The Sagittarius stream in Gaia Early Data Release 3 and the origin of the bifurcations}",
      journal = {\aap},
         year = 2022,
        month = oct,
       volume = {666},
          eid = {A64},
        pages = {A64},
          doi = {10.1051/0004-6361/202142830},
archivePrefix = {arXiv},
       eprint = {2112.02105},
 primaryClass = {astro-ph.GA},
       adsurl = {https://scixplorer.org/abs/2022A&A...666A..64R}
}

@ARTICLE{2018A&A...609A.116R,
       author = {{Ruiz-Dern}, L. and {Babusiaux}, C. and {Arenou}, F. and {Turon}, C. and {Lallement}, R.},
        title = "{Empirical photometric calibration of the Gaia red clump: Colours, effective temperature, and absolute magnitude}",
      journal = {\aap},
         year = 2018,
        month = jan,
       volume = {609},
          eid = {A116},
        pages = {A116},
          doi = {10.1051/0004-6361/201731572},
archivePrefix = {arXiv},
       eprint = {1710.05803},
 primaryClass = {astro-ph.SR},
       adsurl = {https://scixplorer.org/abs/2018A&A...609A.116R}
}

@ARTICLE{2016ApJ...823...59L,
       author = {{Li}, Jing and {Smith}, Martin C. and {Zhong}, Jing and {Hou}, Jinliang and {Carlin}, Jeffrey L. and {Newberg}, Heidi Jo and {Liu}, Chao and {Chen}, Li and {Li}, Linlin and {Shao}, Zhengyi and et al.},
        title = "{Selecting M Giants with Infrared Photometry: Distances, Metallicities, and the Sagittarius Stream}",
      journal = {\apj},
         year = 2016,
        month = may,
       volume = {823},
       number = {1},
          eid = {59},
        pages = {59},
          doi = {10.3847/0004-637X/823/1/59},
archivePrefix = {arXiv},
       eprint = {1603.00262},
 primaryClass = {astro-ph.GA},
       adsurl = {https://scixplorer.org/abs/2016ApJ...823...59L}
}

@ARTICLE{2026A&A...711A...3E,
       author = {{Euclid Collaboration} and {Polenta}, G. and {Frailis}, M. and {Alavi}, A. and {Appleton}, P.~N. and {Awad}, P. and {Bonchi}, A. and {Bouwens}, R. and {Bramante}, L. and {Busonero}, D. and et al.},
        title = "{Euclid Quick Data Release (Q1): III. NIR processing and data products}",
      journal = {\aap},
         year = 2026,
        month = jun,
       volume = {711},
          eid = {A3},
        pages = {A3},
          doi = {10.1051/0004-6361/202554657},
archivePrefix = {arXiv},
       eprint = {2503.15304},
 primaryClass = {astro-ph.CO},
       adsurl = {https://scixplorer.org/abs/2026A&A...711A...3E}
}

@ARTICLE{2002AJ....124.1170D,
       author = {{Dahn}, Conard C. and {Harris}, Hugh C. and {Vrba}, Frederick J. and {Guetter}, Harry H. and {Canzian}, Blaise and {Henden}, Arne A. and {Levine}, Stephen E. and {Luginbuhl}, Christian B. and {Monet}, Alice K.~B. and {Monet}, David G. and et al.},
        title = "{Astrometry and Photometry for Cool Dwarfs and Brown Dwarfs}",
      journal = {\aj},
         year = 2002,
        month = aug,
       volume = {124},
       number = {2},
        pages = {1170-1189},
          doi = {10.1086/341646},
archivePrefix = {arXiv},
       eprint = {astro-ph/0205050},
 primaryClass = {astro-ph},
       adsurl = {https://scixplorer.org/abs/2002AJ....124.1170D}
}

@ARTICLE{2015ApJ...810..158F,
       author = {{Filippazzo}, Joseph C. and {Rice}, Emily L. and {Faherty}, Jacqueline and {Cruz}, Kelle L. and {Van Gordon}, Mollie M. and {Looper}, Dagny L.},
        title = "{Fundamental Parameters and Spectral Energy Distributions of Young and Field Age Objects with Masses Spanning the Stellar to Planetary Regime}",
      journal = {\apj},
         year = 2015,
        month = sep,
       volume = {810},
       number = {2},
          eid = {158},
        pages = {158},
          doi = {10.1088/0004-637X/810/2/158},
archivePrefix = {arXiv},
       eprint = {1508.01767},
 primaryClass = {astro-ph.SR},
       adsurl = {https://scixplorer.org/abs/2015ApJ...810..158F}
}

@ARTICLE{2016ApJS..225...10F,
       author = {{Faherty}, Jacqueline K. and {Riedel}, Adric R. and {Cruz}, Kelle L. and {Gagne}, Jonathan and {Filippazzo}, Joseph C. and {Lambrides}, Erini and {Fica}, Haley and {Weinberger}, Alycia and {Thorstensen}, John R. and {Tinney}, C.~G. and et al.},
        title = "{Population Properties of Brown Dwarf Analogs to Exoplanets}",
      journal = {\apjs},
         year = 2016,
        month = jul,
       volume = {225},
       number = {1},
          eid = {10},
        pages = {10},
          doi = {10.3847/0067-0049/225/1/10},
archivePrefix = {arXiv},
       eprint = {1605.07927},
 primaryClass = {astro-ph.SR},
       adsurl = {https://scixplorer.org/abs/2016ApJS..225...10F}
}

@article{Burgasser_2006,
   title={Discovery of the Coolest Extreme Subdwarf},
   volume={645},
   ISSN={1538-4357},
   url={http://dx.doi.org/10.1086/504375},
   DOI={10.1086/504375},
   number={2},
   journal={The Astrophysical Journal},
   publisher={American Astronomical Society},
   author={Burgasser, Adam J. and Kirkpatrick, J. Davy},
   year={2006},
   month=July, pages={1485–1497} }

@INPROCEEDINGS{2007prpl.conf..427B,
       author = {{Burgasser}, A.~J. and {Reid}, I.~N. and {Siegler}, N. and {Close}, L. and {Allen}, P. and {Lowrance}, P. and {Gizis}, J.},
        title = "{Not Alone: Tracing the Origins of Very-Low-Mass Stars and Brown Dwarfs Through Multiplicity Studies}",
    booktitle = {Protostars and Planets V},
         year = 2007,
       editor = {{Reipurth}, Bo and {Jewitt}, David and {Keil}, Klaus},
        month = jan,
        pages = {427},
          doi = {10.48550/arXiv.astro-ph/0602122},
archivePrefix = {arXiv},
       eprint = {astro-ph/0602122},
 primaryClass = {astro-ph},
       adsurl = {https://scixplorer.org/abs/2007prpl.conf..427B}
}

@ARTICLE{2018MNRAS.479.2702F,
       author = {{Fontanive}, Cl{\'e}mence and {Biller}, Beth and {Bonavita}, Mariangela and {Allers}, Katelyn},
        title = "{Constraining the multiplicity statistics of the coolest brown dwarfs: binary fraction continues to decrease with spectral type}",
      journal = {\mnras},
         year = 2018,
        month = sep,
       volume = {479},
       number = {2},
        pages = {2702-2727},
          doi = {10.1093/mnras/sty1682},
archivePrefix = {arXiv},
       eprint = {1806.08737},
 primaryClass = {astro-ph.SR},
       adsurl = {https://scixplorer.org/abs/2018MNRAS.479.2702F}
}

@ARTICLE{2009AJ....137....1F,
       author = {{Faherty}, Jacqueline K. and {Burgasser}, Adam J. and {Cruz}, Kelle L. and {Shara}, Michael M. and {Walter}, Frederick M. and {Gelino}, Christopher R.},
        title = "{The Brown Dwarf Kinematics Project I. Proper Motions and Tangential Velocities for a Large Sample of Late-Type M, L, and T Dwarfs}",
      journal = {\aj},
         year = 2009,
        month = jan,
       volume = {137},
       number = {1},
        pages = {1-18},
          doi = {10.1088/0004-6256/137/1/1},
archivePrefix = {arXiv},
       eprint = {0809.3008},
 primaryClass = {astro-ph},
       adsurl = {https://scixplorer.org/abs/2009AJ....137....1F}
}

@ARTICLE{2015ApJS..220...18B,
       author = {{Burgasser}, Adam J. and {Logsdon}, Sarah E. and {Gagn{\'e}}, Jonathan and {Bochanski}, John J. and {Faherty}, Jaqueline K. and {West}, Andrew A. and {Mamajek}, Eric E. and {Schmidt}, Sarah J. and {Cruz}, Kelle L.},
        title = "{The Brown Dwarf Kinematics Project (BDKP). IV. Radial Velocities of 85 Late-M and L Dwarfs with MagE}",
      journal = {\apjs},
         year = 2015,
        month = sep,
       volume = {220},
       number = {1},
          eid = {18},
        pages = {18},
          doi = {10.1088/0067-0049/220/1/18},
archivePrefix = {arXiv},
       eprint = {1507.00057},
 primaryClass = {astro-ph.SR},
       adsurl = {https://scixplorer.org/abs/2015ApJS..220...18B}
}

@ARTICLE{2024ApJ...967..115B,
       author = {{Best}, William M.~J. and {Sanghi}, Aniket and {Liu}, Michael C. and {Magnier}, Eugene A. and {Dupuy}, Trent J.},
        title = "{A Volume-limited Sample of Ultracool Dwarfs. II. The Substellar Age and Mass Functions in the Solar Neighborhood}",
      journal = {\apj},
         year = 2024,
        month = jun,
       volume = {967},
       number = {2},
          eid = {115},
        pages = {115},
          doi = {10.3847/1538-4357/ad39ef},
archivePrefix = {arXiv},
       eprint = {2401.09535},
 primaryClass = {astro-ph.SR},
       adsurl = {https://scixplorer.org/abs/2024ApJ...967..115B}
}

@ARTICLE{2019ApJ...883..205B,
       author = {{Bardalez Gagliuffi}, Daniella C. and {Burgasser}, Adam J. and {Schmidt}, Sarah J. and {Theissen}, Christopher and {Gagn{\'e}}, Jonathan and {Gillon}, Michael and {Sahlmann}, Johannes and {Faherty}, Jacqueline K. and {Gelino}, Christopher and {Cruz}, Kelle L. and et al.},
        title = "{The Ultracool SpeXtroscopic Survey. I. Volume-limited Spectroscopic Sample and Luminosity Function of M7-L5 Ultracool Dwarfs}",
      journal = {\apj},
         year = 2019,
        month = oct,
       volume = {883},
       number = {2},
          eid = {205},
        pages = {205},
          doi = {10.3847/1538-4357/ab253d},
archivePrefix = {arXiv},
       eprint = {1906.04166},
 primaryClass = {astro-ph.SR},
       adsurl = {https://scixplorer.org/abs/2019ApJ...883..205B}
}

@ARTICLE{2009ApJ...705.1416R,
       author = {{Reiners}, A. and {Basri}, G.},
        title = "{A Volume-Limited Sample of 63 M7-M9.5 Dwarfs. I. Space Motion, Kinematic Age, and Lithium}",
      journal = {\apj},
         year = 2009,
        month = nov,
       volume = {705},
       number = {2},
        pages = {1416-1424},
          doi = {10.1088/0004-637X/705/2/1416},
archivePrefix = {arXiv},
       eprint = {0909.4647},
 primaryClass = {astro-ph.SR},
       adsurl = {https://scixplorer.org/abs/2009ApJ...705.1416R}
}

@ARTICLE{2010A&A...512A..37S,
       author = {{Seifahrt}, A. and {Reiners}, A. and {Almaghrbi}, K.~A.~M. and {Basri}, G.},
        title = "{On the kinematic age of brown dwarfs: radial velocities and space motions of 43 nearby L dwarfs}",
      journal = {\aap},
         year = 2010,
        month = mar,
       volume = {512},
          eid = {A37},
        pages = {A37},
          doi = {10.1051/0004-6361/200913368},
archivePrefix = {arXiv},
       eprint = {1001.1780},
 primaryClass = {astro-ph.SR},
       adsurl = {https://scixplorer.org/abs/2010A&A...512A..37S}
}

@ARTICLE{2021ApJS..257...45H,
       author = {{Hsu}, Chih-Chun and {Burgasser}, Adam J. and {Theissen}, Christopher A. and {Gelino}, Christopher R. and {Birky}, Jessica L. and {Diamant}, Sharon J.~M. and {Bardalez Gagliuffi}, Daniella C. and {Aganze}, Christian and {Blake}, Cullen H. and {Faherty}, Jacqueline K.},
        title = "{The Brown Dwarf Kinematics Project (BDKP). V. Radial and Rotational Velocities of T Dwarfs from Keck/NIRSPEC High-resolution Spectroscopy}",
      journal = {\apjs},
         year = 2021,
        month = dec,
       volume = {257},
       number = {2},
          eid = {45},
        pages = {45},
          doi = {10.3847/1538-4365/ac1c7d},
archivePrefix = {arXiv},
       eprint = {2107.01222},
 primaryClass = {astro-ph.SR},
       adsurl = {https://scixplorer.org/abs/2021ApJS..257...45H}
}

@ARTICLE{2024ApJS..274...40H,
       author = {{Hsu}, Chih-Chun and {Burgasser}, Adam J. and {Theissen}, Christopher A. and {Birky}, Jessica L. and {Aganze}, Christian and {Gerasimov}, Roman and {Schmidt}, Sarah J. and {Blake}, Cullen H. and {Covey}, Kevin R. and {Moreno-Hilario}, Elizabeth and et al.},
        title = "{The Brown Dwarf Kinematics Project (BDKP). VI. Ultracool Dwarf Radial and Rotational Velocities from SDSS/APOGEE High-resolution Spectroscopy}",
      journal = {\apjs},
         year = 2024,
        month = oct,
       volume = {274},
       number = {2},
          eid = {40},
        pages = {40},
          doi = {10.3847/1538-4365/ad6b27},
archivePrefix = {arXiv},
       eprint = {2403.13760},
 primaryClass = {astro-ph.SR},
       adsurl = {https://scixplorer.org/abs/2024ApJS..274...40H}
}

@ARTICLE{2020AJ....159..257B,
       author = {{Best}, William M.~J. and {Liu}, Michael C. and {Magnier}, Eugene A. and {Dupuy}, Trent J.},
        title = "{The Hawaii Infrared Parallax Program. IV. A Comprehensive Parallax Survey of L0-T8 Dwarfs with UKIRT}",
      journal = {\aj},
         year = 2020,
        month = jun,
       volume = {159},
       number = {6},
          eid = {257},
        pages = {257},
          doi = {10.3847/1538-3881/ab84f4},
archivePrefix = {arXiv},
       eprint = {2010.15850},
 primaryClass = {astro-ph.SR},
       adsurl = {https://scixplorer.org/abs/2020AJ....159..257B}
}

@ARTICLE{2026arXiv261203434G,
       author = {{Gaia Collaboration} and {Gaia Collaboration} and {Sarro}, L.~M. and {Smart}, R.~L. and {Mohandasan}, A. and {Lanzafame}, A.~C. and {Abbas}, U. and {Bailer-Jones}, C.~A.~L. and {Castro-Ginard}, A. and {Creevey}, O.~L. and et al.},
        title = "{Gaia Data Release 4: The bottom of the main sequence}",
      journal = {arXiv e-prints},
         year = 2026,
        month = dec,
          eid = {arXiv:2612.03434},
        pages = {arXiv:2612.03434},
          doi = {10.48550/arXiv.2612.03434},
archivePrefix = {arXiv},
       eprint = {2612.03434},
 primaryClass = {astro-ph.SR},
       adsurl = {https://scixplorer.org/abs/2026arXiv261203434G}
}

@ARTICLE{2017MNRAS.469..401S,
       author = {{Smart}, R.~L. and {Marocco}, F. and {Caballero}, J.~A. and {Jones}, H.~R.~A. and {Barrado}, D. and {Beam{\'\i}n}, J.~C. and {Pinfield}, D.~J. and {Sarro}, L.~M.},
        title = "{The Gaia ultracool dwarf sample - I. Known L and T dwarfs and the first Gaia data release}",
      journal = {\mnras},
         year = 2017,
        month = jul,
       volume = {469},
       number = {1},
        pages = {401-415},
          doi = {10.1093/mnras/stx800},
archivePrefix = {arXiv},
       eprint = {1703.09454},
 primaryClass = {astro-ph.SR},
       adsurl = {https://scixplorer.org/abs/2017MNRAS.469..401S}
}

@ARTICLE{2023A&A...674A..39G,
       author = {{Gaia Collaboration} and {Creevey}, O.~L. and {Sarro}, L.~M. and {Lobel}, A. and {Pancino}, E. and {Andrae}, R. and {Smart}, R.~L. and {Clementini}, G. and {Heiter}, U. and {Korn}, A.~J. and et al.},
        title = "{Gaia Data Release 3. A golden sample of astrophysical parameters}",
      journal = {\aap},
         year = 2023,
        month = jun,
       volume = {674},
          eid = {A39},
        pages = {A39},
          doi = {10.1051/0004-6361/202243800},
archivePrefix = {arXiv},
       eprint = {2206.05870},
 primaryClass = {astro-ph.SR},
       adsurl = {https://scixplorer.org/abs/2023A&A...674A..39G}
}

@ARTICLE{2023A&A...669A.139S,
       author = {{Sarro}, L.~M. and {Berihuete}, A. and {Smart}, R.~L. and {Reyl{\'e}}, C. and {Barrado}, D. and {Garc{\'\i}a-Torres}, M. and {Cooper}, W.~J. and {Jones}, H.~R.~A. and {Marocco}, F. and {Creevey}, O.~L. and et al.},
        title = "{Ultracool dwarfs in Gaia DR3}",
      journal = {\aap},
         year = 2023,
        month = jan,
       volume = {669},
          eid = {A139},
        pages = {A139},
          doi = {10.1051/0004-6361/202244507},
archivePrefix = {arXiv},
       eprint = {2211.03641},
 primaryClass = {astro-ph.SR},
       adsurl = {https://scixplorer.org/abs/2023A&A...669A.139S}
}

@ARTICLE{2021ApJS..253....7K,
       author = {{Kirkpatrick}, J. Davy and {Gelino}, Christopher R. and {Faherty}, Jacqueline K. and {Meisner}, Aaron M. and {Caselden}, Dan and {Schneider}, Adam C. and {Marocco}, Federico and {Cayago}, Alfred J. and {Smart}, R.~L. and {Eisenhardt}, Peter R. and et al.},
        title = "{The Field Substellar Mass Function Based on the Full-sky 20 pc Census of 525 L, T, and Y Dwarfs}",
      journal = {\apjs},
         year = 2021,
        month = mar,
       volume = {253},
       number = {1},
          eid = {7},
        pages = {7},
          doi = {10.3847/1538-4365/abd107},
archivePrefix = {arXiv},
       eprint = {2011.11616},
 primaryClass = {astro-ph.SR},
       adsurl = {https://scixplorer.org/abs/2021ApJS..253....7K}
}

@ARTICLE{2008ApJ...689.1327S,
       author = {{Saumon}, D. and {Marley}, Mark S.},
        title = "{The Evolution of L and T Dwarfs in Color-Magnitude Diagrams}",
      journal = {\apj},
         year = 2008,
        month = dec,
       volume = {689},
       number = {2},
        pages = {1327-1344},
          doi = {10.1086/592734},
archivePrefix = {arXiv},
       eprint = {0808.2611},
 primaryClass = {astro-ph},
       adsurl = {https://scixplorer.org/abs/2008ApJ...689.1327S}
}

@ARTICLE{2026arXiv261117519L,
       author = {{Lodieu}, N. and {{\v{Z}}erjal}, M. and {Vitas}, N. and {Dom{\'\i}nguez Tagle}, C. and {Mart{\'\i}n}, E.~L. and {Zhang}, J.-Y. and {Tsilia}, S.},
        title = "{Euclid DR1 Legacy Science on Ultracool Dwarfs: New URLD candidates in Euclid and SPHEREx}",
      journal = {arXiv e-prints},
         year = 2026,
        month = nov,
          eid = {arXiv:2611.17519},
        pages = {arXiv:2611.17519},
          doi = {10.48550/arXiv.2611.17519},
archivePrefix = {arXiv},
       eprint = {2611.17519},
 primaryClass = {astro-ph.SR},
       adsurl = {https://scixplorer.org/abs/2026arXiv261117519L}
}

@ARTICLE{2026arXiv261117832E,
       author = {{Euclid Collaboration} and {K{\"u}mmel}, M. and {Romelli}, E. and {Gracia-Carpio}, J. and {Hern{\'a}ndez Lang}, D. and {Merlin}, E. and {Caro}, F. and {Soubrie}, E. and {Dole}, H. and {Galeotta}, S. and et al.},
        title = "{Euclid Data Release 1 (DR1): The MERge processing}",
      journal = {arXiv e-prints},
         year = 2026,
        month = nov,
          eid = {arXiv:2611.17832},
        pages = {arXiv:2611.17832},
          doi = {10.48550/arXiv.2611.17832},
archivePrefix = {arXiv},
       eprint = {2611.17832},
 primaryClass = {astro-ph.IM},
       adsurl = {https://scixplorer.org/abs/2026arXiv261117832E}
}

@ARTICLE{2014MNRAS.439..372M,
       author = {{Marocco}, F. and {Day-Jones}, A.~C. and {Lucas}, P.~W. and {Jones}, H.~R.~A. and {Smart}, R.~L. and {Zhang}, Z.~H. and {Gomes}, J.~I. and {Burningham}, B. and {Pinfield}, D.~J. and {Raddi}, R. and et al.},
        title = "{The extremely red L dwarf ULAS J222711-004547 - dominated by dust}",
      journal = {\mnras},
         year = 2014,
        month = mar,
       volume = {439},
       number = {1},
        pages = {372-386},
          doi = {10.1093/mnras/stt2463},
archivePrefix = {arXiv},
       eprint = {1401.0420},
 primaryClass = {astro-ph.SR},
       adsurl = {https://scixplorer.org/abs/2014MNRAS.439..372M}
}

@ARTICLE{2026arXiv261135138D,
       author = {{Dominguez-Tagle}, C. and {Mu{\~n}oz Torres}, S. and {Sedighi}, N. and {{\v{Z}}erjal}, M. and {Tsilia}, S. and {Mas-Buitrago}, P. and {Mart{\'\i}n}, E.~L. and {B{\'e}jar}, V.~J.~S. and {Lodieu}, N. and {Barkaoui}, K. and et al.},
        title = "{Euclid DR1 Legacy Science on Ultracool Dwarfs: Search, Classify and Analyze L-, T- and Y-type Objects}",
      journal = {arXiv e-prints},
         year = 2026,
        month = nov,
          eid = {arXiv:2611.35138},
        pages = {arXiv:2611.35138},
          doi = {10.48550/arXiv.2611.35138},
archivePrefix = {arXiv},
       eprint = {2611.35138},
 primaryClass = {astro-ph.SR},
       adsurl = {https://scixplorer.org/abs/2026arXiv261135138D}
}

@ARTICLE{2026A&A...715A.470V,
       author = {{Vitas}, N. and {{\v{Z}}erjal}, M. and {Mart{\'\i}n}, E.~L. and {Mordente}, R. and {Tata}, R. and {Lodieu}, N. and {Dominguez-Tagle}, C. and {Sedighi}, N. and {Zhang}, J.-Y. and {Mu{\~n}oz Torres}, S. and et al.},
        title = "{Exploring the spectral morphology of ultracool dwarf candidates in Euclid Q1 using k clustering}",
      journal = {\aap},
         year = 2026,
        month = dec,
       volume = {715},
          eid = {A470},
        pages = {A470},
          doi = {10.1051/0004-6361/202660546},
       adsurl = {https://scixplorer.org/abs/2026A&A...715A.470V}
}

@ARTICLE{2026A&A...711A...1E,
       author = {{Euclid Collaboration} and {Aussel}, H. and {Tereno}, I. and {Schirmer}, M. and {Alguero}, G. and {Altieri}, B. and {Balbinot}, E. and {de Boer}, T. and {Casenove}, P. and {Corcho-Caballero}, P. and et al.},
        title = "{Euclid Quick Data Release (Q1): I. Data release overview}",
      journal = {\aap},
         year = 2026,
        month = jun,
       volume = {711},
          eid = {A1},
        pages = {A1},
          doi = {10.1051/0004-6361/202554610},
archivePrefix = {arXiv},
       eprint = {2503.15302},
 primaryClass = {astro-ph.GA},
       adsurl = {https://scixplorer.org/abs/2026A&A...711A...1E}
}

@ARTICLE{2026ApJ..1009...15G,
       author = {{Gagn{\'e}}, Jonathan and {Faherty}, Jacqueline K. and {Ruiz Diaz}, Azul and {Coulombe}, Louis-Philippe and {Bickle}, Thomas P. and {Schneider}, Adam C. and {Kirkpatrick}, J. Davy and {Kuchner}, Marc J. and {Meisner}, Aaron M. and {Caselden}, Dan and et al.},
        title = "{A SPHEREx Pipeline and Spectral Library for Ultracool Dwarfs}",
      journal = {\apj},
         year = 2026,
        month = sep,
       volume = {1009},
       number = {1},
          eid = {15},
        pages = {15},
          doi = {10.3847/1538-4357/ae8aed},
archivePrefix = {arXiv},
       eprint = {2604.22012},
 primaryClass = {astro-ph.SR},
       adsurl = {https://scixplorer.org/abs/2026ApJ..1009...15G}
}

@article{Kirkpatrick_2010,
doi = {10.1088/0067-0049/190/1/100},
url = {https://doi.org/10.1088/0067-0049/190/1/100},
year = {2010},
month = {aug},
publisher = {The American Astronomical Society},
volume = {190},
number = {1},
pages = {100},
author = {Kirkpatrick, J. Davy and Looper, Dagny L. and Burgasser, Adam J. and Schurr, Steven D. and Cutri, Roc M. and Cushing, Michael C. and Cruz, Kelle L. and Sweet, Anne C. and Knapp, Gillian R. and Barman, Travis S. and Bochanski, John J. and Roellig, Thomas L. and McLean, Ian S. and McGovern, Mark R. and Rice, Emily L.},
title = {DISCOVERIES FROM A NEAR-INFRARED PROPER MOTION SURVEY USING MULTI-EPOCH TWO MICRON ALL-SKY SURVEY DATA*},
journal = {The Astrophysical Journal Supplement Series}
}

@ARTICLE{2002ApJ...564..466G,
       author = {{Geballe}, T.~R. and {Knapp}, G.~R. and {Leggett}, S.~K. and {Fan}, X. and {Golimowski}, D.~A. and {Anderson}, S. and {Brinkmann}, J. and {Csabai}, I. and {Gunn}, J.~E. and {Hawley}, S.~L. and et al.},
        title = "{Toward Spectral Classification of L and T Dwarfs: Infrared and Optical Spectroscopy and Analysis}",
      journal = {\apj},
         year = 2002,
        month = jan,
       volume = {564},
       number = {1},
        pages = {466-481},
          doi = {10.1086/324078},
archivePrefix = {arXiv},
       eprint = {astro-ph/0108443},
 primaryClass = {astro-ph},
       adsurl = {https://scixplorer.org/abs/2002ApJ...564..466G}
}

@ARTICLE{2001ApJ...556..872A,
       author = {{Ackerman}, Andrew S. and {Marley}, Mark S.},
        title = "{Precipitating Condensation Clouds in Substellar Atmospheres}",
      journal = {\apj},
         year = 2001,
        month = aug,
       volume = {556},
       number = {2},
        pages = {872-884},
          doi = {10.1086/321540},
archivePrefix = {arXiv},
       eprint = {astro-ph/0103423},
 primaryClass = {astro-ph},
       adsurl = {https://scixplorer.org/abs/2001ApJ...556..872A}
}

@ARTICLE{2002ApJ...571L.151B,
       author = {{Burgasser}, Adam J. and {Marley}, Mark S. and {Ackerman}, Andrew S. and {Saumon}, Didier and {Lodders}, Katharina and {Dahn}, Conard C. and {Harris}, Hugh C. and {Kirkpatrick}, J. Davy},
        title = "{Evidence of Cloud Disruption in the L/T Dwarf Transition}",
      journal = {\apjl},
         year = 2002,
        month = jun,
       volume = {571},
       number = {2},
        pages = {L151-L154},
          doi = {10.1086/341343},
archivePrefix = {arXiv},
       eprint = {astro-ph/0205051},
 primaryClass = {astro-ph},
       adsurl = {https://scixplorer.org/abs/2002ApJ...571L.151B}
}

@ARTICLE{2006ApJ...640.1063B,
       author = {{Burrows}, Adam and {Sudarsky}, David and {Hubeny}, Ivan},
        title = "{L and T Dwarf Models and the L to T Transition}",
      journal = {\apj},
         year = 2006,
        month = apr,
       volume = {640},
       number = {2},
        pages = {1063-1077},
          doi = {10.1086/500293},
archivePrefix = {arXiv},
       eprint = {astro-ph/0509066},
 primaryClass = {astro-ph},
       adsurl = {https://scixplorer.org/abs/2006ApJ...640.1063B}
}

@ARTICLE{2012ApJ...756..172M,
       author = {{Morley}, Caroline V. and {Fortney}, Jonathan J. and {Marley}, Mark S. and {Visscher}, Channon and {Saumon}, Didier and {Leggett}, S.~K.},
        title = "{Neglected Clouds in T and Y Dwarf Atmospheres}",
      journal = {\apj},
         year = 2012,
        month = sep,
       volume = {756},
       number = {2},
          eid = {172},
        pages = {172},
          doi = {10.1088/0004-637X/756/2/172},
archivePrefix = {arXiv},
       eprint = {1206.4313},
 primaryClass = {astro-ph.SR},
       adsurl = {https://scixplorer.org/abs/2012ApJ...756..172M}
}

@ARTICLE{2000ARA&A..38..337C,
       author = {{Chabrier}, Gilles and {Baraffe}, Isabelle},
        title = "{Theory of Low-Mass Stars and Substellar Objects}",
      journal = {\araa},
         year = 2000,
        month = jan,
       volume = {38},
        pages = {337-377},
          doi = {10.1146/annurev.astro.38.1.337},
archivePrefix = {arXiv},
       eprint = {astro-ph/0006383},
 primaryClass = {astro-ph},
       adsurl = {https://scixplorer.org/abs/2000ARA&A..38..337C}
}

@ARTICLE{2011ApJ...727...57S,
       author = {{Spiegel}, David S. and {Burrows}, Adam and {Milsom}, John A.},
        title = "{The Deuterium-burning Mass Limit for Brown Dwarfs and Giant Planets}",
      journal = {\apj},
         year = 2011,
        month = jan,
       volume = {727},
       number = {1},
          eid = {57},
        pages = {57},
          doi = {10.1088/0004-637X/727/1/57},
archivePrefix = {arXiv},
       eprint = {1008.5150},
 primaryClass = {astro-ph.EP},
       adsurl = {https://scixplorer.org/abs/2011ApJ...727...57S}
}

@ARTICLE{2016MNRAS.460.1270D,
       author = {{Dark Energy Survey Collaboration} and {Abbott}, T. and {Abdalla}, F.~B. and {Aleksi{\'c}}, J. and {Allam}, S. and {Amara}, A. and {Bacon}, D. and {Balbinot}, E. and {Banerji}, M. and {Bechtol}, K. and et al.},
        title = "{The Dark Energy Survey: more than dark energy - an overview}",
      journal = {\mnras},
         year = 2016,
        month = aug,
       volume = {460},
       number = {2},
        pages = {1270-1299},
          doi = {10.1093/mnras/stw641},
archivePrefix = {arXiv},
       eprint = {1601.00329},
 primaryClass = {astro-ph.CO},
       adsurl = {https://scixplorer.org/abs/2016MNRAS.460.1270D}
}

@ARTICLE{2023arXiv230612363H,
       author = {{Holwerda}, Benne and {Pirzkal}, Nor and {Burgasser}, Adam and {Hsu}, Chih-Chun},
        title = "{Detection and characterization of M-L-T-Y dwarfs belonging to the Milky Way Disks and Stellar Halo with the Roman Space Telescope}",
      journal = {arXiv e-prints},
         year = 2023,
        month = jun,
          eid = {arXiv:2306.12363},
        pages = {arXiv:2306.12363},
          doi = {10.48550/arXiv.2306.12363},
archivePrefix = {arXiv},
       eprint = {2306.12363},
 primaryClass = {astro-ph.GA},
       adsurl = {https://scixplorer.org/abs/2023arXiv230612363H}
}

@ARTICLE{2019arXiv190205569A,
       author = {{Akeson}, Rachel and {Armus}, Lee and {Bachelet}, Etienne and {Bailey}, Vanessa and {Bartusek}, Lisa and {Bellini}, Andrea and {Benford}, Dominic and {Bennett}, David and {Bhattacharya}, Aparna and {Bohlin}, Ralph and et al.},
        title = "{The Wide Field Infrared Survey Telescope: 100 Hubbles for the 2020s}",
      journal = {arXiv e-prints},
         year = 2019,
        month = feb,
          eid = {arXiv:1902.05569},
        pages = {arXiv:1902.05569},
          doi = {10.48550/arXiv.1902.05569},
archivePrefix = {arXiv},
       eprint = {1902.05569},
 primaryClass = {astro-ph.IM},
       adsurl = {https://scixplorer.org/abs/2019arXiv190205569A}
}

@ARTICLE{1999ApJ...522L..65B,
       author = {{Burgasser}, Adam J. and {Kirkpatrick}, J. Davy and {Brown}, Michael E. and {Reid}, I. Neill and {Gizis}, John E. and {Dahn}, Conard C. and {Monet}, David G. and {Beichman}, Charles A. and {Liebert}, James and {Cutri}, Roc M. and et al.},
        title = "{Discovery of Four Field Methane (T-Type) Dwarfs with the Two Micron All-Sky Survey}",
      journal = {\apjl},
         year = 1999,
        month = sep,
       volume = {522},
       number = {1},
        pages = {L65-L68},
          doi = {10.1086/312221},
archivePrefix = {arXiv},
       eprint = {astro-ph/9907019},
 primaryClass = {astro-ph},
       adsurl = {https://scixplorer.org/abs/1999ApJ...522L..65B}
}

@ARTICLE{2002AJ....123.3409H,
       author = {{Hawley}, Suzanne L. and {Covey}, Kevin R. and {Knapp}, Gillian R. and {Golimowski}, David A. and {Fan}, Xiaohui and {Anderson}, Scott F. and {Gunn}, James E. and {Harris}, Hugh C. and {Ivezi{\'c}}, {\v{Z}}eljko and {Long}, Gary M. and et al.},
        title = "{Characterization of M, L, and T Dwarfs in the Sloan Digital Sky Survey}",
      journal = {\aj},
         year = 2002,
        month = jun,
       volume = {123},
       number = {6},
        pages = {3409-3427},
          doi = {10.1086/340697},
archivePrefix = {arXiv},
       eprint = {astro-ph/0204065},
 primaryClass = {astro-ph},
       adsurl = {https://scixplorer.org/abs/2002AJ....123.3409H}
}

@ARTICLE{2002ApJ...564..421B,
       author = {{Burgasser}, Adam J. and {Kirkpatrick}, J. Davy and {Brown}, Michael E. and {Reid}, I. Neill and {Burrows}, Adam and {Liebert}, James and {Matthews}, Keith and {Gizis}, John E. and {Dahn}, Conard C. and {Monet}, David G. and et al.},
        title = "{The Spectra of T Dwarfs. I. Near-Infrared Data and Spectral Classification}",
      journal = {\apj},
         year = 2002,
        month = jan,
       volume = {564},
       number = {1},
        pages = {421-451},
          doi = {10.1086/324033},
archivePrefix = {arXiv},
       eprint = {astro-ph/0108452},
 primaryClass = {astro-ph},
       adsurl = {https://scixplorer.org/abs/2002ApJ...564..421B}
}

@ARTICLE{2002ApJ...564..452L,
       author = {{Leggett}, S.~K. and {Golimowski}, David A. and {Fan}, Xiaohui and {Geballe}, T.~R. and {Knapp}, G.~R. and {Brinkmann}, J. and {Csabai}, Istv{\'a}n and {Gunn}, James E. and {Hawley}, Suzanne L. and {Henry}, Todd J. and et al.},
        title = "{Infrared Photometry of Late-M, L, and T Dwarfs}",
      journal = {\apj},
         year = 2002,
        month = jan,
       volume = {564},
       number = {1},
        pages = {452-465},
          doi = {10.1086/324037},
archivePrefix = {arXiv},
       eprint = {astro-ph/0108435},
 primaryClass = {astro-ph},
       adsurl = {https://scixplorer.org/abs/2002ApJ...564..452L}
}

@INCOLLECTION{2006asup.book....1L,
       author = {{Lodders}, K. and {Fegley}, Jr., B.},
        title = "{Chemistry of Low Mass Substellar Objects}",
    booktitle = {Astrophysics Update 2. Springer Praxis Books},
         year = 2006,
       editor = {{Mason}, John W.},
        pages = {1-28},
          doi = {10.1007/3-540-30313-8_1},
       adsurl = {https://scixplorer.org/abs/2006asup.book....1L}
}

@ARTICLE{2006ApJ...637.1067B,
       author = {{Burgasser}, Adam J. and {Geballe}, T.~R. and {Leggett}, S.~K. and {Kirkpatrick}, J. Davy and {Golimowski}, David A.},
        title = "{A Unified Near-Infrared Spectral Classification Scheme for T Dwarfs}",
      journal = {\apj},
         year = 2006,
        month = feb,
       volume = {637},
       number = {2},
        pages = {1067-1093},
          doi = {10.1086/498563},
archivePrefix = {arXiv},
       eprint = {astro-ph/0510090},
 primaryClass = {astro-ph},
       adsurl = {https://scixplorer.org/abs/2006ApJ...637.1067B}
}

@INPROCEEDINGS{2005ASPC..347...29T,
       author = {{Taylor}, M.~B.},
        title = "{TOPCAT \& STIL: Starlink Table/VOTable Processing Software}",
    booktitle = {Astronomical Data Analysis Software and Systems XIV},
         year = 2005,
       editor = {{Shopbell}, P. and {Britton}, M. and {Ebert}, R.},
       series = {Astronomical Society of the Pacific Conference Series},
       volume = {347},
        month = dec,
        pages = {29},
       adsurl = {https://ui.adsabs.harvard.edu/abs/2005ASPC..347...29T}
}

@ARTICLE{2026AJ....171..341S,
       author = {{Schneider}, Adam C. and {Kuchner}, Marc J. and {Faherty}, Jacqueline K. and {Meisner}, Aaron M. and {Kirkpatrick}, J. Davy and {Burgasser}, Adam J. and {Bardalez Gagliuffi}, Daniella and {Bickle}, Thomas P. and {Caselden}, Dan and {Casewell}, Sarah L. and et al.},
        title = "{Three Thousand Motion-confirmed L and T Dwarf Candidates from the Backyard Worlds: Planet 9 Citizen Science Project}",
      journal = {\aj},
         year = 2026,
        month = jun,
       volume = {171},
       number = {6},
          eid = {341},
        pages = {341},
          doi = {10.3847/1538-3881/ae5b60},
archivePrefix = {arXiv},
       eprint = {2604.01323},
 primaryClass = {astro-ph.SR},
       adsurl = {https://ui.adsabs.harvard.edu/abs/2026AJ....171..341S}
}

@ARTICLE{2019MNRAS.489.5301C,
       author = {{Carnero Rosell}, A. and {Santiago}, B. and {dal Ponte}, M. and {Burningham}, B. and {da Costa}, L.~N. and {James}, D.~J. and {Marshall}, J.~L. and {McMahon}, R.~G. and {Bechtol}, K. and {De Paris}, L. and et al.},
        title = "{Brown dwarf census with the Dark Energy Survey year 3 data and the thin disc scale height of early L types}",
      journal = {\mnras},
         year = 2019,
        month = nov,
       volume = {489},
       number = {4},
        pages = {5301-5325},
          doi = {10.1093/mnras/stz2398},
archivePrefix = {arXiv},
       eprint = {1903.10806},
 primaryClass = {astro-ph.SR},
       adsurl = {https://ui.adsabs.harvard.edu/abs/2019MNRAS.489.5301C}
}

@ARTICLE{2023MNRAS.522.1951D,
       author = {{dal Ponte}, M. and {Santiago}, B. and {Carnero Rosell}, A. and {De Paris}, L. and {Pace}, A.~B. and {Bechtol}, K. and {Abbott}, T.~M.~C. and {Aguena}, M. and {Allam}, S. and {Alves}, O. and et al.},
        title = "{Ultracool dwarfs candidates based on 6 yr of the Dark Energy Survey data}",
      journal = {\mnras},
         year = 2023,
        month = jun,
       volume = {522},
       number = {2},
        pages = {1951-1967},
          doi = {10.1093/mnras/stad955},
archivePrefix = {arXiv},
       eprint = {2303.15156},
 primaryClass = {astro-ph.SR},
       adsurl = {https://ui.adsabs.harvard.edu/abs/2023MNRAS.522.1951D}
}

@ARTICLE{2026A&A...711A...5E,
       author = {{Euclid Collaboration} and {Tucci}, M. and {Paltani}, S. and {Hartley}, W.~G. and {Dubath}, F. and {Morisset}, N. and {Bolzonella}, M. and {Fotopoulou}, S. and {Tarsitano}, F. and {Saulder}, C. and et al.},
        title = "{Euclid Quick Data Release (Q1): V. Photometric redshifts and physical properties of galaxies through the PHZ processing function}",
      journal = {\aap},
         year = 2026,
        month = jun,
       volume = {711},
          eid = {A5},
        pages = {A5},
          doi = {10.1051/0004-6361/202554588},
archivePrefix = {arXiv},
       eprint = {2503.15306},
 primaryClass = {astro-ph.GA},
       adsurl = {https://scixplorer.org/abs/2026A&A...711A...5E}
}

@ARTICLE{2026arXiv261115877E,
       author = {{Euclid Collaboration} and {Nersesian}, A. and {Nightingale}, J.~W. and {Sluse}, D. and {Bolzonella}, M. and {Lines}, N.~E.~P. and {Holloway}, P. and {Schuldt}, S. and {Sonnenfeld}, A. and {Tortora}, C. and et al.},
        title = "{Euclid Data Release 1 (DR1). Euclid Lens Identification Pipeline and Scientific Exploration (ECLIPSE) D: Photometric redshifts and the first census of strong lenses in the galaxy evolution framework}",
      journal = {arXiv e-prints},
         year = 2026,
        month = nov,
          eid = {arXiv:2611.15877},
        pages = {arXiv:2611.15877},
          doi = {10.48550/arXiv.2611.15877},
archivePrefix = {arXiv},
       eprint = {2611.15877},
 primaryClass = {astro-ph.GA},
       adsurl = {https://scixplorer.org/abs/2026arXiv261115877E}
}

@ARTICLE{2026arXiv261116119E,
       author = {{Euclid Collaboration} and {Polenta}, G. and {Frailis}, M. and {Alavi}, A. and {Appleton}, P.~N. and {Awad}, P. and {Bonchi}, A. and {Bramante}, L. and {Calderone}, G. and {Cogato}, F. and et al.},
        title = "{Euclid Data Release 1 (DR1). Near-infrared processing and data products}",
      journal = {arXiv e-prints},
         year = 2026,
        month = nov,
          eid = {arXiv:2611.16119},
        pages = {arXiv:2611.16119},
          doi = {10.48550/arXiv.2611.16119},
archivePrefix = {arXiv},
       eprint = {2611.16119},
 primaryClass = {astro-ph.IM},
       adsurl = {https://scixplorer.org/abs/2026arXiv261116119E}
}

@INPROCEEDINGS{2006ASPC..351..666T,
       author = {{Taylor}, M.~B.},
        title = "{STILTS - A Package for Command-Line Processing of Tabular Data}",
    booktitle = {Astronomical Data Analysis Software and Systems XV},
         year = 2006,
       editor = {{Gabriel}, C. and {Arviset}, C. and {Ponz}, D. and {Enrique}, S.},
       series = {Astronomical Society of the Pacific Conference Series},
       volume = {351},
        month = jul,
        pages = {666},
       adsurl = {https://ui.adsabs.harvard.edu/abs/2006ASPC..351..666T}
}

@dataset{best_2025_15802304,
  author       = {Best, William M. J. and
                  Dupuy, Trent J. and
                  Liu, Michael C. and
                  Sanghi, Aniket and
                  Siverd, Robert J. and
                  Zhang, Zhoujian},
  title        = {The UltracoolSheet: Photometry, Astrometry,
                   Spectroscopy, and Multiplicity for 4000+ Ultracool
                   Dwarfs and Imaged Exoplanets
                  },
  month        = jul,
  year         = 2025,
  publisher    = {Zenodo},
  version      = {2.1.0},
  doi          = {10.5281/zenodo.15802304},
  url          = {https://doi.org/10.5281/zenodo.15802304},
}

@ARTICLE{carlos25,
       author = {{Dominguez-Tagle}, C. and {{\v{Z}}erjal}, M. and {Sedighi}, N. and {Mas-Buitrago}, P. and {Martin}, E.~L. and {Zhang}, J.-Y. and {Vitas}, N. and {B{\'e}jar}, V.~J.~S. and {Tsilia}, S. and {Mu{\~n}oz Torres}, S. and {Lodieu}, N. and {Barrado}, D. and {Solano}, E. and {Cruz}, P. and {Tata}, R. and {Phan-Bao}, N. and {Burgasser}, A.},
        title = "{Euclid Quick Data Release (Q1){\textemdash}Spectroscopic Search, Classification, and Analysis of Ultracool Dwarfs in the Deep Fields}",
      journal = {\apj},
         year = 2025,
        month = sep,
       volume = {991},
       number = {1},
          eid = {84},
        pages = {84},
          doi = {10.3847/1538-4357/adf72d},
archivePrefix = {arXiv},
       eprint = {2503.22442},
 primaryClass = {astro-ph.SR},
       adsurl = {https://ui.adsabs.harvard.edu/abs/2025ApJ...991...84D}
}

@ARTICLE{2022A&A...660A..38W,
       author = {{Wang}, You-Fen and {Luo}, A.-Li and {Chen}, Wen-Ping and {Jones}, Hugh R.~A. and {Du}, Bing and {Li}, Yin-Bi and {Zhang}, Shuo and {Bai}, Zhong-Rui and {Kong}, Xiao and {Guo}, Yan-Xin},
        title = "{Ultracool dwarfs identified using spectra in LAMOST DR7}",
      journal = {\aap},
         year = 2022,
        month = apr,
       volume = {660},
          eid = {A38},
        pages = {A38},
          doi = {10.1051/0004-6361/202142009},
archivePrefix = {arXiv},
       eprint = {2204.03358},
 primaryClass = {astro-ph.SR},
       adsurl = {https://ui.adsabs.harvard.edu/abs/2022A&A...660A..38W}
}

@ARTICLE{2004ApJS..155..191B,
       author = {{Burgasser}, Adam J.},
        title = "{T Dwarfs and the Substellar Mass Function. I. Monte Carlo Simulations}",
      journal = {\apjs},
         year = 2004,
        month = nov,
       volume = {155},
       number = {1},
        pages = {191-207},
          doi = {10.1086/424386},
archivePrefix = {arXiv},
       eprint = {astro-ph/0407624},
 primaryClass = {astro-ph},
       adsurl = {https://ui.adsabs.harvard.edu/abs/2004ApJS..155..191B}
}

@ARTICLE{2018ApJS..236...28T,
       author = {{Tinney}, C.~G. and {Kirkpatrick}, J. Davy and {Faherty}, Jacqueline K. and {Mace}, Gregory N. and {Cushing}, Mike and {Gelino}, Christopher R. and {Burgasser}, Adam J. and {Sheppard}, Scott S. and {Wright}, Edward L.},
        title = "{New Y and T Dwarfs from WISE Identified by Methane Imaging}",
      journal = {\apjs},
         year = 2018,
        month = jun,
       volume = {236},
       number = {2},
          eid = {28},
        pages = {28},
          doi = {10.3847/1538-4365/aabad3},
archivePrefix = {arXiv},
       eprint = {1804.00362},
 primaryClass = {astro-ph.SR},
       adsurl = {https://ui.adsabs.harvard.edu/abs/2018ApJS..236...28T}
}

@ARTICLE{2012ApJ...753..156K,
       author = {{Kirkpatrick}, J. Davy and {Gelino}, Christopher R. and {Cushing}, Michael C. and {Mace}, Gregory N. and {Griffith}, Roger L. and {Skrutskie}, Michael F. and {Marsh}, Kenneth A. and {Wright}, Edward L. and {Eisenhardt}, Peter R. and {McLean}, Ian S. and {Mainzer}, Amanda K. and {Burgasser}, Adam J. and {Tinney}, C.~G. and {Parker}, Stephen and {Salter}, Graeme},
        title = "{Further Defining Spectral Type ``Y'' and Exploring the Low-mass End of the Field Brown Dwarf Mass Function}",
      journal = {\apj},
         year = 2012,
        month = jul,
       volume = {753},
       number = {2},
          eid = {156},
        pages = {156},
          doi = {10.1088/0004-637X/753/2/156},
archivePrefix = {arXiv},
       eprint = {1205.2122},
 primaryClass = {astro-ph.SR},
       adsurl = {https://ui.adsabs.harvard.edu/abs/2012ApJ...753..156K}
}

@ARTICLE{2026AJ....171..108K,
       author = {{Kiwy}, Frank and {Kirkpatrick}, J. Davy and {Schneider}, Adam C. and {Meisner}, Aaron M. and {Faherty}, Jacqueline K. and {Kuchner}, Marc J. and {Bardalez Gagliuffi}, Daniella and {Casewell}, Sarah L. and {Bickle}, Thomas P. and {The Backyard Worlds: Planet 9 Collaboration}},
        title = "{A Search for Late-type Brown Dwarfs in the Euclid Quick Data Release 1}",
      journal = {\aj},
         year = 2026,
        month = feb,
       volume = {171},
       number = {2},
          eid = {108},
        pages = {108},
          doi = {10.3847/1538-3881/ae2fb7},
archivePrefix = {arXiv},
       eprint = {2512.17494},
 primaryClass = {astro-ph.SR},
       adsurl = {https://scixplorer.org/abs/2026AJ....171..108K}
}

@ARTICLE{2020ApJ...899..123M,
       author = {{Meisner}, Aaron M. and {Faherty}, Jacqueline K. and {Kirkpatrick}, J. Davy and {Schneider}, Adam C. and {Caselden}, Dan and {Gagn{\'e}}, Jonathan and {Kuchner}, Marc J. and {Burgasser}, Adam J. and {Casewell}, Sarah L. and {Debes}, John H. and {Artigau}, {\'E}tienne and {Bardalez Gagliuffi}, Daniella C. and {Logsdon}, Sarah E. and {Kiman}, Rocio and {Allers}, Katelyn and {Hsu}, Chih-chun and {Wisniewski}, John P. and {Allen}, Michaela B. and {Beaulieu}, Paul and {Colin}, Guillaume and {Durantini Luca}, Hugo A. and {Goodman}, Sam and {Gramaize}, L{\'e}opold and {Hamlet}, Leslie K. and {Hinckley}, Ken and {Kiwy}, Frank and {Martin}, David W. and {Pendrill}, William and {Rothermich}, Austin and {Sainio}, Arttu and {Sch{\"u}mann}, J{\"o}rg and {Andersen}, Nikolaj Stevnbak and {Tanner}, Christopher and {Thakur}, Vinod and {Th{\'e}venot}, Melina and {Walla}, Jim and {W{\k{e}}dracki}, Zbigniew and {Aganze}, Christian and {Gerasimov}, Roman and {Theissen}, Christopher and {Backyard Worlds: Planet 9 Collaboration}},
        title = "{Spitzer Follow-up of Extremely Cold Brown Dwarfs Discovered by the Backyard Worlds: Planet 9 Citizen Science Project}",
      journal = {\apj},
         year = 2020,
        month = aug,
       volume = {899},
       number = {2},
          eid = {123},
        pages = {123},
          doi = {10.3847/1538-4357/aba633},
archivePrefix = {arXiv},
       eprint = {2008.06396},
 primaryClass = {astro-ph.SR},
       adsurl = {https://ui.adsabs.harvard.edu/abs/2020ApJ...899..123M}
}

@ARTICLE{2026A&A...711A..37Z,
       author = {{{\v{Z}}erjal}, M. and {Dominguez-Tagle}, C. and {Vitas}, N. and {Sedighi}, N. and {Mart{\'\i}n}, E.~L. and {Zapatero Osorio}, M.~R. and {Olivares}, J. and {Mu{\~n}oz Torres}, S. and {Tsilia}, S. and {Zhang}, J.-Y. and {Barrado}, D. and {B{\'e}jar}, V.~J.~S. and {Bouy}, H. and {Burgasser}, A. and {Cruz}, P. and {Lodieu}, N. and {Mas Buitrago}, P. and {Phan-Bao}, N. and {Solano}, E. and {Tata}, R. and {Goldman}, B. and {Mohandasan}, A. and {Reyl{\'e}}, C. and {Smart}, R.~L. and {Aghanim}, N. and {Altieri}, B. and {Amara}, A. and {Andreon}, S. and {Auricchio}, N. and {Baccigalupi}, C. and {Baldi}, M. and {Balestra}, A. and {Bardelli}, S. and {Battaglia}, P. and {Biviano}, A. and {Bonchi}, A. and {Branchini}, E. and {Brescia}, M. and {Brinchmann}, J. and {Camera}, S. and {Ca{\~n}as-Herrera}, G. and {Capobianco}, V. and {Carbone}, C. and {Carretero}, J. and {Casas}, S. and {Castellano}, M. and {Castignani}, G. and {Cavuoti}, S. and {Chambers}, K.~C. and {Cimatti}, A. and {Colodro-Conde}, C. and {Congedo}, G. and {Conselice}, C.~J. and {Conversi}, L. and {Copin}, Y. and {Courbin}, F. and {Courtois}, H.~M. and {Cropper}, M. and {Cuby}, J.-G. and {Da Silva}, A. and {Degaudenzi}, H. and {De Lucia}, G. and {Dolding}, C. and {Dole}, H. and {Douspis}, M. and {Dubath}, F. and {Dupac}, X. and {Dusini}, S. and {Escoffier}, S. and {Farina}, M. and {Faustini}, F. and {Ferriol}, S. and {Fotopoulou}, S. and {Frailis}, M. and {Franceschi}, E. and {Galeotta}, S. and {George}, K. and {Gillis}, B. and {Giocoli}, C. and {G{\'o}mez-Alvarez}, P. and {Gracia-Carpio}, J. and {Granett}, B.~R. and {Grazian}, A. and {Grupp}, F. and {Haugan}, S.~V.~H. and {Hoar}, J. and {Holmes}, W. and {Hormuth}, F. and {Hornstrup}, A. and {Jahnke}, K. and {Jhabvala}, M. and {Keih{\"a}nen}, E. and {Kermiche}, S. and {Kiessling}, A. and {Kubik}, B. and {Kuijken}, K. and {K{\"u}mmel}, M. and {Kunz}, M. and {Kurki-Suonio}, H. and {Le Boulc'h}, Q. and {Le Brun}, A.~M.~C. and {Ligori}, S. and {Lilje}, P.~B. and {Lindholm}, V. and {Lloro}, I. and {Mainetti}, G. and {Maino}, D. and {Maiorano}, E. and {Mansutti}, O. and {Marggraf}, O. and {Martinelli}, M. and {Martinet}, N. and {Marulli}, F. and {Massey}, R. and {Medinaceli}, E. and {Mei}, S. and {Mellier}, Y. and {Meneghetti}, M. and {Merlin}, E. and {Meylan}, G. and {Mora}, A. and {Moresco}, M. and {Moscardini}, L. and {Nakajima}, R. and {Neissner}, C. and {Niemi}, S.-M. and {Padilla}, C. and {Paltani}, S. and {Pasian}, F. and {Pedersen}, K. and {Percival}, W.~J. and {Pettorino}, V. and {Pires}, S. and {Polenta}, G. and {Poncet}, M. and {Popa}, L.~A. and {Pozzetti}, L. and {Raison}, F. and {Rebolo}, R. and {Renzi}, A. and {Rhodes}, J. and {Riccio}, G. and {Romelli}, E. and {Roncarelli}, M. and {Saglia}, R. and {Sakr}, Z. and {Sapone}, D. and {Sartoris}, B. and {Schewtschenko}, J.~A. and {Schirmer}, M. and {Schneider}, P. and {Secroun}, A. and {Seidel}, G. and {Seiffert}, M. and {Serrano}, S. and {Simon}, P. and {Sirignano}, C. and {Sirri}, G. and {Stanco}, L. and {Steinwagner}, J. and {Tallada-Cresp{\'\i}}, P. and {Taylor}, A.~N. and {Tereno}, I. and {Toft}, S. and {Toledo-Moreo}, R. and {Torradeflot}, F. and {Tsyganov}, A. and {Tutusaus}, I. and {Valenziano}, L. and {Valiviita}, J. and {Vassallo}, T. and {Verdoes Kleijn}, G. and {Veropalumbo}, A. and {Wang}, Y. and {Weller}, J. and {Zacchei}, A. and {Zamorani}, G. and {Zerbi}, F.~M. and {Zucca}, E. and {Mart{\'\i}n-Fleitas}, J. and {Scottez}, V.},
        title = "{Euclid: Quick Data Release (Q1) ─ A photometric search for ultracool dwarfs in the Euclid Deep Fields}",
      journal = {\aap},
         year = 2026,
        month = jun,
       volume = {711},
          eid = {A37},
        pages = {A37},
          doi = {10.1051/0004-6361/202556980},
archivePrefix = {arXiv},
       eprint = {2503.22497},
 primaryClass = {astro-ph.SR},
       adsurl = {https://ui.adsabs.harvard.edu/abs/2026A&A...711A..37Z}
}

@ARTICLE{2011AnApS...5.1657B,
       author = {{Bovy}, Jo and {Hogg}, David W. and {Roweis}, Sam T.},
        title = "{Extreme deconvolution: Inferring complete distribution functions from noisy, heterogeneous and incomplete observations}",
      journal = {Annals of Applied Statistics},
         year = 2011,
        month = jun,
       volume = {5},
       number = {2},
        pages = {1657-1677},
          doi = {10.1214/10-AOAS439},
archivePrefix = {arXiv},
       eprint = {0905.2979},
 primaryClass = {stat.ME},
       adsurl = {https://ui.adsabs.harvard.edu/abs/2011AnApS...5.1657B}
}

@ARTICLE{2026A&A...713A.245M,
       author = {{Mohandasan}, A. and {Smart}, R.~L. and {Reyl{\'e}}, C. and {Le Brun}, V. and {P{\'e}rez-Garrido}, A. and {Ba{\~n}ados}, E. and {Jones}, H.~R.~A. and {Dupuy}, T. and {Goldman}, B. and {Casewell}, S.~L. and {Zapatero Osorio}, M.~R. and {Rejkuba}, M. and {Mart{\'\i}n}, E.~L. and {Mu{\~n}oz Torres}, S. and {Dom{\'\i}nguez-Tagle}, C. and {{\v{Z}}erjal}, M. and {Hu{\'e}lamo}, N. and {Lodieu}, N. and {Cruz}, P. and {Majidi}, F.~Z. and {Rebolo}, R. and {Phillips}, M.~W. and {Zhang}, J.-Y. and {Aghanim}, N. and {Altieri}, B. and {Amara}, A. and {Andreon}, S. and {Auricchio}, N. and {Baccigalupi}, C. and {Baldi}, M. and {Balestra}, A. and {Bardelli}, S. and {Battaglia}, P. and {Biviano}, A. and {Bonchi}, A. and {Branchini}, E. and {Brescia}, M. and {Brinchmann}, J. and {Camera}, S. and {Ca{\~n}as-Herrera}, G. and {Capobianco}, V. and {Carbone}, C. and {Carretero}, J. and {Casas}, S. and {Castellano}, M. and {Castignani}, G. and {Cavuoti}, S. and {Chambers}, K.~C. and {Cimatti}, A. and {Colodro-Conde}, C. and {Congedo}, G. and {Conselice}, C.~J. and {Conversi}, L. and {Copin}, Y. and {Costille}, A. and {Courbin}, F. and {Courtois}, H.~M. and {Cropper}, M. and {Da Silva}, A. and {Degaudenzi}, H. and {De Lucia}, G. and {Dole}, H. and {Douspis}, M. and {Dubath}, F. and {Dupac}, X. and {Dusini}, S. and {Escoffier}, S. and {Farina}, M. and {Faustini}, F. and {Ferriol}, S. and {Fotopoulou}, S. and {Frailis}, M. and {Franceschi}, E. and {Galeotta}, S. and {George}, K. and {Gillard}, W. and {Gillis}, B. and {Giocoli}, C. and {Gracia-Carpio}, J. and {Granett}, B.~R. and {Grazian}, A. and {Grupp}, F. and {Haugan}, S.~V.~H. and {Hoar}, J. and {Holmes}, W. and {Hook}, I.~M. and {Hormuth}, F. and {Hornstrup}, A. and {Jahnke}, K. and {Jhabvala}, M. and {Keih{\"a}nen}, E. and {Kermiche}, S. and {Kiessling}, A. and {Kubik}, B. and {Kuijken}, K. and {K{\"u}mmel}, M. and {Kunz}, M. and {Kurki-Suonio}, H. and {Le Boulc'h}, Q. and {Le Brun}, A.~M.~C. and {Le Mignant}, D. and {Ligori}, S. and {Lilje}, P.~B. and {Lindholm}, V. and {Lloro}, I. and {Mainetti}, G. and {Maino}, D. and {Maiorano}, E. and {Mansutti}, O. and {Marcin}, S. and {Marggraf}, O. and {Martinelli}, M. and {Martinet}, N. and {Marulli}, F. and {Massey}, R. and {Medinaceli}, E. and {Mei}, S. and {Mellier}, Y. and {Meneghetti}, M. and {Merlin}, E. and {Meylan}, G. and {Mora}, A. and {Moresco}, M. and {Moscardini}, L. and {Nakajima}, R. and {Neissner}, C. and {Niemi}, S.-M. and {Padilla}, C. and {Paltani}, S. and {Pasian}, F. and {Pedersen}, K. and {Percival}, W.~J. and {Pettorino}, V. and {Pires}, S. and {Polenta}, G. and {Poncet}, M. and {Popa}, L.~A. and {Pozzetti}, L. and {Raison}, F. and {Renzi}, A. and {Rhodes}, J. and {Riccio}, G. and {Romelli}, E. and {Roncarelli}, M. and {Saglia}, R. and {Sakr}, Z. and {Sapone}, D. and {Sartoris}, B. and {Schewtschenko}, J.~A. and {Schirmer}, M. and {Schneider}, P. and {Schrabback}, T. and {Secroun}, A. and {Seidel}, G. and {Serrano}, S. and {Simon}, P. and {Sirignano}, C. and {Sirri}, G. and {Stanco}, L. and {Steinwagner}, J. and {Surace}, C. and {Tallada-Cresp{\'\i}}, P. and {Taylor}, A.~N. and {Tereno}, I. and {Toledo-Moreo}, R. and {Torradeflot}, F. and {Tsyganov}, A. and {Tutusaus}, I. and {Valenziano}, L. and {Valiviita}, J. and {Vassallo}, T. and {Kleijn}, G. Verdoes and {Veropalumbo}, A. and {Vibert}, D. and {Wang}, Y. and {Weller}, J. and {Zacchei}, A. and {Zamorani}, G. and {Zerbi}, F.~M. and {Zucca}, E. and {Mart{\'\i}n-Fleitas}, J. and {Scottez}, V.},
        title = "{Euclid: Quick Data Release (Q1) - Ultracool dwarfs in the Euclid Deep Fields}",
      journal = {\aap},
         year = 2026,
        month = sep,
       volume = {713},
          eid = {A245},
        pages = {A245},
          doi = {10.1051/0004-6361/202660157},
       adsurl = {https://ui.adsabs.harvard.edu/abs/2026A&A...713A.245M}
}

@ARTICLE{2021MNRAS.501..281S,
       author = {{Solano}, E. and {G{\'a}lvez-Ortiz}, M.~C. and {Mart{\'\i}n}, E.~L. and {G{\'o}mez Mu{\~n}oz}, I.~M. and {Rodrigo}, C. and {Burgasser}, A.~J. and {Lodieu}, N. and {B{\'e}jar}, V.~J.~S. and {Hu{\'e}lamo}, N. and {Morales-Calder{\'o}n}, M. and {Bouy}, H.},
        title = "{Ultracool dwarfs in deep extragalactic surveys using the virtual observatory: ALHAMBRA and COSMOS}",
      journal = {\mnras},
         year = 2021,
        month = jan,
       volume = {501},
       number = {1},
        pages = {281-290},
          doi = {10.1093/mnras/staa3423},
archivePrefix = {arXiv},
       eprint = {2010.16392},
 primaryClass = {astro-ph.SR},
       adsurl = {https://ui.adsabs.harvard.edu/abs/2021MNRAS.501..281S}
}

@ARTICLE{2006AJ....131.1163S,
       author = {{Skrutskie}, M.~F. and {Cutri}, R.~M. and {Stiening}, R. and {Weinberg}, M.~D. and {Schneider}, S. and {Carpenter}, J.~M. and {Beichman}, C. and {Capps}, R. and {Chester}, T. and {Elias}, J. and {Huchra}, J. and {Liebert}, J. and {Lonsdale}, C. and {Monet}, D.~G. and {Price}, S. and {Seitzer}, P. and {Jarrett}, T. and {Kirkpatrick}, J.~D. and {Gizis}, J.~E. and {Howard}, E. and {Evans}, T. and {Fowler}, J. and {Fullmer}, L. and {Hurt}, R. and {Light}, R. and {Kopan}, E.~L. and {Marsh}, K.~A. and {McCallon}, H.~L. and {Tam}, R. and {Van Dyk}, S. and {Wheelock}, S.},
        title = "{The Two Micron All Sky Survey (2MASS)}",
      journal = {\aj},
         year = 2006,
        month = feb,
       volume = {131},
       number = {2},
        pages = {1163-1183},
          doi = {10.1086/498708},
       adsurl = {https://ui.adsabs.harvard.edu/abs/2006AJ....131.1163S}
}

@ARTICLE{2020Phillips,
       author = {{Phillips}, M.~W. and {Tremblin}, P. and {Baraffe}, I. and {Chabrier}, G. and {Allard}, N.~F. and {Spiegelman}, F. and {Goyal}, J.~M. and {Drummond}, B. and {H{\'e}brard}, E.},
        title = "{A new set of atmosphere and evolution models for cool T-Y brown dwarfs and giant exoplanets}",
      journal = {\aap},
         year = 2020,
        month = may,
       volume = {637},
          eid = {A38},
        pages = {A38},
          doi = {10.1051/0004-6361/201937381},
archivePrefix = {arXiv},
       eprint = {2003.13717},
 primaryClass = {astro-ph.SR},
       adsurl = {https://ui.adsabs.harvard.edu/abs/2020A&A...637A..38P}
}

@ARTICLE{2014A&A...571A..11P,
       author = {{Planck Collaboration} and {Abergel}, A. and {Ade}, P.~A.~R. and {Aghanim}, N. and {Alves}, M.~I.~R. and {Aniano}, G. and {Armitage-Caplan}, C. and {Arnaud}, M. and {Ashdown}, M. and {Atrio-Barandela}, F. and {Aumont}, J. and {Baccigalupi}, C. and {Banday}, A.~J. and {Barreiro}, R.~B. and {Bartlett}, J.~G. and {Battaner}, E. and {Benabed}, K. and {Beno{\^\i}t}, A. and {Benoit-L{\'e}vy}, A. and {Bernard}, J. -P. and {Bersanelli}, M. and {Bielewicz}, P. and {Bobin}, J. and {Bock}, J.~J. and {Bonaldi}, A. and {Bond}, J.~R. and {Borrill}, J. and {Bouchet}, F.~R. and {Boulanger}, F. and {Bridges}, M. and {Bucher}, M. and {Burigana}, C. and {Butler}, R.~C. and {Cardoso}, J. -F. and {Catalano}, A. and {Chamballu}, A. and {Chary}, R. -R. and {Chiang}, H.~C. and {Chiang}, L. -Y. and {Christensen}, P.~R. and {Church}, S. and {Clemens}, M. and {Clements}, D.~L. and {Colombi}, S. and {Colombo}, L.~P.~L. and {Combet}, C. and {Couchot}, F. and {Coulais}, A. and {Crill}, B.~P. and {Curto}, A. and {Cuttaia}, F. and {Danese}, L. and {Davies}, R.~D. and {Davis}, R.~J. and {de Bernardis}, P. and {de Rosa}, A. and {de Zotti}, G. and {Delabrouille}, J. and {Delouis}, J. -M. and {D{\'e}sert}, F. -X. and {Dickinson}, C. and {Diego}, J.~M. and {Dole}, H. and {Donzelli}, S. and {Dor{\'e}}, O. and {Douspis}, M. and {Draine}, B.~T. and {Dupac}, X. and {Efstathiou}, G. and {En{\ss}lin}, T.~A. and {Eriksen}, H.~K. and {Falgarone}, E. and {Finelli}, F. and {Forni}, O. and {Frailis}, M. and {Fraisse}, A.~A. and {Franceschi}, E. and {Galeotta}, S. and {Ganga}, K. and {Ghosh}, T. and {Giard}, M. and {Giardino}, G. and {Giraud-H{\'e}raud}, Y. and {Gonz{\'a}lez-Nuevo}, J. and {G{\'o}rski}, K.~M. and {Gratton}, S. and {Gregorio}, A. and {Grenier}, I.~A. and {Gruppuso}, A. and {Guillet}, V. and {Hansen}, F.~K. and {Hanson}, D. and {Harrison}, D.~L. and {Helou}, G. and {Henrot-Versill{\'e}}, S. and {Hern{\'a}ndez-Monteagudo}, C. and {Herranz}, D. and {Hildebrandt}, S.~R. and {Hivon}, E. and {Hobson}, M. and {Holmes}, W.~A. and {Hornstrup}, A. and {Hovest}, W. and {Huffenberger}, K.~M. and {Jaffe}, A.~H. and {Jaffe}, T.~R. and {Jewell}, J. and {Joncas}, G. and {Jones}, W.~C. and {Juvela}, M. and {Keih{\"a}nen}, E. and {Keskitalo}, R. and {Kisner}, T.~S. and {Knoche}, J. and {Knox}, L. and {Kunz}, M. and {Kurki-Suonio}, H. and {Lagache}, G. and {L{\"a}hteenm{\"a}ki}, A. and {Lamarre}, J. -M. and {Lasenby}, A. and {Laureijs}, R.~J. and {Lawrence}, C.~R. and {Leonardi}, R. and {Le{\'o}n-Tavares}, J. and {Lesgourgues}, J. and {Levrier}, F. and {Liguori}, M. and {Lilje}, P.~B. and {Linden-V{\o}rnle}, M. and {L{\'o}pez-Caniego}, M. and {Lubin}, P.~M. and {Mac{\'\i}as-P{\'e}rez}, J.~F. and {Maffei}, B. and {Maino}, D. and {Mandolesi}, N. and {Maris}, M. and {Marshall}, D.~J. and {Martin}, P.~G. and {Mart{\'\i}nez-Gonz{\'a}lez}, E. and {Masi}, S. and {Massardi}, M. and {Matarrese}, S. and {Matthai}, F. and {Mazzotta}, P. and {McGehee}, P. and {Melchiorri}, A. and {Mendes}, L. and {Mennella}, A. and {Migliaccio}, M. and {Mitra}, S. and {Miville-Desch{\^e}nes}, M. -A. and {Moneti}, A. and {Montier}, L. and {Morgante}, G. and {Mortlock}, D. and {Munshi}, D. and {Murphy}, J.~A. and {Naselsky}, P. and {Nati}, F. and {Natoli}, P. and {Netterfield}, C.~B. and {N{\o}rgaard-Nielsen}, H.~U. and {Noviello}, F. and {Novikov}, D. and {Novikov}, I. and {Osborne}, S. and {Oxborrow}, C.~A. and {Paci}, F. and {Pagano}, L. and {Pajot}, F. and {Paladini}, R. and {Paoletti}, D. and {Pasian}, F. and {Patanchon}, G. and {Perdereau}, O. and {Perotto}, L. and {Perrotta}, F. and {Piacentini}, F. and {Piat}, M. and {Pierpaoli}, E. and {Pietrobon}, D. and {Plaszczynski}, S. and {Pointecouteau}, E. and {Polenta}, G. and {Ponthieu}, N. and {Popa}, L. and {Poutanen}, T. and {Pratt}, G.~W. and {Pr{\'e}zeau}, G. and {Prunet}, S. and {Puget}, J. -L. and {Rachen}, J.~P. and {Reach}, W.~T. and {Rebolo}, R. and {Reinecke}, M. and {Remazeilles}, M. and {Renault}, C. and {Ricciardi}, S. and {Riller}, T.},
        title = "{Planck 2013 results. XI. All-sky model of thermal dust emission}",
      journal = {\aap},
         year = 2014,
        month = nov,
       volume = {571},
          eid = {A11},
        pages = {A11},
          doi = {10.1051/0004-6361/201323195},
archivePrefix = {arXiv},
       eprint = {1312.1300},
 primaryClass = {astro-ph.GA},
       adsurl = {https://ui.adsabs.harvard.edu/abs/2014A&A...571A..11P}
}

@ARTICLE{2021ApJ...920...85M,
       author = {{Marley}, Mark S. and {Saumon}, Didier and {Visscher}, Channon and {Lupu}, Roxana and {Freedman}, Richard and {Morley}, Caroline and {Fortney}, Jonathan J. and {Seay}, Christopher and {Smith}, Adam J.~R.~W. and {Teal}, D.~J. and {Wang}, Ruoyan},
        title = "{The Sonora Brown Dwarf Atmosphere and Evolution Models. I. Model Description and Application to Cloudless Atmospheres in Rainout Chemical Equilibrium}",
      journal = {\apj},
         year = 2021,
        month = oct,
       volume = {920},
       number = {2},
          eid = {85},
        pages = {85},
          doi = {10.3847/1538-4357/ac141d},
archivePrefix = {arXiv},
       eprint = {2107.07434},
 primaryClass = {astro-ph.SR},
       adsurl = {https://ui.adsabs.harvard.edu/abs/2021ApJ...920...85M}
}

@ARTICLE{2019MNRAS.485.4423S,
       author = {{Smart}, R.~L. and {Marocco}, F. and {Sarro}, L.~M. and {Barrado}, D. and {Beam{\'\i}n}, J.~C. and {Caballero}, J.~A. and {Jones}, H.~R.~A.},
        title = "{The Gaia ultracool dwarf sample - II. Structure at the end of the main sequence}",
      journal = {\mnras},
         year = 2019,
        month = may,
       volume = {485},
       number = {3},
        pages = {4423-4440},
          doi = {10.1093/mnras/stz678},
archivePrefix = {arXiv},
       eprint = {1902.07571},
 primaryClass = {astro-ph.SR},
       adsurl = {https://ui.adsabs.harvard.edu/abs/2019MNRAS.485.4423S}
}

@ARTICLE{1999ApJ...519..802K,
       author = {{Kirkpatrick}, J. Davy and {Reid}, I. Neill and {Liebert}, James and {Cutri}, Roc M. and {Nelson}, Brant and {Beichman}, Charles A. and {Dahn}, Conard C. and {Monet}, David G. and {Gizis}, John E. and {Skrutskie}, Michael F.},
        title = "{Dwarfs Cooler than ``M``: The Definition of Spectral Type ``L'' Using Discoveries from the 2 Micron All-Sky Survey (2MASS)}",
      journal = {\apj},
         year = 1999,
        month = jul,
       volume = {519},
       number = {2},
        pages = {802-833},
          doi = {10.1086/307414},
       adsurl = {https://ui.adsabs.harvard.edu/abs/1999ApJ...519..802K}
}

@ARTICLE{proceedings,
       author = {{{\v Z}erjal}, M. and others},
        title = "{Proceedings...}",
        year = 2026,
}

@INCOLLECTION{2024sdm..book....1N,
       author = {{Navarro}, Vicente and {del Rio}, Sara and {Angel Diego}, Miguel and {Lopez-Caniego}, Marcos and {Marinic}, Filip and {Kruk}, Sandor and {Reerink}, Jan and {Arviset}, Christophe},
        title = "{ESA Datalabs: Digital Innovation in Space Science}",
    booktitle = {Space Data Management. Studies in Big Data},
         year = 2024,
       volume = {141},
        pages = {1-13},
          doi = {10.1007/978-981-97-0041-7_1},
       adsurl = {https://ui.adsabs.harvard.edu/abs/2024sdm..book....1N}
}

@ARTICLE{2021ApJS..255...20A,
       author = {{Abbott}, T.~M.~C. and {Adam{\'o}w}, M. and {Aguena}, M. and {Allam}, S. and {Amon}, A. and {Annis}, J. and {Avila}, S. and {Bacon}, D. and {Banerji}, M. and {Bechtol}, K. and {Becker}, M.~R. and {Bernstein}, G.~M. and {Bertin}, E. and {Bhargava}, S. and {Bridle}, S.~L. and {Brooks}, D. and {Burke}, D.~L. and {Carnero Rosell}, A. and {Carrasco Kind}, M. and {Carretero}, J. and {Castander}, F.~J. and {Cawthon}, R. and {Chang}, C. and {Choi}, A. and {Conselice}, C. and {Costanzi}, M. and {Crocce}, M. and {da Costa}, L.~N. and {Davis}, T.~M. and {De Vicente}, J. and {DeRose}, J. and {Desai}, S. and {Diehl}, H.~T. and {Dietrich}, J.~P. and {Drlica-Wagner}, A. and {Eckert}, K. and {Elvin-Poole}, J. and {Everett}, S. and {Evrard}, A.~E. and {Ferrero}, I. and {Fert{\'e}}, A. and {Flaugher}, B. and {Fosalba}, P. and {Friedel}, D. and {Frieman}, J. and {Garc{\'\i}a-Bellido}, J. and {Gaztanaga}, E. and {Gelman}, L. and {Gerdes}, D.~W. and {Giannantonio}, T. and {Gill}, M.~S.~S. and {Gruen}, D. and {Gruendl}, R.~A. and {Gschwend}, J. and {Gutierrez}, G. and {Hartley}, W.~G. and {Hinton}, S.~R. and {Hollowood}, D.~L. and {Honscheid}, K. and {Huterer}, D. and {James}, D.~J. and {Jeltema}, T. and {Johnson}, M.~D. and {Kent}, S. and {Kron}, R. and {Kuehn}, K. and {Kuropatkin}, N. and {Lahav}, O. and {Li}, T.~S. and {Lidman}, C. and {Lin}, H. and {MacCrann}, N. and {Maia}, M.~A.~G. and {Manning}, T.~A. and {Maloney}, J.~D. and {March}, M. and {Marshall}, J.~L. and {Martini}, P. and {Melchior}, P. and {Menanteau}, F. and {Miquel}, R. and {Morgan}, R. and {Myles}, J. and {Neilsen}, E. and {Ogando}, R.~L.~C. and {Palmese}, A. and {Paz-Chinch{\'o}n}, F. and {Petravick}, D. and {Pieres}, A. and {Plazas}, A.~A. and {Pond}, C. and {Rodriguez-Monroy}, M. and {Romer}, A.~K. and {Roodman}, A. and {Rykoff}, E.~S. and {Sako}, M. and {Sanchez}, E. and {Santiago}, B. and {Scarpine}, V. and {Serrano}, S. and {Sevilla-Noarbe}, I. and {Smith}, J. Allyn and {Smith}, M. and {Soares-Santos}, M. and {Suchyta}, E. and {Swanson}, M.~E.~C. and {Tarle}, G. and {Thomas}, D. and {To}, C. and {Tremblay}, P.~E. and {Troxel}, M.~A. and {Tucker}, D.~L. and {Turner}, D.~J. and {Varga}, T.~N. and {Walker}, A.~R. and {Wechsler}, R.~H. and {Weller}, J. and {Wester}, W. and {Wilkinson}, R.~D. and {Yanny}, B. and {Zhang}, Y. and {Nikutta}, R. and {Fitzpatrick}, M. and {Jacques}, A. and {Scott}, A. and {Olsen}, K. and {Huang}, L. and {Herrera}, D. and {Juneau}, S. and {Nidever}, D. and {Weaver}, B.~A. and {Adean}, C. and {Correia}, V. and {de Freitas}, M. and {Freitas}, F.~N. and {Singulani}, C. and {Vila-Verde}, G. and {Linea Science Server}},
        title = "{The Dark Energy Survey Data Release 2}",
      journal = {\apjs},
         year = 2021,
        month = aug,
       volume = {255},
       number = {2},
          eid = {20},
        pages = {20},
          doi = {10.3847/1538-4365/ac00b3},
archivePrefix = {arXiv},
       eprint = {2101.05765},
 primaryClass = {astro-ph.IM},
       adsurl = {https://ui.adsabs.harvard.edu/abs/2021ApJS..255...20A}
}

@ARTICLE{2026ApJ..1004..214H,
       author = {{Honaker}, Easton J. and {Gizis}, John E. and {Aganze}, Christian and {Chaini}, Siddharth and {Bianco}, Federica B. and {{\v{Z}}erjal}, Maru{\v{s}}a and {Mart{\'\i}n}, Eduardo L. and {Clarke}, Riley W. and {Southwick}, Ashton and {Petrie}, Harrison and et al.},
        title = "{Searching for Ultracool Dwarfs in Early LSST Data Products}",
      journal = {\apj},
         year = 2026,
        month = jun,
       volume = {1004},
       number = {2},
          eid = {214},
        pages = {214},
          doi = {10.3847/1538-4357/ae6ce9},
archivePrefix = {arXiv},
       eprint = {2604.08387},
 primaryClass = {astro-ph.SR},
       adsurl = {https://scixplorer.org/abs/2026ApJ..1004..214H}
}

@ARTICLE{2017AJ....153..196S,
       author = {{Schneider}, Adam C. and {Windsor}, James and {Cushing}, Michael C. and {Kirkpatrick}, J. Davy and {Shkolnik}, Evgenya L.},
        title = "{A 2MASS/AllWISE Search for Extremely Red L Dwarfs: The Discovery of Several Likely L Type Members of {\ensuremath{\beta}} Pic, AB Dor, Tuc-Hor, Argus, and the Hyades}",
      journal = {\aj},
         year = 2017,
        month = apr,
       volume = {153},
       number = {4},
          eid = {196},
        pages = {196},
          doi = {10.3847/1538-3881/aa6624},
archivePrefix = {arXiv},
       eprint = {1703.03774},
 primaryClass = {astro-ph.SR},
       adsurl = {https://scixplorer.org/abs/2017AJ....153..196S}
}

@ARTICLE{2024RNAAS...8..137S,
       author = {{Sanghi}, Aniket and {Liu}, Michael C. and {Dupuy}, Trent J. and {Best}, William M. and {Siverd}, Robert J. and {Zhang}, Zhoujian},
        title = "{Ultracool Dwarf Absolute Magnitude Versus Spectral Type Relations for Euclid and Roman Near-infrared Filters}",
      journal = {Research Notes of the American Astronomical Society},
         year = 2024,
        month = may,
       volume = {8},
       number = {5},
          eid = {137},
        pages = {137},
          doi = {10.3847/2515-5172/ad4cec},
archivePrefix = {arXiv},
       eprint = {2405.11160},
 primaryClass = {astro-ph.SR},
       adsurl = {https://scixplorer.org/abs/2024RNAAS...8..137S}
}

@ARTICLE{2024ApJS..271...55K,
       author = {{Kirkpatrick}, J. Davy and {Marocco}, Federico and {Gelino}, Christopher R. and {Raghu}, Yadukrishna and {Faherty}, Jacqueline K. and {Bardalez Gagliuffi}, Daniella C. and {Schurr}, Steven D. and {Apps}, Kevin and {Schneider}, Adam C. and {Meisner}, Aaron M. and {Kuchner}, Marc J. and {Caselden}, Dan and {Smart}, R.~L. and {Casewell}, S.~L. and {Raddi}, Roberto and {Kesseli}, Aurora and {Stevnbak Andersen}, Nikolaj and {Antonini}, Edoardo and {Beaulieu}, Paul and {Bickle}, Thomas P. and {Bilsing}, Martin and {Chieng}, Raymond and {Colin}, Guillaume and {Deen}, Sam and {Dereveanco}, Alexandru and {Doll}, Katharina and {Durantini Luca}, Hugo A. and {Frazer}, Anya and {Gantier}, Jean Marc and {Gramaize}, L{\'e}opold and {Grant}, Kristin and {Hamlet}, Leslie K. and {Higashimura}, Hiro and {Hyogo}, Michiharu and {Ja{\l}owiczor}, Peter A. and {Jonkeren}, Alexander and {Kabatnik}, Martin and {Kiwy}, Frank and {Martin}, David W. and {Michaels}, Marianne N. and {Pendrill}, William and {Pessanha Machado}, Celso and {Pumphrey}, Benjamin and {Rothermich}, Austin and {Russwurm}, Rebekah and {Sainio}, Arttu and {Sanchez}, John and {Sapelkin-Tambling}, Fyodor Theo and {Sch{\"u}mann}, J{\"o}rg and {Selg-Mann}, Karl and {Singh}, Harshdeep and {Stenner}, Andres and {Sun}, Guoyou and {Tanner}, Christopher and {Th{\'e}venot}, Melina and {Ventura}, Maurizio and {Voloshin}, Nikita V. and {Walla}, Jim and {W{\k{e}}dracki}, Zbigniew and {Adorno}, Jose I. and {Aganze}, Christian and {Allers}, Katelyn N. and {Brooks}, Hunter and {Burgasser}, Adam J. and {Calamari}, Emily and {Connor}, Thomas and {Costa}, Edgardo and {Eisenhardt}, Peter R. and {Gagn{\'e}}, Jonathan and {Gerasimov}, Roman and {Gonzales}, Eileen C. and {Hsu}, Chih-Chun and {Kiman}, Rocio and {Li}, Guodong and {Low}, Ryan and {Mamajek}, Eric and {Pantoja}, Blake M. and {Popinchalk}, Mark and {Rees}, Jon M. and {Stern}, Daniel and {Su{\'a}rez}, Genaro and {Theissen}, Christopher and {Tsai}, Chao-Wei and {Vos}, Johanna M. and {Zurek}, David and {The Backyard Worlds: Planet 9 Collaboration}},
        title = "{The Initial Mass Function Based on the Full-sky 20 pc Census of {\ensuremath{\sim}}3600 Stars and Brown Dwarfs}",
      journal = {\apjs},
         year = 2024,
        month = apr,
       volume = {271},
       number = {2},
          eid = {55},
        pages = {55},
          doi = {10.3847/1538-4365/ad24e2},
archivePrefix = {arXiv},
       eprint = {2312.03639},
 primaryClass = {astro-ph.SR},
       adsurl = {https://ui.adsabs.harvard.edu/abs/2024ApJS..271...55K}
}

@ARTICLE{2018A&A...619L...8R,
       author = {{Reyl{\'e}}, C.},
        title = "{New ultra-cool and brown dwarf candidates in Gaia DR2}",
      journal = {\aap},
         year = 2018,
        month = nov,
       volume = {619},
          eid = {L8},
        pages = {L8},
          doi = {10.1051/0004-6361/201834082},
archivePrefix = {arXiv},
       eprint = {1809.08244},
 primaryClass = {astro-ph.SR},
       adsurl = {https://ui.adsabs.harvard.edu/abs/2018A&A...619L...8R}
}

@ARTICLE{2010MNRAS.406.1885B,
       author = {{Burningham}, Ben and {Pinfield}, D.~J. and {Lucas}, P.~W. and {Leggett}, S.~K. and {Deacon}, N.~R. and {Tamura}, M. and {Tinney}, C.~G. and {Lodieu}, N. and {Zhang}, Z.~H. and {Huelamo}, N. and et al.},
        title = "{47 new T dwarfs from the UKIDSS Large Area Survey}",
      journal = {\mnras},
         year = 2010,
        month = aug,
       volume = {406},
       number = {3},
        pages = {1885-1906},
          doi = {10.1111/j.1365-2966.2010.16800.x},
archivePrefix = {arXiv},
       eprint = {1004.1912},
 primaryClass = {astro-ph.GA},
       adsurl = {https://scixplorer.org/abs/2010MNRAS.406.1885B}
}

@ARTICLE{2013MNRAS.433..457B,
       author = {{Burningham}, Ben and {Cardoso}, C.~V. and {Smith}, L. and {Leggett}, S.~K. and {Smart}, R.~L. and {Mann}, A.~W. and {Dhital}, S. and {Lucas}, P.~W. and {Tinney}, C.~G. and {Pinfield}, D.~J. and et al.},
        title = "{76 T dwarfs from the UKIDSS LAS: benchmarks, kinematics and an updated space density}",
      journal = {\mnras},
         year = 2013,
        month = jul,
       volume = {433},
       number = {1},
        pages = {457-497},
          doi = {10.1093/mnras/stt740},
archivePrefix = {arXiv},
       eprint = {1304.7246},
 primaryClass = {astro-ph.SR},
       adsurl = {https://scixplorer.org/abs/2013MNRAS.433..457B}
}

@ARTICLE{2012A&A...548A..53L,
       author = {{Lodieu}, N. and {Burningham}, B. and {Day-Jones}, A. and {Scholz}, R.-D. and {Marocco}, F. and {Koposov}, S. and {Barrado y Navascu{\'e}s}, D. and {Lucas}, P.~W. and {Cruz}, P. and {Lillo}, J. and et al.},
        title = "{First T dwarfs in the VISTA Hemisphere Survey}",
      journal = {\aap},
         year = 2012,
        month = dec,
       volume = {548},
          eid = {A53},
        pages = {A53},
          doi = {10.1051/0004-6361/201220182},
archivePrefix = {arXiv},
       eprint = {1210.5148},
 primaryClass = {astro-ph.SR},
       adsurl = {https://scixplorer.org/abs/2012A&A...548A..53L}
}

@ARTICLE{2018MNRAS.473.5113D,
       author = {{Dye}, S. and {Lawrence}, A. and {Read}, M.~A. and {Fan}, X. and {Kerr}, T. and {Varricatt}, W. and {Furnell}, K.~E. and {Edge}, A.~C. and {Irwin}, M. and {Hambly}, N. and et al.},
        title = "{The UKIRT Hemisphere Survey: definition and J-band data release}",
      journal = {\mnras},
         year = 2018,
        month = feb,
       volume = {473},
       number = {4},
        pages = {5113-5125},
          doi = {10.1093/mnras/stx2622},
archivePrefix = {arXiv},
       eprint = {1707.09975},
 primaryClass = {astro-ph.IM},
       adsurl = {https://scixplorer.org/abs/2018MNRAS.473.5113D}
}

@ARTICLE{2023AJ....166..103S,
       author = {{Schneider}, Adam C. and {Munn}, Jeffrey A. and {Vrba}, Frederick J. and {Bruursema}, Justice and {Dahm}, Scott E. and {Williams}, Stephen J. and {Liu}, Michael C. and {Dorland}, Bryan N.},
        title = "{Astrometry and Photometry for {\ensuremath{\approx}}1000 L, T, and Y Dwarfs from the UKIRT Hemisphere Survey}",
      journal = {\aj},
         year = 2023,
        month = sep,
       volume = {166},
       number = {3},
          eid = {103},
        pages = {103},
          doi = {10.3847/1538-3881/ace9bf},
archivePrefix = {arXiv},
       eprint = {2307.11882},
 primaryClass = {astro-ph.SR},
       adsurl = {https://scixplorer.org/abs/2023AJ....166..103S}
}

@ARTICLE{2025AJ....170..277Z,
       author = {{Zhang}, Wings and {Schneider}, Adam C. and {Bickle}, Thomas P. and {Burgasser}, Adam J. and {Softich}, Emma and {Marocco}, Federico and {Bardalez Gagliuffi}, Daniella and {Faherty}, Jacqueline K. and {Meisner}, Aaron M. and {Kirkpatrick}, J. Davy and et al.},
        title = "{High Proper Motion Discoveries from the UKIRT Hemisphere Survey}",
      journal = {\aj},
         year = 2025,
        month = nov,
       volume = {170},
       number = {5},
          eid = {277},
        pages = {277},
          doi = {10.3847/1538-3881/ae0ad5},
archivePrefix = {arXiv},
       eprint = {2509.22605},
 primaryClass = {astro-ph.SR},
       adsurl = {https://scixplorer.org/abs/2025AJ....170..277Z}
}

@ARTICLE{2011ApJS..197...19K,
       author = {{Kirkpatrick}, J. Davy and {Cushing}, Michael C. and {Gelino}, Christopher R. and {Griffith}, Roger L. and {Skrutskie}, Michael F. and {Marsh}, Kenneth A. and {Wright}, Edward L. and {Mainzer}, A. and {Eisenhardt}, Peter R. and {McLean}, Ian S. and et al.},
        title = "{The First Hundred Brown Dwarfs Discovered by the Wide-field Infrared Survey Explorer (WISE)}",
      journal = {\apjs},
         year = 2011,
        month = dec,
       volume = {197},
       number = {2},
          eid = {19},
        pages = {19},
          doi = {10.1088/0067-0049/197/2/19},
archivePrefix = {arXiv},
       eprint = {1108.4677},
 primaryClass = {astro-ph.SR},
       adsurl = {https://scixplorer.org/abs/2011ApJS..197...19K}
}

@ARTICLE{2011ApJ...743...50C,
       author = {{Cushing}, Michael C. and {Kirkpatrick}, J. Davy and {Gelino}, Christopher R. and {Griffith}, Roger L. and {Skrutskie}, Michael F. and {Mainzer}, A. and {Marsh}, Kenneth A. and {Beichman}, Charles A. and {Burgasser}, Adam J. and {Prato}, Lisa A. and et al.},
        title = "{The Discovery of Y Dwarfs using Data from the Wide-field Infrared Survey Explorer (WISE)}",
      journal = {\apj},
         year = 2011,
        month = dec,
       volume = {743},
       number = {1},
          eid = {50},
        pages = {50},
          doi = {10.1088/0004-637X/743/1/50},
archivePrefix = {arXiv},
       eprint = {1108.4678},
 primaryClass = {astro-ph.SR},
       adsurl = {https://scixplorer.org/abs/2011ApJ...743...50C}
}

@ARTICLE{2007MNRAS.379.1599L,
       author = {{Lawrence}, A. and {Warren}, S.~J. and {Almaini}, O. and {Edge}, A.~C. and {Hambly}, N.~C. and {Jameson}, R.~F. and {Lucas}, P. and {Casali}, M. and {Adamson}, A. and {Dye}, S. and {Emerson}, J.~P. and {Foucaud}, S. and {Hewett}, P. and {Hirst}, P. and {Hodgkin}, S.~T. and {Irwin}, M.~J. and {Lodieu}, N. and {McMahon}, R.~G. and {Simpson}, C. and {Smail}, I. and {Mortlock}, D. and {Folger}, M.},
        title = "{The UKIRT Infrared Deep Sky Survey (UKIDSS)}",
      journal = {\mnras},
         year = 2007,
        month = aug,
       volume = {379},
       number = {4},
        pages = {1599-1617},
          doi = {10.1111/j.1365-2966.2007.12040.x},
archivePrefix = {arXiv},
       eprint = {astro-ph/0604426},
 primaryClass = {astro-ph},
       adsurl = {https://ui.adsabs.harvard.edu/abs/2007MNRAS.379.1599L}
}

@ARTICLE{2010AJ....140.1868W,
       author = {{Wright}, Edward L. and {Eisenhardt}, Peter R.~M. and {Mainzer}, Amy K. and {Ressler}, Michael E. and {Cutri}, Roc M. and {Jarrett}, Thomas and {Kirkpatrick}, J. Davy and {Padgett}, Deborah and {McMillan}, Robert S. and {Skrutskie}, Michael and {Stanford}, S.~A. and {Cohen}, Martin and {Walker}, Russell G. and {Mather}, John C. and {Leisawitz}, David and {Gautier}, III, Thomas N. and {McLean}, Ian and {Benford}, Dominic and {Lonsdale}, Carol J. and {Blain}, Andrew and {Mendez}, Bryan and {Irace}, William R. and {Duval}, Valerie and {Liu}, Fengchuan and {Royer}, Don and {Heinrichsen}, Ingolf and {Howard}, Joan and {Shannon}, Mark and {Kendall}, Martha and {Walsh}, Amy L. and {Larsen}, Mark and {Cardon}, Joel G. and {Schick}, Scott and {Schwalm}, Mark and {Abid}, Mohamed and {Fabinsky}, Beth and {Naes}, Larry and {Tsai}, Chao-Wei},
        title = "{The Wide-field Infrared Survey Explorer (WISE): Mission Description and Initial On-orbit Performance}",
      journal = {\aj},
         year = 2010,
        month = dec,
       volume = {140},
       number = {6},
        pages = {1868-1881},
          doi = {10.1088/0004-6256/140/6/1868},
archivePrefix = {arXiv},
       eprint = {1008.0031},
 primaryClass = {astro-ph.IM},
       adsurl = {https://ui.adsabs.harvard.edu/abs/2010AJ....140.1868W}
}

@ARTICLE{2021ApJS..253....8M,
       author = {{Marocco}, Federico and {Eisenhardt}, Peter R.~M. and {Fowler}, John W. and {Kirkpatrick}, J. Davy and {Meisner}, Aaron M. and {Schlafly}, Edward F. and {Stanford}, S.~A. and {Garcia}, Nelson and {Caselden}, Dan and {Cushing}, Michael C. and et al.},
        title = "{The CatWISE2020 Catalog}",
      journal = {\apjs},
         year = 2021,
        month = mar,
       volume = {253},
       number = {1},
          eid = {8},
        pages = {8},
          doi = {10.3847/1538-4365/abd805},
archivePrefix = {arXiv},
       eprint = {2012.13084},
 primaryClass = {astro-ph.IM},
       adsurl = {https://scixplorer.org/abs/2021ApJS..253....8M}
}

@ARTICLE{2019ApJ...873..111I,
       author = {{Ivezi{\'c}}, {\v{Z}}eljko and {Kahn}, Steven M. and {Tyson}, J. Anthony and {Abel}, Bob and {Acosta}, Emily and {Allsman}, Robyn and {Alonso}, David and {AlSayyad}, Yusra and {Anderson}, Scott F. and {Andrew}, John and et al.},
        title = "{LSST: From Science Drivers to Reference Design and Anticipated Data Products}",
      journal = {\apj},
         year = 2019,
        month = mar,
       volume = {873},
       number = {2},
          eid = {111},
        pages = {111},
          doi = {10.3847/1538-4357/ab042c},
archivePrefix = {arXiv},
       eprint = {0805.2366},
 primaryClass = {astro-ph},
       adsurl = {https://scixplorer.org/abs/2019ApJ...873..111I}
}

@ARTICLE{2007AJ....133..734B,
       author = {{Blanton}, Michael R. and {Roweis}, Sam},
        title = "{K-Corrections and Filter Transformations in the Ultraviolet, Optical, and Near-Infrared}",
      journal = {\aj},
         year = 2007,
        month = feb,
       volume = {133},
       number = {2},
        pages = {734-754},
          doi = {10.1086/510127},
archivePrefix = {arXiv},
       eprint = {astro-ph/0606170},
 primaryClass = {astro-ph},
       adsurl = {https://scixplorer.org/abs/2007AJ....133..734B}
}

@ARTICLE{2021A&A...649A...3R,
       author = {{Riello}, M. and {De Angeli}, F. and {Evans}, D.~W. and {Montegriffo}, P. and {Carrasco}, J.~M. and {Busso}, G. and {Palaversa}, L. and {Burgess}, P.~W. and {Diener}, C. and {Davidson}, M. and et al.},
        title = "{Gaia Early Data Release 3. Photometric content and validation}",
      journal = {\aap},
         year = 2021,
        month = may,
       volume = {649},
          eid = {A3},
        pages = {A3},
          doi = {10.1051/0004-6361/202039587},
archivePrefix = {arXiv},
       eprint = {2012.01916},
 primaryClass = {astro-ph.IM},
       adsurl = {https://scixplorer.org/abs/2021A&A...649A...3R}
}

@ARTICLE{2026ApJ...999..139B,
       author = {{Bock}, James J. and {Aboobaker}, Asad M. and {Adamo}, Joseph and {Akeson}, Rachel and {Alred}, John M. and {Alibay}, Farah and {Ashby}, Matthew L.~N. and {Bach}, Yoonsoo P. and {Bleem}, Lindsey E. and {Bolton}, Douglas and et al.},
        title = "{The SPHEREx Satellite Mission}",
      journal = {\apj},
         year = 2026,
        month = mar,
       volume = {999},
       number = {1},
          eid = {139},
        pages = {139},
          doi = {10.3847/1538-4357/ae2be2},
archivePrefix = {arXiv},
       eprint = {2511.02985},
 primaryClass = {astro-ph.IM},
       adsurl = {https://scixplorer.org/abs/2026ApJ...999..139B}
}

@ARTICLE{2003ApJ...592.1186B,
       author = {{Burgasser}, Adam J. and {Kirkpatrick}, J. Davy and {Burrows}, Adam and {Liebert}, James and {Reid}, I. Neill and {Gizis}, John E. and {McGovern}, Mark R. and {Prato}, L. and {McLean}, Ian S.},
        title = "{The First Substellar Subdwarf? Discovery of a Metal-poor L Dwarf with Halo Kinematics}",
      journal = {\apj},
         year = 2003,
        month = aug,
       volume = {592},
       number = {2},
        pages = {1186-1192},
          doi = {10.1086/375813},
archivePrefix = {arXiv},
       eprint = {astro-ph/0304174},
 primaryClass = {astro-ph},
       adsurl = {https://scixplorer.org/abs/2003ApJ...592.1186B}
}

@ARTICLE{2026arXiv261116444E,
       author = {{Euclid Collaboration} and {Enia}, A. and {Hartley}, W.~G. and {Bolzonella}, M. and {Dubath}, F. and {Paltani}, S. and {Pozzetti}, L. and {Saulder}, C. and {Tucci}, M. and {Morisset}, N. and et al.},
        title = "{Euclid Data Release 1 (DR1). The PHZ processing function for the physical properties of galaxies}",
      journal = {arXiv e-prints},
         year = 2026,
        month = nov,
          eid = {arXiv:2611.16444},
        pages = {arXiv:2611.16444},
          doi = {10.48550/arXiv.2611.16444},
archivePrefix = {arXiv},
       eprint = {2611.16444},
 primaryClass = {astro-ph.GA},
       adsurl = {https://scixplorer.org/abs/2026arXiv261116444E}
}

@ARTICLE{2026arXiv261203167H,
       author = {{Hern{\'a}ndez}, J. and {Lindegren}, L. and {Klioner}, S. and {Bastian}, U. and {Bombrun}, A. and {Crowley}, C. and {Gerlach}, E. and {Ramos-Lerate}, M. and {Steidelm{\"u}ller}, H. and {Casta{\~n}eda}, J. and et al.},
        title = "{Gaia Data Release 4: The astrometric solution}",
      journal = {arXiv e-prints},
         year = 2026,
        month = dec,
          eid = {arXiv:2612.03167},
        pages = {arXiv:2612.03167},
          doi = {10.48550/arXiv.2612.03167},
archivePrefix = {arXiv},
       eprint = {2612.03167},
 primaryClass = {astro-ph.GA},
       adsurl = {https://scixplorer.org/abs/2026arXiv261203167H}
}

@ARTICLE{2026arXiv261115987E,
       author = {{Euclid Collaboration} and {Hartley}, W.~G. and {Paltani}, S. and {Dubath}, F. and {Tucci}, M. and {Enia}, A. and {Bolzonella}, M. and {Morisset}, N. and {Degaudenzi}, H. and {Fotopoulou}, S. and et al.},
        title = "{Euclid Data Release 1 (DR1): Photometric-redshift pipeline overview and validation}",
      journal = {arXiv e-prints},
         year = 2026,
        month = nov,
          eid = {arXiv:2611.15987},
        pages = {arXiv:2611.15987},
          doi = {10.48550/arXiv.2611.15987},
archivePrefix = {arXiv},
       eprint = {2611.15987},
 primaryClass = {astro-ph.CO},
       adsurl = {https://scixplorer.org/abs/2026arXiv261115987E}
}

@ARTICLE{2026arXiv261116533E,
       author = {{Euclid Collaboration} and {Corcho-Caballero}, P. and {Balbinot}, E. and {de Jong}, J.~T.~A. and {Fabricius}, M. and {George}, K. and {Masoumzadeh}, N. and {Poulain}, M. and {Andika}, I.~T. and {Vassallo}, T. and et al.},
        title = "{Euclid Data Release 1 (DR1). Colouring Euclid with external ground-based imaging data}",
      journal = {arXiv e-prints},
         year = 2026,
        month = nov,
          eid = {arXiv:2611.16533},
        pages = {arXiv:2611.16533},
          doi = {10.48550/arXiv.2611.16533},
archivePrefix = {arXiv},
       eprint = {2611.16533},
 primaryClass = {astro-ph.CO},
       adsurl = {https://scixplorer.org/abs/2026arXiv261116533E}
}

@ARTICLE{2004ARA&A..42..685Z,
       author = {{Zuckerman}, B. and {Song}, Inseok},
        title = "{Young Stars Near the Sun}",
      journal = {\araa},
         year = 2004,
        month = sep,
       volume = {42},
       number = {1},
        pages = {685-721},
          doi = {10.1146/annurev.astro.42.053102.134111},
       adsurl = {https://scixplorer.org/abs/2004ARA&A..42..685Z}
}

@ARTICLE{2008ApJ...686..528L,
       author = {{Looper}, Dagny L. and {Kirkpatrick}, J. Davy and {Cutri}, Roc M. and {Barman}, Travis and {Burgasser}, Adam J. and {Cushing}, Michael C. and {Roellig}, Thomas and {McGovern}, Mark R. and {McLean}, Ian S. and {Rice}, Emily and et al.},
        title = "{Discovery of Two Nearby Peculiar L Dwarfs from the 2MASS Proper-Motion Survey: Young or Metal-Rich?}",
      journal = {\apj},
         year = 2008,
        month = oct,
       volume = {686},
       number = {1},
        pages = {528-541},
          doi = {10.1086/591025},
archivePrefix = {arXiv},
       eprint = {0806.1059},
 primaryClass = {astro-ph},
       adsurl = {https://scixplorer.org/abs/2008ApJ...686..528L}
}

@ARTICLE{2010ApJS..190..100K,
       author = {{Kirkpatrick}, J. Davy and {Looper}, Dagny L. and {Burgasser}, Adam J. and {Schurr}, Steven D. and {Cutri}, Roc M. and {Cushing}, Michael C. and {Cruz}, Kelle L. and {Sweet}, Anne C. and {Knapp}, Gillian R. and {Barman}, Travis S. and et al.},
        title = "{Discoveries from a Near-infrared Proper Motion Survey Using Multi-epoch Two Micron All-Sky Survey Data}",
      journal = {\apjs},
         year = 2010,
        month = sep,
       volume = {190},
       number = {1},
        pages = {100-146},
          doi = {10.1088/0067-0049/190/1/100},
archivePrefix = {arXiv},
       eprint = {1008.3591},
 primaryClass = {astro-ph.SR},
       adsurl = {https://scixplorer.org/abs/2010ApJS..190..100K}
}

@INPROCEEDINGS{2014SPIE.9149E..1TF,
       author = {{Fitzpatrick}, Michael J. and {Olsen}, Knut and {Economou}, Frossie and {Stobie}, Elizabeth B. and {Beers}, T.~C. and {Dickinson}, Mark and {Norris}, Patrick and {Saha}, Abi and {Seaman}, Robert and {Silva}, David R. and et al.},
        title = "{The NOAO Data Laboratory: a conceptual overview}",
    booktitle = {Observatory Operations: Strategies, Processes, and Systems V},
         year = 2014,
       editor = {{Peck}, Alison B. and {Benn}, Chris R. and {Seaman}, Robert L.},
       series = {Society of Photo-Optical Instrumentation Engineers (SPIE) Conference Series},
       volume = {9149},
        month = aug,
          eid = {91491T},
        pages = {91491T},
          doi = {10.1117/12.2057445},
       adsurl = {https://scixplorer.org/abs/2014SPIE.9149E..1TF}
}

@ARTICLE{2020A&C....3300411N,
       author = {{Nikutta}, R. and {Fitzpatrick}, M. and {Scott}, A. and {Weaver}, B.~A.},
        title = "{Data Lab-A community science platform}",
      journal = {Astronomy and Computing},
         year = 2020,
        month = oct,
       volume = {33},
          eid = {100411},
        pages = {100411},
          doi = {10.1016/j.ascom.2020.100411},
       adsurl = {https://scixplorer.org/abs/2020A&C....3300411N}
}

@ARTICLE{2021CSE....23b..15J,
       author = {{Juneau}, Stephanie and {Olsen}, Knut and {Nikutta}, Robert and {Jacques}, Alice and {Bailey}, Stephen},
        title = "{Jupyter-Enabled Astrophysical Analysis Using Data-Proximate Computing Platforms}",
      journal = {Computing in Science and Engineering},
         year = 2021,
        month = mar,
       volume = {23},
       number = {2},
        pages = {15-25},
          doi = {10.1109/MCSE.2021.3057097},
archivePrefix = {arXiv},
       eprint = {2104.06527},
 primaryClass = {astro-ph.IM},
       adsurl = {https://scixplorer.org/abs/2021CSE....23b..15J}
}

@ARTICLE{2026arXiv261227105G,
       author = {{Gizis}, John E. and {Honaker}, Easton J. and {Tjia}, Angelina K. and {Shakespear}, Zacory and {Stassun}, Keivan G.},
        title = "{Known Ultracool Dwarfs in Vera C. Rubin Observatory Early Data Preview 2}",
      journal = {arXiv e-prints},
         year = 2026,
        month = dec,
          eid = {arXiv:2612.27105},
        pages = {arXiv:2612.27105},
          doi = {10.48550/arXiv.2612.27105},
archivePrefix = {arXiv},
       eprint = {2612.27105},
 primaryClass = {astro-ph.SR},
       adsurl = {https://scixplorer.org/abs/2026arXiv261227105G}
}

@INCOLLECTION{2008hsf2.book..757T,
       author = {{Torres}, C.~A.~O. and {Quast}, G.~R. and {Melo}, C.~H.~F. and {Sterzik}, M.~F.},
        title = "{Young Nearby Loose Associations}",
    booktitle = {Handbook of Star Forming Regions, Volume II},
         year = 2008,
       editor = {{Reipurth}, B.},
       volume = {5},
        pages = {757},
          doi = {10.48550/arXiv.0808.3362},
       adsurl = {https://scixplorer.org/abs/2008hsf2.book..757T}
}

@ARTICLE{2000AJ....120.1579Y,
       author = {{York}, Donald G. and {Adelman}, J. and {Anderson}, Jr., John E. and {Anderson}, Scott F. and {Annis}, James and {Bahcall}, Neta A. and {Bakken}, J.~A. and {Barkhouser}, Robert and {Bastian}, Steven and {Berman}, Eileen and {Boroski}, William N. and {Bracker}, Steve and {Briegel}, Charlie and {Briggs}, John W. and {Brinkmann}, J. and {Brunner}, Robert and {Burles}, Scott and {Carey}, Larry and {Carr}, Michael A. and {Castander}, Francisco J. and {Chen}, Bing and {Colestock}, Patrick L. and {Connolly}, A.~J. and {Crocker}, J.~H. and {Csabai}, Istv{\'a}n and {Czarapata}, Paul C. and {Davis}, John Eric and {Doi}, Mamoru and {Dombeck}, Tom and {Eisenstein}, Daniel and {Ellman}, Nancy and {Elms}, Brian R. and {Evans}, Michael L. and {Fan}, Xiaohui and {Federwitz}, Glenn R. and {Fiscelli}, Larry and {Friedman}, Scott and {Frieman}, Joshua A. and {Fukugita}, Masataka and {Gillespie}, Bruce and {Gunn}, James E. and {Gurbani}, Vijay K. and {de Haas}, Ernst and {Haldeman}, Merle and {Harris}, Frederick H. and {Hayes}, J. and {Heckman}, Timothy M. and {Hennessy}, G.~S. and {Hindsley}, Robert B. and {Holm}, Scott and {Holmgren}, Donald J. and {Huang}, Chi-hao and {Hull}, Charles and {Husby}, Don and {Ichikawa}, Shin-Ichi and {Ichikawa}, Takashi and {Ivezi{\'c}}, {\v{Z}}eljko and {Kent}, Stephen and {Kim}, Rita S.~J. and {Kinney}, E. and {Klaene}, Mark and {Kleinman}, A.~N. and {Kleinman}, S. and {Knapp}, G.~R. and {Korienek}, John and {Kron}, Richard G. and {Kunszt}, Peter Z. and {Lamb}, D.~Q. and {Lee}, B. and {Leger}, R. French and {Limmongkol}, Siriluk and {Lindenmeyer}, Carl and {Long}, Daniel C. and {Loomis}, Craig and {Loveday}, Jon and {Lucinio}, Rich and {Lupton}, Robert H. and {MacKinnon}, Bryan and {Mannery}, Edward J. and {Mantsch}, P.~M. and {Margon}, Bruce and {McGehee}, Peregrine and {McKay}, Timothy A. and {Meiksin}, Avery and {Merelli}, Aronne and {Monet}, David G. and {Munn}, Jeffrey A. and {Narayanan}, Vijay K. and {Nash}, Thomas and {Neilsen}, Eric and {Neswold}, Rich and {Newberg}, Heidi Jo and {Nichol}, R.~C. and {Nicinski}, Tom and {Nonino}, Mario and {Okada}, Norio and {Okamura}, Sadanori and {Ostriker}, Jeremiah P. and {Owen}, Russell and {Pauls}, A. George and {Peoples}, John and {Peterson}, R.~L. and {Petravick}, Donald and {Pier}, Jeffrey R. and {Pope}, Adrian and {Pordes}, Ruth and {Prosapio}, Angela and {Rechenmacher}, Ron and {Quinn}, Thomas R. and {Richards}, Gordon T. and {Richmond}, Michael W. and {Rivetta}, Claudio H. and {Rockosi}, Constance M. and {Ruthmansdorfer}, Kurt and {Sandford}, Dale and {Schlegel}, David J. and {Schneider}, Donald P. and {Sekiguchi}, Maki and {Sergey}, Gary and {Shimasaku}, Kazuhiro and {Siegmund}, Walter A. and {Smee}, Stephen and {Smith}, J. Allyn and {Snedden}, S. and {Stone}, R. and {Stoughton}, Chris and {Strauss}, Michael A. and {Stubbs}, Christopher and {SubbaRao}, Mark and {Szalay}, Alexander S. and {Szapudi}, Istvan and {Szokoly}, Gyula P. and {Thakar}, Anirudda R. and {Tremonti}, Christy and {Tucker}, Douglas L. and {Uomoto}, Alan and {Vanden Berk}, Dan and {Vogeley}, Michael S. and {Waddell}, Patrick and {Wang}, Shu-i. and {Watanabe}, Masaru and {Weinberg}, David H. and {Yanny}, Brian and {Yasuda}, Naoki and {SDSS Collaboration}},
        title = "{The Sloan Digital Sky Survey: Technical Summary}",
      journal = {\aj},
         year = 2000,
        month = sep,
       volume = {120},
       number = {3},
        pages = {1579-1587},
          doi = {10.1086/301513},
archivePrefix = {arXiv},
       eprint = {astro-ph/0006396},
 primaryClass = {astro-ph},
       adsurl = {https://ui.adsabs.harvard.edu/abs/2000AJ....120.1579Y}
}

@software{2022ascl.soft05003T,
       author = {{Temple}, Matthew J. and {Hewett}, Paul C. and {Banerji}, Manda},
        title = "{QSOGEN: Model quasar SEDs}",
 howpublished = {Astrophysics Source Code Library, record ascl:2205.003},
         year = 2022,
        month = may,
          eid = {ascl:2205.003},
archivePrefix = {ascl},
       eprint = {2205.003},
       adsurl = {https://scixplorer.org/abs/2022ascl.soft05003T}
}

@ARTICLE{2021MNRAS.508..737T,
       author = {{Temple}, Matthew J. and {Hewett}, Paul C. and {Banerji}, Manda},
        title = "{Modelling type 1 quasar colours in the era of Rubin and Euclid}",
      journal = {\mnras},
         year = 2021,
        month = nov,
       volume = {508},
       number = {1},
        pages = {737-754},
          doi = {10.1093/mnras/stab2586},
archivePrefix = {arXiv},
       eprint = {2109.04472},
 primaryClass = {astro-ph.GA},
       adsurl = {https://scixplorer.org/abs/2021MNRAS.508..737T}
}

@ARTICLE{2023ApJ...957L..27L,
       author = {{Langeroodi}, Danial and {Hjorth}, Jens},
        title = "{Little Red Dots or Brown Dwarfs? NIRSpec Discovery of Three Distant Brown Dwarfs Masquerading as NIRCam-selected Highly Reddened Active Galactic Nuclei}",
      journal = {\apjl},
         year = 2023,
        month = nov,
       volume = {957},
       number = {2},
          eid = {L27},
        pages = {L27},
          doi = {10.3847/2041-8213/acfeec},
archivePrefix = {arXiv},
       eprint = {2308.10900},
 primaryClass = {astro-ph.GA},
       adsurl = {https://scixplorer.org/abs/2023ApJ...957L..27L}
}

@ARTICLE{2026arXiv260416178E,
       author = {{Euclid Collaboration} and {Tumborang}, A.~A. and {Caputi}, K.~I. and {Rinaldi}, P. and {Bisigello}, L. and {Girardi}, G. and {Iani}, E. and {Bouwens}, R. and {Navarro-Carrera}, R. and {Desprez}, G. and et al.},
        title = "{Euclid: Scaled-up little red dots and other sources with v-shaped spectral energy distributions at z>4}",
      journal = {arXiv e-prints},
         year = 2026,
        month = apr,
          eid = {arXiv:2604.16178},
        pages = {arXiv:2604.16178},
          doi = {10.48550/arXiv.2604.16178},
archivePrefix = {arXiv},
       eprint = {2604.16178},
 primaryClass = {astro-ph.GA},
       adsurl = {https://scixplorer.org/abs/2026arXiv260416178E}
}

@ARTICLE{2021A&A...649A...6G,
       author = {{Gaia Collaboration} and {Smart}, R.~L. and {Sarro}, L.~M. and {Rybizki}, J. and {Reyl{\'e}}, C. and {Robin}, A.~C. and {Hambly}, N.~C. and {Abbas}, U. and {Barstow}, M.~A. and {de Bruijne}, J.~H.~J. and et al.},
        title = "{Gaia Early Data Release 3. The Gaia Catalogue of Nearby Stars}",
      journal = {\aap},
         year = 2021,
        month = may,
       volume = {649},
          eid = {A6},
        pages = {A6},
          doi = {10.1051/0004-6361/202039498},
archivePrefix = {arXiv},
       eprint = {2012.02061},
 primaryClass = {astro-ph.SR},
       adsurl = {https://scixplorer.org/abs/2021A&A...649A...6G}
}

@ARTICLE{2023A&A...670A..19G,
       author = {{Golovin}, Alex and {Reffert}, Sabine and {Just}, Andreas and {Jordan}, Stefan and {Vani}, Akash and {Jahrei{\ss}}, Hartmut},
        title = "{The Fifth Catalogue of Nearby Stars (CNS5)}",
      journal = {\aap},
         year = 2023,
        month = feb,
       volume = {670},
          eid = {A19},
        pages = {A19},
          doi = {10.1051/0004-6361/202244250},
archivePrefix = {arXiv},
       eprint = {2211.01449},
 primaryClass = {astro-ph.SR},
       adsurl = {https://scixplorer.org/abs/2023A&A...670A..19G}
}

@ARTICLE{2022A&A...663A..84L,
       author = {{Lodieu}, N. and {Zapatero Osorio}, M.~R. and {Mart{\'\i}n}, E.~L. and {Rebolo L{\'o}pez}, R. and {Gauza}, B.},
        title = "{Physical properties and trigonometric distance of the peculiar dwarf WISE J181005.5‒101002.3}",
      journal = {\aap},
         year = 2022,
        month = jul,
       volume = {663},
          eid = {A84},
        pages = {A84},
          doi = {10.1051/0004-6361/202243516},
archivePrefix = {arXiv},
       eprint = {2206.13097},
 primaryClass = {astro-ph.SR},
       adsurl = {https://scixplorer.org/abs/2022A&A...663A..84L}
}

@ARTICLE{2023A&A...674A...1G,
       author = {{Gaia Collaboration} and {Vallenari}, A. and {Brown}, A.~G.~A. and {Prusti}, T. and {de Bruijne}, J.~H.~J. and {Arenou}, F. and {Babusiaux}, C. and {Biermann}, M. and {Creevey}, O.~L. and {Ducourant}, C. and et al.},
        title = "{Gaia Data Release 3. Summary of the content and survey properties}",
      journal = {\aap},
         year = 2023,
        month = jun,
       volume = {674},
          eid = {A1},
        pages = {A1},
          doi = {10.1051/0004-6361/202243940},
archivePrefix = {arXiv},
       eprint = {2208.00211},
 primaryClass = {astro-ph.GA},
       adsurl = {https://scixplorer.org/abs/2023A&A...674A...1G}
}

@ARTICLE{2026ApJ..1010L..13B,
       author = {{Bradac}, Maru{\v{s}}a and {Willott}, Chris and {Asada}, Yoshihisa and {Albert}, Lo{\"\i}c and {Rihtar{\v{s}}i{\v{c}}}, Gregor and {Harshan}, Anishya and {Jude{\v{z}}}, Jon and {Martis}, Nicholas S. and {Ferrara}, Andrea and {Hainline}, Kevin and et al.},
        title = "{Two Exciting High-redshift Galaxy Candidates Turn Out to Be Two Exciting Brown Dwarfs}",
      journal = {\apjl},
         year = 2026,
        month = oct,
       volume = {1010},
       number = {1},
          eid = {L13},
        pages = {L13},
          doi = {10.3847/2041-8213/ae9085},
archivePrefix = {arXiv},
       eprint = {2604.23668},
 primaryClass = {astro-ph.GA},
       adsurl = {https://scixplorer.org/abs/2026ApJ..1010L..13B}
}

@ARTICLE{2019A&A...631A..85E,
       author = {{Euclid Collaboration} and {Barnett}, R. and {Warren}, S.~J. and {Mortlock}, D.~J. and {Cuby}, J.-G. and {Conselice}, C. and {Hewett}, P.~C. and {Willott}, C.~J. and {Auricchio}, N. and {Balaguera-Antol{\'\i}nez}, A. and et al.},
        title = "{Euclid preparation. V. Predicted yield of redshift 7 < z < 9 quasars from the wide survey}",
      journal = {\aap},
         year = 2019,
        month = nov,
       volume = {631},
          eid = {A85},
        pages = {A85},
          doi = {10.1051/0004-6361/201936427},
archivePrefix = {arXiv},
       eprint = {1908.04310},
 primaryClass = {astro-ph.GA},
       adsurl = {https://scixplorer.org/abs/2019A&A...631A..85E}
}

@ARTICLE{2026A&A...711A.104Y,
       author = {{Yang}, D. and {Hennawi}, J.~F. and {Guarneri}, F. and {Wolf}, J. and {Belladitta}, S. and {Schindler}, J.-T. and {Hughes}, A.~C.~N. and {Ba{\~n}ados}, E. and {Mortlock}, D.~J. and {Yang}, J. and et al.},
        title = "{Euclid: Discovery of 31 new quasars at 6.6 < z < 7.8}",
      journal = {\aap},
         year = 2026,
        month = jul,
       volume = {711},
          eid = {A104},
        pages = {A104},
          doi = {10.1051/0004-6361/202658883},
archivePrefix = {arXiv},
       eprint = {2607.03432},
 primaryClass = {astro-ph.GA},
       adsurl = {https://scixplorer.org/abs/2026A&A...711A.104Y}
}

@ARTICLE{2026A&A...711A.285E,
       author = {{Euclid Collaboration} and {Fu}, Y. and {Bouwens}, R. and {Caputi}, K.~I. and {Vergani}, D. and {Scialpi}, M. and {Margalef-Bentabol}, B. and {Wang}, L. and {Bolzonella}, M. and {Banerji}, M. and et al.},
        title = "{Euclid Quick Data Release (Q1): XXXVIII. Euclid spectroscopy of quasars. 1. Identification and redshift determination of 3500 bright quasars}",
      journal = {\aap},
         year = 2026,
        month = jul,
       volume = {711},
          eid = {A285},
        pages = {A285},
          doi = {10.1051/0004-6361/202558490},
archivePrefix = {arXiv},
       eprint = {2512.08803},
 primaryClass = {astro-ph.GA},
       adsurl = {https://scixplorer.org/abs/2026A&A...711A.285E}
}

\begin{appendix}

\section{Comparison of Q1 and DR1 photometry}\label{app.q1_dr1_flux_shift}
\begin{figure*}
\includegraphics[width=\linewidth]{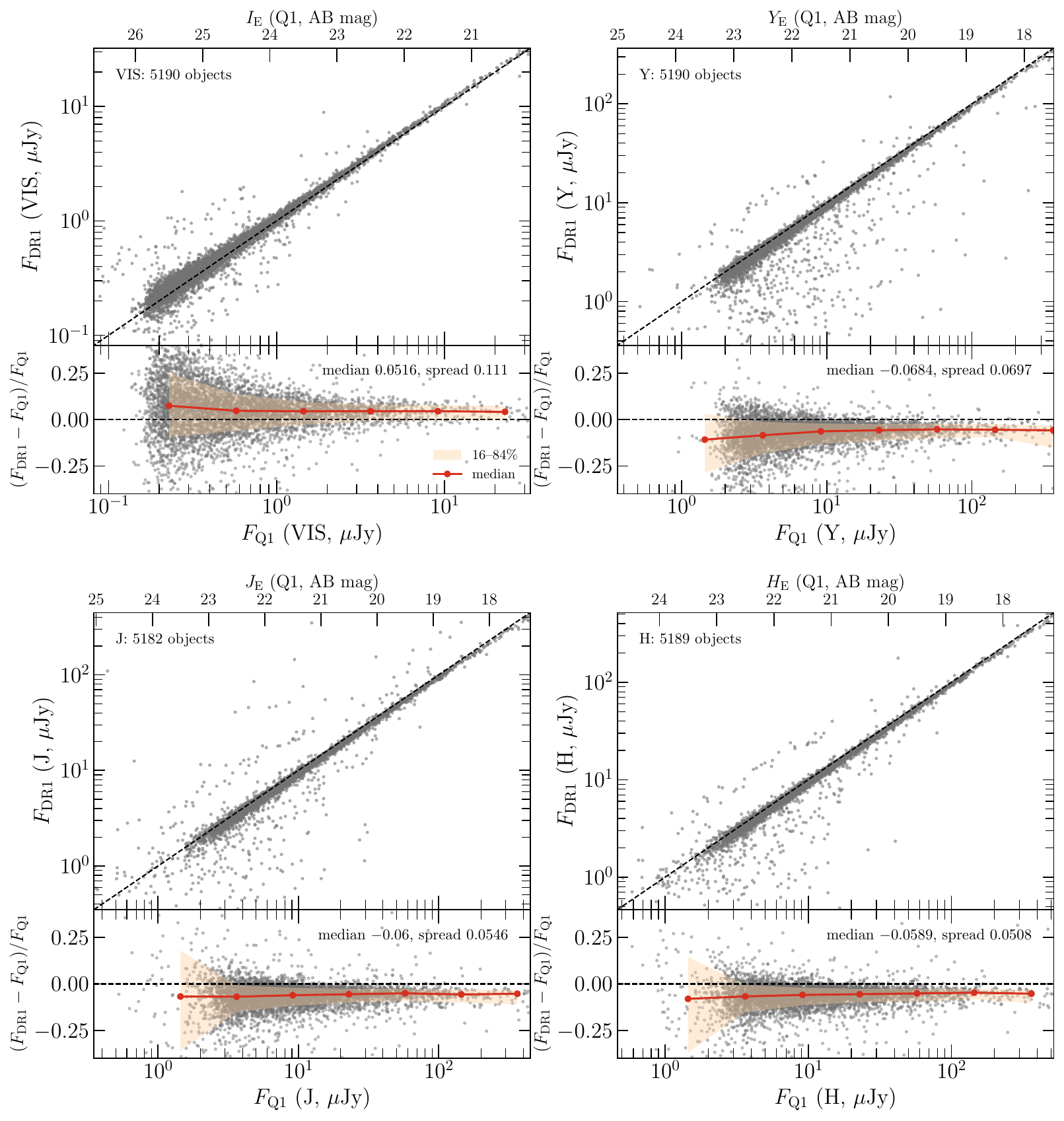}
\caption{Fluxes of the Q1 UCD candidates \citepalias{2026A&A...711A..37Z} in Q1 and DR1, in VIS, $Y_\mathrm{E}$, $J_\mathrm{E}$ and $H_\mathrm{E}$ (2$\times$FWHM apertures). Upper panels: DR1 against Q1 flux; the dashed line is the 1:1 relation, and the top axis gives the Q1 AB magnitude. Lower panels: relative difference $(F_\mathrm{DR1}-F_\mathrm{Q1})/F_\mathrm{Q1}$. The red line and the shaded area show the median and the 16th--84th percentile range in 1-mag bins with at least 30 objects; the overall median and spread (half the 16th--84th percentile range) are given in each panel.}
\label{fig.flux_q1_dr1}
\end{figure*}

We cross-matched the 5306 UCD candidates from the Q1 data release \citepalias{2026A&A...711A..37Z} with the DR1 data in the EDS (match radius 1\arcsec). The 2$\times$FWHM aperture fluxes of the same objects differed systematically between the two releases (Fig.\,\ref{fig.flux_q1_dr1}): the DR1 fluxes were typically 5\% higher in VIS and 6--7\% lower in the NISP bands, and the difference grew slightly towards the faint end.

\begin{figure}
\includegraphics[width=\linewidth]{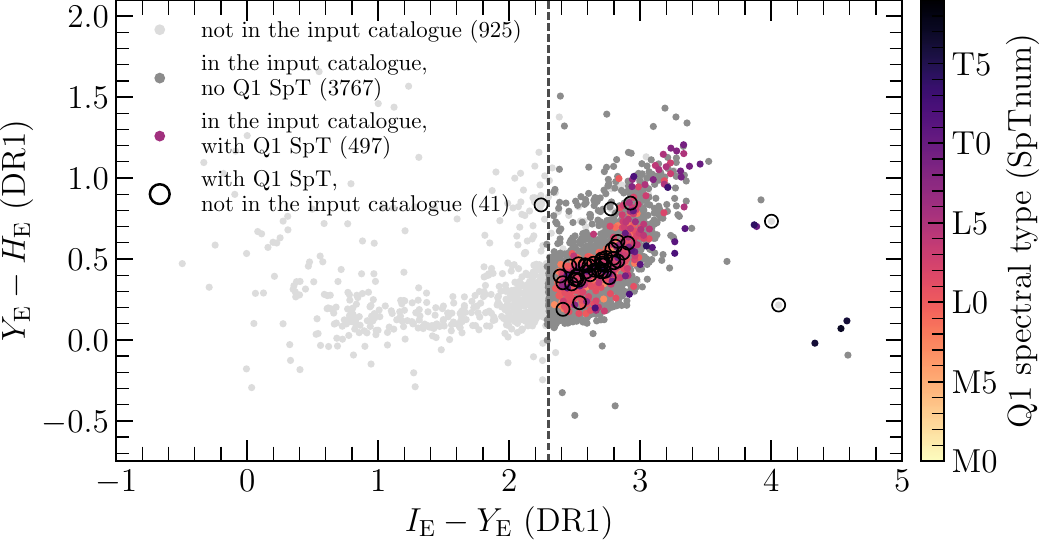}
\caption{$Y_\mathrm{E}-H_\mathrm{E}$ against $I_\mathrm{E}-Y_\mathrm{E}$ of the Q1 UCD candidates \citepalias{2026A&A...711A..37Z}, computed with the DR1 photometry. Objects in the DR1 input catalogue are shown in dark grey, or colour-coded by their spectral type where one is available; objects missing from the DR1 input catalogue are shown in light grey. The dashed line marks $I_\mathrm{E}-Y_\mathrm{E}=2.3$, the colour limit of the DR1 selection. All objects to its left had $I_\mathrm{E}-Y_\mathrm{E}>2.5$ in Q1 and are therefore bluer in DR1; most of them are faint. Black circles mark objects that were spectroscopically confirmed in Q1 but are missing from the DR1 input catalogue, including two T dwarfs.
}
\label{fig.bluebottle_q1_dr1}
\end{figure}

These offsets changed the colours we computed. Together, a higher VIS flux and a lower $Y_\mathrm{E}$ flux made $I_\mathrm{E}-Y_\mathrm{E}$ bluer by about 0.1\,mag in DR1, with larger differences for fainter objects. Figure\,\ref{fig.bluebottle_q1_dr1} shows the Q1 sample with DR1 colours: although all objects had been selected with $I_\mathrm{E}-Y_\mathrm{E}>2.5$ in Q1, 50\% of them fell below this limit in DR1. This included bright objects with spectral types, i.e. confirmed UCDs, which shifted slightly bluewards across the boundary.

To avoid losing such objects, we built the DR1 input catalogue with a looser colour limit of $I_\mathrm{E}-Y_\mathrm{E}>2.3$, combined with the quality criteria described in Sec.\,\ref{sec.point_source}. All colour boundaries used in this work are based on the DR1 photometry.

The offsets are likely due to changes in the photometric calibration between Q1 and DR1: the photometric redshifts of Q1 required multiplicative zero-point corrections of 3--5\% in the NISP bands \citep{2026A&A...711A...5E}, whereas no such corrections were needed for DR1 \citep{2026arXiv261115877E}. In addition, the PSF models of the NISP images were improved in DR1, which reduced the scatter between PSF and aperture magnitudes by a factor of 2--5 \citep{2026arXiv261116119E}, so differences in the point-spread function between the Q1 and DR1 stacks may also affect the aperture fluxes in the deep fields.

\section{Effect of the signal-to-noise requirements}
\label{app.snr_tests}
The selection of the point-source catalogue described in Sec.\,\ref{sec.data} relies on several photometric requirements, which inevitably remove some genuine UCDs together with spurious sources. To quantify how restrictive these requirements are, and in particular to compare our $\mathrm{SNR}(J_\mathrm{E})>3$ criterion with a requirement of a detection in VIS, we performed a test on an initial catalogue to which no signal-to-noise or colour criteria had been applied.

For this test, we retrieved all EWS sources with $\texttt{det\_quality\_flag}=0$ and $-3.5<\texttt{mumax\_minus\_mag}<-2.5$ (Sec.\,\ref{sec.data}). Because the near-infrared photometry is essential for identifying and characterising UCDs, we also required positive fluxes in all three NISP bands, $Y_\mathrm{E}$, $J_\mathrm{E}$, and $H_\mathrm{E}$. Of the 70\,822\,898 sources retrieved, 69\,920\,981 satisfy all these criteria and form the initial catalogue for this test. Of these, 0.01\% have no VIS flux measurement and 0.54\% have a non-positive VIS flux.

A total of 1\,703\,980 sources (2.4\%) have $I_\mathrm{E}-Y_\mathrm{E}>2.5$. We evaluated this colour criterion in flux space, so sources with a non-positive VIS flux, which are formally very red, were retained, whereas sources without a VIS flux measurement cannot be assigned a colour and were excluded. Of these sources, 66.6\% are fainter than $J_\mathrm{E}=24.5$, close to the median $5\sigma$ depth of the EWS in $J_\mathrm{E}$ (24.3\,mag; \citealp{2026arXiv261116602E}), where the photometry is dominated by noise. We therefore restricted the test to the 569\,035 sources with $I_\mathrm{E}-Y_\mathrm{E}>2.5$ and $J_\mathrm{E}<24.5$, hereafter the test sample. Of these, 100\,943 (17.7\%) have a non-positive $I_\mathrm{E}$ flux. In the $Y_\mathrm{E}-H_\mathrm{E}$ versus $Y_\mathrm{E}-J_\mathrm{E}$ diagram, these sources follow the overall distribution of the test sample (not shown) and therefore largely overlap with the UCD sequence. After all criteria described in Sec.\,\ref{sec.data}, our final point-source catalogue contains 408\,143 sources, that is, 0.58\% of the initial catalogue.

\begin{figure}
\includegraphics[width=\linewidth]{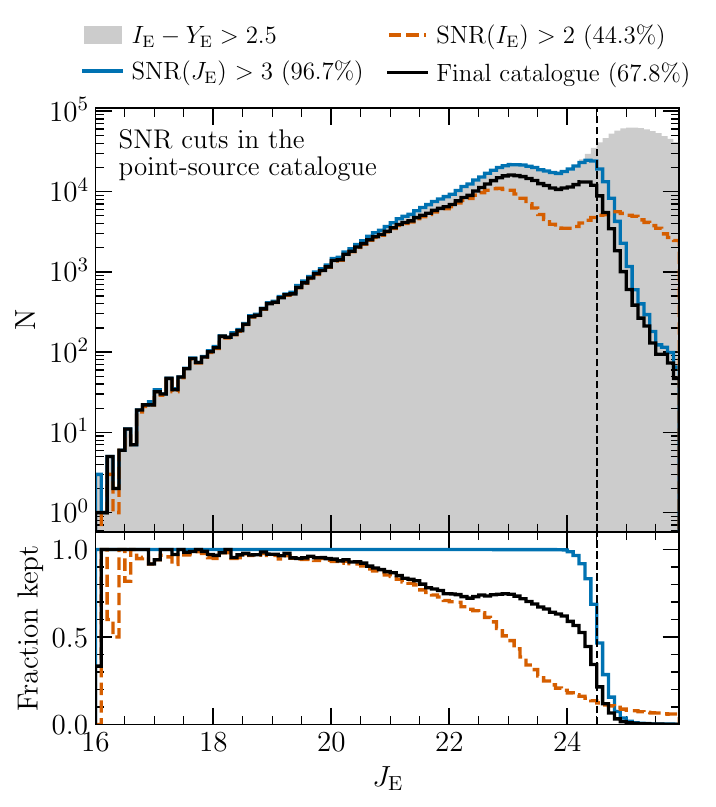}
\caption{$J_\mathrm{E}$ distribution of the sources with $I_\mathrm{E}-Y_\mathrm{E}>2.5$ (grey), of those with $\mathrm{SNR}(J_\mathrm{E})>3$ (blue, solid), and of those with $\mathrm{SNR}(I_\mathrm{E})>2$ (orange, dashed). The black line shows the final point-source catalogue. The vertical dashed line marks $J_\mathrm{E}=24.5$; the percentages in the legend refer to the test sample, that is, the sources with $I_\mathrm{E}-Y_\mathrm{E}>2.5$ and $J_\mathrm{E}<24.5$. The lower panel shows, for each magnitude bin, the fraction of the sources with $I_\mathrm{E}-Y_\mathrm{E}>2.5$ in each set.}
\label{fig.iy_jdist}
\end{figure}

In the selection of our point-source catalogue, VIS enters only through the $I_\mathrm{E}-Y_\mathrm{E}>2.5$ colour criterion, which we applied using lower limits on $I_\mathrm{E}$ for sources with low $\mathrm{SNR}(I_\mathrm{E})$ (Sec.\,\ref{sec.data}). We did not impose a signal-to-noise requirement in VIS, because the reddest UCDs are faint or undetected in $I_\mathrm{E}$. Figure\,\ref{fig.iy_jdist} illustrates the effect of the two signal-to-noise criteria on the test sample. Our $\mathrm{SNR}(J_\mathrm{E})>3$ requirement removes only 3.3\% of it, whereas a requirement of $\mathrm{SNR}(I_\mathrm{E})>2$ would remove 55.7\%. We deliberately adopted a more lenient threshold for VIS than for $J_\mathrm{E}$, because $I_\mathrm{E}$ is the band in which UCDs are faintest; the comparison is therefore conservative, and a requirement of $\mathrm{SNR}(I_\mathrm{E})>3$ would remove even more sources. Of the sources removed by either criterion, 15\,132 fail both, 3920 fail only the $J_\mathrm{E}$ criterion, and 301\,724 fail only the VIS criterion. A VIS detection requirement would therefore have been considerably more restrictive than our $\mathrm{SNR}(J_\mathrm{E})>3$ cut: the fraction of sources with $\mathrm{SNR}(I_\mathrm{E})>2$ drops below 50\% at $J_\mathrm{E}\approx23.0$, whereas the fraction with $\mathrm{SNR}(J_\mathrm{E})>3$ remains above 50\% down to $J_\mathrm{E}=24.5$. Requiring a VIS detection would thus have removed many of the faintest and reddest UCD candidates. 

\section{\label{app.reference_objects}Reference objects}
Table\,\ref{tab.reference_objects} lists example objects of the reference set, which we describe in more detail in Sec.\,\ref{sec.reference_objects}. For objects that appear in more than one source, we adopted the spectral type from one source only, listed in the column Ref. The table shows at least one object from each source. It includes only objects with a \textit{Euclid} counterpart. The full table is available in electronic form at the CDS.


\begin{table*}
\caption{Example objects of the reference set with a \textit{Euclid} counterpart.}
\label{tab.reference_objects}
\centering
\begin{tabular}{lrrlll}
\hline\hline
\texttt{source\_id} & RA & Dec & $J_\mathrm{E}$ & SpT & Ref. \\
 & deg & deg & mag &  &  \\
\hline
$-$594353335662905438 & 59.43533 & $-$66.29054 & 20.49$\pm$0.01 & M8.5 & 3 \\
$-$614159477662819150 & 61.41595 & $-$66.28192 & 19.31$\pm$0.01 & M8.5 & 3 \\
$-$623954933662739702 & 62.39549 & $-$66.27397 & 20.71$\pm$0.02 & M8 & 3 \\
$-$606579804662521457 & 60.65798 & $-$66.25215 & 18.53$\pm$0.00 & M8 & 3 \\
$-$699150546662377589 & 69.91505 & $-$66.23776 & 22.16$\pm$0.05 & T2 & 5 \\
$-$676821668662012812 & 67.68217 & $-$66.20128 & 21.79$^{+0.02}_{-0.03}$ & T3 & 2 \\
$-$562902781661830474 & 56.29028 & $-$66.18305 & 17.43$\pm$0.00 & M9 & 6 \\
$-$91320334644601123 & 9.13203 & $-$64.46011 & 20.12$\pm$0.02 & T7 & 7 \\
$-$611808907643418638 & 61.18089 & $-$64.34186 & 21.30$^{+0.03}_{-0.02}$ & T9 & 1 \\
$-$645766518480701304 & 64.57665 & $-$48.07013 & 22.25$^{+0.02}_{-0.01}$ & T6 & 4 \\
\hline
\end{tabular}
\tablefoot{The entire table is available only in electronic form at the CDS.}
\end{table*}

\section{Details of the mixture model}\label{app.gmm}
The model on which the UCD probabilities are based is introduced in Sec.\,\ref{sec.selection}. Here we give the details that are needed to understand and reproduce it: how the UCD model was trained and how its number of components was chosen, how the model was fitted to the catalogue together with the background and which safeguards were used in this fit, how the number of background components was chosen, and how the model was compared with the data.

\subsection{UCD model} 
The UCD model was trained on known UCDs observed by Euclid: the 16\,840 spectroscopically confirmed UCDs in the catalogue, with their catalogue photometry, and the 494 objects of the reference set (Sec.\,\ref{sec.reference_objects}) that were not among them; the remaining 779 objects of the reference set were already in the spectroscopic sample. The two samples were merged by their Euclid identifiers, so that objects in both were used once, which gave a training set of 17\,334 objects. We excluded 44 objects (7 confirmed and 37 reference objects) with colours outside the region $2.2 < I_\mathrm{E}-Y_\mathrm{E} < 5.5$, $-0.25 < Y_\mathrm{E}-J_\mathrm{E} < 1$, and $-0.25 < Y_\mathrm{E}-H_\mathrm{E} < 2$, mostly with unreliable photometry; they lay far from the UCD locus and would otherwise have required a separate, very broad component. Since some spectral types are much more common in the training set than others, each object was weighted by the inverse of the number of objects of its spectral type (in bins of 1 subtype, with weights limited to 10 times the median), so that the rare types, which populate the sparse parts of the locus, shaped the model as much as the common ones; the amplitudes of the components were then recomputed from the unweighted training set. We fitted models with 7--20 components, each from a single initialisation, and adopted the minimum of the Bayesian information criterion (BIC), $N_\mathrm{UCD} = 15$ (Fig.~\ref{fig.bic}). The components are shown in Fig.~\ref{fig.ucd_model}.

\subsection{Fit to the catalogue} 
\begin{figure}
\includegraphics[width=\linewidth]{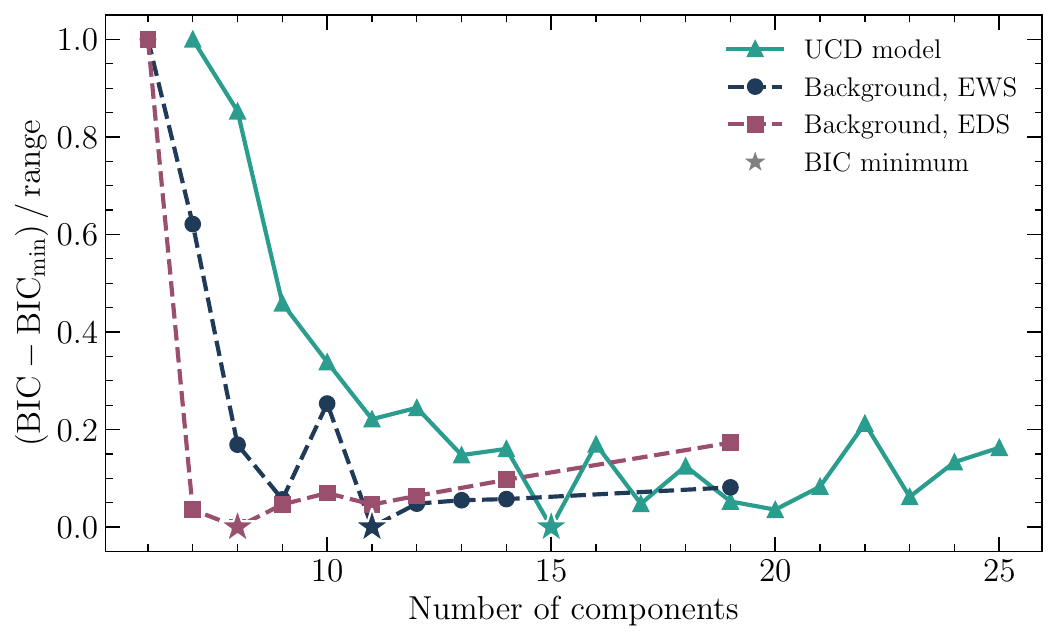} 
\caption{Bayesian information criterion (BIC) as a function of the number of Gaussian components. The solid line shows the UCD model, fitted to the known UCDs; the same model was used for both surveys. The dashed lines show the background model of the joint fit for the EWS and the EDS. For each curve, the BIC was rescaled to run from 0 (minimum) to 1 (maximum), because the fits contain different numbers of sources. Stars mark the BIC minima, which we adopted: 15 components for the UCD model, and 11 and 8 for the background of the EWS and the EDS. The background counts include the components added for the faint contamination peak and for outliers. Beyond the minimum, the BIC increases again: additional components do not improve the fit enough to justify their extra parameters.}
\label{fig.bic}
\end{figure}

\begin{figure*}
\includegraphics[width=\linewidth]{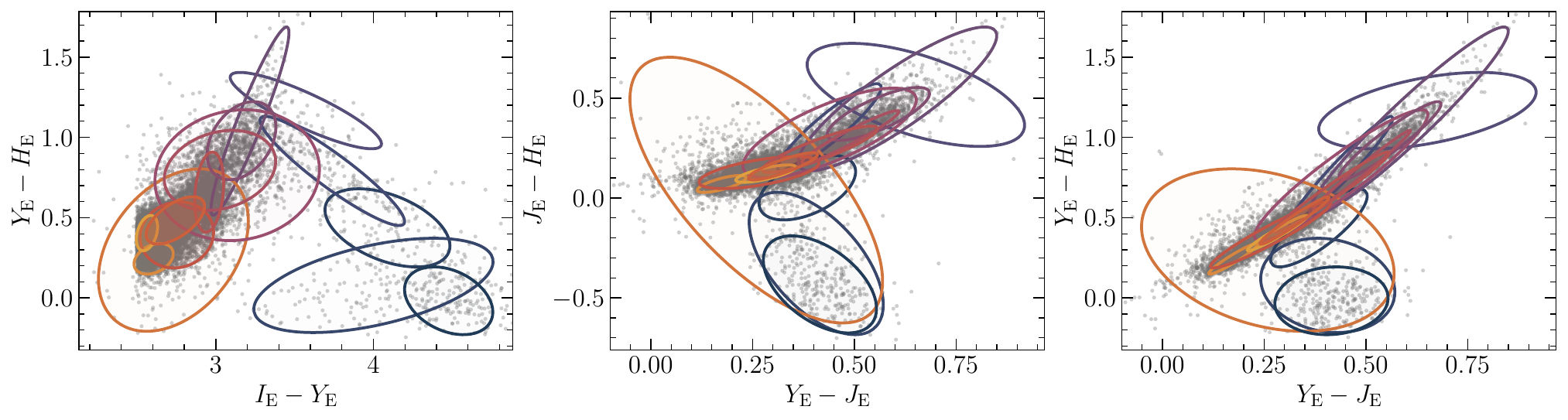} 
\caption{Components of the UCD model in three colour--colour planes. The ellipses show the intrinsic (deconvolved) Gaussian components at $2\sigma$, coloured in order of their mean $I_\mathrm{E}-Y_\mathrm{E}$ (from ochre to navy), which roughly follows the spectral sequence. The grey points are the known UCDs the model was fitted to, with their measured colours; they spread wider than the ellipses because of their photometric uncertainties. The number of components (15) was chosen by the BIC (Fig.\,{\color{red}\ref{fig.bic}}). The apparent void in the data at $(I_\mathrm{E}-Y_\mathrm{E},\,Y_\mathrm{E}-H_\mathrm{E}) \approx (3.9, 0.4)$, discussed in Sec.\,\ref{sec.Tgap}, lies near the centre of a component rather than at its edge, so UCDs with these colours are well covered by the model. Likewise, the unusually red L dwarfs, with $Y_\mathrm{E}-H_\mathrm{E}$ reaching 1.5 and beyond, are covered by a component that includes the normal L dwarfs and extends to these red colours.}
\label{fig.ucd_model}
\end{figure*}

With the shapes of the UCD components fixed, we fitted the model to the input catalogue: the background components and the amplitudes of the UCD components were fitted together by maximising the likelihood of all catalogue sources. The amplitude of each UCD component could change by at most a factor of 3 relative to its share in the training set, so that contaminants near the UCD locus could not inflate the UCD part. The reference UCDs in the catalogue were assigned to the UCD part, so that they would not shape the background. Contaminants have no reason to follow the UCD sequence, so the background should be smooth across the UCD locus. To ensure this, we set lower limits on the variances of the background components: 0.2\,mag$^2$ within 3$\sigma$ of the UCD components and 0.02\,mag$^2$ elsewhere. A fixed, broad component accounted for outliers that no other component described. The fit included all sources in the colour box (Sec.\,\ref{sec.ucd_probability}) extended by 0.5\,mag in each colour, to avoid edge effects near the locus; candidates were selected only within the box itself. The iterations stopped when the relative change of the log-likelihood fell below $10^{-5}$. We chose the number of background components by repeating the fit with 5--25 components on a random subsample of 100\,000 sources (Fig.~\ref{fig.bic}). The BIC was lowest for 11 components (8 for EDS), and we adopted these values.


\section{Calibration of the selection thresholds}\label{app.thresholds}

A source is selected as a UCD candidate if its $P_\mathrm{UCD}$ lies above a threshold. A single threshold for all sources would not work well. Bright UCDs have precise colours and receive a $P_\mathrm{UCD}$ close to 1, whereas faint UCDs have noisy colours, and their $P_\mathrm{UCD}$ is spread over a wide range of values. The same threshold would therefore keep almost all bright UCDs but miss many faint ones. Instead, we chose the threshold separately at each magnitude, so that the candidate tables are equally complete at all magnitudes. To find these thresholds, we needed a set of UCDs with known properties that are as noisy as the real ones.

We therefore injected 50\,000 artificial UCDs into the catalogue. They were used only to calibrate the selection and are not part of the candidate tables. Each received the colours of a UCD from the reference set, a $J_\mathrm{E}$ magnitude between that of the brightest and the faintest catalogue sources, and photometric uncertainties taken from catalogue sources of the same magnitude. We then computed their $P_\mathrm{UCD}$ exactly as for the catalogue sources, and split them by S/N$(I_\mathrm{E})$ in the same way as the candidates.

\begin{figure*}
\includegraphics[width=\linewidth]{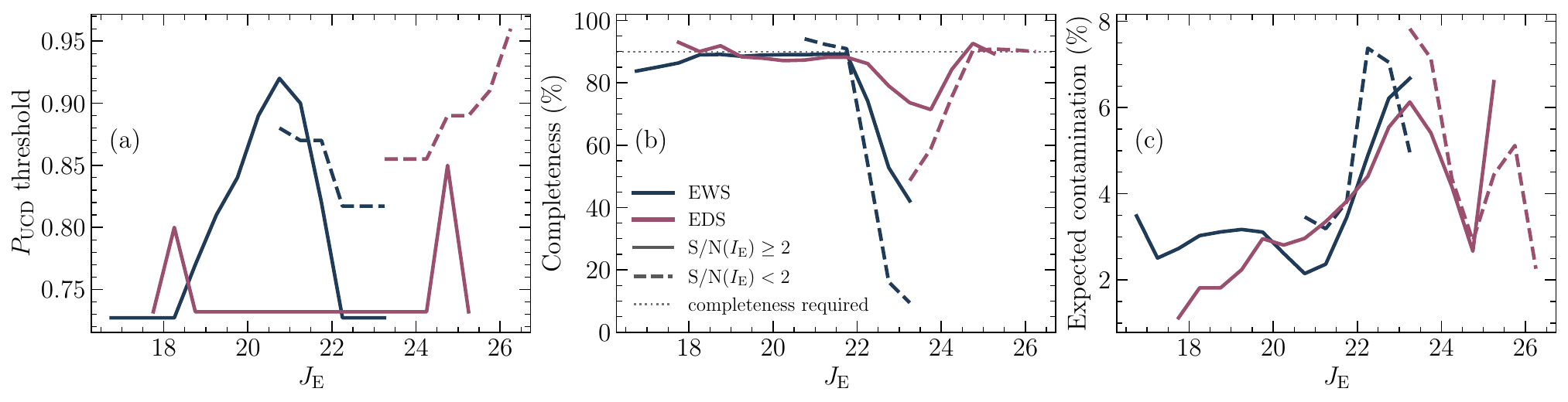} 
\caption{Selection of the candidates as a function of $J_\mathrm{E}$, in the EWS (navy) and the EDS (plum), for sources with S/N$(I_\mathrm{E}) \geq 2$ (solid lines) and S/N$(I_\mathrm{E}) < 2$ (dashed lines). (a) The $P_\mathrm{UCD}$ threshold: a source is selected as a candidate if its $P_\mathrm{UCD}$ is above this value. The threshold was set separately in each magnitude bin, using artificial UCDs injected into the catalogue (Appendix\,\ref{app.thresholds}). (b) The completeness: the fraction of the injected UCDs whose $P_\mathrm{UCD}$ is above the threshold, i.e. the fraction of real UCDs we expect to find in the candidate tables. The dotted line shows the required completeness of 90\%. At the faintest magnitudes, the threshold could not be lowered further, and the completeness drops below this value. Because the EDS is deeper, its completeness stays high to fainter magnitudes. (c) The expected contamination: the mean of $1 - P_\mathrm{UCD}$ of the candidates, i.e. the fraction of them that the model considers background sources. Bins with fewer than 20 injected UCDs are not shown.}
\label{fig.completeness}
\end{figure*}

Within each S/N class, we grouped the injected UCDs into bins of 0.5\,mag in $J_\mathrm{E}$. In each bin, we set the $P_\mathrm{UCD}$ threshold so that 90\% of the injected UCDs lie above it. Where few background sources reach a high $P_\mathrm{UCD}$, mostly at bright magnitudes, we raised the completeness further, up to 99\%, as long as the expected contamination of the bin stayed below 2\%. The expected contamination is the mean of $1-P_\mathrm{UCD}$ over the candidates in the bin. It is the fraction of the candidates that the model itself considers background sources, and is therefore an estimate based on the model rather than a measured value. 
Figure\,\ref{fig.completeness} shows the thresholds, the completeness, and the expected contamination as a function of $J_\mathrm{E}$.


The completeness refers to the UCDs that lie within the colour box and in the given S/N class. For example, a completeness of 90\% at $J_\mathrm{E} = 22$ in Table\,\ref{tab.UCD_candidates_EWS_main} means that this table contains 90\% of the UCDs at that magnitude that lie within the colour box and have S/N$(I_\mathrm{E}) \geq 2$. 

\section{Photometric UCD candidates}
We list the photometric UCD candidates in four tables, one for each survey (EWS and EDS) and each $\mathrm{S/N}(I_\mathrm{E})$ class: Tables\,\ref{tab.UCD_candidates_EWS_main} and \ref{tab.UCD_candidates_EWS_low_snr_I} for the EWS with $\mathrm{S/N}(I_\mathrm{E})\geq2$ and $<2$, and Tables\,\ref{tab.UCD_candidates_EDS_main} and \ref{tab.UCD_candidates_EDS_low_snr_I} for the EDS. In the paper, we show only excerpts of these tables, with a few example objects each. The full tables are available in electronic form at the CDS.

\begin{table*}
\caption{First 10 L and T dwarf candidates with $\mathrm{S/N}(I_\mathrm{E}) \geq 2$ and PhT uncertainties of at most 3 subtypes in the EWS, sorted by right ascension.}
\label{tab.UCD_candidates_EWS_main}
\centering
\begin{tabular}{lrrllllrl}
\hline\hline
\texttt{source\_id} & RA & Dec & $J_\mathrm{E}$ & $I_\mathrm{E}-Y_\mathrm{E}$ & $Y_\mathrm{E}-H_\mathrm{E}$ & $J_\mathrm{E}-H_\mathrm{E}$ & $P_\mathrm{UCD}$ & PhT \\
 & deg & deg & mag & mag & mag & mag &  &  \\
\hline
$-$6955630639241447 & 0.69556 & $-$63.92414 & 19.39$\pm$0.01 & 2.96$\pm$0.02 & 0.58$\pm$0.01 & 0.21$\pm$0.01 & 0.997 & L0$\pm$2 \\
$-$7553532641981851 & 0.75535 & $-$64.19819 & 19.94$\pm$0.01 & 2.94$^{+0.05}_{-0.04}$ & 0.70$\pm$0.02 & 0.25$\pm$0.02 & 0.997 & L1$^{+3}_{-2}$ \\
$-$9406181610426549 & 0.94062 & $-$61.04265 & 21.82$^{+0.03}_{-0.04}$ & 3.03$^{+0.19}_{-0.16}$ & 0.57$^{+0.06}_{-0.07}$ & 0.22$\pm$0.05 & 0.993 & L0$\pm$3 \\
$-$9620936648256301 & 0.96209 & $-$64.82563 & 20.72$\pm$0.03 & 4.00$^{+0.21}_{-0.18}$ & 0.07$\pm$0.04 & $-$0.50$\pm$0.04 & 0.993 & T9$^{+1}_{-2}$ \\
$-$10131933641769992 & 1.01319 & $-$64.17700 & 16.90$\pm$0.00 & 3.20$\pm$0.01 & 1.16$\pm$0.00 & 0.53$\pm$0.00 & 0.997 & L7$^{+1}_{-2}$ \\
$-$14028307641573559 & 1.40283 & $-$64.15736 & 20.02$\pm$0.01 & 3.14$\pm$0.06 & 1.12$^{+0.03}_{-0.02}$ & 0.51$\pm$0.01 & 1.000 & L6$^{+2}_{-3}$ \\
$-$15825574647691718 & 1.58256 & $-$64.76917 & 19.97$\pm$0.01 & 2.92$^{+0.04}_{-0.03}$ & 0.61$\pm$0.02 & 0.21$^{+0.02}_{-0.01}$ & 0.995 & L0$^{+2}_{-3}$ \\
$-$16236503609786856 & 1.62365 & $-$60.97869 & 20.26$\pm$0.01 & 4.45$^{+0.21}_{-0.15}$ & 0.22$\pm$0.02 & $-$0.20$\pm$0.02 & 0.999 & T4$\pm$1 \\
$-$16783193652967601 & 1.67832 & $-$65.29676 & 20.01$\pm$0.01 & 2.79$^{+0.03}_{-0.04}$ & 0.76$\pm$0.02 & 0.31$\pm$0.02 & 0.909 & L1$^{+3}_{-2}$ \\
$-$17087681632209319 & 1.70877 & $-$63.22093 & 20.55$\pm$0.02 & 3.01$^{+0.07}_{-0.06}$ & 0.57$\pm$0.03 & 0.22$^{+0.03}_{-0.04}$ & 0.995 & L1$\pm$2 \\
\hline
\end{tabular}
\end{table*}

\begin{table*}
\caption{First 10 L and T dwarf candidates with $\mathrm{S/N}(I_\mathrm{E}) < 2$ and PhT uncertainties of at most 3 subtypes in the EWS, sorted by right ascension.}
\label{tab.UCD_candidates_EWS_low_snr_I}
\centering
\begin{tabular}{lrrllllrl}
\hline\hline
\texttt{source\_id} & RA & Dec & $J_\mathrm{E}$ & $I_\mathrm{E}-Y_\mathrm{E}$ & $Y_\mathrm{E}-H_\mathrm{E}$ & $J_\mathrm{E}-H_\mathrm{E}$ & $P_\mathrm{UCD}$ & PhT \\
 & deg & deg & mag & mag & mag & mag &  &  \\
\hline
$-$37665307604336489 & 3.76653 & $-$60.43365 & 21.71$^{+0.08}_{-0.07}$ & 3.60 & 1.28$^{+0.19}_{-0.15}$ & 0.59$^{+0.10}_{-0.09}$ & 0.890 & L7$\pm$2 \\
$-$104511427548752237 & 10.45114 & $-$54.87522 & 21.42$\pm$0.03 & 5.23 & $-$0.07$\pm$0.05 & $-$0.50$\pm$0.05 & 0.923 & T7$\pm$1 \\
$-$111903411642730104 & 11.19034 & $-$64.27301 & 21.62$^{+0.02}_{-0.03}$ & 4.67$^{+0.78}_{-0.45}$ & 0.17$\pm$0.05 & $-$0.25$^{+0.03}_{-0.04}$ & 0.996 & T4$\pm$1 \\
$-$159109906527076403 & 15.91099 & $-$52.70764 & 22.04$^{+0.03}_{-0.04}$ & 4.60$^{+1.00}_{-0.59}$ & 0.22$^{+0.08}_{-0.07}$ & $-$0.07$\pm$0.05 & 0.867 & T3$\pm$1 \\
$-$177321282584197844 & 17.73213 & $-$58.41978 & 21.55$\pm$0.03 & 4.71$^{+0.75}_{-0.48}$ & 0.05$\pm$0.06 & $-$0.35$^{+0.06}_{-0.04}$ & 0.998 & T5$^{+2}_{-1}$ \\
$-$193501806575389455 & 19.35018 & $-$57.53895 & 21.27$\pm$0.02 & 4.72$^{+0.84}_{-0.45}$ & 0.14$\pm$0.04 & $-$0.37$\pm$0.03 & 0.996 & T5$^{+2}_{-1}$ \\
$-$262666261511336741 & 26.26663 & $-$51.13367 & 21.11$\pm$0.02 & 5.16$^{+1.13}_{-0.46}$ & 0.34$^{+0.05}_{-0.04}$ & 0.04$^{+0.04}_{-0.03}$ & 0.917 & T3$^{+1}_{-2}$ \\
$-$274925031451655809 & 27.49250 & $-$45.16558 & 21.67$\pm$0.04 & 4.94$^{+1.39}_{-0.75}$ & 0.02$^{+0.09}_{-0.08}$ & $-$0.50$^{+0.07}_{-0.08}$ & 0.987 & T7$^{+1}_{-2}$ \\
$-$281037781502477155 & 28.10378 & $-$50.24772 & 21.84$\pm$0.03 & 4.02$^{+0.74}_{-0.38}$ & 0.13$\pm$0.07 & $-$0.27$^{+0.05}_{-0.06}$ & 0.969 & T5$\pm$1 \\
$-$286899024524839343 & 28.68990 & $-$52.48393 & 22.35$^{+0.06}_{-0.08}$ & 3.69$^{+0.76}_{-0.48}$ & 0.32$^{+0.13}_{-0.11}$ & $-$0.14$\pm$0.09 & 0.856 & T3$\pm$1 \\
\hline
\end{tabular}
\end{table*}

\begin{table*}
\caption{First 10 L and T dwarf candidates with $\mathrm{S/N}(I_\mathrm{E}) \geq 2$ and PhT uncertainties of at most 3 subtypes in the EDS, sorted by right ascension.}
\label{tab.UCD_candidates_EDS_main}
\centering
\begin{tabular}{lrrllllrl}
\hline\hline
\texttt{source\_id} & RA & Dec & $J_\mathrm{E}$ & $I_\mathrm{E}-Y_\mathrm{E}$ & $Y_\mathrm{E}-H_\mathrm{E}$ & $J_\mathrm{E}-H_\mathrm{E}$ & $P_\mathrm{UCD}$ & PhT \\
 & deg & deg & mag & mag & mag & mag &  &  \\
\hline
$-$509179404282206335 & 50.91794 & $-$28.22063 & 21.53$\pm$0.02 & 2.97$\pm$0.12 & 0.65$^{+0.06}_{-0.04}$ & 0.17$^{+0.02}_{-0.03}$ & 0.956 & L1$^{+3}_{-2}$ \\
$-$511046546269779696 & 51.10465 & $-$26.97797 & 20.23$\pm$0.01 & 3.75$^{+0.07}_{-0.06}$ & 0.67$^{+0.01}_{-0.02}$ & 0.31$\pm$0.01 & 1.000 & T1$\pm$1 \\
$-$512664377271740352 & 51.26644 & $-$27.17404 & 20.49$\pm$0.01 & 2.98$^{+0.05}_{-0.04}$ & 0.60$\pm$0.02 & 0.22$\pm$0.02 & 0.998 & L1$\pm$2 \\
$-$513207280278535521 & 51.32073 & $-$27.85355 & 20.86$\pm$0.01 & 2.87$\pm$0.06 & 0.66$\pm$0.03 & 0.21$\pm$0.02 & 0.985 & L0$^{+2}_{-3}$ \\
$-$516302447289028908 & 51.63024 & $-$28.90289 & 20.01$\pm$0.01 & 2.90$^{+0.03}_{-0.02}$ & 0.65$^{+0.02}_{-0.01}$ & 0.23$\pm$0.01 & 0.997 & L0$\pm$2 \\
$-$516938349281011974 & 51.69383 & $-$28.10120 & 17.44$\pm$0.00 & 2.90$\pm$0.00 & 0.65$\pm$0.00 & 0.23$\pm$0.00 & 1.000 & L0$\pm$2 \\
$-$517137618281318509 & 51.71376 & $-$28.13185 & 21.26$\pm$0.02 & 4.19$\pm$0.23 & 0.09$\pm$0.04 & $-$0.38$\pm$0.03 & 0.996 & T6$^{+2}_{-1}$ \\
$-$517518386295768168 & 51.75184 & $-$29.57682 & 19.34$\pm$0.01 & 3.37$^{+0.03}_{-0.02}$ & 1.07$\pm$0.01 & 0.52$\pm$0.01 & 1.000 & L7$\pm$2 \\
$-$519971830278279220 & 51.99718 & $-$27.82792 & 19.77$\pm$0.01 & 4.57$^{+0.10}_{-0.09}$ & 0.12$\pm$0.02 & $-$0.24$\pm$0.01 & 1.000 & T4$\pm$1 \\
$-$520901838294873088 & 52.09018 & $-$29.48731 & 21.31$^{+0.02}_{-0.03}$ & 2.95$^{+0.12}_{-0.11}$ & 0.61$\pm$0.04 & 0.23$\pm$0.03 & 0.991 & L0$\pm$2 \\
\hline
\end{tabular}
\end{table*}

\begin{table*}
\caption{First 10 L and T dwarf candidates with $\mathrm{S/N}(I_\mathrm{E}) < 2$ and PhT uncertainties of at most 3 subtypes in the EDS, sorted by right ascension.}
\label{tab.UCD_candidates_EDS_low_snr_I}
\centering
\begin{tabular}{lrrllllrl}
\hline\hline
\texttt{source\_id} & RA & Dec & $J_\mathrm{E}$ & $I_\mathrm{E}-Y_\mathrm{E}$ & $Y_\mathrm{E}-H_\mathrm{E}$ & $J_\mathrm{E}-H_\mathrm{E}$ & $P_\mathrm{UCD}$ & PhT \\
 & deg & deg & mag & mag & mag & mag &  &  \\
\hline
$-$516628167271861797 & 51.66282 & $-$27.18618 & 21.57$\pm$0.02 & 4.55$^{+0.86}_{-0.38}$ & 0.78$\pm$0.03 & 0.32$\pm$0.03 & 0.991 & T1$\pm$1 \\
$-$523930891285345163 & 52.39309 & $-$28.53452 & 23.82$^{+0.16}_{-0.15}$ & 5.42 & 0.28$^{+0.66}_{-0.53}$ & $-$0.80$^{+0.34}_{-0.44}$ & 0.883 & T7$^{+2}_{-3}$ \\
$-$531300233263740154 & 53.13002 & $-$26.37402 & 21.91$\pm$0.03 & 4.81$^{+1.15}_{-0.67}$ & $-$0.02$^{+0.08}_{-0.07}$ & $-$0.42$\pm$0.05 & 0.966 & T6$^{+2}_{-1}$ \\
$-$564979522489564702 & 56.49795 & $-$48.95647 & 25.49$^{+0.22}_{-0.16}$ & 3.52 & 1.68$^{+0.56}_{-0.44}$ & 0.78$^{+0.23}_{-0.21}$ & 0.949 & L7$^{+2}_{-3}$ \\
$-$567921477507425023 & 56.79215 & $-$50.74250 & 23.71$^{+0.08}_{-0.07}$ & 5.23 & $-$0.26$^{+0.17}_{-0.18}$ & $-$0.73$\pm$0.16 & 0.920 & T8$\pm$2 \\
$-$575959679503837459 & 57.59597 & $-$50.38375 & 22.67$^{+0.03}_{-0.02}$ & 4.65$^{+0.83}_{-0.46}$ & 0.07$^{+0.06}_{-0.05}$ & $-$0.38$^{+0.03}_{-0.04}$ & 0.995 & T6$^{+2}_{-1}$ \\
$-$591826326496757917 & 59.18263 & $-$49.67579 & 22.59$\pm$0.02 & 4.85$^{+0.92}_{-0.51}$ & 0.28$^{+0.05}_{-0.04}$ & $-$0.07$^{+0.03}_{-0.04}$ & 0.901 & T3$\pm$1 \\
$-$595662001504327211 & 59.56620 & $-$50.43272 & 22.65$\pm$0.02 & 4.58$^{+0.68}_{-0.41}$ & 0.15$\pm$0.04 & $-$0.12$^{+0.04}_{-0.03}$ & 0.958 & T4$\pm$1 \\
$-$604138244471098923 & 60.41382 & $-$47.10989 & 22.30$\pm$0.02 & 5.00$^{+0.75}_{-0.41}$ & 0.10$\pm$0.03 & $-$0.25$^{+0.03}_{-0.02}$ & 0.993 & T5$\pm$1 \\
$-$606355057464252585 & 60.63551 & $-$46.42526 & 22.72$\pm$0.04 & 4.32$^{+0.83}_{-0.52}$ & 0.03$^{+0.09}_{-0.08}$ & $-$0.28$\pm$0.07 & 0.937 & T5$\pm$1 \\
\hline
\end{tabular}
\end{table*}

\section{Selecting UCD candidates for other science cases}\label{app.users}
The candidate tables (Tables\,\ref{tab.UCD_candidates_EWS_main} and \ref{tab.UCD_candidates_EWS_low_snr_I}) contain the UCD candidates selected for this paper (Sec.\,\ref{sec.candidates}). Different science cases, however, need different trade-offs between completeness and contamination. We therefore also provide catalogues for users, which contain all sources of the point-source catalogue that can be selected, that is, sources inside the colour box that pass the hard cuts (Sec.\,\ref{sec.ucd_probability}). Tables\,\ref{tab.users_EWS} and \ref{tab.users_EDS} show their first rows for the EWS and the EDS. For each source, the catalogues give $P_\mathrm{UCD}$, the PhT and its uncertainty, S/N$(I_\mathrm{E})$, and the completeness $C_\mathrm{cut}$ at which the source enters a selection. A sample with a completeness $C$ consists of the sources with $C_\mathrm{cut}<C$ and $P_\mathrm{UCD}$ above the threshold floor of their S/N$(I_\mathrm{E})$ class (Appendix\,\ref{app.thresholds}). The column $C_\mathrm{paper}$ gives the completeness used for each source's $J_\mathrm{E}$ bin in this paper.

Users can make their own selection with a \textit{Jupyter} notebook (\texttt{users\_select\_candidates.ipynb}), 
which requires only \texttt{numpy}, \texttt{astropy}, and \texttt{matplotlib}. The notebook selects the sources for a chosen completeness, S/N$(I_\mathrm{E})$ class, and range in $J_\mathrm{E}$ and PhT. It reports the number of selected sources, their expected contamination, and the expected number of true UCDs among them. With the completeness used in this paper, it reproduces Tables\,\ref{tab.UCD_candidates_EWS_main} and \ref{tab.UCD_candidates_EWS_low_snr_I} exactly. Its parameters are described in the notebook itself. The completeness refers to UCDs inside the colour box and does not include the losses caused by the criteria that defined the input catalogue (Sec.\,\ref{sec.completeness}). For a range of PhT, it can also differ from the requested value (Fig.\,\ref{fig.completeness_pht}). The full tables are only available in electronic form at the CDS via anonymous ftp to \url{cdsarc.cds.unistra.fr} (130.79.128.5) or via \url{https://cdsarc.cds.unistra.fr/cgi-bin/qcat?J/A+A/}.

\begin{table*}
\caption{Example rows of the EWS catalogue for users, sorted by right ascension: 312\,030 sources, of which 229\,428 are in Tables\,\ref{tab.UCD_candidates_EWS_main} and \ref{tab.UCD_candidates_EWS_low_snr_I}. A source is selected for a completeness $C$ if $C_\mathrm{cut} < C$ and $P_\mathrm{UCD}$ is above the floor of its S/N$(I_\mathrm{E})$ class; with $C = C_\mathrm{paper}$ this gives the paper tables.}
\label{tab.users_EWS}
\centering
\begin{tabular}{lrrlrrrrrl}
\hline\hline
\texttt{source\_id} & RA & Dec & $J_\mathrm{E}$ & $P_\mathrm{UCD}$ & S/N$(I_\mathrm{E})$ & $C_\mathrm{cut}$ & $C_\mathrm{paper}$ & In tables & PhT \\
 & deg & deg & mag &  &  &  &  &  &  \\
\hline
$-$5434503649934369 & 0.54345 & $-$64.99344 & 23.04$^{+0.17}_{-0.12}$ & 0.345 & 3.9 & 0.985 & 0.90 & no & M6 \\
$-$5434655650689030 & 0.54347 & $-$65.06890 & 21.36$\pm$0.03 & 0.950 & 11.5 & 0.847 & 0.90 & yes & M7 \\
$-$5583079609594637 & 0.55831 & $-$60.95946 & 23.32$^{+0.11}_{-0.12}$ & 0.960 & 3.4 & 0.447 & 0.90 & yes & M7 \\
$-$5624111650923551 & 0.56241 & $-$65.09236 & 22.66$^{+0.06}_{-0.08}$ & 0.967 & 2.2 & 0.236 & 0.90 & yes & M7 \\
$-$5802110640061105 & 0.58021 & $-$64.00611 & 22.62$^{+0.06}_{-0.08}$ & 0.987 & 5.4 & 0.013 & 0.90 & yes & M7 \\
$-$5959000643199857 & 0.59590 & $-$64.31999 & 19.88$\pm$0.01 & 0.963 & 31.5 & 0.770 & 0.90 & yes & M7 \\
$-$6308540643551700 & 0.63085 & $-$64.35517 & 22.67$\pm$0.07 & 0.695 & 1.5 & 0.454 & 0.90 & no & L4 \\
$-$6361895639207566 & 0.63619 & $-$63.92076 & 22.15$\pm$0.06 & 0.430 & 5.8 & 0.904 & 0.90 & no & M8 \\
$-$7325051639128165 & 0.73251 & $-$63.91282 & 20.33$\pm$0.02 & 0.448 & 33.2 & 0.964 & 0.90 & no & M8 \\
$-$7910720628157736 & 0.79107 & $-$62.81577 & 21.70$\pm$0.05 & 0.223 & 7.1 & 0.984 & 0.90 & no & L0 \\
\hline
\end{tabular}
\end{table*}

\begin{table*}
\caption{Example rows of the EDS catalogue for users, sorted by right ascension: 30\,681 sources, of which 21\,761 are in Tables\,\ref{tab.UCD_candidates_EDS_main} and \ref{tab.UCD_candidates_EDS_low_snr_I}. A source is selected for a completeness $C$ if $C_\mathrm{cut} < C$ and $P_\mathrm{UCD}$ is above the floor of its S/N$(I_\mathrm{E})$ class; with $C = C_\mathrm{paper}$ this gives the paper tables.}
\label{tab.users_EDS}
\centering
\begin{tabular}{lrrlrrrrrl}
\hline\hline
\texttt{source\_id} & RA & Dec & $J_\mathrm{E}$ & $P_\mathrm{UCD}$ & S/N$(I_\mathrm{E})$ & $C_\mathrm{cut}$ & $C_\mathrm{paper}$ & In tables & PhT \\
 & deg & deg & mag &  &  &  &  &  &  \\
\hline
$-$506082587276232766 & 50.60826 & $-$27.62328 & 24.81$^{+0.16}_{-0.17}$ & 0.745 & 0.4 & 0.952 & 0.90 & no & L6 \\
$-$506228362276141101 & 50.62284 & $-$27.61411 & 24.27$^{+0.31}_{-0.26}$ & 0.964 & 0.6 & 0.306 & 0.90 & yes & T1 \\
$-$506251304277198463 & 50.62513 & $-$27.71985 & 21.32$^{+0.02}_{-0.03}$ & 0.996 & 11.3 & 0.000 & 0.90 & yes & L2 \\
$-$506404524277781083 & 50.64045 & $-$27.77811 & 24.27$^{+0.31}_{-0.25}$ & 0.962 & 0.6 & 0.306 & 0.90 & yes & L7 \\
$-$506568985276967041 & 50.65690 & $-$27.69670 & 24.81$^{+0.41}_{-0.23}$ & 0.965 & 0.0 & 0.667 & 0.90 & yes & T2 \\
$-$506688923276221456 & 50.66889 & $-$27.62215 & 22.58$^{+0.06}_{-0.05}$ & 0.943 & 6.1 & 0.504 & 0.90 & yes & M7 \\
$-$506721045276522228 & 50.67210 & $-$27.65222 & 20.49$\pm$0.01 & 0.066 & 57.9 & 0.969 & 0.90 & no & M7 \\
$-$506753912267511758 & 50.67539 & $-$26.75118 & 23.71$\pm$0.06 & 0.759 & 1.4 & 0.703 & 0.90 & no & T6 \\
$-$506843625277312722 & 50.68436 & $-$27.73127 & 23.86$^{+0.15}_{-0.14}$ & 0.761 & 1.9 & 0.695 & 0.90 & no & L1 \\
$-$507068901268112415 & 50.70689 & $-$26.81124 & 22.31$\pm$0.04 & 0.007 & 4.2 & 0.990 & 0.90 & no & \ldots \\
\hline
\end{tabular}
\end{table*}

\section{Contaminants associated with nearby galaxies}\label{app.contaminants}
The sky density of T-dwarf candidates in the EWS showed an unexpected excess at Galactic latitudes of $50^\circ<|b|<60^\circ$. Since T dwarfs in our sample lie within a few hundred parsecs, their density should hardly depend on latitude. A closer look showed that the excess came from a few small regions of the sky.

\begin{figure*}
\includegraphics[width=\linewidth]{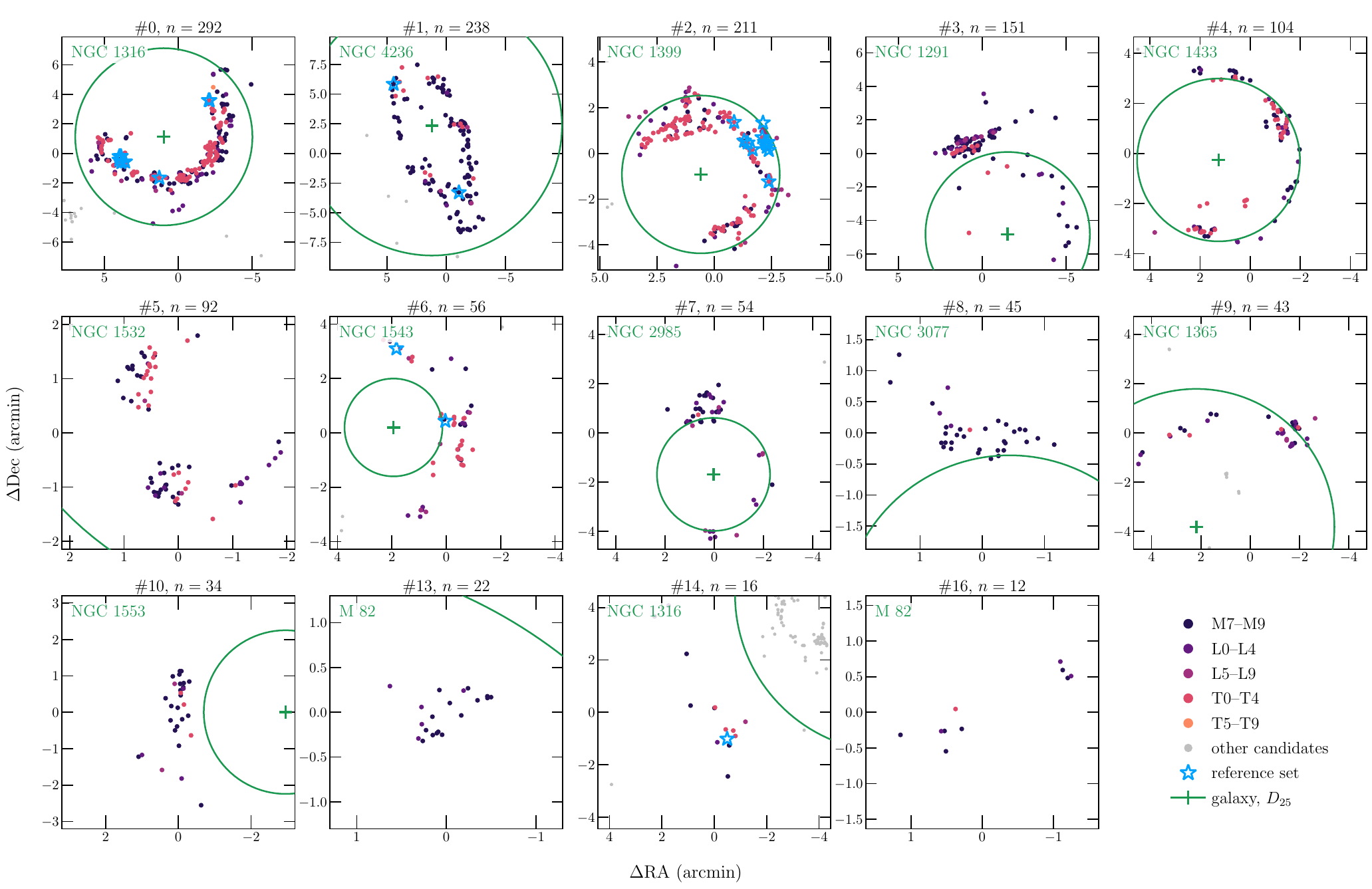}
\caption{Groups of candidates found with friends-of-friends (linking length $2^\prime$) that lie on nearby galaxies. Group members are coloured by photometric class, other candidates are grey, reference objects are blue stars, and the galaxies are shown with their $D_{25}$ diameter (green). The title of each panel gives the group number and the number of members.}
\label{fig.fof_gallery}
\end{figure*}

To find such regions, we linked all candidates closer than $2^\prime$ to each other with a friends-of-friends algorithm \citep{1982ApJ...257..423H}. Groups with at least 11 members do not occur in random catalogues of the same size and footprint, and we found 21 of them. We then compared each group with the density of candidates in a ring of $30^\prime$ around it, and kept the 18 groups that are at least five times denser than their surroundings and significant at more than $5\sigma$. Figure\,\ref{fig.fof_gallery} shows the groups. Almost all of them lie on bright, nearby galaxies, and many follow the structure of the galaxy, forming arcs, rings, and clumps. Their members have a mix of photometric types, mostly M7--M9 and T, which would not be expected for a physical group of UCDs.

\begin{figure*}
\includegraphics[width=\linewidth]{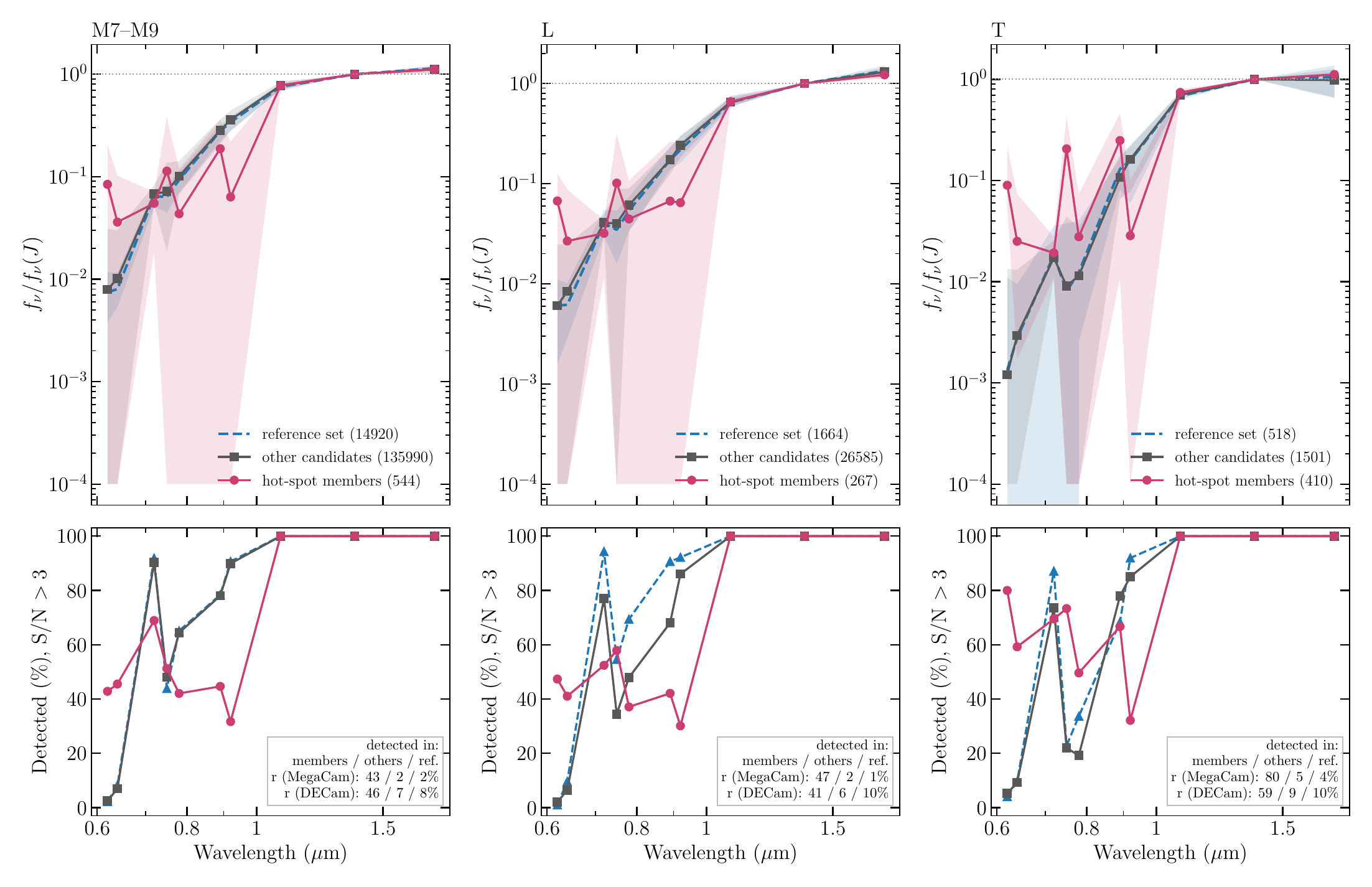}
\caption{Median spectral energy distributions, normalised to $J_\mathrm{E}$ (top), and the fraction of objects detected with S/N$\,>3$ in each band (bottom), for the group members (pink), the other candidates of the same class with the same $J_\mathrm{E}$ distribution (grey), and the reference set (blue), for M7--M9, L, and T dwarfs. Shaded areas show the 16th to 84th percentiles. The group members match the other candidates in the near-infrared, but are much more often detected in the optical.}
\label{fig.fof_sed}
\end{figure*}

Figure\,\ref{fig.fof_sed} compares the spectral energy distributions of the group members, built from the \textit{Euclid} photometry and the ground-based optical photometry included in the \textit{Euclid} MER catalogue \citep{2026arXiv261116533E}, with those of the other candidates of the same class and similar $J_\mathrm{E}$, and with those of the reference set. In $Y_\mathrm{E}$, $J_\mathrm{E}$, and $H_\mathrm{E}$, the three agree, which explains why the members passed our selection. In the optical, however, 40--80\% of the members are detected in $g$ and $r$, compared with only 3--8\% of the other candidates. At $J_\mathrm{E}\approx21$, a UCD would be fainter than about $r=25$, so it would rarely be detected. The members therefore emit much more optical light than a UCD photosphere does, as expected for star clusters, luminous cool giants, or blends of stars in these galaxies, or for photometry affected by the light of the galaxy. A few of the group members have spectroscopic types of M5--M8 in our reference set; given their positions, these may also be cool giants or composite sources rather than M dwarfs, and we flag them as well.

We consider the members of the 18 groups and the candidates within one $D_{25}$ diameter of these galaxies that show the same optical excess as likely contaminants, in total 1488 EWS candidates (789 M7--M9, 275 L, and 424 T dwarfs), and remove them from the candidate tables and from all statistics.


\section{Why were some known UCDs not recovered?}\label{sec.reference_why_excluded}
Some UCDs of the reference set and of the spectroscopically confirmed sample were not recovered in our catalogue of UCD candidates (Tables\,\ref{tab.UCD_candidates_EWS_main} and \ref{tab.UCD_candidates_EWS_low_snr_I}). Here, we investigated the reasons.

\begin{figure*}
\includegraphics[width=\linewidth]{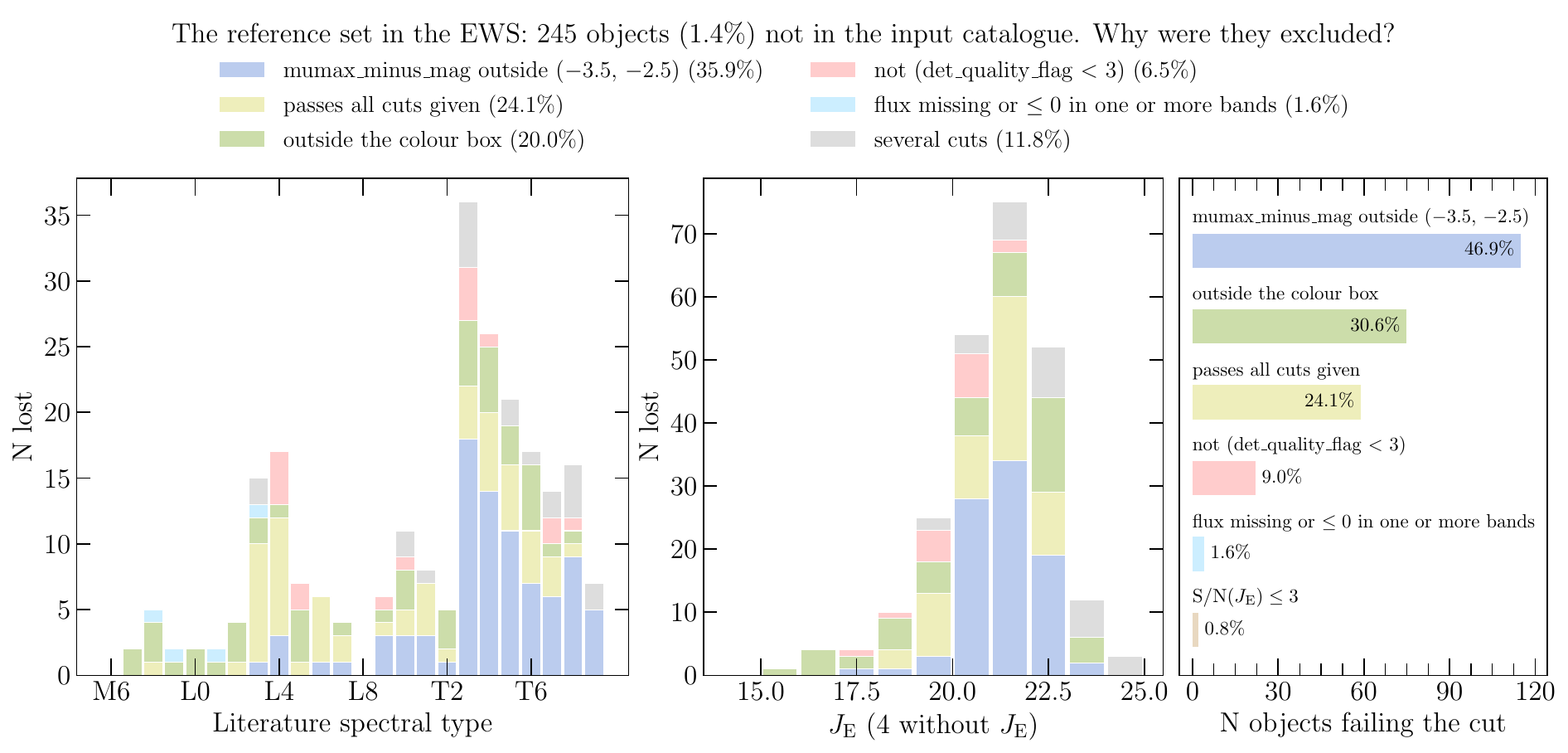} 
\caption{Reference objects in the EWS that are not in the input catalogue (250 objects, or 19.3\% of the reference set in the EWS), and why they were excluded. Here, the input catalogue also includes the colour box described in Sec.\,\ref{sec.ucd_probability}: objects outside the box are counted as excluded. The main reasons were problematic photometry, with a missing or non-positive flux in at least one band (40.0\%) or a detection quality flag set (40.0\%), and point-source morphology outside the selection range (\texttt{mumax\_minus\_mag}; 33.6\%). Left and middle: number of excluded objects per literature spectral type and per $J_\mathrm{E}$ magnitude, coloured by the reason for their exclusion. Objects that fail more than one criterion are grouped as `several cuts', and the percentages in the legend refer to all excluded objects, with each object counted once. Objects without a $J_\mathrm{E}$ measurement are not included in the middle panel. Right: number of excluded objects failing each criterion, regardless of whether they also fail others, so the percentages add up to more than 100\%.}
\label{fig.recovery_input}
\end{figure*}

Of the 17\,582 reference objects, 164 were not located in the EWS but in other Euclid fields, so they could not be in our input catalogue. We therefore restricted the comparison to the remaining 17\,418 reference objects in the EWS. The reference set was compiled from Euclid photometry without any quality or morphology cuts, while the spectroscopic sample was drawn from the point-source catalogue, without any colour cuts other than $I_\mathrm{E}-Y_\mathrm{E}>2.5$. We first investigated how the criteria that defined our input catalogue, including the colour box (Sec.\,\ref{sec.ucd_probability}), affected the recovery of known UCDs. Figure\,\ref{fig.recovery_input} shows that 245 reference objects in the EWS (1.4\%) were not in the input catalogue. Some of them had problematic photometry: 1.6\% had a missing or non-positive flux in at least one NISP band, so that their colours could not be computed, and 9.0\% had a detection quality flag of 3 or higher, above the limit of our input catalogue. In total, 26 reference objects in the EWS (0.1\%) were lost because of problematic photometry, distributed over all spectral types. About half of the 245 objects (47\%) had a \texttt{mumax\_minus\_mag} value outside the range used to select point sources. Of the 241 excluded objects with positive fluxes in all bands, 115 (48\%) failed this criterion, 88 of them for this reason only. Most of these objects were T dwarfs (91\%), and they were at the faint end of the $J_\mathrm{E}$ distribution (median $J_\mathrm{E}=21.5$, compared with 20.2 for all reference objects in the EWS; Figs.\,\ref{fig.magnitude_distribution} and \ref{fig.recovery_input}), where this parameter becomes less reliable because of the lower signal-to-noise ratio. A different selection of point sources would therefore recover more T dwarfs, but probably at the cost of much higher contamination. Finally, 30\% of the excluded objects lay outside the colour box and were considered photometric outliers.

\begin{figure*}
\includegraphics[width=\linewidth]{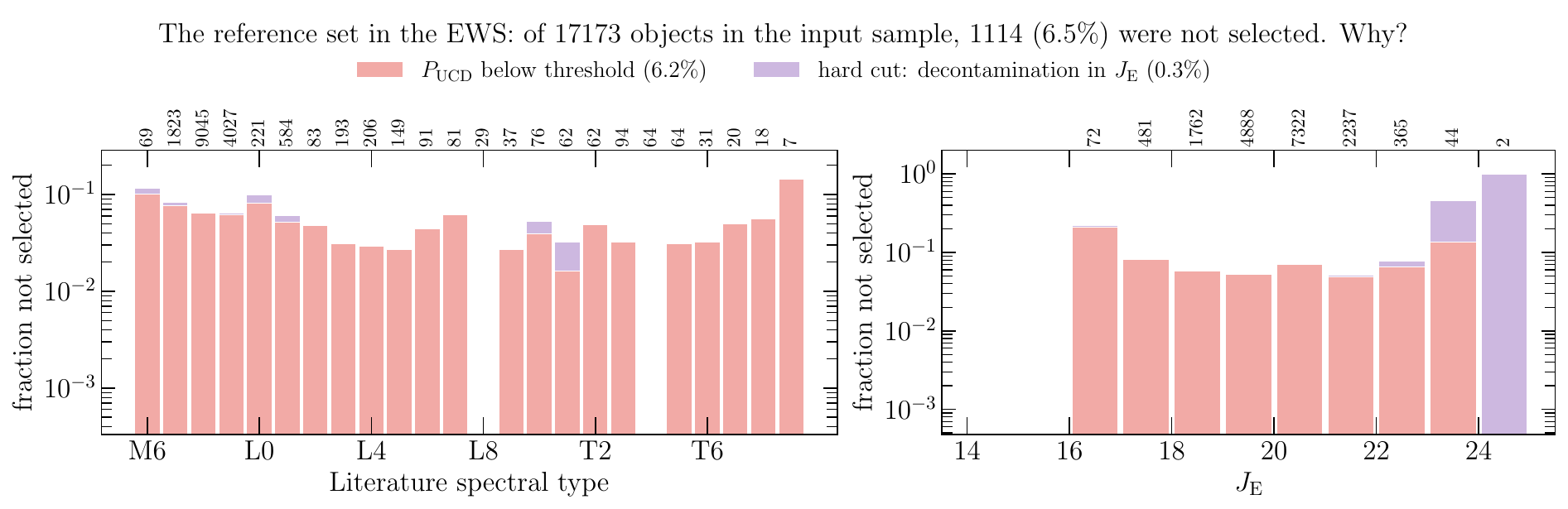} 
\caption{Recovery of the reference objects in the EWS that are in the input catalogue (1046 objects). Our selection recovered 1017 of them (97.2\%). Shown is the fraction of objects that were not selected, per literature spectral type (left) and per $J_\mathrm{E}$ magnitude (right), on a logarithmic scale, with the number of objects per bin above the panels. Objects were not selected if their $P_\mathrm{UCD}$ was below the threshold of their $J_\mathrm{E}$ bin (2.0\%; Sec.\,\ref{sec.candidates}), or if they were removed by the decontamination in $J_\mathrm{E}$ (0.8\%; Sec.\,\ref{sec.decontamination}).}
\label{fig.recovery_selection}
\end{figure*}

Of the 17\,173 reference objects in the input catalogue, the large majority were recovered in our UCD catalogue (Fig.\,\ref{fig.recovery_selection}): 16\,059 objects, or 93.5\%. Only 6.2\% had $P_\mathrm{UCD}$ below the threshold of their $J_\mathrm{E}$ bin, with no strong preference for particular spectral types, and 0.3\% were removed by the decontamination in $J_\mathrm{E}$ (Sec.\,\ref{sec.decontamination}). This high recovery rate is partly by design: the reference set was part of the training set of the UCD model (Sec.\,\ref{sec.selection} and Appendix\,\ref{app.gmm}), and its objects were, in addition, assigned to the UCD part of the model during the fit to the catalogue. The recovery of known UCDs is therefore not an independent measure of the completeness, which we derived from the injected UCDs instead (Sec.\,\ref{sec.candidates}). It does, however, show that our selection method recovers known UCDs reliably, at least at the bright end.



\section{Survey depth comparison}\label{app.depths}
To compare how far different surveys can detect UCDs (Fig.~\ref{fig.horizons}), we computed synthetic magnitudes of model spectra and converted the survey depths into maximum distances. We used model spectra at the resolution of the JWST/NIRSpec prism as distributed with the \texttt{ucdmcmc} package \citep{adam_burgasser_2026_18530144}, with $\log g = 5$ and solar metallicity: BT-Settl \citep{2012RSPTA.370.2765A} at 2500\,K, Sonora Diamondback \citep{2024ApJ...975...59M} from 900 to 2400\,K, and ATMO2020++ \citep{2020A&A...637A..38P, 2021ApJ...918...11L, 2023AJ....166...57M} from 400 to 800\,K. We scaled the surface fluxes to 10\,pc assuming a radius of $0.9\,R_{\rm Jup}$ ($1.0\,R_{\rm Jup}$ at 2500\,K) and computed AB magnitudes in each survey filter, using the filter curves from SPLAT \citep{2017ASInC..14....7B}. We converted effective temperatures into spectral types with the relation of \citet{2021ApJS..253....7K}, which is valid between L0 and Y2.

For each survey, we took the published $5\sigma$ point-source depth in each band and converted it to $3\sigma$, the detection threshold of our catalogue. We assumed that the noise is dominated by the background, so that the $3\sigma$ limit is $2.5\log_{10}(5/3)\approx0.55$\,mag fainter. We then calculated the distance at which a model dwarf reaches this limit, $d = 10\,{\rm pc}\times10^{0.2(m_{\rm lim}-M)}$, using the band that gives the largest distance for surveys with several bands. The depths were taken from \citet[Euclid Wide Survey]{2022A&A...662A.112E}, with the Euclid Deep Survey assumed to be 2\,mag deeper \citep{2025A&A...697A...1E}, \citet[LSST]{2019ApJ...873..111I}, \citet[DES DR2]{2021ApJS..255...20A}, \citet[2MASS]{2006AJ....131.1163S}, \citet[VHS]{2013Msngr.154...35M}, \citet[CatWISE2020]{2021ApJS..253....8M}, and \citet[\textit{Nancy Grace Roman Space Telescope}, medium tier of the High Latitude Wide Area Survey]{2025arXiv250510574O}. Depths published in the Vega system were converted to AB with the offsets of \citet{2007AJ....133..734B}. For the catalogue of this work, we used the selection of Sec.~\ref{sec.selection}: $S/N>3$ in $J_{\rm E}$, $S/N>2$ in $I_{\rm E}$ and $I_{\rm E}-Y_{\rm E}>2.3$. The requirement of positive $Y_{\rm E}$ and $H_{\rm E}$ fluxes does not limit the depth, and the $I_{\rm E}$ detection sets the maximum distance at all spectral types. For comparison, we also show two other Euclid selections: a $3\sigma$ detection in any Euclid band, and a $3\sigma$ detection in all three NISP bands ($Y_{\rm E}$, $J_{\rm E}$ and $H_{\rm E}$) without the $I_{\rm E}$ requirement.

For spectroscopy, we used the limit of $J\approx19$\,mag (2MASS, Vega) for useful UCD spectra from the Euclid red grism \citep{carlos25} and the SPHEREx all-sky depths of \citet{2026ApJ...999..139B}. For Gaia DR4, we show the distance out to which the parallax is measured at $5\sigma$. We computed $G$ magnitudes with the passband and zero points of \citet{2021A&A...649A...3R}, used the DR4 parallax uncertainty as a function of $G$ (about 0.4\,mas at $G=20$; \citealp{2026arXiv261203167H}), and stopped at $G=21$, the faint limit of the DR4 astrometry.

Fig.~\ref{fig.horizons} shows maximum distances, not volumes. To turn them into a surveyed volume or an expected number of objects, the sky area of each survey and the structure of the Galactic disc must be included. For Euclid, the covered volume is also a shell rather than a sphere: the nearest UCDs are bright enough to saturate the detectors, and only the area of the Euclid footprint is covered.

These distances are idealised. They assume a single surface gravity, metallicity and radius per temperature, and ignore extinction, unresolved binaries and the drop in completeness near each survey limit. The small bump around T6 comes from a change in the cloud parameter ($f_{\rm sed}$) between model spectra, not from the surveys.

\end{appendix}

\label{LastPage}
\end{document}